\documentclass[a4paper,UKenglish,nolineno]{socg-lipics-v2021}
\usepackage{amsmath}
\usepackage[font=small,labelfont=bf]{caption}
\usepackage[dvipsnames,x11names,table]{xcolor}
\usepackage{amsthm}
\usepackage{xspace}
\usepackage{graphicx}
\usepackage{hyperref}
\hypersetup{colorlinks=true, urlcolor=Blue, citecolor=DeepSkyBlue4, linkcolor=DeepPink4, breaklinks, unicode} 
\usepackage{url}
\usepackage[shortlabels]{enumitem}
\usepackage[export]{adjustbox}
\usepackage{comment}
\usepackage{mathtools}
\usepackage[T1]{fontenc}
\usepackage{babel}
\usepackage[utf8]{inputenc}
\usepackage[numbers, sort]{natbib} 
\usepackage{multirow}
\usepackage{array}
\usepackage{makecell}
\usepackage{subcaption}
\usepackage{tikz}
\usepackage{lineno}
\usepackage[capitalise]{cleveref}
\hideLIPIcs

\RequirePackage{enumitem}
\setitemize{itemsep=0pt}
\setenumerate{itemsep=0pt}

\RequirePackage{arydshln}
\newtheorem{algorithm}[theorem]{Algorithm}

\crefname{observation}{Observation}{Observations}
\Crefname{observation}{Observation}{Observations}
\crefname{claim}{Claim}{Claims}
\Crefname{claim}{Claim}{Claims}

\ccsdesc[500]{Theory of computation~Computational geometry}
\ccsdesc[500]{Theory of computation~Approximation algorithms analysis}
\keywords{maximum independent set, segments, approximation scheme, dynamic programming, branch decomposition}

\usepackage{thm-restate}

\newenvironment{innerproof}
 {\proof}
 {\endproof}

\newcommand{\occ}{\mathsf{occ}}
\newcommand{\p}{\mathsf{p}}

\newcommand{\grain}{\mathsf{grain}}
\newcommand{\tw}{\mathsf{tw}}
\newcommand{\bw}{\mathsf{bw}}

\newcommand{\eps}{\varepsilon}

\newcommand{\Oh}{\mathcal{O}}
\newcommand{\poly}{\mathsf{poly}}

\newcommand{\sub}{\subseteq}
\newcommand{\sm}{\setminus}

\newcommand{\zz}{\ensuremath{\mathbb{Z}}}
\newcommand{\rr}{\ensuremath{\mathbb{R}}}
\newcommand{\nn}{\ensuremath{\mathbb{N}}}

\newcommand{\rcal}{\ensuremath{\mathcal{R}}}
\newcommand{\pcal}{\ensuremath{\mathcal{P}}}
\newcommand{\dcal}{\ensuremath{\mathcal{D}}}

\definecolor{BrickRed}{rgb}{.72,0,0}
\newcommand{\mycol}{DeepPink4} 
\newcommand{\ccol}[1]{{\textcolor{\mycol}{#1}}}

\title{Carving Segments out of the Plane with  Branch Decompositions}
\date{}

\author{Vera Chekan}
{Humboldt-Universität zu Berlin, Germany}
{vera.chekan@hu-berlin.de}
{https://orcid.org/0000-0002-6165-1566}
{}
\author{Tomasz Krawczyk}
{Warsaw University of Technology, Poland}
{tomasz.krawczyk@pw.edu.pl}
{https://orcid.org/0000-0002-8777-269X}
{Supported by the Polish National Science Centre OPUS-27 grant 2024/53/B/ST6/02558.} 
\author{Michał Włodarczyk}
{University of Warsaw, Poland}
{m.wlodarczyk@mimuw.edu.pl}
{https://orcid.org/0000-0003-0968-8414}
{Supported by the Polish National Science Centre SONATA-19 grant 2023/51/D/ST6/00155.}

\authorrunning{V. Chekan, T. Krawczyk, M. Włodarczyk}

\newcommand{\defproblem}[3]{%
    \vspace{3mm}
    \noindent
    \fbox{%
        \begin{minipage}{0.96\linewidth}
            \textsc{#1}

            \medskip
            \textbf{Input:} #2

            \textbf{Task:} #3
        \end{minipage}%
    }
    \vspace{2mm}
}

\definecolor{shrekgreen}{HTML}{8CBF3F}

\ifdefined\DEBUG{}
\newcommand{\mic}[1]{{\color{blue}{#1}}}
\def\rem#1{{\marginpar{\raggedright\scriptsize #1}}}
\newcommand{\micr}[1]{\rem{\textcolor{blue}{\(\bullet \) #1}}}
\newcommand{\ver}[1]{{\color{purple}{#1}}}
\newcommand{\verr}[1]{\rem{\textcolor{purple}{\(\bullet \) #1}}}

\newcommand{\tkk}[1]{\rem{\textcolor{green}{\(\bullet \) #1}}}

\newcommand{\karr}[1]{\rem{\textcolor{orange}{\(\bullet \) #1}}}

\newcommand{\revnote}[1]{\textcolor{red}{\textbf{[Review:} #1\textbf{]}}}
\else
\newcommand{\mic}[1]{#1}
\newcommand{\ver}[1]{#1}

\newcommand{\micr}[1]{ }
\newcommand{\verr}[1]{ }
\newcommand{\karr}[1]{ }
\newcommand{\tkk}[1]{}

\newcommand{\revnote}[1]{}

\newcommand{\revold}[1]{}
\fi

\newcommand{\decomposition}{\operatorname{D}}
\newcommand{\contraction}{\Lambda}

\begin{document}

\maketitle

\begin{abstract}
In the \textsc{Maximum Independent Set of Segments} (MISS) problem, we are given a set of segments in the plane and the objective is to select a subset of non-intersecting segments that has maximum size.
More generally, the segments may have assigned weights and the goal becomes to find a solution of maximum weight.
When all the segments are axis-parallel and they have unit lengths (or when their length ratio is bounded), the problem can be solved via a polynomial-time approximation scheme (PTAS) [Adamaszek, Har-Peled, and Wiese, J. ACM 2019].
However, this algorithm relies on an involved partitioning scheme that is tailored to this specific case.

We present an alternative analysis of the PTAS that is based on branch decompositions, creating a~new connection between structural graph theory and geometric dynamic programming algorithms.
Our arguments generalize to the variant in which the segments are not necessarily axis-parallel.
Specifically, we obtain a PTAS for weighted MISS under the assumption that the segments come from a fixed set of directions and the length ratio is bounded. We complement this with a strengthened NP-hardness result, working already for unit axis-parallel segments.

\end{abstract}


\section{Introduction}


The {\sc Maximum Independent Set} (MIS) problem enjoys a particularly elegant interpretation in geometric intersection graphs -- it asks for a largest subcollection of objects that are pairwise non-intersecting.
While on general $n$-vertex graphs MIS has no $\Oh(n^{1-\eps})$-approximation algorithm for any $\eps > 0$ unless P=NP~\cite{zuckerman2006linear},
approximation turns out to be easier in the geometric realm.
Given any collection of polygons in the plane, their MIS can be approximated within factor $(1+\eps)$ in quasi-polynomial time~\cite{AdamaszekHW19} (cf.~\cite{AdamaszekW13,chuzhoy2016approximating});
and within factor~$n^\eps$ 
in polynomial time~\cite{Fox11}, which was recently improved to $\mathsf{OPT}^\eps$~\cite{CslovjecsekPW24b}.
The existence of a quasi-polynomial approximation scheme (QPTAS) is a strong indicator that the problem may in fact admit a PTAS.
Indeed,
no problem with a QPTAS can be shown to be APX-hard
unless every problem in NP is solvable in quasi-polynomial time.

A special case that has attracted a lot of
attention over the recent years concerns MIS of axis-parallel rectangles (MISR).
After a long line of improvements \cite{khanna1998approximating, nielsen2000fast, ChanH12, mitchell2024approximating, Chalermsook2009, Chalermsook21, GalvezKMMPW22}, the current-best polynomial-time approximation for MISR is by G{\'{a}}lvez, Khan, Mari, M{\"{o}}mke, Pittu, and Wiese~\cite{galvez2021} and achieves the approximation ratio  $(2+\eps)$.
However, when one seeks a maximum \emph{weight} independent set of rectangles, the state of the art remains $\Oh(\log\log n)$ by Chalermsook and Walczak~\cite{Chalermsook21}.
For the more general variant of convex polygons with sides in~$d$ directions,
Grandoni, Husi\'{c}, Mari, and Tinguely~\cite{Grandoni24} obtained an $(8d/3)$-approximation algorithm in the unweighted setting.

Another basic variant involves finding MIS of line segments (MISS) in the plane~\cite{Kratochvíl1990, Agarwal06, Fox11}.
This case has been also considered from the perspective of FPT algorithms, under parameterization by the solution size $k$.
Marx~\cite{Marx06} proved that MISS is W[1]-hard even if all the segments have unit lengths, implying that an algorithm with running time $f(k)\cdot n^{\Oh(1)}$ (i.e., FPT) is unlikely.
On the other side, Marx~\cite{Marx06} and K{\'{a}}ra and Kratochv{\'{\i}}l~\cite{KaraK06} showed that the problem can be solved in time 
$f(k,d)\cdot n^{\Oh(1)}$
for a collection of segments in $d$ directions.
Cslovjecsek, Pilipczuk, and Węgrzycki~\cite{CslovjecsekPW24} presented an FPT approximation scheme for weighted axis-parallel segments.

In the purely polynomial-time regime, the approximation status of MISS is poorly understood.
While the $d$-directional case admits a simple $d$-approximation algorithm, it remains open whether this can be improved even for $d=2$. 
To the best of our knowledge, the only result in this direction is an approximation scheme (PTAS) for axis-parallel segments of unit lengths (and more generally, when the length ratio is bounded)~\cite{AdamaszekHW19}, discussed in more detail in the next paragraph.


\subparagraph{Known techniques.}
There are three main techniques for handling MIS in geometric intersection graphs:
linear programming relaxations~\cite{Chalermsook2009, Chalermsook21, ChanH12},
dynamic programming~\cite{chan2003polynomial, pach2000cutting, abed2015guillotine, mitchell2024approximating, GalvezKMMPW22, Grandoni19}, and  balanced separators~\cite{AdamaszekHW19, AdamaszekW13, chuzhoy2016approximating, PilipczukLW20}.
Concerning the latter, Adamaszek, Har-Peled, and Wiese~\cite{AdamaszekHW19} 
showed that for any independent set~$S$ of $m$ weighted polygons with total weight $W$, there exists a polygon $P$ such that (1) $\partial P$ intersects polygons in $S$ of total weight $\frac\eps { \log m}\cdot W$, (2) $\partial P$ separates the non-intersected polygons in~$S$ into two groups, each with weight at most $\frac 9 {10} \cdot W$, and (3) $P$ can be represented using $\poly(\log m,\, 1/\eps)$ bits. 
This powerful theorem allows one to design an algorithm with running time $2^{\poly(\log m,\, 1/\eps)}$ that loses only an $\eps$-fraction of the optimum, i.e., a~QPTAS.

It remains a major challenge to improve the above result to a PTAS, even for simple types of input objects, such as rectangles or segments.
A natural approach is the \ccol{``plane-cutting''} \ccol{dynamic programming (DP)}, with states corresponding to 
regions of the plane, confined by polygons from some family $\pcal$.
The elements of the family $\pcal$ may be, e.g., rectangles~\cite{pach2000cutting, abed2015guillotine} or polygons on at most $\tau$ vertices~\cite{Grandoni24, mitchell2024approximating, GalvezKMMPW22, AdamaszekHW19, chuzhoy2016approximating},
leading to $\Oh(n^\tau)$ states in the DP.
These regions are dubbed ``containers'' in~\cite{Grandoni24}.
For each polygon $P \in \pcal$ one aims to store the maximum size of a collection of non-intersecting objects contained in $P$.
To compute the DP value for~$P$, one considers all the divisions of the polygon $P$ into disjoint polygons $P_1,P_2 \in \pcal$ with $P_1,P_2 \sub P$.
To analyze the quality of such a DP, one needs to prove that 
for every independent set of considered objects there exists a large subset
that can be split recursively using polygons from $\pcal$.

Pach and Tardos~\cite{pach2000cutting} conjectured that
one can achieve an $\Oh(1)$-approximation for MIS of axis-parallel rectangles by employing a DP over axis-parallel rectangles. 
While this conjecture remains open (cf.~\cite{abed2015guillotine}), Mitchell~\cite{mitchell2024approximating} showed that this is doable with $\pcal$ comprising polygons on at most 6 vertices.
In the analysis, he employs a charging scheme to make the successfully counted rectangles ``pay'' for the ones that belong to an optimal solution but are lost in the DP.
This technique has been later applied also in~\cite{GalvezKMMPW22, galvez2021, Grandoni19}.
The downside is that the charging argument does not work in the weighted setting and it seems unsuitable
to obtain a better approximation factor than 2.

Adamaszek, Har-Peled, and Wiese~\cite{AdamaszekHW19} showed that their QPTAS can be improved to a PTAS for the case of ``$\delta$-large'' axis-parallel rectangles, where the longer side of each rectangle has length at least $\delta$ times the side of a bounding box.
This also entails a PTAS for MIS of axis-parallel segments with bounded length ratio (see \Cref{sec:outline}).
In their algorithm, they employed a DP over axis-parallel polygons on $\tau = \poly(1/\delta,\, 1/\eps)$ vertices.
The authors in~\cite{AdamaszekHW19} expressed hope that the considered partitioning scheme and the associated DP ``are the first step in obtaining a PTAS for the
general problem''.
However, they also noted that ``it requires a novel
and rather involved construction, as we cannot use the standard tools to facilitate it''.
This suggests that we need stronger and more versatile techniques to understand the more challenging variants of MIS.

\subparagraph{Our contribution.}

We revisit the DP strategy for geometric MIS.
While our algorithm is relatively standard, the analysis is substantially different from previous approaches and it relies on
\ccol{branch} \ccol{decompositions}.
This tool has  been already leveraged in algorithms for geometric MIS but so far it has only produced QPTASes~\cite{PilipczukLW20, BlasiusHKWW25}.\footnote{The algorithm in \cite{BlasiusHKWW25} yields a PTAS under the assumption that the instances have constant {\em ply}.}

Our contribution is twofold.
First, our proof gives an alternative and, in our opinion, more instructive analysis for the case of unit axis-parallel segments, compared to~\cite{AdamaszekHW19}.
Our technique directly maps ``bags'' of a branch decomposition to  DP states.
This allows us to employ advanced graph-theoretic tools to analyze the geometric DP and it provides a framework to design PTASes in more general settings.
Second, we exhibit this potential by
 extending the analysis  to the case with segments in multiple directions. 
Compared to~\cite{AdamaszekHW19}, our analysis never inspects the shapes of the polygons used by the DP, whereas their partition into trails and rings is tailored to two orthogonal directions; this is what makes the extension to any fixed set of directions possible.
Moreover, the argument is modular, as only the diagram 
(a partition of the plane into cells accommodating the independent set of segments) depends on the objects being segments, and it brings sphere-cut decompositions and Baker-style layering to the analysis of geometric DPs.

For a~collection of vectors~${\cal D}$, we
say that a segment $s$ is a \ccol{${\cal D}$-segment} if it is parallel to some vector from ${\cal D}$.
From this point, we change the convention and use $(1-\eps)$ instead of $\alpha > 1$ to denote the~approximation factor in a maximization problem, which is more convenient to analyze a PTAS.

\begin{restatable}{theorem}{thmMain}
\label{thm:main:apx}
    For every finite set of vectors ${\cal D}$ 
    the problem {\sc Maximum Weight Independent Set of ${\cal D}$-Segments} admits a $(1-\eps)$-approximation algorithm with running time $n^{\poly(\Delta, 1/\eps)}$,
    where $n$ is the number of segments, $\Delta$ is their maximum length ratio, and~$\eps \in (0,1)$.
\end{restatable}

The coefficients of the polynomial in the exponent depend on the angles between the vectors in ${\cal D}$, however the polynomial degree is a fixed constant, less than 100.

We complement \Cref{thm:main:apx} with an improved hardness for MISS.
Namely, we present a simple reduction from {\sc Planar Monotone (2,3)-SAT} that yields
NP-hardness already in the unit axis-parallel case, while the previous hardness results required either unbounded lengths~\cite{Kratochvíl1990, mitchell25} or unlimited directions~\cite{Marx06}. 

\begin{theorem}\label{thm:main:nphard}
    {\sc Maximum Independent Set of Unit Axis-Parallel Segments} is NP-hard.
\end{theorem}
 
\subparagraph{Related work.}
The parameterized complexity of MIS has been studied for axis-parallel rectangles as well~\cite{Marx05, Grandoni19, CslovjecsekPW24}.
MIS is solvable in polynomial-time in outerstring graphs~\cite{Keil17} which are intersection graphs of curves inside a disk such that each curve has an endpoint at the boundary of the disk.
PTASes for MIS are known in intersection graphs of disks, squares, pseudo-disks, and so-called ``fat objects''~\cite{Erlebach05, chan2003polynomial, ChanH12}.

\subparagraph{History of this project.}

Most of the work on this project was carried out in 2025.
As we have not managed to publish this article since then and we expect our theorem to be superseded soon (see \cite{Sandor26hexagon}), we have decided to make it available in its current form. We hope that the ideas discussed in this paper will contribute to a better understanding of geometric DPs in the future.

\subparagraph{AI Statement.}

All the technical ideas in this work originate from the authors.
We used gpt-6.2-astra for proofreading. It identified gaps in the proofs of Lemmas \ref{lem:light-leaf-implies-light-homogeneous-leaf-d-dir}, \ref{lem:algo:sphere}, and \ref{lem:sat-ind-set}, which we have then repaired.
No text in this paper has been generated by AI.

\section{Outline}
\label{sec:outline}

In this section we give a high-level overview of the ideas behind \Cref{thm:main:apx}.
For the sake of smooth presentation, we first describe our techniques in the unit axis-parallel case and in the end we explain how they extend to the more general setting.

 \subparagraph{Plane-cutting DP.}

We define the \ccol{order}
of a polyline as the number of its vertices.
Let $\pcal^\tau$ denote the family of simple polygons (not necessarily axis-aligned) whose boundary is a closed polyline of order at most $\tau$.
Suppose that we are given a collection $X$ of weighted segments on the plane and we execute the following DP algorithm.
For each~$P \in \pcal^\tau$, in the order of increasing area:
\begin{enumerate}
    \item  set $\texttt{DP}[P]$ to the maximum weight of a segment from $X$ contained in the interior of $P$,
    \item for each pair $P_1,P_2 \in \pcal^\tau$ such that $P_1,P_2 \sub P$ and $P_1,P_2 $ are internally disjoint, perform refinement $\texttt{DP}[P] \leftarrow \max(\texttt{DP}[P],\, \texttt{DP}[P_1] + \texttt{DP}[P_2])$. 
\end{enumerate}

A few remarks are in order.
First, in our construction we show that one can restrict the family $\mathcal{P}^\tau$ to polygons with vertices chosen from a set depending on $X$, whose size is polynomial in $|X|$.
Then the above DP runs in time $|X|^{\Oh(\tau)}$.
Next, it is easy to see that for every considered polygon $P$, the value of $\texttt{DP}[P]$ corresponds to the weight of some independent set of segments inside $P$.
Moreover, due to the ordering, each of $P_1,P_2$ will be considered before $P$, so the DP always reads already populated variables.
Our main focus is on understanding how large $\tau$ needs to be, depending on $\eps$ and the structure of $X$, for the above algorithm to yield a $(1-\eps)$-approximation. 

\begin{figure}[t]
\centering
            \includegraphics[width=\textwidth]{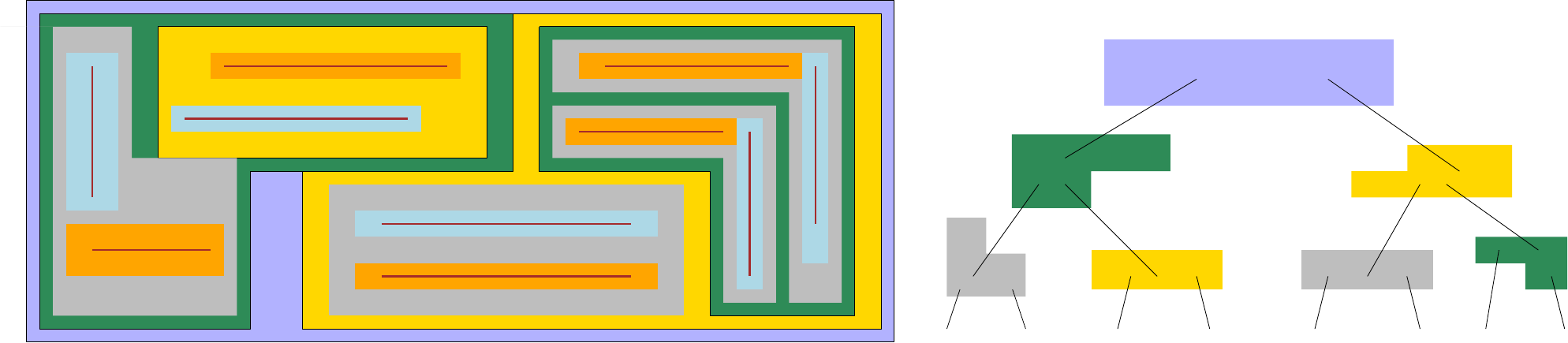}
\caption{A $\pcal^6$-decomposition of an independent segment set $S$ (brown lines). The bounding rectangle is recursively decomposed using polygons on at most 6 vertices, so that in the end every segment is enclosed in its private polygon. A part of the decomposition tree $T$ is illustrated on the right and the mapping $\rho$ is visualized by shapes and colors of the corresponding polygons.
}
    \label{fig:outline:detect}
\end{figure}

Let $S \sub X$ be an independent set, i.e., a collection of non-intersecting segments.
We say that $S$ is \ccol{detectable} by a family of polygons $\pcal$ if there exists a rooted binary tree $T$ and a mapping $\rho\colon V(T) \to \pcal$, such that:
\begin{enumerate}
    \item for each non-leaf $t \in V(T)$ with children $t_1,t_2 \in V(T)$ it holds that $\rho(t_1),\,\rho(t_2)$ are internally disjoint and both contained in $\rho(t)$,
    \item for each $s \in S$ there exists a leaf $t \in V(T)$, different for distinct $s$, such that $s$ is contained in the interior of $\rho(t)$.
\end{enumerate}

We refer to $(T,\rho)$ as a \ccol{$\pcal$-decomposition} of $S$.

It is easy to see that when $S$ is detectable then the DP reports existence of an independent set of weight at least $w(S)$.
Hence, the analysis boils down to showing that there exists an almost optimal independent set that is detectable by $\pcal^\tau$.
We achieve this goal in five steps. 

\begin{enumerate}
\item Reduce the problem to the box $[0, b] \times [0, b]$ for bounded $b$. This is a standard argument.
\item Construct a \ccol{diagram} that partitions the box into convex \ccol{cells} so that each segment in the optimal solution resides inside some (almost) private cell.
\item Neglect some parts of the diagram to obtain pieces with a bounded number of layers.
\item Prove that the plane graph corresponding to such a drawing has bounded treewidth.
\item Turn the sphere-cut decomposition of this graph into a $\pcal^\tau$-decomposition by replacing face-traversing curves with polylines of bounded order.\label{item:outline:roadmap5}
\end{enumerate}

In the setting of unit axis-parallel segments our main technical theorem can be phrased as follows.

\begin{theorem}[Informal]\label{thm:informal}
    Let $S$ be an independent set of unit axis-parallel segments inside the box $[0, b] \times [0, b]$.
    Then there exists a subset $\widehat S \sub S$ such that $w(\widehat S) \ge (1-\eps)\cdot w(S)$ and $\widehat S$ is detectable by $\pcal^\tau$, where $\tau \in \poly(b, \frac 1 \eps)$.
\end{theorem}

\subparagraph{The bounding box.}
We first justify the assumption that the input is confined in the bounding box $[0, b] \times [0, b]$ for some $b$.
Consider a collection $X$ of unit segments 
in the plane and an (unknown) independent set $S \sub X$.
Let~$b = \lceil \frac 4 {\eps} \rceil$.
For an integer $w$, we define the horizontal line $L_w$ as $L_w = \{(x,y) \mid y = w\}$.
Next, for an integer $\tau \in [0,\, b-1]$ let $L^\tau$ be the 
union of lines $\{L_w \mid w = \tau + ib,\, i\in \zz\}$
and 
let $X^\tau \sub X$ comprise the segments in $X$ that intersect~$L^\tau$.
Since each segment $s \in S$ has unit length, it intersects at most two of the sets $L^0, L^1,\dots, L^{b-1}$.
It follows that there is a value $\tau \in [0, b-1]$ satisfying $w(S^\tau) \le \frac 2 b \cdot w(S)$ hence removing the set~$X^\tau$ from the input affects the value of the optimum only by the factor of $\frac 2 b$.
Next, the set~$X \sm X^\tau$ can be divided into sets lying between the consecutive lines from $L^\tau$.
This division splits the input into pieces confined in horizontal stripes of width $b$ which can be treated independently from each other.
By repeating the same argument in the vertical direction, we can split the input into pieces confined into boxes of side $b$ by sacrificing the factor $\frac 2 b \le  \frac \eps 2 $ twice. 
Note that there are~$\Oh(1 / \eps)$ choices for the shift $\tau$ in each of the two directions, so one can consider all  $\Oh((1 / {\eps})^2)$ such pairs and then we are guaranteed that for some pair we will lose only an $\eps$-factor in the optimum.
This is proven formally in \Cref{lem:algo:reduce-to-box}.

\begin{figure}[t]
\centering
            \includegraphics[width=0.65\textwidth]{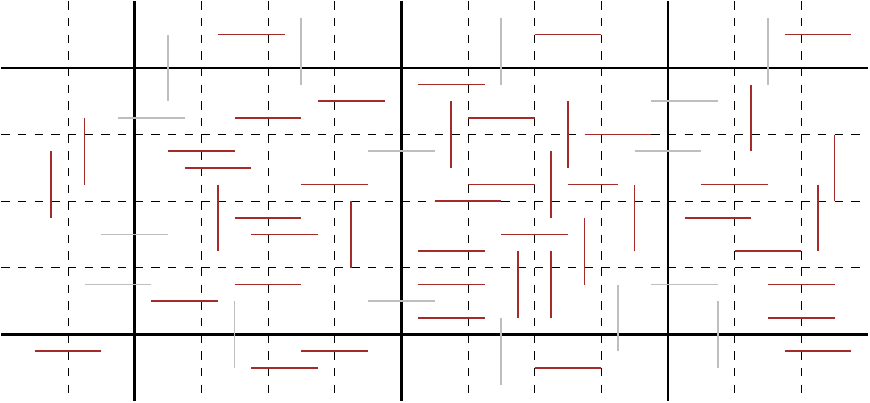}
\caption{The reduction to the case with the bounding box for $b=4$.
The solid horizontal lines represent the set
$L^\tau$ and an analogous construction occurs for the vertical lines.
The independent segment set $S$ is divided into gray segments $S^\tau$ that intersect the solid lines and the brown segments that can be partitioned into independent instances, each confined in a box of side length $b$.
}
    \label{fig:outline:box}
\end{figure}

In the axis-parallel case, the above argument reduces the problem to the setting considered in~\cite{AdamaszekHW19}.
Specifically, by treating each segment as a thin axis-parallel rectangle, we obtain a rectangle set in which the longer side of each rectangle has length at least $\delta = \frac  \eps 4$ times the side of the bounding box.
Such a problem can be solved in time $n^{\poly(1 / \eps)}$~\cite[Theorem 4.23]{AdamaszekHW19}.
In their proof the bounding box is partitioned into polygons called {\em trails} and {\em rings}, so that
only a negligible fraction of rectangles is being lost.
While the partitioning scheme in~\cite{AdamaszekHW19} requires an involved case analysis, our proof is oblivious to the shapes of polygons appearing in the DP and the objects resembling trails and rings are handled automatically with tools from graph theory.

\subparagraph{The support graph.}

We will now sketch the main ideas behind the proof of \Cref{thm:informal}. 
Let~$S$ be an independent set of segments. 
We will call a plane graph $G$ a \ccol{support graph} for $S$ if every segment $s \in S$ lies fully inside some edge $e \in E(G)$ and the segments covered by each edge $e$ are colinear.
Such an edge $e$ can be subdivided so that each segment $s$ receives its private edge, but for technical reasons it is more convenient to allow for more segments inside a single edge.
To certify that $S$ is detectable we will construct a support graph of bounded branchwidth $\bw$.
Branchwidth is functionally equivalent to treewidth and
a branch decomposition of a plane graph can be augmented with a convenient topological structure, giving rise to a {sphere-cut decomposition}.

\begin{figure}[h]
\centering
            \includegraphics[width=\textwidth]{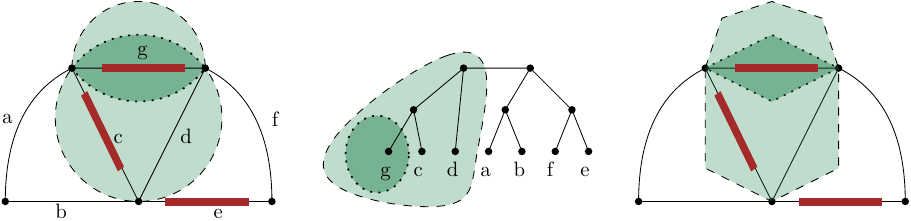}
\caption{Left: A support graph $G$ for the set of three brown segments. The edges of $G$ are labeled with letters.
Middle: A sphere-cut decomposition of $G$.
For two edges $e_1,e_2$ in the decomposition tree the closed curves $\gamma(e_1),\, \gamma(e_2)$ in $G$ are drawn.
Each of them splits the edge set of $G$ into two subsets, corresponding to the separation of leaves in the decomposition tree.
Right: Replacement of the curves $\gamma(e_1),\, \gamma(e_2)$ with polygons from $P^8$.
}
    \label{fig:outline:branch}
\end{figure}

A \ccol{sphere-cut decomposition} of a plane graph $G$ is an unrooted ternary tree $T$ with leaves bijectively mapped to the edges of $G$. 
Every edge $e$ of $T$ splits it into two connected components of $T \setminus e$ and gives rise to the partition $(E_1, E_2)$ of $E(G)$ determined by the leaves of these two subtrees. 
This corresponds to a vertex cut $mid(e)$ of $G$ defined as the set of all vertices incident with both an edge in $E_1$ and an edge in $E_2$.
The cut $mid(e)$ is represented by a closed curve $\gamma(e)$ that intersects the plane graph $G$ only at the vertices of $mid(e)$ and separates the leaves corresponding to the edges in $E_1$ from the leaves corresponding to $E_2$.
The width of this decomposition is the largest size of $mid(e)$ over all edges of~$T$.

It is easy to notice apparent analogies between a {sphere-cut decomposition} and a~$\pcal$-decomposition.
To take advantage of this realization, we must face
 two  challenges.
\begin{enumerate}
    \item How to construct a segment set $S$ of approximately optimal weight that admits a support graph of low branchwidth?
    \item How to replace the curves $\gamma(e)$ with polylines of low order? 
\end{enumerate}

\subparagraph{The diagram.}

\begin{figure}[t]
\centering
            \includegraphics[width=0.8\textwidth]{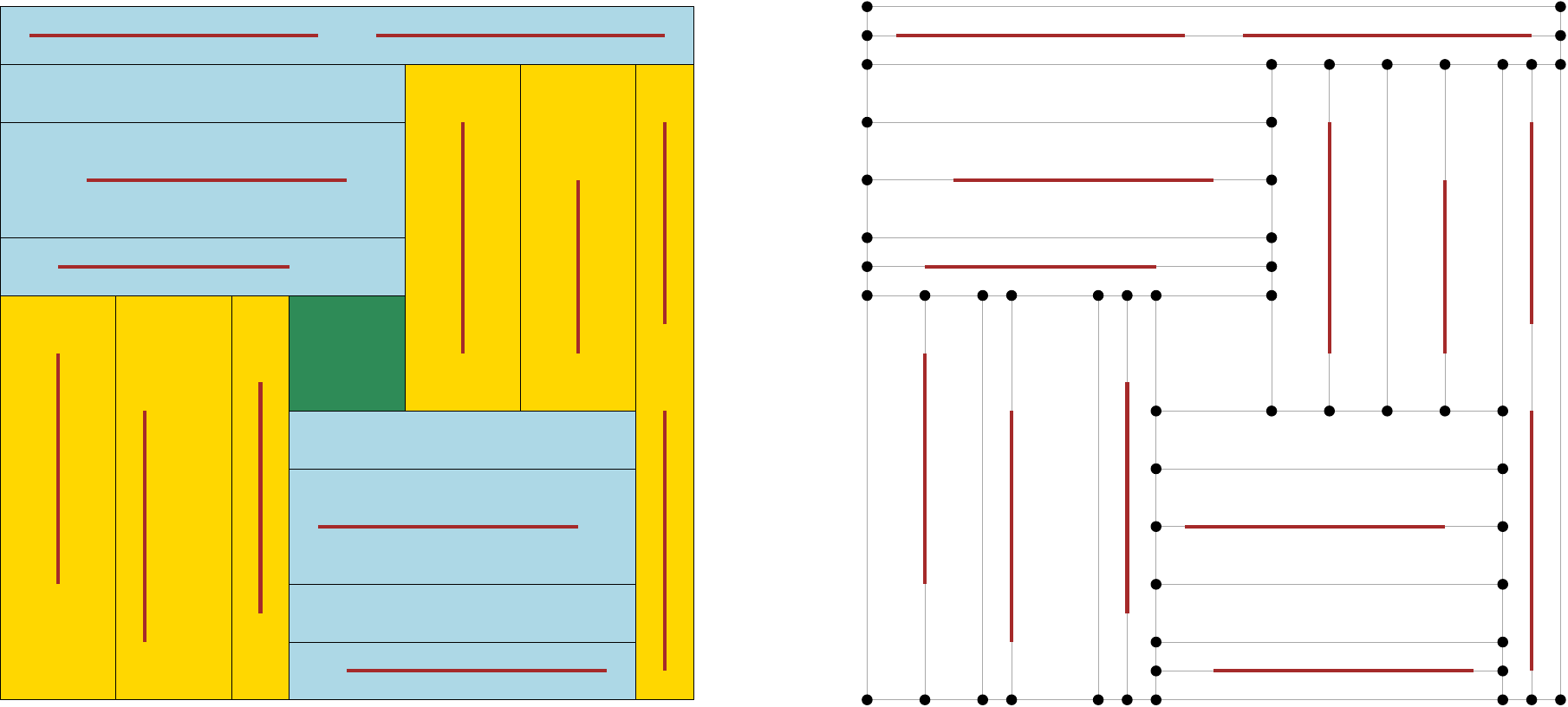}
\caption{
Left: A diagram $\Omega$ that accommodates the independent segment set $S$.
The horizontal cells are blue, the vertical cells are yellow, and the only small cell is green.
The four connected monochromatic regions are homogeneous.
Right: The graph $G_{\Omega,S}$ which is a support graph for $S$.
Note that both $G_\Omega$ and $G_{\Omega,S}$
are 2-outerplanar.
}
\label{fig:outline:diagram}
\end{figure}

In order to address both challenges, we will analyze an independent segment set $S$ inside  the box $[0, b] \times [0, b]$ through the lens of a \emph{diagram}.
It is a division of the box~$[0, b] \times [0, b]$ into rectangles (called {\em cells}) of three types: {\em horizontal, vertical}, and {\em small}.
In \Cref{lem:diagram:construct} we show that for every independent set $S$ of unit axis-parallel segments there exists a diagram~$\Omega$ with the following properties (see \cref{fig:outline:diagram} on the left for illustration):
\begin{enumerate}
    \item every horizontal (resp.\ vertical) cell has width  (resp.\ height) at least $\frac 1 4$, \label{outline:item:width}
    \item every horizontal (resp.\ vertical) $s \in S$ lies inside a horizontal (resp.\ vertical) cell,
    \item every horizontal (resp.\ vertical) cell contains only colinear horizontal (resp.\ vertical) segments from $S$ and it is allowed to contain no segments at all, \label{outline:item:colinear}
    \item every horizontal  cell is adjacent by its left (resp.\ right) side to either a vertical cell or the boundary of the box, \label{outline:item:adj1}
    \item every vertical  cell is adjacent by its upper (resp.\ lower) side to either a horizontal cell or the boundary of the box, \label{outline:item:adj2}
    \item the cells which are neither horizontal nor vertical are called {\em small}; their number is $\Oh(b^2)$,
    \item no four cells touch.
\end{enumerate}

\Cref{outline:item:width} may seem counter-intuitive since the cells are meant to be containers for segments of unit length but cells of smaller height/width (yet still $\Omega(1)$) come in useful for filling the bounding box while keeping the number of small cells in check.
Also, we allow one cell to contain multiple colinear segments (\Cref{outline:item:colinear}) in order to avoid sequential chains of same-type cells and to guarantee Items \ref{outline:item:adj1} and \ref{outline:item:adj2}.

We say that such a diagram $\Omega$ \ccol{accommodates} $S$.
A diagram $\Omega$ can be modeled as a plane graph $G_\Omega$ with vertices given by the points where three cells touch, together with the four corners of the box.
When $\Omega$ accommodates $S$ we can turn $G_\Omega$ into a support graph 
$G_{\Omega,S}$ of~$S$ by inserting additional edges passing through the faces of $G_\Omega$ (see \cref{fig:outline:diagram} on the right for illustration).
For simplicity, we will focus on bounding the branchwidth (or equivalently, treewidth) of $G_\Omega$ but the same argument works for  $G_{\Omega,S}$.

A \ccol{region} in $\Omega$ is a union of cells
that forms a connected subset of the plane. 
Next, a \ccol{homogeneous} region comprises cells that are either all horizontal or all vertical.
To address our second challenge, we will need a mechanism to replace a curve $\gamma$ passing through a face $F$ in a support graph with a polyline $\widehat\gamma$ inside $F$ with the same endpoints as $\gamma$ but of low order.
In our construction, we will repeatedly simplify the diagram by removing all segments and edges inside some homogeneous region $R$ and thus replacing $R$ in $G_\Omega$ with a single empty face.
We refer to this operation as \ccol{contraction} of $R$. 
We prove that after the contraction, the face obtained from $R$ can be traversed with a polyline of low order, which is crucial in the final step of the analysis (Step \ref{item:outline:roadmap5}).

\begin{lemma}[Informal version of \Cref{lem:polyline-traverse}]\label{lem:informal:traverse}
    Let $\Omega$ be a diagram that divides the box~$[0, b] \times [0, b]$, let $R$ be a homogeneous region in $\Omega$, and let $p,q$ be points lying on the boundary of $R$.
    Then there exists a polyline $\widehat\gamma$ with endpoints $p,q$, whose interior is contained in the interior of $R$, and the order of $\widehat\gamma$ is $\Oh(b^3)$.
\end{lemma}

\begin{figure}[t]
\centering
            \includegraphics[width=0.7\textwidth]{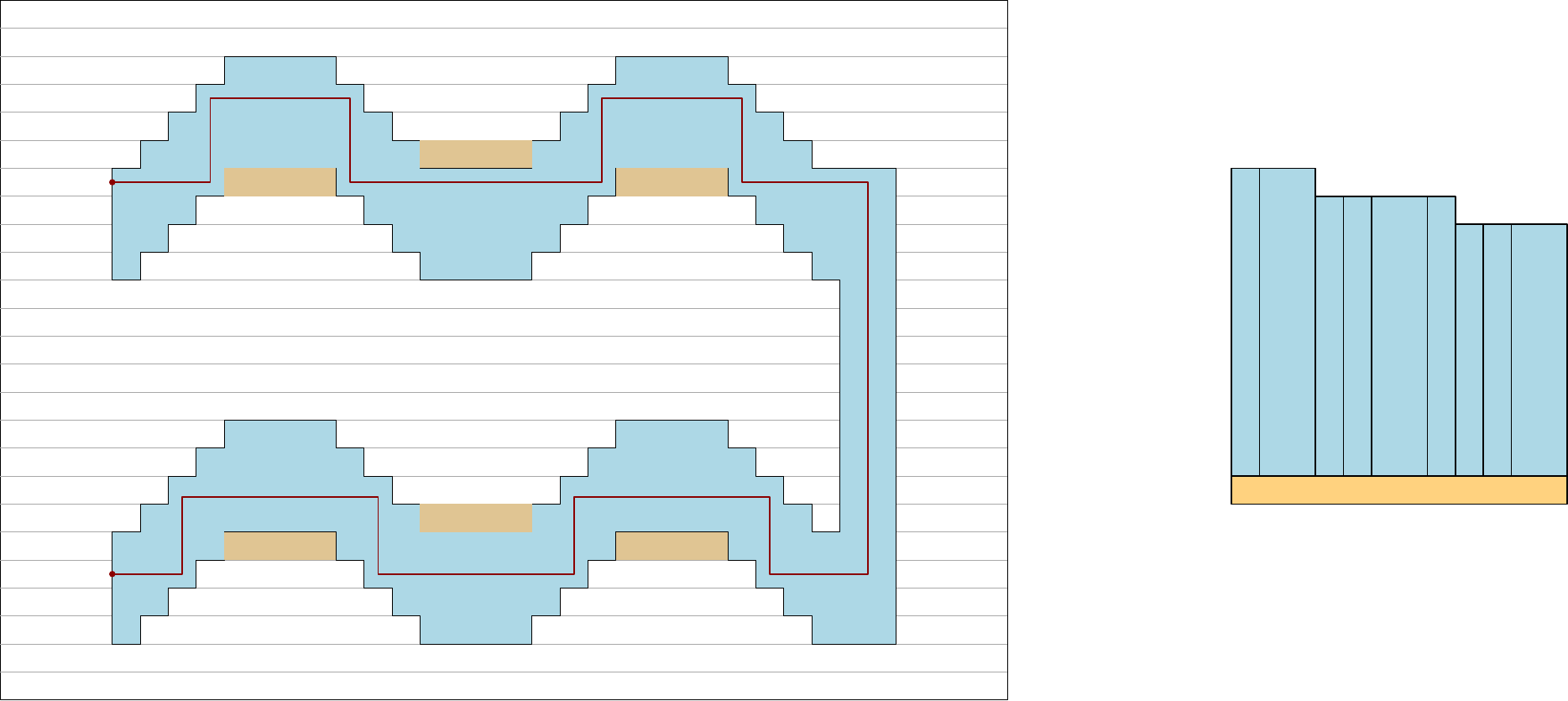}
\caption{Left: An illustration to \Cref{lem:informal:traverse}.
The blue area depicts a homogeneous region $R$ comprising all the vertical cells in the diagram.
Observe that $R$ cannot contain a ``zigzag'' with too many bends, because in between each pair of bends there must be sufficient space to fit a horizontal cell (orange).
By discarding all the edges of $G_\Omega$ inside $R$ we obtain the plane graph $G_\Omega / \{R\}$.
Even though the boundary of $R$ may be a polyline of a high order, any pair of points on the boundary of $R$ can be connected by a low-order polyline (in brown) contained in~$R$.
Right: A comb with a horizontal base, oriented upwards.
Note that its area is at least $(\frac 1 4)^2$.
}
    \label{fig:outline:traverse}
\end{figure}

See \Cref{fig:outline:traverse} for an illustration.
The proof of \Cref{lem:informal:traverse} constitutes one of our main technical contributions.
We utilize the property that every horizontal cell is adjacent by its shorter sides to vertical cells, and vice versa, excluding the possibility that $R$ forms a ``zigzag'' with an unbounded number of bends. 
Another fact used in this proof is stated in the following lemma, which come in useful later as well.


\begin{lemma}[Informal version of \Cref{lem:complexity-full-d-dir}]\label{lem:informal:complexity}
    Let $\Omega$ be a diagram that divides the box~$[0, b] \times [0, b]$.
    Then the number of maximal homogeneous regions in  $\Omega$ is $\Oh(b^2)$.
\end{lemma}

The proof of \Cref{lem:informal:complexity} first inspects the homogeneous regions that are adjacent to the box boundary.
Their number is $\Oh(b)$ because each horizontal side of the bounding box can be adjacent to only $\Oh(b)$ horizontal cells and likewise for the vertical sides.
To count the internal regions, we observe that whenever, e.g., a~horizontal homogeneous region $R$ is fully surrounded by a vertical homogeneous region, then $R$ contains a cell that is adjacent by one of its longer sides to only vertical cells.
We call such a structure a \ccol{comb}; see \Cref{fig:outline:traverse} on the right.
Since an area of a comb is $\Omega(1)$ and two combs of the same orientation (out of four possible) are disjoint, there can be only~$\Oh(b^2)$ combs in the diagram.
Finally, since the number of small cells is $\Oh(b^2)$, the number of homogeneous regions adjacent to a small cell is likewise bounded.

\subparagraph{Bounding the treewidth: first attempt.}

A plane graph is called \ccol{$k$-outerplanar} if starting from every face $F$ one can reach the outer face by passing through at most $k$ internal faces (including $F$).
It is known that the treewidth of a $k$-outerplanar graph is at most $3k$~\cite{Bodlaender98}.
If~$G_\Omega$ was $k$-outerplanar, then $G_{\Omega,S}$ would be  $2k$-outerplanar and our job would be done.

On a high level, we employ a partitioning scheme resembling the Baker's shifting technique that splits a planar graph into pieces of low treewidth for the sake of designing PTASes~\cite{baker}.
We define the \ccol{complexity} of a region $R$ as the number of maximal homogeneous regions contained in $R$.
Ideally, we would like to divide the diagram $\Omega$ into layers $N_0,N_1,\dots$ so that the following holds for some $k = k(b)$ (while $b = \Oh(1/\eps))$:
\begin{enumerate}
    \item the cells of $N_{j+1}$ lie in the bounded connected components of $\rr^2 \sm N_j$, 
    \item each layer $N_j$ is a union of regions of complexity at most $k$, 
    \item  each layer $N_j$ induces a subgraph of $G_\Omega$ that is $k$-outerplanar.
\end{enumerate}

\begin{figure}[t]
\centering
\includegraphics[width=0.45\textwidth]{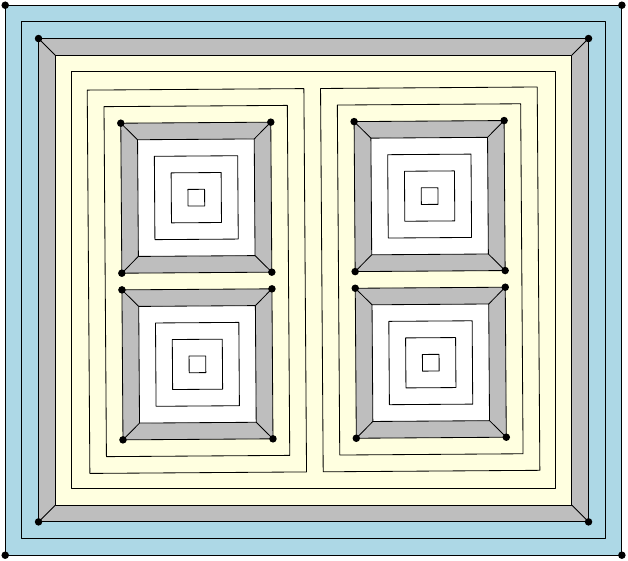}
\caption{A schematic view of the graph $G$ in \Cref{lem:algo:support}.
The gray layers correspond to sets~$\nabla(\chi(t))$.
The blue color represents $\chi(r)$ and the remaining colors stand for sets $\chi(t) \sm \nabla(\chi(t))$ -- each of them induces a subgraph of $G$ that is $k$-outerplanar.
The edges in these areas have been omitted.
The sets $D_t$ are marked with black disks.
Due to contractions, each gray layer has only few faces and $|D_t|$ are bounded by $k\beta$.
Hence, $G$ can be split into $k$-outerplanar graphs via separators of size $k\beta$, which implies that $\tw(G)$ is bounded.
}
    \label{fig:algo:treewidth}
\end{figure}

We briefly explain why this construction would be sufficient to prove \Cref{thm:informal}.
For this let~$\beta = \lceil \frac 1 \eps \rceil$.
Observe that by neglecting layers $N_\tau, N_{\tau + \beta}, N_{\tau + 2\beta}, \dots$ for some $\tau \in [0,\beta-1]$, 
we neglect a subset of segments of total weight at most $\eps\cdot w(S)$.
For each neglected layer, we contract each of its at most $k$ homogeneous regions into a single face.
The graph $G'$ obtained this way from $G_{\Omega,S}$ 
is a support graph for some $\widehat S \sub S$ satisfying $w(\widehat S) \ge (1-\eps)\cdot w(S)$.
Moreover, $G'$ can be shown to have treewidth bounded by a function of $k$ and $\beta$. 
Indeed, every sequence of $\beta-1$ consecutive layers yields a subgraph of $G'$ with $\beta k$ outerplanarity layers, hence its treewidth is $\le 3\beta k$, and such subgraphs are being connected sequentially via separators of size $k$ (see \Cref{fig:algo:treewidth} on page \pageref{fig:algo:treewidth}).
Note that the number of small cells is bounded in the entire diagram so they are immaterial for this analysis.
It follows that $G'$ admits a sphere-cut decomposition of width $\Oh(\frac k \eps)$. 
Since the faces of $G'$ are either rectangular cells or homogeneous regions in~$\Omega$, \Cref{lem:informal:traverse} allows one to replace each curve $\gamma(e)$ in the sphere-cut decomposition with a polyline $\widehat\gamma(e)$ of order $\tau = \Oh((\frac 1 \eps)^3 \cdot \frac k \eps)$ 
that passes through the same vertices and faces of $G'$.
This yields a  ${\cal P}^\tau$-decomposition of the collection
 $\widehat S$.

\begin{figure}[t]
\centering
            \includegraphics[width=0.45\textwidth]{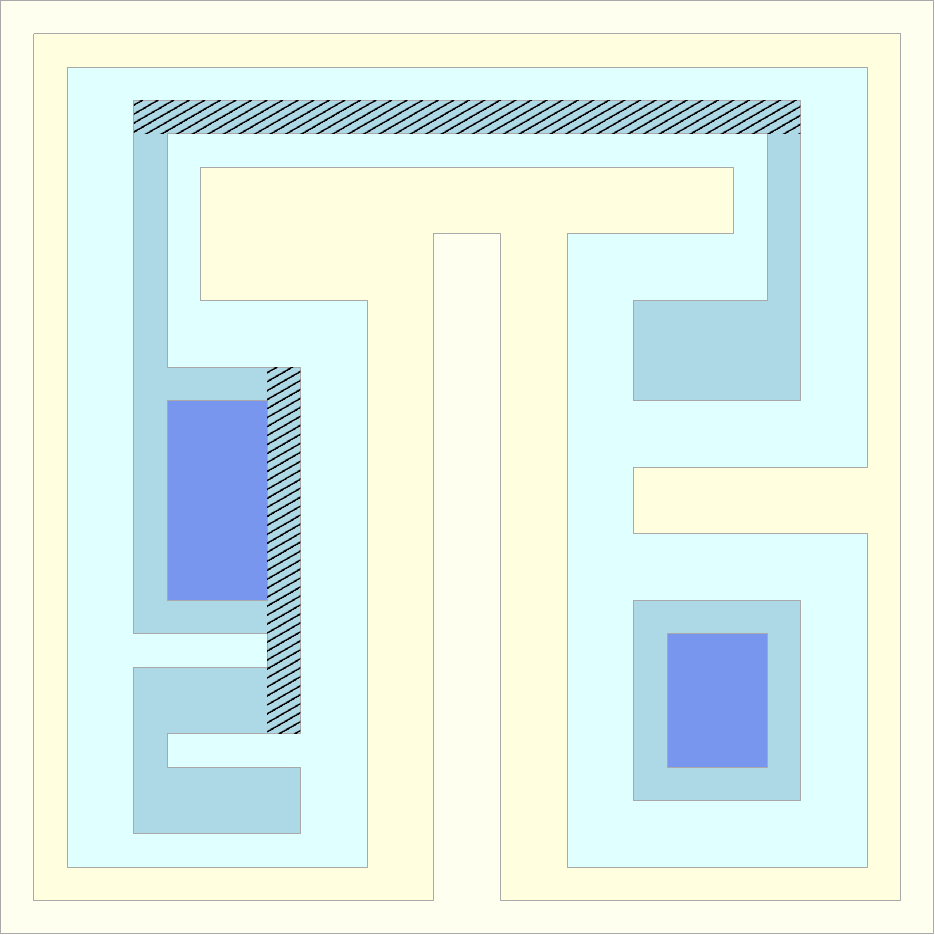}
\caption{An illustration to \Cref{lem:informal:decompose} with five layers, visualized with different colors.
Each layer is a union of cells from the diagram $\Omega$.
In the layer $N_4$, the regions $R_1, R_2$ are sketched with skew lines.
They form the family $\cal R$.
Contracting $R_1, R_2$ into single faces helps us reduce the number of outerplanarity layers in the subgraph of $G_\Omega$ given by vertices and edges in $N_4$.
}
    \label{fig:outline:decomp}
\end{figure}


\subparagraph{Region decomposition.}

Unfortunately, the simple division into layers suggested above is unlikely to exist.
To mitigate this, we will sacrifice $\eps$-fraction in accuracy for the third time.
For a collection of internally disjoint simple regions 
$\cal R$ in a diagram $\Omega$ let $G_\Omega / \cal R$ denote the graph obtained from $G_\Omega$ by removing all edges appearing inside any of the regions from $\cal R$.
Note that each~$R \in \cal R$ forms a face of $G_\Omega / \cal R$.
For a region $R$ let {$\nabla R \sub R$} denote the union of its cells that are adjacent to the unbounded connected component of $\rr^2 \sm R$.
We extend this notation to $R$ being a union of regions, i.e., to a disconnected union of cells.
Then we show the following:

\begin{lemma}[Informal version of \Cref{thm:decomposition-theorem-d-dir}]
\label{lem:informal:decompose}
    There exists a value $k \in \poly(b,\frac 1 \eps)$ so that the following holds.
    Let $S$ be an independent set of unit axis-parallel segments inside $[0,b]\times[0,b]$ and let $\Omega$ be a diagram that accommodates~$S$.
    Then there exists a collection $\cal R$ of internally disjoint homogeneous regions in $\Omega$ and a division of $\Omega$ into layers $N_0,N_1,N_2\dots$ with the following properties:
    \begin{enumerate}
        \item the cells of $N_{j+1}$ lie in the bounded connected components of $\rr^2 \sm N_j$, 
        \item for each layer $N_j$ the complexity of $\nabla N_j$ is at most $k$, \label{outline:item:nabla}
        \item for each $R \in \cal R$ there exists a layer $N_j$ such that $R \sub N_j$,
        \item each layer $N_j$ induces a subgraph of  $G_\Omega / \cal R$ that is $k$-outerplanar,
        \item \label{outline:item:eps}the total weight of segments from $S$ that are contained in the regions of $\cal R$ is at most~$\eps\cdot w(S)$.
    \end{enumerate}
\end{lemma}

This lemma is still sufficient to prove \Cref{thm:informal}, by
a similar argument as before but applied to the graph $G_\Omega / \cal R$ instead of $G_\Omega$.
In the remainder, we sketch the proof  of \Cref{lem:informal:decompose}. 

We say that a region $R$ is \ccol{simple} if $\rr^2 \sm R$ has only one connected component, i.e., $R$ has no holes.
We consider a sequence $U_0 \supset U_1 \supset \dots$ where $U_0$ is the entire bounding box and each~$U_j$ is a union of disjoint simple regions of total complexity bounded by some~$\widehat k = \widehat k(b, \eps)$, a parameter to be fixed later.
Our goal is to iteratively construct~$N_j \sub U_j$ and decide on the region family ${\cal R}_j$ to be contracted inside $N_j$ so that $(N_j, \rcal_j)$ meet the conditions of the lemma and $U_{j+1} = U_j \sm N_j$ satisfies the invariant of having bounded complexity.

The initial bound $\Oh(b^2)$ on the complexity of $U_0$ follows from \Cref{lem:informal:complexity}.
Consider the~$j$-th iteration and assume that the complexity of $U_j$ is bounded by $\widehat k$.
In \cref{lem:nabla-into-simple-d-dir,lem:minus-nabla-d-dir} we prove that the complexity of $\nabla U_j$ and $U_j \sm \nabla U_j$ is bounded by $f(\widehat k,b)$ for some polynomial function $f$. We also prove that no connected component of $U_j \sm \nabla U_j$ contains a hole.
We begin construction of $N_j$ by taking  $N_j = \nabla U_j$ which implies $\nabla N_j = \nabla U_j$ and bounds the complexity of $\nabla N_j$ by $f(\widehat k,b)$ to achieve \Cref{outline:item:nabla} (\Cref{lem:informal:decompose}).
However, in order to maintain the invariant
we need to add more cells to $N_j$ to reduce the complexity of $U_j \sm N_j$ from $f(\widehat k, b)$ to $\widehat k$.

\begin{figure}[t]
\centering
    \begin{subfigure}[b]{0.6\textwidth} 
            \centering
            \includegraphics[width=\textwidth]{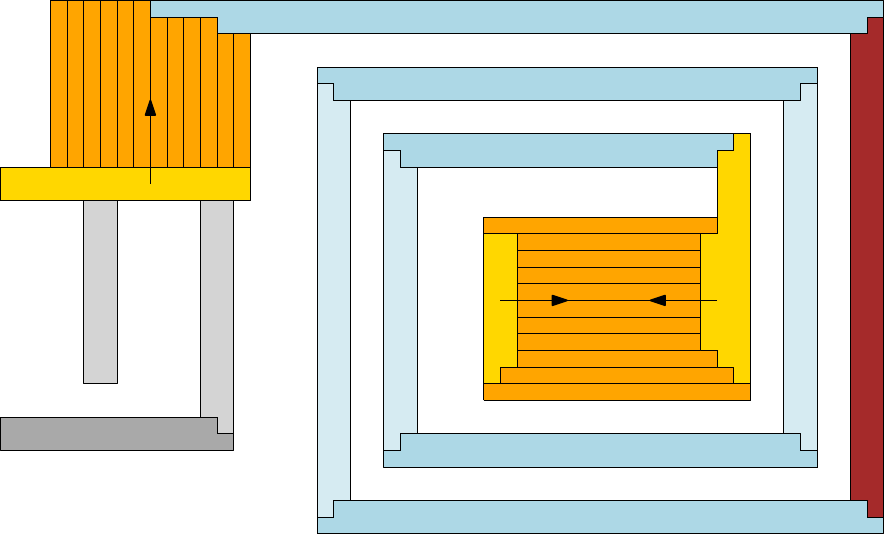}
            \label{fig:outline:arms1}
    \end{subfigure}%
    \begin{subfigure}[b]{0.4\textwidth}
            \centering
            \includegraphics[width=0.8\textwidth]{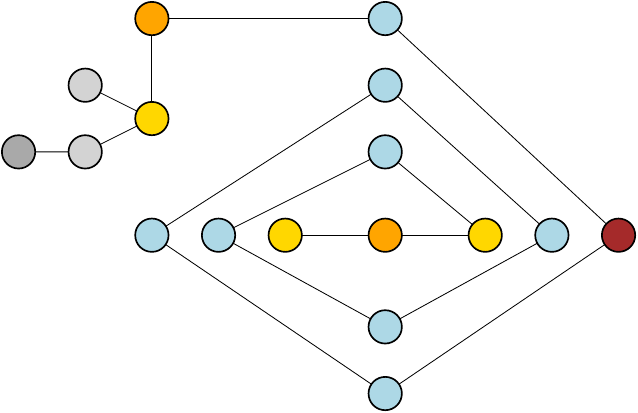}
            \vspace{1.2cm}
            \label{fig:outline:arms2}
            
    \end{subfigure}
\caption{An exemplary decomposition into maximal homogeneous regions of $O = U_j \sm \nabla U_j$ and the graph $G_O$.
The three yellow {cells adjacent to} combs in $\Omega$ (but not necessarily in $O$) are depicted with arrows -- they correspond to heavy nodes in $G_O$. 
The dark gray region forms a light leaf so every cell inside it is adjacent to the area outside $O$ and so it can be safely moved to $N_j$ while the corresponding node is removed from $G_O$.
The two remaining gray regions are being moved next.
The marked set $M$ comprises the yellow nodes. The current graph $G_O$ has a path $P$ of length 10 with no marked nodes. 
If $10 \ge 1/\eps$ then we contract the region on $P$ of smallest weight -- the brown one -- then move it to $N_j$ and remove from $G_O$.
Afterwards, the newly formed leaves are being moved to $N_j$, resulting in the removal of all the blue and orange nodes of this path.
Eventually, only the three yellow ones and the ``central'' orange node remain. 
}
    \label{fig:outline:arms}
\end{figure}

It suffices to handle each connected component of $U_j$ separately so
let us assume that~$U_j$ is connected, i.e., it is a simple region.
Let $O = U_j \sm \nabla U_j$ and let $G_O$ be the graph with nodes corresponding to maximal homogeneous regions of $O$ and edges given by adjacency.
To simplify the presentation, we also assume that $O$ contains no small cells.
Since $O$ has no holes and no four cells in the diagram touch, it follows that $G_O$ is in fact a forest.
We say that a node $r \in V(G_O)$ is \ccol{heavy} if the region represented by $r$ contains a base of a comb in~$\Omega$.
As noted before, the number of combs in the diagram is $\Oh(b^2)$ which also bounds the number of heavy nodes.
The remaining nodes of $G_O$ are called \ccol{light}.

Let $r_1 \in V(G_O)$ be a light node of degree one; let $r_2$ denote its only neighbor.
We show in \cref{lem:light-edge-shorter-side-d-dir}
that no cell in $r_1$ can have both its shorter sides adjacent to cells in $r_2$ as this would give rise to a comb, contradicting that $r_1$ is light.
This implies that every cell in~$r_1$ is adjacent to a cell in $N_j$.
We can thus insert all the cells from $r_1$ to $N_j$, increasing its outerplanarity index by one, but decreasing the size of $G_O$.

After performing this step exhaustively, 
we mark all the heavy nodes in $G_O$ plus the nodes of degree larger than two (see \Cref{fig:outline:arms}).
Since every leaf in $G_O$ must be now  heavy, the number of marked nodes is $\Oh(b^2)$; let us denote this set by~$M$.
We prove that for every unmarked node $r \in V(G_O) \sm M$, the corresponding region cannot be surrounded by the regions from $V(G_O)$ (as this would give rise to a comb) and so $r$ contains a cell adjacent to a cell already added to $N_j$.

It follows that $G_O - M$ is a disjoint union of $\Oh(b^2)$ paths.
It remains to decrease the length of each such path $P$ to at most $\beta = \lceil \frac 1 \eps \rceil$.
If $P$ is longer than $\beta$, we pick a region~$r \in V(P)$ 
of lowest weight (with respect to the segments located inside $r$)
 among all the regions on~$P$.
We add $r$ to the family $\rcal$ -- note that the weight of discarded segments is at most $\eps$ times the total weight of segments located in the regions from $V(P)$, implying the bound requested in \Cref{lem:informal:decompose}~(\cref{outline:item:eps}). 
We also insert all the cells from $r$ to $N_j$.
Even though not all cells in~$r$ may be adjacent to those already added to $N_j$, recall that we only care about the number of outerplanarity layers inside $N_j$ with respect to the graph $G_\Omega / \rcal$.
In this graph, the entire region $r$ is treated as a single face.
Afterwards, each neighbor $r'$ of $r$ on $P$ becomes a leaf in~$G_O$.
Specifically, since $r'$ was a non-marked degree-2 node (in particular, it is light), every cell in $r'$ must have a side adjacent to $N_j$: either this is adjacent to $r$ or it was adjacent to~$N_j$ even before adding $r$ to it.
By the same argument as before, we can add $r'$ to $N_j$ and iterate this process until all regions from $P$ are placed in~$N_j$.

In summary, we end up with $\Oh(b^2)$ marked regions and $\Oh(\beta\cdot b^2)$ regions in $G_O - M$, while increasing the number of outerplanarity layers inside $N_j$ with respect to $G_\Omega / \rcal$ by at most the complexity of $U_j \sm \nabla U_j$, that is, by $f(\widehat k, b)$.
It follows that the complexity of~$U_{j+1} = U_j \sm N_j$ is bounded by $\Oh(\beta\cdot b^2)$, so we can maintain the invariant with  $\widehat k = \Oh(\beta\cdot b^2)$.
The value of $k$ in \Cref{lem:informal:decompose} can be thus set to 
$f(\widehat k, b)$.

\subparagraph{Extension to multiple directions.}

For a finite collection $\dcal$ of vectors (also called \ccol{directions}) in the plane, a \ccol{$\dcal$-segment} is a segment parallel to some direction in $\dcal$.
The presented algorithm generalizes to  the scenario where instead of unit length the segments have bounded length ratio and instead of being axis-parallel they are $\cal D$-segments.
The first extension is trivial as we simply need to increase the side $b$ of the bounding box accordingly.
To prove a counterpart of \Cref{thm:informal} for $\cal D$-segments, we need to generalize the definition of a diagram~$\Omega$ to accommodate segments that are not axis-parallel.
In such a diagram, the cells become convex polygons with all sides being $\dcal$-segments.
Instead of the horizontal and vertical cells we now have $v$-cells for every $v \in \dcal$, such a cell has two \ccol{bases} parallel to the direction $v$ and the length of each base is lower-bounded by some constant.
We also have special \ccol{small} and \ccol{large} cells, and we 
impose some length conditions on the large cells to bound their number. 
This gives rise to $|\dcal|+2$ \emph{types} of cells.

The crucial property used in all the outlined lemmas was that the number of combs in the box $[0,b] \times [0,b]$ is limited.
In the multi-directional case, a comb is given by a $v$-cell $c$ for some direction $v \in \cal D$ and a base $x$ of $c$ such that every cell adjacent to $c$ along $x$ is a $w$-cell for some direction $w \neq v\in \dcal$ (with possibly different directions $w$ for different adjacent cells).
We can still show that the area of the cells forming a comb is bounded away from 0 and the concrete lower bound depends on the minimal angle between two vectors in~$\cal D$---we may assume that the directions in $\dcal$ are pairwise non-parallel.
Hence, we maintain the property of having only a bounded number of combs.

We call a region \ccol{homogeneous} if it only contains cells of one type.
In the proof sketch of \Cref{lem:informal:decompose} it was important that for a simple region $O$, the graph $G_O$ was a forest.
This is no longer true in the multi-directional case.
Furthermore, if we define the maximal homogeneous regions of $O$ to be the nodes of $G_O$ and we let edges of this graph to reflect the adjacencies between those regions, it is not bipartite anymore.
In particular, any point at which three cells of~$O$ of three different types touch already yields a triangle in $G_O$.
This may even happen in the absence of small and large cells as long as $\dcal$ contains at least three directions.
However, there is a workaround for this.
For a direction $v \in \dcal$, a region $R$ is called \ccol{$v$-homogeneous} if it only contains $v$-cells, and it is \ccol{$v$-mixed} if it contains no $v$-cells.
We define the graph $G^v_O$ to have maximal $v$-homogeneous and maximal $v$-mixed regions of $O$ as its nodes, and we let the edges of $G_O^v$ be given by the adjacencies of these regions.
Then the graph $G^v_O$ is bipartite again and the same argument as before proves that it is a tree.
We say that a node of this tree is \ccol{heavy} if it contains a small or a large cell, or it is adjacent to a small or a large cell in the diagram, or it contains a cell to which a comb is attached in the diagram.
This implies that the number of heavy nodes of $G_O^v$ is bounded.

With this in hand, proceeding similarly to the proof sketch of \cref{lem:informal:decompose}, for directions~$v \in \dcal$, we can already exhaustively eliminate light homogeneous leaves of $G_O^v$.
However, for a fixed direction $v \in \dcal$, it may, in general, be the case that all leaves are $v$-mixed, i.e., every leaf can be a union of a potentially large number of homogeneous regions.
As the simplest example, think of the case where $O$ contains no $v$-cells and hence, no matter what the complexity of $O$ is, the tree $G^v_O$ consists of a single $v$-mixed node.
In this case, with the current ideas we can neither keep this node (as $U_{j+1}$ would have unbounded complexity) nor eliminate this leaf (as this would explode the outerplanarity of $N_j$).

\begin{figure}[t]
\centering
\includegraphics[width=13cm]{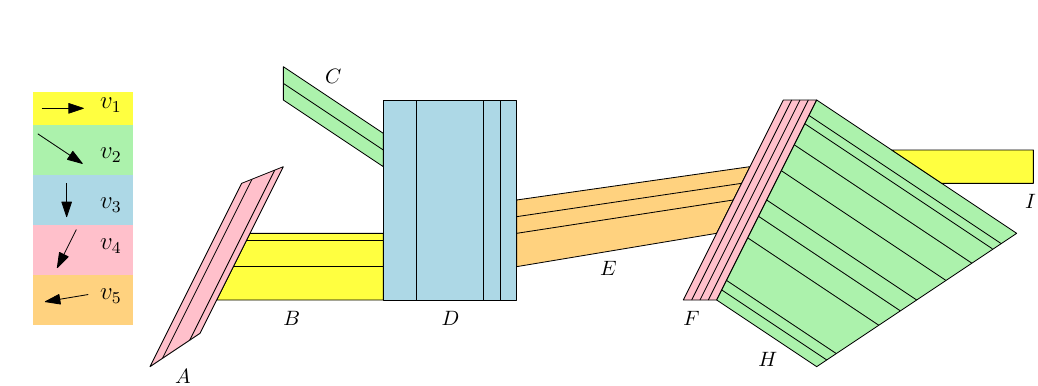}
\caption{The set $\dcal$ consists of five directions $v_1,\dots,v_5$. 
A simple region $O$ consists of eight maximal homogeneous regions $A,B,\dots,I$. The tree $G^{v_5}_O$ consists of a light mixed leaf $O_1 = A \cup B \cup C \cup D$, a homogeneous non-leaf $E$, and a heavy (due to a comb) mixed leaf $O_2 = F \cup H \cup I$. 
To find a homogeneous leaf of $G_R^w$ for some direction $w \in \dcal$, we consider maximal homogeneous regions $A, B, C$, and $D$ of the light mixed leaf $O_1$.
While each of $B$ and $D$ has more than one neighbor in the trees $G_O^{v_1}$ and $G_O^{v_3}$, respectively, both $A$ and $C$ are the desired light homogeneous leaves in the corresponding trees $G_O^{v_4}$ and $G_O^{v_2}$.
By a careful analysis of the boundaries of the region $O$, i.e., the outer boundary together with possible hole boundaries, we will argue that such a light homogeneous leaf always exists. 
} 
\label{fig:light-homogeneous-leaf}
\end{figure}

To overcome this, we prove in \cref{lem:light-leaf-implies-light-homogeneous-leaf-d-dir} that if a tree~$G_O^v$ contains a light leaf, then for some direction~$w \in \dcal$, possibly different from $v$, the tree~$G_O^w$ contains a light homogeneous leaf. 
For this, we start with a light $v$-mixed leaf $O_1$ of $G_O^v$ and analyze maximal homogeneous regions of $O_1$ (we refer to \cref{fig:light-homogeneous-leaf} for an illustration).
We show that for some maximal $w$-homogeneous region $X$ of $O_1$, all cells of $O \setminus X$ adjacent to $X$ form a region and thus belong to the same maximal $w$-mixed region of $O$.
This implies that $X$ is the desired homogeneous leaf of $G_O^w$ and the lightness of $X$ follows from the lightness of $O_1$ by $X \subseteq O_1$. 
On a high level, we proceed as follows to establish this.
First, we argue that there exist at least two maximal homogeneous regions $X_1$ and $X_2$ of $A$ whose intersection with the outer boundary of $O_1$ is consecutive (those are $A$ and $C$ in \cref{fig:light-homogeneous-leaf}).
This consecutiveness ensures that the adjacencies of $X_1$ and $X_2$, respectively, with the remainder of the leaf $O_1$ happen in a controlled way.
Then we handle the possible adjacency to the unique neighbor $O_2$ of $O_1$ in $G_O^v$ as well as the case that the region $O_1$ is not simple, i.e., it contains holes, to show that for at least one of $X_1$ and $X_2$, the adjacency to $O_2$ does not destroy the connectivity of adjacent cells.

Similarly, when eliminating a too long path on light degree-2 nodes in $G^v_O$, by doubling the threshold length from $\lceil \frac 1 \eps \rceil$ to $\lceil \frac 2 \eps \rceil$, we ensure that there is a homogeneous node whose weight is at most an $\eps$-fraction of the total weight of the path.
Because it is light and homogeneous, it contains a cell adjacent to the outer layer $\nabla O$ as desired.
But also, this ensures that after contracting this homogeneous region to a single face, for any two points~$p,q$ on its boundary, there is polyline of low order contained inside this face and connecting $p$ and~$q$. 
Altogether, for every fixed direction $v \in \dcal$ the elimination of too long paths and light homogeneous leaves of $G^v_O$ bounds the number of nodes in $G^v_O$ and in particular, the number of maximal $v$-homogeneous regions of $O$.
Carrying this out for every direction $v \in \dcal$ together with the fact that the number of small and large cells is limited bounds the complexity of the arising region $U_{j+1}$ as desired.



\section{Organization of the paper}

In \Cref{sec:prelim} we formalize the problem, fix our conventions, and introduce parameters depending on $\dcal$.
We also provide a reduction to the case with the bounding box, together with basic properties of polygons.
\Cref{sec:diagram} is devoted to the construction of the multi-directional diagram, which involves several additional challenges compared to the axis-parallel case, and we establish bounds on the number of special cells.
Moreover, we construct a set of points, called $\grain(X)$, which allocates the vertices of the diagram.
This set will be known to the algorithm so it is possible to enumerate low-order polygons originating from the diagram.

In \Cref{sec:regions} we study the regions of a diagram, with a special focus on the homogeneous regions,
and provide bounds on the complexity of certain regions.
This section culminates with the crucial \Cref{lem:informal:traverse} stating that every homogeneous region can be traversed via a low-order polyline.
\Cref{sec:region-decomp} is devoted to the proof of \Cref{thm:decomposition-theorem-d-dir} which yields a ``region decomposition'' of a diagram.
This allows us to build a tree-like structure of a diagram, with tree nodes corresponding to low-depth regions, by sacrificing an $\eps$-fraction of the solution. 
For the sake of smooth presentation, some technical lemmas from that section are proven in \Cref{sec:technical}.
In \Cref{sec:algo} we put all the ingredients together.
First, we combine a sphere-cut decomposition with the traversability property to obtain a ``polygonal decomposition''.
Then we translate the region decomposition of a diagram into a polygonal decomposition of a support graph and prove \Cref{thm:main:apx}.
We prove \Cref{thm:main:nphard} in \Cref{sec:nphard}.

\section{Preliminaries}
\label{sec:prelim}
For a positive integer $n$ we let $[n] = \{1, 2, \dots, n\}$ and $[n]_0 = [n] \cup \{0\}$.

We assume that we work with a fixed set ${\cal D} \sub \mathbb{Q}^2$ of {\em direction defining vectors} to which we sometimes simply refer as \emph{directions}.
We may assume that the vectors in $\dcal$ are pairwise non-parallel and that the set $\dcal$ contains the horizontal vector $(1,0)$ and the vertical vector $(0,-1)$.
The input to our problem is a set $X$ of $n$ segments with rational coordinates, such that each segment in  $X$ is parallel to one of the vectors from~$\cal D$.
These are referred to as $\cal D$-segments.
The maximum length ratio $\Delta(X)$ is defined as the maximum ratio of lengths of two segments in $X$.
We can always assume by scaling that all segments have lengths in $[1,\Delta(X)]$.
For a weight function $w \colon X \to \rr^+$ and $Y \sub X$ we define $w(Y)$ as $\sum_{s\in Y} w(s)$.

\defproblem{Maximum Weight Independent Set of ${\cal D}$-Segments}
{A~collection $X$ of $n$ ${\cal D}$-segments, each of length at least one, weight function $w \colon X \to \rr^+$}
{Find a subcollection $S \sub X$ of pairwise non-intersecting segments of maximal total weight $w(S)$}

We say that an instance is \emph{$b$-bounded} if all the input segments are located in the interior of the box $[0,b] \times [0,b]$.
The following lemma
allows us to restrict ourselves to $b$-bounded instances, for $b = \Oh(\Delta/\eps)$.

\begin{restatable}{lemma}{lemPrelimBox}
\label{lem:algo:reduce-to-box}
    Suppose that {\sc Maximum Weight Independent Set of ${\cal D}$-Segments} can be $(1-\eps)$-approximated in time $T(n, b, \eps)$ on $b$-bounded instances such that function $T$ satisfies $T(x,d,z) + T(y,d,z) \le T(x+y,d,z)$.
    Then the general case can be $(1-\eps)$-approximated in time  $\Oh\left(\frac{\Delta^2}{\eps^2}\right) \cdot T\left(n, \frac{9\Delta}{\eps}, \frac{\eps}{2}\right) + n^{\Oh(1)}$, where $\Delta$ denotes the maximum segment length.
\end{restatable}
\begin{proof}
    Let $b = \lceil\frac{4(\Delta+1)}{\eps}\rceil$.
    Note that $b \le \frac{9\Delta}{\eps}$.
    For an integer $w$, let $H_w$ be the horizontal line defined as $H_w = \{(x,y) \mid y = w\}$.
    For an integer $\tau \in [0,b-1]$ we define $\widehat H_\tau$ as the union of lines $\widehat H_\tau = \{H_w \mid w = \tau + ib,\, i\in \zz\}$.
    Similarly we define $V_w$ as the vertical line with $x$-coordinate $w$, and $\widehat V_\tau$ as the union lines $V_w$ with $w \bmod b = \tau$.

    Let $s$ be a segment of length in $[1,\Delta]$.
    Then $s$ intersects at most $\Delta+1$ consecutive sets $ H_w$ and at most $\Delta+1$ consecutive sets $ V_w$.
    Hence, $s$ intersects at most $\Delta+1$ sets $\widehat H_\tau$ and at most $\Delta+1$ sets $\widehat V_\tau$.
    Hence, picking $\tau \in [0,b-1]$ at random gives probability at most $\frac \eps 4$ of $s$ intersecting $\widehat H_\tau$ (resp.\ $\widehat V_\tau$).
    Let $S \sub X$ be an independent set of maximal weight.
    It follows that there exist $i,j \in [0,b-1]$ for which the weight of the set $S^- \sub S$ of segments 
    intersecting $\widehat H_i \cup \widehat V_j$ is at most $\frac\eps 2 \cdot w(S)$.

    The algorithm tries all the pairs $i,j \in [0,b-1]$, which gives the factor $\Oh\left(\frac{\Delta^2}{\eps^2}\right)$ in the running time.
    Then it solves the instance obtained by removing all the input segments intersecting  $\widehat H_i \cup \widehat V_j$ with accuracy set to $\eps' = \frac \eps 2$.
    This instance can be divided into subinstances confined into boxes of side length $b$, each of which can be shifted to $[0,b] \times [0,b]$.
    This rearrangement can be easily performed in polynomial time.
    By the assumption on the function $T$, solving all the subinstances takes time $T\left(n, \frac{9\Delta}{\eps}, \frac{\eps}{2}\right)$.
    The analysis above implies that there is a pair $(i,j)$ for which this reduction decreases the optimum by at most factor~$\frac \eps 2$.
    The same error comes from solving the reduced instance, resulting in $(1-\eps)$-approximation in the end.
    
\end{proof}

In all lemmas preceding the main theorem we will work with  $b$-bounded instances and we will keep track of dependencies on $b$ and $\eps$.
We assume throughout the paper that the set $\dcal$ is fixed and so the constants in the $\Oh$-notation may depend on $\dcal$.
However, the degree of the polynomial in \Cref{thm:main:apx} does not depend on $\dcal$ -- to advocate this, we will pin down the concrete constants in lemma statements, e.g., $\Oh(b^8/\eps^2)$.

\subsection{Geometry of segments and polygons}
\label{sec:prelim:geometry}
A \emph{polygonal chain} is a finite sequence of distinct points
$P = (p_0, p_1, \ldots, p_k)$ in $\mathbb{R}^2$,
together with the line segments $p_{i-1}p_i$ for $i = 1, \ldots, k$.
It is said to be \emph{simple} if consecutive segments intersect only at their common endpoint  and no two nonconsecutive segments intersect.
A \emph{polyline} is the union of all segments of a simple polygonal chain
$(p_0, p_1, \ldots, p_k)$; the points $p_0$ and $p_k$ are called its \emph{endpoints}.
A \emph{closed polyline} is the union of a polyline $P$ and a segment
$s = p_kp_0$ that connects the endpoints $p_0$ and $p_k$ of $P$
and that intersects $P$ only at its endpoints.

For a set $R \subseteq \mathbb{R}^2$ considered in this paper (typically a polygon or a union of polygons), we denote by~$\overline{R}$ and~$\mathrm{int}(R)$ its \emph{closure} and its \emph{interior}, respectively (with respect to the Euclidean topology), and by~$\partial R$ its \emph{outer boundary}, that is, the boundary of the unbounded connected component of $\mathbb{R}^2 \setminus R$.
For one-dimensional objects, however, we use a different notion of interior: the \emph{interior} of a segment or of a polyline is the set of all its points other than its two endpoints.
Finally, the \emph{interior of a single point} is defined as the point itself.

All segments considered in this work are closed.

A \emph{polygon} is a bounded set in~$\mathbb{R}^2$ with non-empty interior whose outer boundary~$\partial P$ is a closed polyline.
For a polygon $P$ with at least one hole, we will call the outer boundary of this hole a \emph{hole boundary} of $P$.

Two objects (polygons, polylines, points) $P$ and $Q$ \emph{touch (are adjacent)} if they intersect but their interiors are disjoint.

\smallskip

\subsection{$\dcal$-polygons}
\label{sec:prelim:d-polygons}

\begin{figure}[h!]
\centering
\includegraphics[width=8cm]{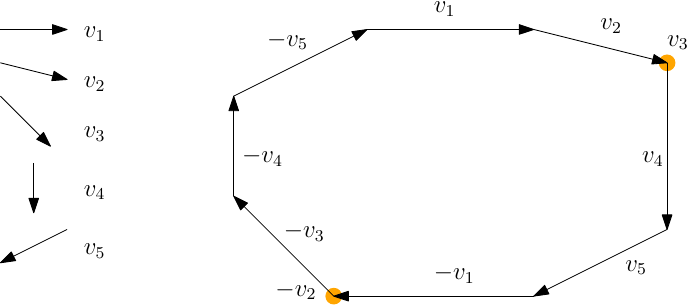}
\caption{A $\dcal$-polygon for ${\cal D} = \{v_1,v_2,v_3,v_4,v_5\}$. Maximal $v_3$-side and minimal $v_2$-side are degenerate and marked as orange disks.}
\label{fig:second_refinement_first_step}
\end{figure}

Recall that $\dcal \subseteq \mathbb{Q}^2$ is a fixed set of $d$ pairwise non-parallel direction defining vectors.
We assume that $\dcal$ contains the horizontal vector $(1,0)$ and the vertical vector $(0,-1)$.
For the purposes of this section, we fix an ordering of the vectors in $\dcal$ by setting $v_1=(1,0)$ and assuming that the vectors $v_2,\ldots,v_d$ point downward and are ordered by increasing slope with respect to~$v_1$; see \Cref{fig:second_refinement_first_step} (left).

For a vector $v_i \in \dcal$, a segment $s$ is called a \emph{$v_i$-segment} if $s$ is parallel to~$v_i$, and $s$ is called a \emph{$\dcal$-segment} if $s$ is a $v_i$-segment for some~$v_i \in \dcal$.

A polygon~$P$ is a \emph{$\dcal$-polygon} if it is convex and all its sides are $\dcal$-segments.
Let $P$ be a $\dcal$-polygon, and suppose we traverse the sides of~$P$ in a clockwise direction.
Observe that every side of~$P$ that is a $v_i$-segment is traversed either in the direction of~$v_i$ or in the direction of~$-v_i$.
In the former case, we call the side \emph{$v_i$-maximal}, and in the latter case, \emph{$v_i$-minimal}.
Both $v_i$-minimal and $v_i$-maximal sides are referred to as \emph{$v_i$-sides}.
Note that during the traversal the successive sides are traversed in directions $v_1,\ldots,v_d,-v_1,\ldots,-v_d$,
although for some vectors in this sequence the actual displacement may be $0$ (see \cref{fig:second_refinement_first_step} for an illustration) --- a side corresponding to such a direction is called \emph{degenerate} (in which case it degenerates to a vertex of the polygon~$P$).

\begin{figure}[h!]
\centering
\includegraphics[width=5.5cm]{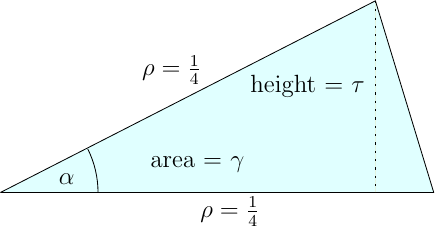}
\caption{The parameters $\rho$, $\alpha$, and $\gamma$.
}
\label{fig:parameters}
\end{figure}

In order to construct and analyze diagrams we will use the following parameters, illustrated in \Cref{fig:parameters}.
\begin{definition}\label{def:parameters}
For a fixed set $\dcal$ we define:
\begin{enumerate}
\item\label{def:rho} $\rho = \frac{1}{4}$ 
will be the minimal allowed length of a base of a cell parallel to some direction in~$\dcal$
(we formalize this requirement in \cref{def:diagram-cells}).
\item $\alpha=\alpha(\dcal)>0$ is defined as the smallest angle between two non-parallel lines $l_1$ and $l_2$ such that each of $l_1$ and $l_2$ is parallel to a vector in~$\dcal$.
In particular, $\alpha\in(0,\frac{\pi}{2}]$.
\item\label{item:def-tau} $\tau = \tau(\cal{D}, \rho)$ is defined as the length of the perpendicular height to a leg in an isosceles triangle with legs of length $\rho$ and the angle $\alpha$ between them.
\item $\gamma = \gamma(\cal{D}, \rho)$ is defined as the area of an isosceles triangle with two legs of length~$\rho$ and the angle~$\alpha$ between them.
\end{enumerate}
\end{definition}
Clearly, we have $\gamma = \frac{1}{2}\rho \tau$ and $\tau = \rho \sin(\alpha)$.

\begin{observation}
\label{obs:diagram:triangle-area}
Let $s$ and $t$ be two segments sharing a common endpoint such that the angle between them belongs to the interval $[\alpha,\pi-\alpha]$. If $s$ and $t$ have lengths at least $c_1\rho$ and $c_2\rho$, respectively, for some $c_1,c_2\in\mathbb{R}^+$, then the area of the triangle determined by $s$ and $t$ is at least $c_1c_2\gamma$.
\end{observation}
Note that the above observation applies to the case where $s$ is a $v_i$-segment and
$t$ is a $v_j$-segment with $i \neq j$.

\begin{observation}\label{obs:maximal-vi-segment}
Let~$P$ be a $\dcal$-polygon having two $v_i$-sides of length at least~$c\rho$, for some $c\in\mathbb{R}^+$.
Then the length of a maximal $v_i$-segment contained in~$P$ is at least~$c\rho$.
\end{observation}

\begin{figure}[h!]
\centering
\includegraphics[width=5cm]{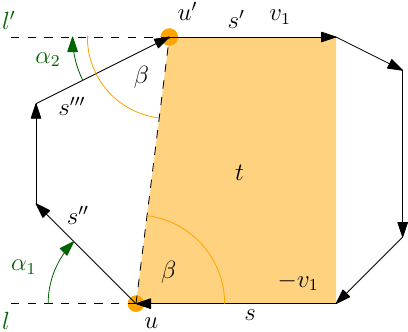}
\caption{An illustration to \Cref{item:D-polygon-lemma-angle} of \Cref{lem:D-polygon-lemma-angle-triangle}.
The angle $\beta$ is at least $\alpha_2 \ge \alpha$ and also $\pi - \beta$ is at least $\alpha_1 \ge \alpha$.
The colored area represents the triangle from \Cref{item:D-polygon-lemma-angle-triangle}.
}
\label{fig:angle-lemma}
\end{figure}

\begin{lemma}
\label{lem:D-polygon-lemma-angle-triangle}
Let $P$ be a $\dcal$-polygon.
Let $s$ be a non-degenerate $v_i$-side of~$P$, and let $s'$ be the opposite (possibly degenerate) $v_i$-side of~$P$.
Let $t$ be the trapezoid with bases $s$ and~$s'$ (or a triangle if $s'$ is degenerate).
Then the following hold (see \Cref{fig:angle-lemma}):
\begin{enumerate}
\item \label{item:D-polygon-lemma-angle}
Every angle of $t$ at an endpoint of $s$ belongs to the interval $[\alpha,\pi-\alpha]$.
If $s'$ is non-degenerate, then every angle of $t$ belongs to this interval.
\item \label{item:D-polygon-lemma-angle-triangle}
If $s$ has length at least $c\rho$ and a leg of $t$ has length at least $c'\rho$, for some $c,c'>0$, then
the area of $t$ is at least $cc'\gamma$.
\end{enumerate}
\end{lemma}
\begin{proof}
Orient the boundary of~$P$ clockwise and assume, without loss of generality, that $s$ is horizontal and $P$ lies above~$s$.
Let $l$ and~$l'$ be the horizontal lines containing $s$ and~$s'$, respectively; thus $P$ lies between $l$ and~$l'$.
Let $u$ be the head of~$\overrightarrow{s}$, let $u'$ be the tail of~$\overrightarrow{s'}$ (if $s'$ is degenerate, then $u'$ is the single point of~$s'$), and let $\beta$ be the angle of~$t$ at~$u$.
Let $s''$ be the side of~$P$ following~$s$ (so $u$ is its tail) and let $s'''$ be the side of~$P$ preceding~$s'$ (so $u'$ is its head); possibly $s''=s'''$.
Let $\alpha_1$ be the counterclockwise angle from~$\overrightarrow{s''}$ to the direction of~$\overrightarrow{s}$, and let $\alpha_2$ be the clockwise angle from~$\overrightarrow{s'''}$ to the direction opposite to~$\overrightarrow{s}$ (see \Cref{fig:angle-lemma}).
Since $s''$ and~$s'''$ are parallel to vectors of~$\dcal$ different from the horizontal one, we have $\alpha_1,\alpha_2\in[\alpha,\pi-\alpha]$.
Since $P$ is convex, it is contained in the angular sector with apex~$u$ bounded by the rays containing $s$ and~$s''$, which has angle $\pi-\alpha_1$, and in the angular sector with apex~$u'$ bounded by $l'$ and the ray containing~$s'''$, which has angle $\pi-\alpha_2$.
As $u'\in P$, the first sector gives $\beta\le\pi-\alpha_1$.
As $u\in P$ and $l$ and~$l'$ are parallel, the second sector gives $\pi-\beta\le\pi-\alpha_2$, that is, $\alpha_2\le\beta$.
Hence $\beta\in[\alpha_2,\pi-\alpha_1]\subseteq[\alpha,\pi-\alpha]$.
The angle of~$t$ at the tail of~$\overrightarrow{s}$ is handled by the mirror-symmetric argument, and if $s'$ is non-degenerate, the angles of~$t$ at the endpoints of~$s'$ are $\pi$ minus the corresponding angles at the endpoints of~$s$.
This proves \Cref{item:D-polygon-lemma-angle}.

\Cref{item:D-polygon-lemma-angle-triangle} follows from \Cref{item:D-polygon-lemma-angle} and \Cref{obs:diagram:triangle-area}.
Indeed, the triangle determined by the base~$s$ and a leg of~$t$ of length at least~$c'\rho$ has area at least~$cc'\gamma$, and this triangle is contained in~$t$.
\end{proof}

\section{The diagram}
\label{sec:diagram}
Recall that \cref{lem:algo:reduce-to-box} allows us to assume that all segments lie within the box $[0,b] \times [0,b]$, for some $b \in \Oh(\frac{\Delta}{\epsilon})$.
For simplicity, $B$ denotes the box $[0,b] \times [0,b]$.

\begin{figure}[h!]
\centering
\includegraphics[width=10cm]{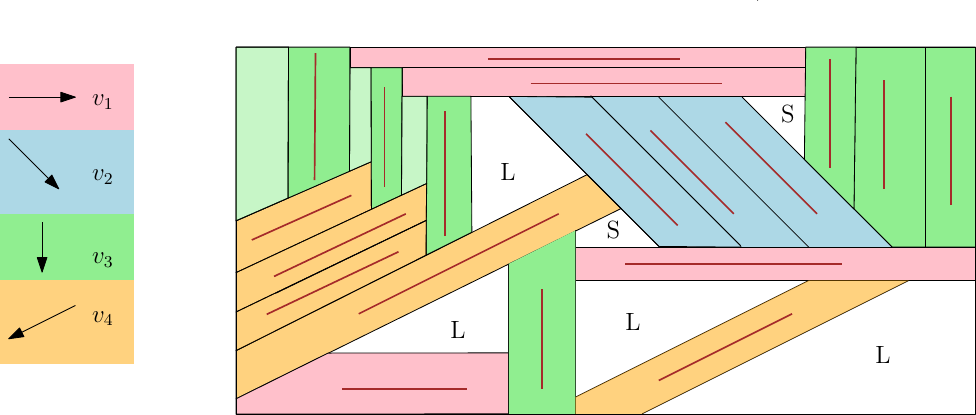}
\caption{
An example of a $(b,\dcal)$-diagram (for the sake of presentation, the box $B$ has been flattened to a rectangle) accommodating the set of brown $\dcal$-segments with the directions~$\dcal = \{v_1, v_2, v_3, v_4\}$ sketched on the left. (Accommodation will be formally defined in \cref{subsec:accomodating-lines-and-grain}: except for some technical details, it means that every brown $v_i$-segment is contained in the interior of a $v_i$-cell.)
The colored areas represent the cells from the families~$C_{v_1}, C_{v_2}, C_{v_3}, C_{v_4}$.
The remaining cells belong to~$S \cup L$ and are marked correspondingly.
}
\label{fig:d-dir-diagram}
\end{figure}

\begin{definition}\label{def:diagram-cells}
A $(b,\dcal)$-diagram $\Omega$ is a partition of the box~$B$ into convex~$\dcal$-polygons (called \emph{cells}) satisfying the following properties.
\begin{enumerate}
\item \label{item:diag-cells-types} The cells are partitioned into $d+2$ sets: $C_{v_1}, \ldots, C_{v_d}$, $S$, and $L$.
The cells in~$S$ and~$L$ are called \emph{small} and \emph{large}, respectively, while the cells in~$C_{v_i}$ are called \emph{$v_i$-cells}.
We set $C = C_{v_1} \cup \ldots \cup C_{v_d}$.
\item \label{item:diag-v-cells} For every $i \in [d]$, each $v_i$-cell has two $v_i$-sides, both of length at least~$\rho$.
These sides are called the \emph{bases} of the cell, while its remaining sides are called \emph{legs}.
Within $C_{v_i}$, we distinguish \emph{long cells}, whose both bases have length at least~$2\rho$.
\item \label{item:leg-contained} Each leg of a cell in $C_{v_i}$ is contained in the base of a long cell from $C \setminus C_{v_i}$ or in the boundary of the box $B$.
\item \label{item:diag-holes-sides} Each cell in $S \cup L$ has no pair of parallel sides of length at least~$\rho$.
All sides of every cell in~$S$ are strictly shorter than~$2\rho$.
Every cell in~$L$ has at least one side whose length is at least~$2\rho$.
\item \label{item:adjacencies-S-L} Each side of a cell in $S \cup L$ is contained in the base of a long cell from $C$ or in the boundary of the box~$B$.
\item \label{item:no-four-cells-touch} No four cells touch in a single point, and no point of~$\partial B$ belongs to more than two cells.
\end{enumerate}
\end{definition}
See \Cref{fig:d-dir-diagram} for an illustration.

A few remarks are in order.
Among the cells in $C$, we distinguish long and non-long cells.
In the construction of a diagram accommodating an independent set of segments (see \cref{lem:diagram:construct}), every segment is contained in a long cell whose bases are parallel to the segment.
The remaining cells, namely the empty cells in $C$ together with the cells in $S\cup L$, fill the space between these non-empty long cells.
In particular, the empty cells in $C$ (three such cells are shown in light green in \Cref{fig:d-dir-diagram}) fill the gaps between nearby non-empty long cells of the same direction.
Although these empty cells need not be long, each still has bases of length at least $\rho$.

\begin{lemma}
\label{lem:diagram-adjacent-cells}
Let $\Omega$ be a $(b,\dcal)$-diagram. Then the intersection of every two touching cells is a non-degenerate segment. Furthermore:
\begin{enumerate}
    \item \label{item:small-and-large-cells-are-pairwise-disjoint}
    All cells in $S \cup L$ are pairwise disjoint.
    \item \label{item:two-v-cells-intersection}
    If two cells $c_1,c_2\in C_{v_i}$, for some $v_i\in\dcal$, touch, then $c_1\cap c_2$ is a segment equal to the intersection of a $v_i$-maximal base of one cell and a $v_i$-minimal base of the other.
\end{enumerate}
\end{lemma}
\begin{proof}
Since every cell of $\Omega$ is convex, the intersection of two touching cells is either a single point or a segment.
In fact, two touching cells $c,c'$ never intersect in a single point~$p$.
Indeed, near~$p$ the cells containing~$p$ are angular sectors with apex~$p$, and the sectors of $c$ and~$c'$ share no bounding ray, so some other cell lies between them on each side.
Hence, if $p$ is in the interior of~$B$, then $p$ belongs to at least four cells, and if $p$ is on~$\partial B$, then $p$ belongs to at least three cells, contradicting Property~\ref{item:no-four-cells-touch}.
This proves the first assertion of the lemma.

To prove~\cref{item:small-and-large-cells-are-pairwise-disjoint}, let $c,c'$ be distinct cells in $S\cup L$, and suppose that they touch.
By the first assertion, $c\cap c'$ is a segment contained in a side~$e$ of~$c$, so $c'$ is the cell on the other side of~$e$; in particular, $e\not\subseteq\partial B$.
By Property~\ref{item:adjacencies-S-L}, $e$ is contained in the base of a long cell from~$C$, which is then the cell on the other side of~$e$, that is,~$c'$.
Hence $c'\in C$, a contradiction.

For \cref{item:two-v-cells-intersection}, let $c,c'\in C_{v_i}$ be touching.
By the first assertion, $c\cap c'$ is a segment contained in a side~$e$ of~$c$, and $c'$ is the cell on the other side of~$e$.
If $e$ were a leg of~$c$, then by Property~\ref{item:leg-contained} the cell on the other side of~$e$ would be a long cell from $C\setminus C_{v_i}$, contradicting $c'\in C_{v_i}$.
Hence $c\cap c'$ is contained in a base of~$c$ and, by symmetry, in a base of~$c'$.
Consequently, it is the intersection of the $v_i$-maximal base of one cell and the $v_i$-minimal base of the other.
\end{proof}

\begin{figure}[h!]
\centering
\includegraphics[width=12cm]{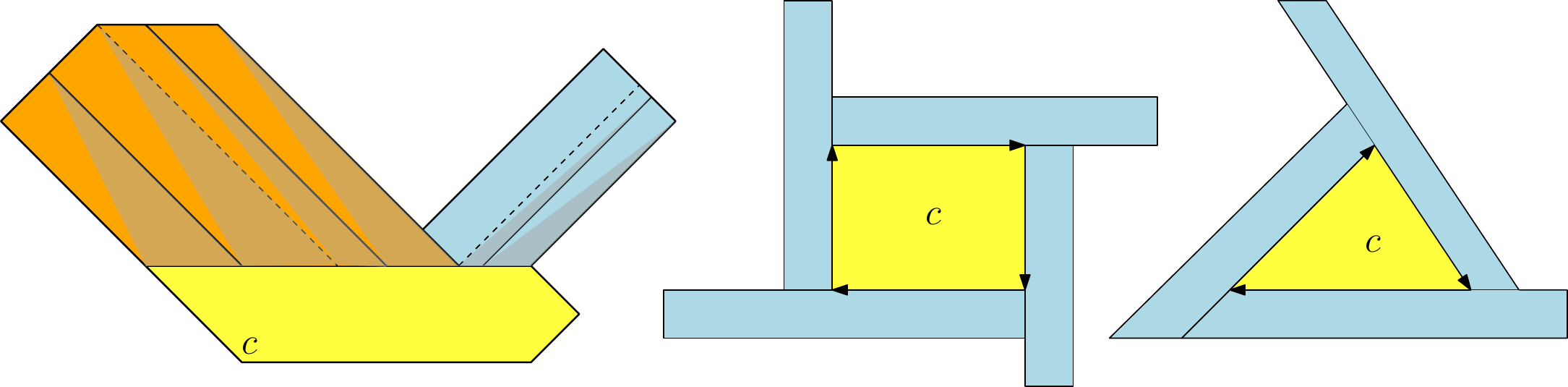}
\caption{On the left: a comb attached to a base of a cell $c$. The areas of the gray triangles used in the proof of \cref{lem:area-of-a-comb-d-dir} have the area of at least $\gamma$.
On the right: two windmills of different combinatorial types.}
\label{fig:comb-windmills}
\end{figure}

Let $c$ be a cell in a $(b,\dcal)$-diagram $\Omega$ and let $s$ be a base of~$c$ not contained in $\partial B$.
Let $c \in C_{v_i}$, for some $v_i \in \dcal$.
We say that $c$ and the cells adjacent to the interior of~$s$ form a \emph{comb} in~$\Omega$ if all such adjacent cells belong to~$C \sm C_{v_i}$.
In this case, we say that the comb is \emph{attached to the cell~$c$ along its base~$s$}.
See \cref{fig:outline:traverse,fig:comb-windmills} for examples.

\begin{lemma}\label{lem:area-of-a-comb-d-dir}
Let $F$ be a comb in~$\Omega$.
Then the area of~$F$ is at least~$\gamma$.
\end{lemma}
\begin{proof}
Let $F$ be a comb attached to a $v_i$-cell $c$ along one of its bases~$s$.
By definition, every cell of $F$ other than~$c$ belongs to $C\setminus C_{v_i}$.
Moreover, the sides of these cells incident to~$s$ partition~$s$.

For each cell $c'$ in $F$ different from $c$, partition $c'$ into trapezoids by inserting the maximal segments contained in~$c'$, passing through its vertices and parallel to its bases (see \cref{fig:comb-windmills} to the left for an illustration).
By \Cref{obs:maximal-vi-segment}, every trapezoid in this partition has both bases of length at least~$\rho$.

Consider a trapezoid whose leg lies on~$s$.
If this leg has length $c\rho$, where $c>0$, then \Cref{obs:diagram:triangle-area} implies that its area is at least $c\gamma$.

The trapezoids whose legs are contained in~$s$ have pairwise disjoint interiors, and these legs partition~$s$.
Since the length of $s$ is at least $\rho$, the sum of their areas is at least~$\gamma$.
As all these trapezoids are contained in~$F$, the area of~$F$ is at least~$\gamma$.
\end{proof}

A careful reader may notice that the proof above yields a stronger bound.
Indeed, the trapezoid considered in the proof has area at least~$2c\gamma$, implying that every comb has area at least~$2\gamma$.
Since this stronger bound is not needed, we state and use the weaker bound of~$\gamma$.

In the next two lemmas, we establish upper bounds on the numbers of large and small cells in a $(b,\dcal)$-diagram.
We start with the large cells, as their case is considerably simpler.
\begin{lemma}
\label{lem:large_cells_count}
Let $\Omega$ be a $(b, \dcal)$-diagram. Then the following properties hold.
\begin{enumerate}
\item Each large cell has area at least $\gamma$.
\item There are at most $\frac{b^2}{\gamma}$ large cells in $\Omega$.
\end{enumerate}
\end{lemma}
\begin{proof}
Let $c\in L$.
By Property~\ref{item:diag-holes-sides}, $c$ has a side $s$ of length at least~$2\rho$ and no pair of parallel sides of length at least~$\rho$.
Hence, if $s'$ denotes the side of $c$ parallel to~$s$ (possibly degenerate), then the length of $s'$ is smaller than $\rho$.

Let $t$ be the trapezoid spanned between $s$ and~$s'$ (or the corresponding triangle if $s'$ is degenerate).
Since $c$ is convex, $t\subseteq c$.
By the triangle inequality, one of the legs of~$t$ has length at least~$\rho/2$.
Applying \Cref{lem:D-polygon-lemma-angle-triangle}\eqref{item:D-polygon-lemma-angle}, this leg forms an angle in $[\alpha,\pi-\alpha]$ with~$s$.
Therefore, \Cref{obs:diagram:triangle-area} implies that the triangle spanned by~$s$ and this leg has area at least~$\gamma$.
Since this triangle is contained in~$c$, the area of~$c$ is at least~$\gamma$, proving the first statement.

The second statement follows immediately from the first.
Indeed, by \Cref{lem:diagram-adjacent-cells}\eqref{item:small-and-large-cells-are-pairwise-disjoint}, the large cells are pairwise disjoint and contained in the box~$B$, whose area is~$b^2$.
\end{proof}

We now turn to small cells in a $(b,\dcal)$-diagram~$\Omega$.
Let $c\in S$ be a small cell, and let $e_1,\ldots,e_k$ be its sides, oriented clockwise and listed in this order (indices modulo~$k$).
By Properties~\ref{item:diag-holes-sides} and~\ref{item:adjacencies-S-L}, each $e_i$ is shorter than~$2\rho$ and is contained in a segment~$b_i$ which is either the base of a long cell or a side of~$B$; in both cases $b_i$ has length at least~$2\rho$.
Hence at least one endpoint of~$e_i$ lies in the interior of~$b_i$.
Assume that the head of~$e_1$ lies in the interior of~$b_1$; the case of the tail is symmetric.

We claim that, for every~$i$, the segment~$b_i$ is the base of a long cell, ends at the tail of~$e_i$, and contains the head of~$e_i$ in its interior.
Let $u$ be the head of~$e_i$ and the tail of~$e_{i+1}$, and suppose that $u$ lies in the interior of~$b_i$.
Then $b_{i+1}$ ends at~$u$: otherwise, the extension of~$e_{i+1}$ beyond~$u$, which is contained in~$b_{i+1}\subseteq B$, would enter the region on the other side of~$b_i$ near~$u$, which lies outside~$B$ or in the interior of the long cell with base~$b_i$.
As $|e_{i+1}|<2\rho\le|b_{i+1}|$, the head of~$e_{i+1}$ lies in the interior of~$b_{i+1}$.
Going around~$c$, this proves the last two parts of the claim for all~$i$.
Finally, if some $b_i$ were a side of~$B$, then its endpoint, the tail of~$e_i$, would be a corner of~$B$ lying in the interior of $b_{i-1}\subseteq B$, which is impossible.

Consequently, every side of~$c$ is contained in the base of a long cell adjacent to~$c$ and shares with this base exactly one endpoint, which is always the tail or always the head of the side.
Thus $c$, together with all cells adjacent to it, forms a \emph{windmill} of one of two combinatorial types; see \Cref{fig:comb-windmills} (middle and right).

Since we cannot pack too many windmills into a diagram, the number of small cells cannot be too large.
We follow this intuition to establish the following lemma.
\begin{lemma}
\label{lem:small_cells_count}
Let $\Omega$ be a $(b, \dcal)$-diagram.
Then there are $\Oh(b^2)$ small cells in the diagram.
\end{lemma}
\begin{proof}
Partition the set $S$ of all small cells into two subsets,
$S_L$ and $S_S$, according to their area: a cell $c \in S$ belongs to $S_L$ if its area is at least $\gamma/16$, and to $S_S$ otherwise.

Since the cells in $S$ are pairwise disjoint,
the number of cells in $S_L$ is at most $16b^2/\gamma$.
As $\gamma$ is fixed, it follows that $|S_L| \in \Oh(b^2)$.

It remains to bound the number of cells in $S_S$.
We first establish the following claim.
\begin{claim}\
\label{claim:small-small-cells-properties}
\begin{enumerate}[(1)]
\item \label{item:small-small-has-a-short-side}
No cell in $S_S$ has two adjacent sides of length at least $\rho/4$.
\item \label{item:small-small-has-no-long-side}
Every side of a cell in $S_S$ has length at most $3\rho/2$.
\end{enumerate}
\end{claim}
\begin{innerproof}
To prove \Cref{item:small-small-has-a-short-side}, suppose that some cell $c\in S_S$ has two adjacent sides of length at least~$\rho/4$.
Then \Cref{obs:diagram:triangle-area} implies that the triangle spanned by these sides has area at least~$\gamma/16$.
Since this triangle is contained in~$c$, the area of~$c$ is at least~$\gamma/16$, contradicting the assumption that $c \in S_S$.

To prove~\Cref{item:small-small-has-no-long-side},
suppose for contradiction that some cell $c \in S_S$ has a side $s$ of length at least $3\rho/2$.
By Property~\ref{item:diag-holes-sides} of the diagram~$\Omega$, the side parallel to $s$ of $c$ has length less than $\rho$.
(That side may be degenerate.)
Let $t$ be the trapezoid spanned between these two sides
(if the second base is degenerate, then $t$ is a triangle).
By the triangle inequality, one of the legs of~$t$ has length at least~$\rho/4$.
Furthermore, \Cref{lem:D-polygon-lemma-angle-triangle}\eqref{item:D-polygon-lemma-angle} implies that the angle between this leg and $s$ belongs to the interval $[\alpha,\pi-\alpha]$.
Therefore, \Cref{obs:diagram:triangle-area} yields that the area of~$t$ is at least
$\frac{3}{2}\cdot \frac{1}{4}\cdot \gamma >\frac{\gamma}{16}$.
Since $t \subseteq c$, the area of $c$ exceeds~$\gamma/16$, contradicting $c \in S_S$.
\end{innerproof}

For each cell $c \in S_S$, let $s_c$ denote the shortest side of $c$, with ties broken arbitrarily.
By \Cref{claim:small-small-cells-properties}\ref{item:small-small-has-a-short-side}, the length of $s_c$ is at most $\rho/4$.

Recall that $c$, together with the cells adjacent to it, forms a windmill (cf.~\Cref{fig:comb-windmills}).
In particular, each vertex of~$c$ is an endpoint of the base of exactly one long cell adjacent to~$c$.
Let $a_c^1$ and $a_c^2$ denote the bases of the two long cells incident to the endpoints of~$s_c$, where $a_c^1$ is chosen to be the base containing~$s_c$ (see \Cref{fig:triangles-T-c}).
The segments $a_c^1$ and $a_c^2$ are called the \emph{arms} of~$c$, and $a_c^1$ is called the \emph{main arm} of $c$.
Since both arms are bases of long cells, each has length at least~$2\rho$.
We now inscribe an isosceles triangle~$T_c$ between the arms of~$c$ such that:
(i) its apex is the intersection point of~$a_c^1$ and~$a_c^2$,
(ii) its two equal sides have length~$\rho/4$ and lie on~$a_c^1$ and~$a_c^2$, and
(iii) $T_c$ and $c$ lie on the same side of~$a_c^1$, but on the opposite side of~$a_c^2$.
The side of~$T_c$ opposite the apex is called the \emph{non-arm side}, and the other two are the \emph{arm sides}.

\begin{figure}[t]
\centering
\includegraphics[width=8cm]{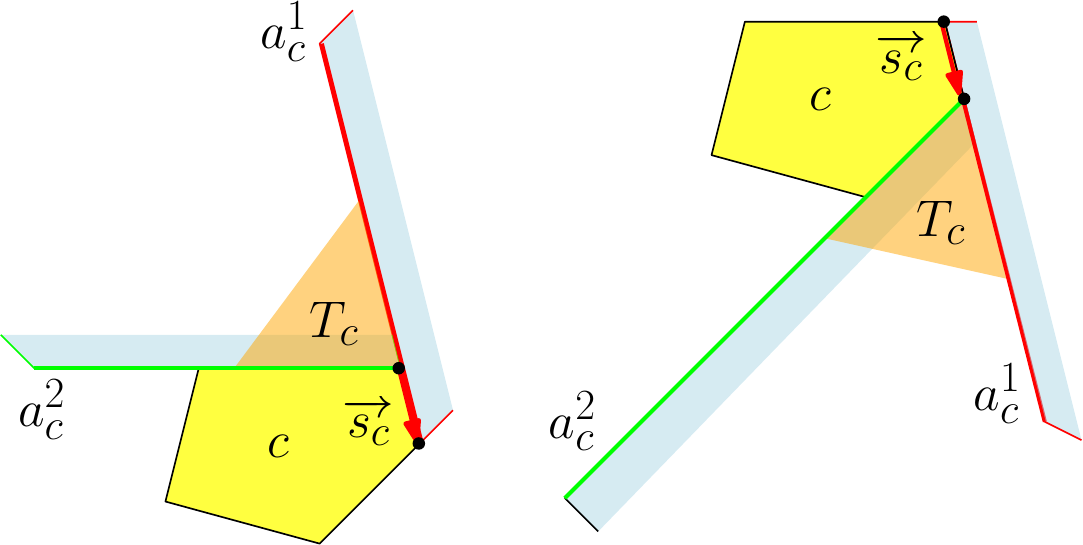}
\caption{
A cell $c \in S_S$ (yellow) is surrounded by a windmill (only the relevant adjacent long cells are shown).
The clockwise oriented shortest side $\overrightarrow{s_c}$ of $c$, of length at most~$\rho/4$, is shown in red.
The two arms of $c$, $a_c^1$ and $a_c^2$, of length at least $2\rho$, are shown in red (the main arm, since it contains~$s_c$) and green, respectively.
The isosceles triangle $T_c$ with equal sides of length $\rho/4$ lying on the arms is shown in orange.
The left subfigure shows a cell $c \in S_S^h$, as the endpoint of the main arm coincides with the head of $\overrightarrow{s_c}$.
The right subfigure shows a cell $c \in S_S^t$, as the endpoint of the main arm coincides with the tail of $\overrightarrow{s_c}$.
}
\label{fig:triangles-T-c}
\end{figure}

Assume that the sides of every cell in $S_S$ are oriented clockwise.
Let $S_S^t$ and $S_S^h$ be the partition of $S_S$ according to the combinatorial type of the windmill around a cell: a~cell $c \in S_S$ belongs to $S_S^t$ (respectively, $S_S^h$) if the main arm $a_c^1$ has an endpoint at the tail (respectively, at the head) of the oriented side $\overrightarrow{s_c}$.
\Cref{fig:triangles-T-c} shows a cell $c$ in the set $S^h_S$ (on the left) and in the set $S^t_S$ (on the right).

To complete the proof of the lemma, it suffices to establish the following claim.
\begin{claim}\
\label{claim:interiors-of-tiny-triangles-T}
\begin{itemize}
\item The triangles in the family $\{T_c \mid c \in S_S^t\}$ are pairwise internally disjoint.
\item The triangles in the family $\{T_c \mid c \in S_S^h\}$ are pairwise internally disjoint.
\end{itemize}
\end{claim}

Since every triangle $T_c$ has area at least~$\gamma/16$, the above claim implies
\[
|S_S| = |S_S^t| + |S_S^h| \le \frac{32b^2}{\gamma} \in \Oh(b^2).
\]
Together with the bound $|S_L| \in \Oh(b^2)$, this completes the proof of the lemma.

\begin{innerproof}[Proof of \Cref{claim:interiors-of-tiny-triangles-T}]
We prove that the triangles in the family $\{T_c \mid c \in S_S^t\}$ are pairwise internally disjoint; the other statement follows by an analogous argument.

Suppose, to the contrary, that there exist two cells $c,c'\in S_S^t$ such that the interiors of $T_c$ and $T_{c'}$ intersect.
Since both $c$ and $c'$ are small, they are non-adjacent.

We first show that $c'$ cannot be adjacent to either arm of $c$; by symmetry, the same holds with the roles reversed.

Suppose for contradiction that $c'$ is adjacent to an arm $a_c^j$ for some $j\in\{1,2\}$.
Since the cells around $c'$ form a windmill and $c$ and $c'$ are disjoint, the cell $c'$ must be incident to the endpoint of~$a_c^j$ not incident to~$c$.
See \cref{fig:triangle-T-c-cell-c-prime}.
The cell $c'$ cannot lie on the left side of $a_c^j$ (when traversing $a_c^j$ from the endpoint adjacent to $c$), since that region is occupied by the long cell having $a_c^j$ as its base.
It also cannot lie on the right side of $a_c^j$, because in that case its combinatorial type would differ from that of~$c$, contradicting $c' \in S_S^t$; see \cref{fig:triangles-T-c}.
Hence, $c'$ is not adjacent to $a_c^j$ for $j=1,2$.

\begin{figure}[h!]
\centering
\includegraphics[width=4cm]{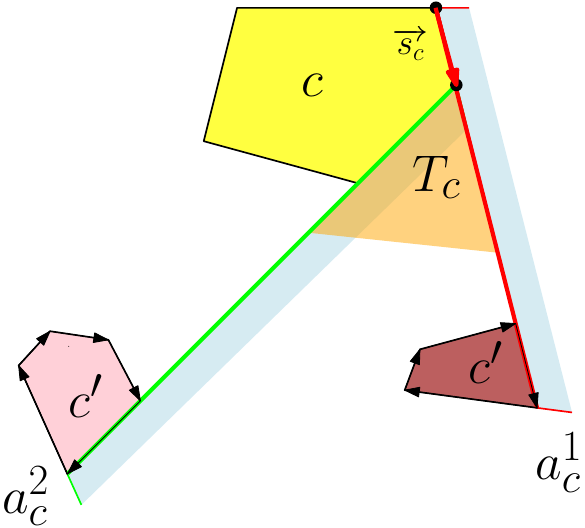}
\caption{
The cell $c'$ cannot touch either arm of $c$, as otherwise it would have a different combinatorial type from~$c$.
}
\label{fig:triangle-T-c-cell-c-prime}
\end{figure}

We conclude that $c$ and $c'$ do not share an arm.
We show that the arms of~$c$ and of~$c'$ are internally disjoint, under the assumption (made below) that $T_c$ and~$T_{c'}$ intersect.
Two non-parallel arms are internally disjoint, since a base of one cell cannot cross the interior of a base of another cell.
Suppose that an arm~$a$ of~$c$ and an arm~$a'$ of~$c'$ are collinear and share a non-degenerate segment.
Let $e$ (respectively,~$e'$) be the endpoint of~$a$ (respectively,~$a'$) that is a vertex of~$c$ (respectively,~$c'$).
The apex of~$T_c$ is an endpoint of~$s_c$ lying on both arms of~$c$, so $e$ is at distance at most $|s_c|\le\rho/4$ from it; moreover, every point of~$T_c$ is at distance at most~$\rho/4$ from this apex.
The same holds for~$c'$, and since $T_c$ and~$T_{c'}$ intersect, we get $|ee'|\le\rho$.
As $a$ and~$a'$ are overlapping intervals of a common line, each of length at least~$2\rho>|ee'|$, one of the points $e,e'$ lies on the other interval, say $e\in a'$.
Then the small cell~$c$ touches the arm~$a'$ of~$c'$, which we have excluded above.

Now assume that the interiors of $T_c$ and $T_{c'}$ intersect.
It follows that one of the triangles is contained in the angular region bounded by the two rays supporting the arms of the other; without loss of generality, assume that $T_{c'}$ lies in the region defined by the arms of $c$.
Since each vertex of $T_{c'}$ lies in the interior of an arm of $c'$, and the arms of $c$ and $c'$ are internally disjoint, the boundary of $T_{c'}$ cannot intersect or touch the arm sides of $T_c$.
Consequently, since the interiors of $T_c$ and $T_{c'}$ intersect, at least one vertex of $T_{c'}$ lies in the interior of $T_c$ and the boundary of $T_{c'}$ intersects the boundary of $T_c$ only along the non-arm side of $T_c$.
See \Cref{fig:triangles-T-c-T-c-prime}(a)-(b) for an illustration.

The remainder of the proof is split into two cases depending on whether $T_c$ and $c'$ intersect internally.
For ease of exposition, we rotate the box $B$ so that the non-arm side of $T_c$ is horizontal and $T_c$ lies above it.
See \Cref{fig:triangles-T-c-T-c-prime} for an illustration of the proof.

Suppose that $c'$ is internally disjoint from~$T_c$.
Let $v$ be a vertex of~$T_{c'}$ contained in the interior of~$T_c$.
Since $c'$ is internally disjoint with $T_c$, $v$ is an endpoint of the non-arm side of~$T_{c'}$.
We distinguish two cases, according to whether $v$ is contained in $a^1_{c'}$ or in $a^2_{c'}$, shown in \Cref{fig:triangles-T-c-T-c-prime}(a) and \Cref{fig:triangles-T-c-T-c-prime}(b), respectively.

If $v$ is contained in the main arm $a^1_{c'}$ of~$c'$, then the following argument applies (see~\Cref{fig:triangles-T-c-T-c-prime}(a)).
Since $c' \in S^t_S$, the arm~$a^1_{c'}$ has its endpoint in the tail of the clockwise oriented shortest side $\overrightarrow{s_{c'}}$ of $c'$.
Traversing~$a^1_{c'}$ upward toward~$v$, we first pass through the segment~$s_{c'}$, whose length is at most~$\rho/4$, and then through the side of $T_{c'}$ of length~$\rho/4$.
Consequently, the part of~$a^1_{c'}$ above $v$ has length at least
$2\rho-\left(\rho/4+\rho/4\right)=3\rho/2$.
Since the diameter of~$T_c$ is strictly smaller than~$\rho/2$, the part of $a^1_{c'}$ above $v$ cannot be entirely contained in~$T_c$.
Therefore, the arm~$a^1_{c'}$ must internally intersect an arm of~$c$, contradicting the fact that arms, as sides of cells, are internally disjoint.

If $v$ is contained in $a^2_{c'}$, the argument is similar (see~\Cref{fig:triangles-T-c-T-c-prime}(b)).
Since $c' \in S^t_S$, the arm~$a^2_{c'}$ has its endpoint in the head of $\overrightarrow{s_{c'}}$.
Traversing~$a^2_{c'}$ upward toward~$v$, we pass through the side of $T_{c'}$, whose length is $\rho/4$.
Consequently, the part of~$a^2_{c'}$ above~$v$ has length at least~$7\rho/4$, and hence it cannot remain entirely inside~$T_c$.
Thus, $a^2_{c'}$ must internally intersect an arm of~$c$, contradicting the fact that arms, as sides of cells, are internally disjoint.

\begin{figure}[h!]
\centering
\includegraphics[width=14cm]{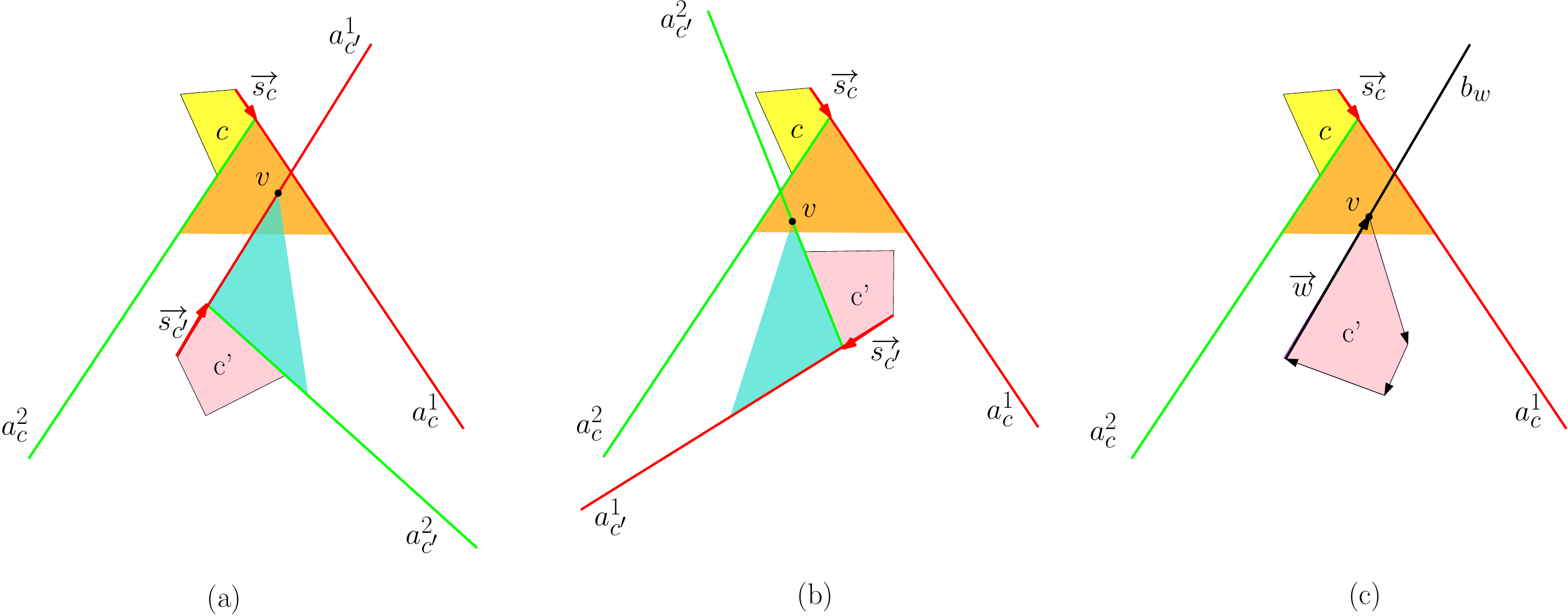}
\caption{
Triangle $T_c$ is shown in orange and $T_{c'}$ in turquoise.
In subfigures (a) and (b), $c'$ and $T_{c}$ are internally disjoint and vertex $v$ of $T_{c'}$ lies in the interior of $T_c$.
(a)~The vertex $v$ of $T_{c'}$ lies on the main arm $a^1_{c'}$ (red).
The portion of this arm above $v$ has length at least $3\rho/2$, so it cannot be contained in $T_c$ and must intersect an arm of $c$.
(b)~The vertex $v$ lies on the arm $a^2_{c'}$ (green).
The portion of this arm above $v$ has length at least $7\rho/4$, and thus also cannot be contained in~$T_c$.
(c)~A vertex of $c'$ lies in the interior of $T_c$.
Let $\overrightarrow{w}$ be the clockwise-oriented side of $c'$ whose head is the topmost (and, in case of a tie, leftmost) vertex of $c'$.
Since $w$ has length at most $3/2\rho$ and the base~$b_w$ containing $w$ has length at least $2\rho$, $b_w$ needs to intersect an arm of $c$.}
\label{fig:triangles-T-c-T-c-prime}
\end{figure}

Suppose that the interiors of $c'$ and $T_c$ intersect.
Let $v$ be the highest vertex of $c'$, breaking ties by choosing the leftmost one. Since $c'$ lies in the angular region determined by the arms of $c$ and touches neither $a^1_c$ nor $a^2_c$, the vertex $v$ must lie in the interior of $T_c$; otherwise, the interiors of $c'$ and $T_c$ would be disjoint.

Orient the sides of~$c'$ clockwise, and let~$\overrightarrow{w}$ denote the side whose head is~$v$.
By the choice of~$v$, $\overrightarrow{w}$ is upward directed.
Let~$b_w$ be the base of the cell adjacent to~$c'$ that contains~$\overrightarrow{w}$.
Since $c'\in S_S^t$, this base has its endpoint at the tail of~$\overrightarrow{w}$.
Moreover, since~$w$ is a side of a cell in~$S_S$, \Cref{claim:small-small-cells-properties}\ref{item:small-small-has-no-long-side} asserts that the length of $w$ is at most $3\rho/2$.
Since the length of $b_w$ is at least $2\rho$, the portion of~$b_w$ above~$v$ has length at least~$\rho/2$.
Since each arm side of~$T_c$ has length~$\rho/4$ and $v$ lies in the interior of~$T_c$, the subsegment of~$b_w$ above $v$ cannot be contained in~$T_c$.
Consequently, $b_w$ must internally intersect an arm of~$c$, contradicting the fact that sides of cells are internally disjoint.
\end{innerproof}
\end{proof}

To analyze the properties of diagrams in a clear way, it is useful to introduce a parameter~$\ell(\Omega)$ that simultaneously bounds the number of small and large cells in the diagram:
\begin{definition}\label{def:ell}
For a $(b,\dcal)$-diagram $\Omega$ we define the value $\ell(\Omega) = \max(|S|, |L|)$.
\end{definition}
When the diagram $\Omega$ is clear from the context, we will often simply use $\ell$ instead of $\ell(\Omega)$.
\cref{lem:large_cells_count} and \cref{lem:small_cells_count} assert that $\ell = \Oh(b^2)$ holds.

\subsection{Accommodating lines and points}
\label{subsec:accomodating-lines-and-grain}

Now we fix an arbitrary $b$-bounded instance $(X, w)$ of \textsc{Maximum Weight Independent Set of ${\cal D}$-Segments}.
Recall that $n$ denotes the number of segments in~$X$.
The polygons used in our decomposition theorems, in particular the cells of diagrams, must have their vertices in a set known to the algorithm, so that they can be enumerated efficiently.
Therefore, before constructing diagrams that accommodate independent sets in~$X$, we define a collection of lines $\mathcal{L}(X)$ and a set of points $\grain(X)$.
The segments used in the diagrams will lie on lines of $\mathcal{L}(X)$, and their endpoints will belong to $\grain(X)$.

We construct these objects in stages.
First, we define an auxiliary point set $\grain^0(X)$ and, for each segment $s \in X$, a collection of lines $\mathcal{L}(s)$.
Next, for each direction $v \in \dcal$, we define an auxiliary collection $\mathcal{L}^\perp_v$ of lines perpendicular to~$v$.
These ingredients are then combined into $\mathcal{L}(X)$ and $\grain(X)$, as formalized in Definitions~\ref{def:grain:grain-0}--\ref{def:grain:L-X-grain-X}.
In \Cref{lem:anchor-lines} we show that all these objects can be chosen to have rational coordinates of polynomial bit length and can be computed in polynomial time.

For a segment $s \in X$, let $l(s)$ denote the line containing~$s$, and let $\mathcal{L}(B)$ denote the set of the four lines containing the sides of the box~$B$.
By slightly enlarging~$B$ if necessary (see the proof of \Cref{lem:anchor-lines}), we assume that
\begin{equation}
\label{eq:grain:box-properties}
\begin{array}{c}
\text{no point of } \partial B \text{ is the intersection point of two distinct lines in } \{l(s) \mid s \in X\}, \\
\text{and no line in } \{l(s) \mid s \in X\} \text{ passes through a corner of } B.
\end{array}
\end{equation}

\begin{definition}
\label{def:grain:grain-0}
Let $\grain^0(X)$ be the set consisting of all intersection points of pairs of distinct, non-parallel lines in
$\mathcal{L}(B) \cup \{l(s) \mid s \in X\}$ and of all endpoints of segments in~$X$.
\end{definition}

\begin{definition}
\label{def:grain:L-s}
For each segment $s \in X$, let $\mathcal{L}(s)$ be a collection of lines satisfying the following conditions:
\begin{enumerate}
\item \label{item:grain:L-s-contains-l-s} $l(s) \in \mathcal{L}(s)$.
\item \label{item:grain:L-s-cardinality} Apart from $l(s)$, the collection $\mathcal{L}(s)$ consists of exactly $8n^2$ lines parallel to $l(s)$, of which $4n^2$ lie on each side of $l(s)$.
\item \label{item:grain:L-s-distance-condition}
Every line $l \in \mathcal{L}(s)$ is at distance less than $\tau$ from $l(s)$.
Moreover, if $\grain^0(X) \not\subseteq l(s)$, then $l$ is at distance less than half the distance between $l(s)$ and the set $\grain^0(X) \setminus l(s)$.
\end{enumerate}
Moreover, if $s, s' \in X$ are collinear, then $\mathcal{L}(s) = \mathcal{L}(s')$.
\end{definition}

\begin{definition}
\label{def:grain:L-perp-v}
For each $v \in \dcal$, let $\mathcal{L}^\perp_v$ be a finite collection of lines perpendicular to~$v$ satisfying the following conditions:
\begin{enumerate}
\item \label{item:grain:L-perp-spacing} Consecutive lines of $\mathcal{L}^\perp_v$ are at distance at most $\rho/4$.
\item \label{item:grain:L-perp-covers-B} The box $B$ lies between the first and the last line of $\mathcal{L}^\perp_v$.
\item \label{item:grain:L-perp-avoids} No line of $\mathcal{L}^\perp_v$ passes through an intersection point of two lines in
$\mathcal{L}(B) \cup \bigcup \{\mathcal{L}(s) \mid s \in X\}$.
\end{enumerate}
\end{definition}

In particular, the lines of $\mathcal{L}^\perp_v$ partition $B$ into pieces.
Each piece lies between two consecutive lines of $\mathcal{L}^\perp_v$, and hence has width at most $\rho/4$.

\begin{definition}
\label{def:grain:L-X-grain-X}
Let \[
\mathcal{L}(X) =
\bigcup_{s \in X} \mathcal{L}(s)
\;\cup\;
\bigcup_{v \in \dcal} \mathcal{L}^\perp_v \cup \mathcal{L}(B).
\]
Let $\grain^1(X)$ be the set of all intersection points of pairs of distinct, non-parallel lines in $\mathcal{L}(X)$.
Let $\grain(X)$ be the set obtained from $\grain^1(X)$ by adding the midpoints of all segments that lie on a line of $\mathcal{L}(X)$ and have both endpoints in $\grain^1(X)$.
\end{definition}

\subsubsection{Accommodating lines and points: size bounds and construction}

\begin{lemma}
\label{lem:anchor-lines}
Suppose that the endpoints of the segments in~$X$ and the corners of~$B$ have rational coordinates,
and that every direction in~$\dcal$ is given by a vector with rational coordinates.
Then the enlargement of~$B$ and the collections $\mathcal{L}(s)$, $s \in X$, and $\mathcal{L}^\perp_v$, $v \in \dcal$, can be chosen so that:
\begin{enumerate}
\item $|\mathcal{L}(X)| = \Oh(n^3+b)$ and $|\grain(X)| = \Oh((n^3+b)^3)$;
\item every line in $\mathcal{L}(X)$ has an equation with rational coefficients, and every point of $\grain(X)$ has rational coordinates, all of bit length polynomial in the size of the input;
\item $\mathcal{L}(X)$ and $\grain(X)$ can be computed in time polynomial in the size of the input and~$b$.
\end{enumerate}
\end{lemma}
\begin{proof}
Since $\dcal$ is fixed, we can fix a rational constant $\tau_0$ with $0 < \tau_0 \leq \tau$.
To avoid square roots, we measure distances vertically.
For a non-vertical line $l$ given by $y = ax + c$, the \emph{vertical distance} of a point $p = (p_x, p_y)$ from~$l$ is $|p_y - a p_x - c|$,
and the vertical distance between $l$ and a parallel line $y = ax + c'$ is $|c - c'|$.
Both are equal to the corresponding Euclidean distance multiplied by $\sqrt{1+a^2} \geq 1$.
Hence a Euclidean distance never exceeds the corresponding vertical distance,
and two distances to the same line compare in the same way whether they are measured vertically or in the Euclidean way.
For vertical lines we use horizontal distances instead.

\emph{Enlarging $B$.}
We replace $B=[0,b]^2$ by a square $B'=[x_0,x_0+a]\times[y_0,y_0+a]$, where $x_0,y_0\in(-\frac12,0]$ and $a\in[\,b-\min(x_0,y_0),\,b+1)$ are rational; then $B\subseteq B'$.
We choose $y_0$, then $x_0$, then~$a$.
Condition~\eqref{eq:grain:box-properties} for the bottom side excludes $\Oh(n^2)$ values of~$y_0$ (the $y$-coordinates of intersection points of two lines $l(s)$ and of horizontal lines $l(s)$).
Once $y_0$ is fixed, the condition for the left side and for the corner $(x_0,y_0)$ excludes $\Oh(n^2)$ values of~$x_0$.
Once $x_0,y_0$ are fixed, the condition for the top and right sides and for the remaining three corners excludes $\Oh(n^2)$ values of~$a$; a line through $(x_0+a,y_0+a)$ for infinitely many~$a$ would pass through $(x_0,y_0)$, which is already excluded.
Hence suitable rational values exist.
Finally, we translate the plane by $(-x_0,-y_0)$, which preserves rationality of coordinates, the directions in~$\dcal$ and all incidences.
Then $B'=[0,a]^2$ with $b\le a<b+1$, and from now on we write $B$ for~$B'$ and $b$ for~$a$; this changes every bound of the form $\Oh(b^k)$ only by a constant factor.

\emph{The collections $\mathcal{L}(s)$.}
We construct one collection for each line in $\{l(s) \mid s \in X\}$ and assign it to all segments of~$X$ on that line;
thus $\mathcal{L}(s) = \mathcal{L}(s')$ whenever $s$ and $s'$ are collinear.
Let $l(s)$ be given by $y = ax + c$ (the vertical case is symmetric).
Let $\mu$ be the minimum vertical distance between $l(s)$ and a point of $\grain^0(X) \setminus l(s)$ (or $\mu = \infty$ if there is no such point),
and let $\beta = \min\{\tau_0/2,\, \mu/3\}$.
Let $\mathcal{L}(s)$ consist of the lines
\[
y = ax + c + i \cdot \frac{\beta}{4n^2}, \qquad i \in \{-4n^2, \ldots, 4n^2\}.
\]
This gives $l(s)$ and $4n^2$ lines on each side of it.
Each of these lines has vertical distance at most $\beta$ from $l(s)$.
Hence its Euclidean distance from $l(s)$ is at most $\tau_0/2 < \tau$,
and, as $\beta \leq \mu/3 < \mu/2$, it is less than half the distance between $l(s)$ and $\grain^0(X) \setminus l(s)$.
Thus \Cref{def:grain:L-s} is satisfied.

\emph{The collections $\mathcal{L}^\perp_v$.}
Fix $v \in \dcal$ and suppose that the lines perpendicular to~$v$ are given by $y = a_v x + c$ (the vertical case is symmetric).
Let $P$ be the set of intersection points of pairs of lines in $\mathcal{L}(B) \cup \bigcup \{\mathcal{L}(s) \mid s \in X\}$, and let $K = |P|$.
For $k \in \{0, \ldots, K\}$, let $\mathcal{F}_k$ be the family of lines $y = a_v x + c$ with
$c \in \tfrac{\rho}{4}\mathbb{Z} + \tfrac{k\rho}{4(K+1)}$, restricted to the lines meeting~$B$ together with one line on each side of~$B$.
Consecutive lines of $\mathcal{F}_k$ are at vertical distance $\rho/4$, hence at Euclidean distance at most $\rho/4$.
Since $a_v$ depends only on~$v$ and $B$ has diameter $\Oh(b)$, we have $|\mathcal{F}_k| = \Oh(b)$.
Each point of~$P$ lies on a line of $\mathcal{F}_k$ for at most one~$k$.
Hence some $\mathcal{F}_k$ avoids~$P$, and we set $\mathcal{L}^\perp_v = \mathcal{F}_k$.
Thus \Cref{def:grain:L-perp-v} is satisfied.

\emph{Size and complexity.}
We have $|\mathcal{L}(X)| \leq n(8n^2+1) + |\dcal| \cdot \Oh(b) = \Oh(n^3+b)$.
The set $\grain^1(X)$ has at most $|\mathcal{L}(X)|^2$ points.
Each line of $\mathcal{L}(X)$ contains at most $|\mathcal{L}(X)|$ of them, so there are at most $|\mathcal{L}(X)|^3$ midpoints.
This shows $|\grain(X)| = \Oh((n^3+b)^3)$.
Every number computed above is obtained by a constant number of arithmetic operations from the input coordinates, the constants $\tau_0$ and $\rho$ and the coordinates of the vectors in $\dcal$, and integers of absolute value polynomial in $n$ and~$b$.
Hence all these numbers are rational and have bit length polynomial in the size of the input.
Since the construction performs a number of arithmetic operations polynomial in $n$ and~$b$, the lemma follows.
\end{proof}

From now on, we fix $\mathcal{L}(X)$ and $\grain(X)$ as computed in \Cref{lem:anchor-lines}.

\subsection{Construction of a diagram}
For a direction $v \in \dcal$, a $v$-segment $s \in X$, and a $(b, \dcal)$-diagram $\Omega$, we say that $s$ is \emph{accommodated} by $\Omega$ if $s$ is contained in the interior of a long cell from $C_v$.

\begin{lemma}\label{lem:diagram:construct}
Let $S \subseteq X$ be an independent set of segments.
Then there exists a~$(b,\dcal)$-diagram $\Omega$ that satisfies the following properties:
\begin{enumerate}
    \item Each segment from $S$ is accommodated by $\Omega$. 
    \item For every direction $v \in \dcal$, each cell in $C_v$ contains only $v$-segments from $S$.
    Moreover, each such cell either contains a non-empty set of colinear $v$-segments from $S$ (and then the cell is long), or it contains no segments from $S$.
    \item All cells have their sides on lines from the set $\mathcal{L}(B) \cup \bigcup_{s \in X} \mathcal{L}(s) \subseteq \mathcal{L}(X)$ and their vertices in the set~$\grain^1(X)$.
\end{enumerate}
\end{lemma}
We call any $(b,\dcal)$-diagram satisfying the above properties an
\emph{($\mathcal{L}(X), \grain^1(X))$-anchored diagram
accommodating~$S$}.
\begin{proof}
We construct the diagram $\Omega$ in three steps.
\begin{enumerate}
\item For each segment $s \in S$, we construct a \emph{host segment} $h(s)$ that contains $s$ in its interior. This host segment serves as the backbone for the cell accommodating~$s$.
\item For each segment $s \in S$, we construct a trapezoid $c(s)$ containing the host segment~$h(s)$.
\item Finally, for each segment $s \in S$, we carve out from $c(s)$ a cell accommodating the segment~$s$.
\end{enumerate}

The construction of the host segments for the segments in~$S$ is fairly simple.
We process the segments of~$S$ in an arbitrary order, and for each segment $s \in S$ we construct its \emph{host segment}~$h(s)$ as follows:
we extend $s$ along the line $l(s)$ in both directions until it hits either a boundary segment of the box~$B$,
the interior of a host segment of a previously processed segment,
or an unprocessed segment of~$S$ not colinear with~$s$.
If $s$ is already contained in the host segment~$h$ of a previously processed collinear segment, we do not extend~$s$ but set $h(s)=h$.
Note that two segments~$s$ and~$s'$ may share the same host segment (i.e., $h(s)=h(s')$), which can only happen if $s$ and~$s'$ are collinear.
A sample collection of host segments constructed by this algorithm for an independent set $S$ is shown in~\cref{fig:host_segments}.
\begin{figure}[h!]
\centering
\includegraphics[width=6cm]{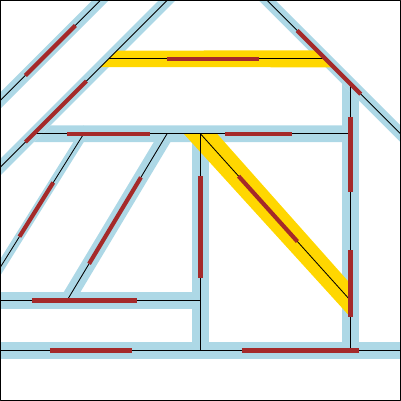}
\caption{Host segments (in black and brown) for the segments of the independent set $S$ (in brown).
The union of the trapezoids
$c(s)$ is marked with blue and yellow, and the two yellow trapezoids are drawn in detail.
Note that the lower one overlaps with one brown vertical segment.}
\label{fig:host_segments}
\end{figure}

\begin{claim}
\label{claim:host-segments-properties}
Let $\{h(s) \mid s \in S\}$ be the collection of host segments produced by the algorithm above. Then the following properties hold:
\begin{enumerate}
\item
\label{item:host-segments-segment}
For every $s\in S$, the host segment $h(s)$ contains $s$ in its interior.
\item
\label{item:host-segments-endpoints}
For every $s\in S$, each endpoint of $h(s)$ lies either in the interior of a boundary segment or in the interior of a host segment $h(s')$ for some segment $s'\in S$ whose direction differs from that of~$s$.
\item
\label{item:host-segments-box-partition}
The boundary segments together with the host segments $\{h(s) \mid s \in S\}$ are pairwise internally disjoint and partition the box~$B$ into (convex) $\dcal$-polygons.
Moreover, every side of each such polygon is contained in a line from the set~$\mathcal{L}(B) \cup \{l(s): s \in S\}$, and hence every vertex belongs to the set~$\grain^0(X)$ (cf. \cref{def:grain:grain-0}).
\end{enumerate}
\end{claim}
\begin{innerproof}
Let $s \in S$.
To prove~\Cref{item:host-segments-segment}, recall that $s$ lies in the interior of the box~$B$.
If $s$ is contained in a previously constructed host, the claim holds trivially. Otherwise, when the algorithm processes~$s$, no previously constructed host segment contains an endpoint of~$s$ in its interior: a non-collinear host stops as soon as it hits the unprocessed segment~$s$ (possibly at an endpoint of~$s$), and a collinear host that meets~$s$ contains~$s$, since it is extended through unprocessed collinear segments.
Consequently, $s$ is extended in both directions along $l(s)$ and
thus is contained in the interior of $h(s)$.

\Cref{item:host-segments-endpoints} follows directly from the construction of the host segment~$h(s)$.
Note that, by the perturbation of the box~$B$, no endpoint of~$h(s)$ coincides with a corner of~$B$.

We claim that the host segments, together with the sides of~$B$, partition the box into (convex) $\dcal$-polygons.
Suppose, for a contradiction, that two host segments sharing an endpoint form a reflex angle (i.e., an angle greater than~$\pi$), and that no other host segment emanates from this endpoint into the interior of the angle. Then the host segment processed later would have been extended beyond the common endpoint, contradicting the assumption.
Hence, the partition consists of convex polygons. Since every host segment is contained in a line from $\{l(s)\mid s\in S\}$, each polygon is a $\dcal$-polygon.
Finally, every vertex of the partition is an intersection point of two lines in $\mathcal{L}(B)\cup \{l(s)\mid s\in S\}$ and therefore belongs to~$\grain^0(X)$.
This completes the proof of \Cref{item:host-segments-box-partition}.
\end{innerproof}

We now describe the second step of the construction.
For each segment $s\in S$, we construct a trapezoid $c(s)$ from which, in the final step, we carve out a cell accommodating~$s$.
Recall that, for every $s \in S$, the set $\mathcal{L}(X)$ contains the collection of lines $\mathcal{L}(s)$ satisfying Conditions~\ref{item:grain:L-s-contains-l-s}--\ref{item:grain:L-s-distance-condition} of \Cref{def:grain:L-s}.

Fix $s \in S$.
Let $\beta_s$ be the maximum distance between $l(s)$ and a line of
$\mathcal L(s)$.
Let $S_s$ be the strip bounded by the two lines parallel to $l(s)$ at
distance $2\beta_s$ from $l(s)$, one on each side of $l(s)$.
By \Cref{def:grain:L-s}\eqref{item:grain:L-s-distance-condition}, we have $\beta_s < \tau$, and every point of $\grain^0(X)$ lies either on~$l(s)$ or outside~$S_s$.

Let $p_s$ and $p'_s$ be the endpoints of the host segment $h(s)$.
By \Cref{claim:host-segments-properties}\eqref{item:host-segments-endpoints},
there are unique host/boundary segments $b(s)$ and $b'(s)$ whose interiors
contain $p_s$ and $p'_s$, respectively.
Since neither $b(s)$ nor $b'(s)$ is parallel to $h(s)$,
\Cref{claim:host-segments-properties}\eqref{item:host-segments-box-partition}
implies that their endpoints belong to $\grain^0(X)\setminus l(s)$.
Hence each of them has one endpoint on either side of $S_s$.
See \Cref{fig:trapezoid-hostsegments} for an illustration.

Let $l\in\mathcal L(s)\setminus\{l(s)\}$.
The line $l$ intersects both $b(s)$ and $b'(s)$;
let $q$ and $q'$ denote the intersection points.
Since $l$ is at distance at most $\beta_s<\tau$ (cf. \Cref{def:parameters}) from $l(s)$, the length of $p_sq$ is at most $\rho$.
Likewise, the length of $p'_sq'$ is at most $\rho$.
As $h(s)$ has length at least $4\rho$ (it contains $s$ of length at least $4\rho$), the triangle inequality yields that the length of~$qq'$ is at least $2\rho$.

By \Cref{def:grain:L-s}\eqref{item:grain:L-s-cardinality}, for each $s \in S$, the set $\mathcal{L}(s)$ contains at least $4n^2$ lines on each side of the host segment~$h(s)$.
Consequently, each pair of lines of $\mathcal L(s)$ lying on opposite sides of
$l(s)$ determines a trapezoid whose legs are contained in
$b(s)$ and $b'(s)$.
For each $s \in S$, choose one such trapezoid $c(s)$ so that the following properties hold:
\begin{itemize}
\item[(1)] If $h(s_1)=h(s_2)$ for some $s_1,s_2\in S$, then $c(s_1)=c(s_2)$; that is, segments sharing the same host segment also share the same trapezoid.
\item[(2)]  The lines containing the bases of the trapezoids in $\{c(s)\mid s\in S\}$ are pairwise distinct, no three of them meet at a common point, and no two of them intersect in~$\partial B$.
\end{itemize}
We claim that such a choice is always possible.

We choose the trapezoids greedily.
Suppose that trapezoids have already been chosen for $k<n$ segments.
Their bases lie on at most $2k$ lines, which determine at most $\binom{2k}{2}\le 2k^2$ intersection points and meet~$\partial B$ in at most $4k$ points.

Consider the next segment~$s$.
If the host segment of $s$ has already been processed, set $c(s)=c(s')$ for a previously processed segment $s'$ with $h(s')=h(s)$.
Otherwise, $\mathcal L(s)$ contains $4n^2$ candidate lines on each side of $l(s)$, and any point lies on at most one of them.
Among them, at most $2k$ are forbidden because they have already been selected, at most $2k^2$ because they pass through a previously determined intersection point, and at most $4k$ because they pass through a point of~$\partial B$ on a previously selected line.
Since $k\le n-1$, we have $2k^2+6k\le 2(n-1)^2+6(n-1)<4n^2$, so there are two lines, one on each side of~$l(s)$, that can be chosen to support the bases of~$c(s)$ while preserving Property~(2).
\begin{figure}[h]
\centering
\includegraphics[width=14cm]{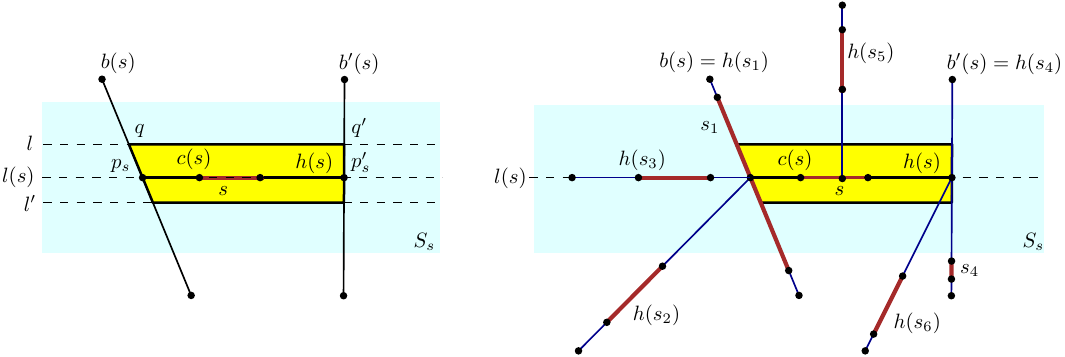}
\caption{
The strip $S_s$ is shown in light blue.
Points of $\grain^0(X)$ are marked by dots; each lies either on $l(s)$ or outside $S_s$.
Left: two lines $l,l'\in\mathcal{L}(s)$ together with the segments $b(s)$ and $b'(s)$ determine the trapezoid $c(s)$.
Right: the host segments intersecting $c(s)$ (shown in dark blue) for several segments in $S$ (shown in brown).
Here, $h(s_1)=b(s)$ and $h(s_4)=b'(s)$, $h(s_3)$ is collinear with $h(s)$, $h(s_2)$ and $h(s_6)$ share an endpoint with $h(s)$, and an endpoint of $h(s_5)$ lies in the interior of $h(s)$.
}
\label{fig:trapezoid-hostsegments}
\end{figure}

The following observation describes the host/boundary segments that
intersect trapezoid $c(s)$.
See \Cref{fig:trapezoid-hostsegments} (right).
\begin{observation}
\label{obs:host-segment-trapezoid}
Let $s \in S$ and let $h$ be a boundary segment or a host segment in the set $\{h(s)\mid s\in S\}$, distinct from $h(s)$, such that $h \cap c(s)\neq\emptyset$.
Then:
\begin{enumerate}
\item \label{item:host-segment-trapezoid}  Either $h \in \{b(s),b'(s)\}$ or $h$ is a host segment with an endpoint on the segment~$h(s)$.
\item \label{item:host-segment-trapezoid-grain-0}
Let $x$ be the intersection point of $h$ and $h(s)$ and let $y$ be a point of $h$ belonging to $\grain^0(X) \setminus h(s)$.
Then the portion of the segment~$xy$ contained in the trapezoid~$c(s)$ is shorter than the portion lying outside~$c(s)$.
\end{enumerate}
\end{observation}
\begin{innerproof}
Suppose that $h \notin \{b(s),b'(s)\}$.
Since $b(s)$ and~$b'(s)$ are adjacent to~$h(s)$ and the interiors of the segments in $\{h,b(s),b'(s),h(s)\}$ are pairwise disjoint, the segment~$h$ can intersect~$c(s)$ only if one of its endpoints lies in~$c(s)$.
Since every endpoint of~$h$ belongs to~$\grain^0(X)$ and $c(s)$ is contained in the strip~$S_s$, the endpoint of~$h$ lying in~$c(s)$ must lie on the host segment~$h(s)$.
This completes the proof of~\cref{item:host-segment-trapezoid}.

For~\cref{item:host-segment-trapezoid-grain-0}, the claim is trivial if $h$ is collinear with $h(s)$, since in that case the portion of~$h$ contained in~$c(s)$ degenerates to a single point.
Otherwise, the statement follows from the fact that the point~$y$ lies outside the strip~$S_s$ and that the base of~$c(s)$ is at most as far from the host line as from the strip boundary.
\end{innerproof}

The following claim summarizes the second step of the construction.
\begin{claim}
\label{claim:trapezoids-properties}
Let $\{c(s) : s \in S\}$ be the collection of the trapezoids constructed above.
Then the following properties hold.
\begin{enumerate}
\item \label{item:trapezoid-properties}
For every $s \in S$, the bases of $c(s)$ are contained in lines from $\mathcal{L}(s)$ and have length at least $2\rho$.
Moreover, the family $\{c(s) : s \in S\}$ satisfies Properties (1) and (2).
\item \label{item:two-trapezoids-intersection} For every $s,s' \in S$ with $h(s)\neq h(s')$, the trapezoids $c(s)$ and $c(s')$ intersect if and only if the host segments $h(s)$ and $h(s')$ touch.
Furthermore, $c(s)$ may intersect the segment $s'$ only when $h(s') \in \{b(s),b'(s)\}$.
\end{enumerate}
\end{claim}
\begin{innerproof}
\Cref{item:trapezoid-properties} was already proved in the course of defining the trapezoids in the set ~$\{c(s) \mid s \in S\}$.

We prove the first part of
\cref{item:two-trapezoids-intersection}.
The implication $
h(s)\cap h(s')\neq\emptyset
\Longrightarrow
c(s)\cap c(s')\neq\emptyset
$
is immediate.
Suppose therefore that
$c(s)\cap c(s')\neq\emptyset$.

Since $h(s)$ and $h(s')$ are internally disjoint,
the intersection $c(s)\cap c(s')$ cannot be a parallelogram bounded by the bases of~$c(s)$ and~$c(s')$.
Consequently, at least one leg of one of the two trapezoids must intersect the other trapezoid.
Without loss of generality, assume that a leg of~$c(s')$ contained in the host/boundary segment $b(s')$ intersects~$c(s)$.
In particular, we have $b(s') \cap c(s) \neq \emptyset$.

Since $b(s') \cap c(s) \neq \emptyset$, \Cref{obs:host-segment-trapezoid}\eqref{item:host-segment-trapezoid} implies that either $b(s') \in \{b(s),b'(s),h(s)\}$ or one of the endpoints of~$b(s')$ lies on the segment~$h(s)$.

If $b(s')=h(s)$, then
the leg of $c(s')$ is contained in $h(s)$, and $h(s')\cap h(s)\neq\emptyset$, as required.

Suppose next that $b(s')=b(s)$ (see \Cref{fig:trapezoid-trapezoids}, right, the lower gray trapezoid). Let $p_s$ and $p_{s'}$ be the common points of the pairs of segments $(h(s),b(s))$ and $(h(s'),b(s'))$, respectively.
Since $p_s,p_{s'}\in\grain^0(X)$, it suffices to show that $p_s=p_{s'}$. Suppose, to the contrary, that $p_s\neq p_{s'}$. Then $p_{s'}$ lies outside the strip $S_s$.
By \Cref{obs:host-segment-trapezoid}\eqref{item:host-segment-trapezoid-grain-0}, the portion of the segment $p_sp_{s'}$ contained in $c(s)$ is shorter than the portion outside $c(s)$.
By symmetry, the analogous statement holds for $c(s')$. Consequently, the legs of $c(s)$ and $c(s')$ contained in the common segment $b(s)=b(s')$ are disjoint, contradicting the assumption that a leg of $c(s')$ intersects the trapezoid $c(s)$.

The case $b(s')=b'(s)$ is analogous.

Finally, suppose that one endpoint of $b(s')$ lies on the host segment $h(s)$ (see \Cref{fig:trapezoid-trapezoids}, right, the upper gray trapezoid).
As in the previous case, the portions of $b(s')$ contained in $c(s)$ and $c(s')$ are disjoint.
Hence, the leg of $c(s')$ contained in $b(s')$ does not intersect $c(s)$, contradicting our assumption.

This completes the proof of the first part of \Cref{item:two-trapezoids-intersection}.

Since $s'$ intersects $c(s)$ and the endpoints of $s'$ belong to $\grain^0(X)$, we must have $h(s') \in \{b(s),b'(s)\}$.
See \Cref{fig:trapezoid-trapezoids} on the left.
\end{innerproof}

\begin{figure}[h]
\centering
\includegraphics[width=14cm]{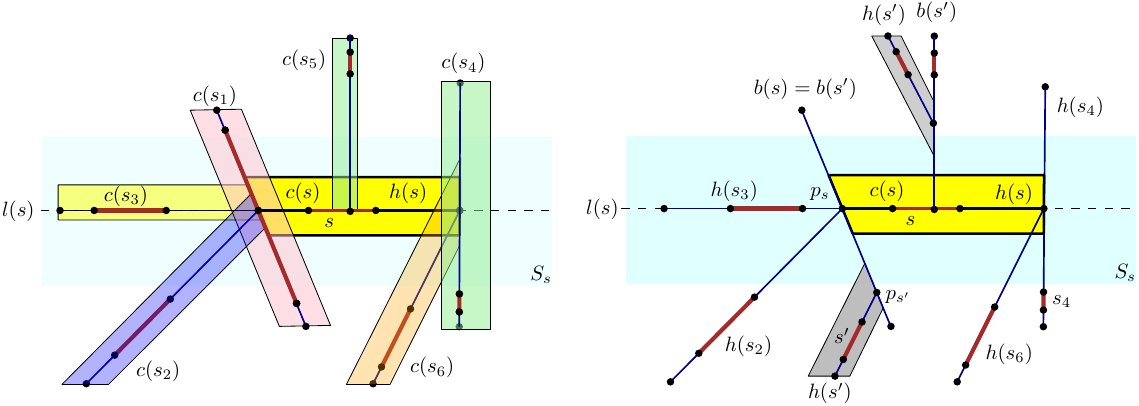}
\caption{
Left: the trapezoids intersecting $c(s)$, corresponding to host segments that touch $h(s)$.
Right: sample trapezoids whose host segments are disjoint from $h(s)$ but whose legs are contained in host segments that touch $h(s)$.
}
\label{fig:trapezoid-trapezoids}
\end{figure}

In the third step of the construction, we transform each trapezoid $c(s)$, for $s \in S$, into a cell accommodating~$s$.
We then use the resulting cells $\{c(s)\mid s\in S\}$ to construct the desired diagram~$\Omega$.

Recall that the perturbation of the box~$B$ performed in the previous subsection guarantees that no two host segments in the set $\{h(s)\mid s\in S\}$ intersect on the boundary of~$B$.
Consequently, by
\cref{claim:trapezoids-properties}\eqref{item:two-trapezoids-intersection},
no two trapezoids in the family $\{c(s)\mid s\in S\}$ intersect on the boundary
of~$B$.

Let $p$ be a point in the interior of~$B$ where at least two host segments meet.
Let $s_0,s_1,\ldots,s_k$ be a maximal sequence of pairwise non-parallel segments
of~$S$ such that
\begin{itemize}
\item $p$ lies in the interior of $h(s_0)$, whereas each of
$h(s_1),\ldots,h(s_k)$ has an endpoint at~$p$;
\item the host segments $h(s_1),\ldots,h(s_k)$ lie on the same side of
$h(s_0)$ and appear around~$p$ in clockwise order $h(s_0),h(s_1),\ldots,h(s_k),h(s_0)$.
\end{itemize}

By \cref{claim:trapezoids-properties}\eqref{item:two-trapezoids-intersection},
the segment $s_i$ is disjoint from the trapezoids $c(s_0),\ldots,c(s_{i-1})$ for every $i\in[k]$.
We then redefine
$c(s_0),c(s_1),\ldots,c(s_k)$ as follows
(see \Cref{fig:cells-from-trapezoids}):
\begin{itemize}
\item $c(s_0)$ remains unchanged;
\item for each $i\in[k]$, let $c(s_i)$ be the closure of the connected component of
\[
c(s_i)\setminus
(c(s_0)\cup\cdots\cup c(s_{i-1}))
\]
that contains the segment~$s_i$.
\end{itemize}
\begin{figure}[h!]
\centering
\includegraphics[width=13cm]{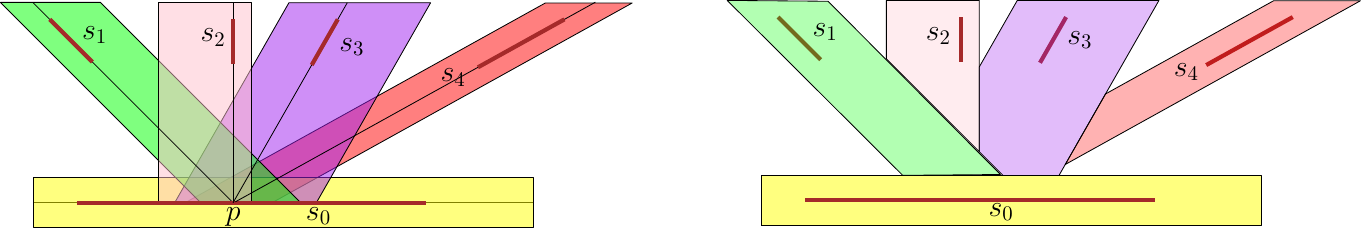}
\caption{Cutting the trapezoid $c(s_i)$ by the previously constructed cells
$c(s_0),\ldots,c(s_{i-1})$: the cell $c(s_i)$ can be constructed by successively cutting off the part of the trapezoid $c(s_i)$ not containing $s_i$ below the maximal bases of $c(s_0), \ldots, c(s_{i-1})$.
In particular, all non-base sides of $c(s_i)$ are contained in maximal bases of the cells $c(s_0),\ldots,c(s_{i-1})$.}
\label{fig:cells-from-trapezoids}
\end{figure}

We perform the same operation for the host segments incident to~$p$ on the
opposite side of $h(s_0)$.
We repeat this procedure for every point in the interior of~$B$ at which at
least two host segments meet, transforming every trapezoid $c(s)$ into a polygon~$c(s)$.
Each trapezoid is modified at most once along each leg, and thus at most twice in total.
The resulting polygon $c(s)$ is called the \emph{cell} of~$s$, and its sides parallel to~$s$ are called the \emph{bases} of~$c(s)$.
By
\cref{claim:trapezoids-properties}\eqref{item:two-trapezoids-intersection}, the cells in the set $\{c(s) \mid s \in S\}$ are internally pairwise disjoint.

\begin{claim}
\label{claim:diagram-non-empty-cells}
For each $s\in S$, the cell $c(s)$ is convex, and each non-base side of $c(s)$ is contained in a base of some cell $c(s')$, where $s'$ is non-parallel to~$s$, or in $\partial B$.
\end{claim}
\begin{innerproof}
Fix a point $p$ at which the host segments
$h(s_0),h(s_1),\ldots,h(s_k)$ are processed.
Assume, without loss of generality, that $h(s_0)$ is horizontal.
For simplicity, assume that $p$ is the first processed point.
We modify the trapezoids $c(s_1),\ldots,c(s_k)$ in this order.
We prove, by induction on $i$, that every non-base side created while
constructing $c(s_i)$ is contained in the maximal base of some previously
constructed cell.
Since every modification cuts a convex polygon by a line, this immediately
implies that all resulting cells remain convex.
See \Cref{fig:cells-from-trapezoids} for an illustration.

For $i=1$, the cell $c(s_1)$ is obtained by removing the part of its trapezoid lying below the maximal base of $c(s_0)$.
Since this base intersects both bases of the trapezoid $c(s_1)$, the newly
created side joins the two bases of $c(s_1)$ and is contained in the maximal
base of $c(s_0)$.

Assume now that $i>1$ and that the claim holds for
$c(s_1),\ldots,c(s_{i-1})$.
The construction of $c(s_i)$ begins by cutting off the portion of the trapezoid $c(s_i)$ lying below the maximal base of $c(s_0)$, creating a side joining two bases of $c(s_i)$ and contained in the maximal base of $c(s_0)$.

Next, for each $j=1,\ldots,i-1$, if $c(s_j)$ intersects $c(s_i)$, we remove from $c(s_i)$ the portion lying below the maximal base of $c(s_j)$.
By the induction hypothesis, the lower side of $c(s_j)$ adjacent to its maximal base is contained in the maximal base of some cell $c(s_{j'})$ with $j'<j$.
Hence the maximal base of $c(s_j)$ intersects two sides of $c(s_i)$ and cuts
across the entire cell $c(s_i)$.
Therefore, the newly created side of $c(s_i)$ is contained in the maximal base
of $c(s_j)$.

Thus every newly created non-base side is contained in the maximal base of a
previously constructed cell, completing the induction.
Since each modification is obtained by cutting a convex polygon with a line,
every resulting cell is convex.
\end{innerproof}

\begin{claim}
\label{claim:diagram-non-empty-cells-are-long}
For each $s\in S$, each base of $c(s)$ has length at least $2\rho$.
\end{claim}
\begin{innerproof}
Suppose, for contradiction, that one of the bases of $c(s)$ has length smaller
than $2\rho$.
Then the trapezoid spanned between this base and the maximal segment of $c(s)$
containing $s$ (whose length is at least $4\rho=1$) has a leg longer than
$\rho$.
Hence the distance between $s$ and this base is at least $\tau$
(cf.~\cref{def:parameters}); indeed, by \Cref{lem:D-polygon-lemma-angle-triangle}\eqref{item:D-polygon-lemma-angle} applied to the part of~$c(s)$ between this base and the maximal segment containing~$s$ (a $\dcal$-polygon whose two $v$-sides are these segments), this leg forms an angle in $[\alpha,\pi-\alpha]$ with the maximal segment containing~$s$, so the distance is larger than $\rho\sin\alpha=\tau$, contradicting the fact that the supporting line of the base belongs to $\mathcal{L}(s)$.
\end{innerproof}

Since the cells in $\{c(s)\mid s\in S\}$ are pairwise internally disjoint, their bases are pairwise internally disjoint as well.
Moreover, every non-base side of such a cell is contained in a base of another cell in $\{c(s)\mid s\in S\}$ or in $\partial B$.
Consequently, every endpoint of a base lies either on the base of another cell in~$\{c(s)\mid s\in S\}$ or on~$\partial B$;
in the latter case, it lies in the interior of a side of~$B$, since no line in $\mathcal{L}(s)$, $s \in S$, passes through a corner of~$B$ (see Condition~\eqref{eq:grain:box-properties}).
Hence, the bases of the cells in~$\{c(s)\mid s\in S\}$, together with~$\partial B$, subdivide~$B$ into polygons, and every cell in~$\{c(s)\mid s\in S\}$ is one of these polygons: its boundary is covered by bases and~$\partial B$.
The resulting subdivision of~$B$ is the desired diagram~$\Omega$.
We call the cells in $\{c(s)\mid s\in S\}$ the \emph{non-empty cells} of $\Omega$ and the remaining cells are called \emph{empty cells} of~$\Omega$.

\begin{claim}
\label{claim:diagram-empty-cells}
Let $c$ be an empty cell of the diagram~$\Omega$.
Then $c$ is convex, and each side of~$c$ is contained in a base of some cell
$c(s)$, where $s \in S$, or in $\partial B$.
\end{claim}
\begin{innerproof}
By \Cref{claim:host-segments-properties}\eqref{item:host-segments-box-partition},
the host segments in $\{h(s)\mid s\in S\}$ partition the box~$B$ into convex polygons.
Let~$P$ be the polygon of this partition containing~$c$.

By the definition of the cells of~$\Omega$, every side of $c$ is contained in a base of some cell $c(s)$, where $s\in S$, or in~$\partial B$.
Note that $c$ can be obtained from $P$ by successively cutting off the portions lying on the side of these bases occupied by the corresponding cells $c(s)$.
Since each such operation preserves convexity, $c$ is convex.
\end{innerproof}
\begin{figure}[h!]
\centering
\includegraphics[width=6cm]{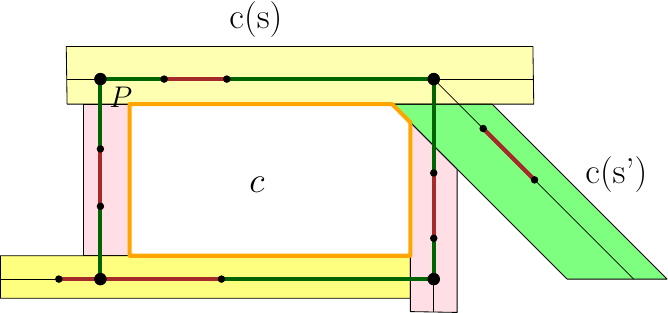}
\caption{The empty cell $c$ (orange boundary) is obtained from the convex polygon $P$ (green boundary), whose sides lie on host segments or on the boundary of~$B$, by successively cutting off portions along the bases of the adjacent non-empty cells. Hence, $c$ remains convex.}
\label{fig:empty-cell-sides}
\end{figure}

For each $v_i \in \dcal$, we initialize the set
\[
C_{v_i} = \{c(s) \mid \text{$s$ is a $v_i$-segment in $S$}\}.
\]
We distribute the empty cells $c$ as follows:
\begin{itemize}
\item If for some direction $v_i \in \dcal$, two sides of $c$ are parallel to $v_i$ and have length at least $\rho$, we add $c$ to the set $C_{v_i}$---we break ties arbitrarily.
\item Otherwise, $c$ is added to the set~$L$ or~$S$, depending on whether $c$ has a side of length at least ~$2\rho$, or not.
\end{itemize}
Thus, $C_{v_1},\ldots,C_{v_d},S,L$ form a partition of the set of all cells of the diagram.
Recall that within the set $C=C_{v_1}\cup\cdots\cup C_{v_d}$ we distinguish the long cells, i.e., cells whose two bases have length at least $2\rho$ (cf.~Property~\ref{item:diag-v-cells}).
\Cref{claim:diagram-non-empty-cells-are-long} shows that every non-empty cell is long.
\Cref{claim:diagram-non-empty-cells} and  \Cref{claim:diagram-empty-cells} show that every non-base side of a cell in $C$ is contained in the base of a long cell from $C$ of different direction or in $\partial B$.
\Cref{claim:diagram-empty-cells} shows that all sides of the cells from $S \cup L$ are contained in the bases of long cells in $C$ or in $\partial B$.
Summing up, the diagram $\Omega$ satisfies Properties~\ref{item:diag-cells-types}--\ref{item:adjacencies-S-L} of the diagram.

It remains to verify Property~\ref{item:no-four-cells-touch}.
Every side of a cell of~$\Omega$ is contained in~$\partial B$ or in a base of a non-empty cell, and these bases are pairwise internally disjoint and not contained in~$\partial B$.
Let $p$ be a point contained in at least two cells.
Near~$p$, these cells are angular sectors with apex~$p$, and any two consecutive sectors are separated by a ray from~$p$ contained in a base of a non-empty cell.
At most one base contains~$p$ in its interior, and it contributes two such rays; every other base containing~$p$ ends at~$p$ and contributes one ray.
If $p\in\mathrm{int}(B)$ and four cells contain~$p$, there are at least four rays, so at least three bases, lying on three distinct lines, pass through~$p$, contradicting Property~(2).
If $p\in\partial B$ and three cells contain~$p$, there are at least two rays, and every base containing~$p$ ends at~$p$, since its line leaves~$B$ at~$p$; so at least two bases, lying on two distinct lines, pass through~$p$, again contradicting Property~(2).

Finally, each side of a cell lies on a line from $\bigcup_{s \in S} \mathcal{L}(s) \cup \mathcal{L}(B) \subseteq \mathcal{L}(X)$.
Therefore, every vertex of every cell belongs to~$\grain^1(X)$
(cf.~\cref{def:grain:L-X-grain-X}).
This completes the proof of the lemma.
\end{proof}

\section{Regions}
\label{sec:regions}

Given a weight function $w \colon X \to \rr^+$,
we naturally extend it to the corresponding diagram,
by assigning to each cell the sum of the weights of the segments of the accommodated independent set~$S$ contained in it.

A {\em region} in a $(b,\mathcal{D})$-diagram $\Omega$ is a union of a subfamily of cells in $\Omega$ that is connected.
The \emph{weight} $w(R)$ of a region $R$ is then naturally defined as the sum of the weights of the cells contained in $R$.
A region is {\em simple} when it is homeomorphic to a topological disc.
The {\em outer layer} of a region~$R$, denoted by~$\nabla R$, is the union of the cells of~$R$ that intersect the boundary of the unbounded connected component of $\rr^2 \sm R$, that is, the cells of~$R$ that intersect~$\partial R$
(recall that $\partial R$ is the outer boundary of $R$, defined as the boundary of the unbounded connected component of $\rr^2 \sm R$).
Similarly, for a family $\mathcal{R}$ of pairwise disjoint regions, we define the \emph{outer layer} of
$\mathcal{R}$ as the union of $\nabla R$ over all $R \in \mathcal{R}$.
The {\em depth} of a region is the number of times one needs to peel off the outer layer to obtain an empty region.
For a direction $v \in \dcal$, a region is called \emph{$v$-homogeneous} if all cells in this region belong to $C_v$.
A region is \emph{homogeneous} if it is $v$-homogeneous for some direction $v \in \dcal$, or it consists of a single cell from~$S \cup L$.
The {\em complexity} of a region is the number of maximal homogeneous regions it contains.
A region is \emph{horizontal} if all its cells belong to $C_{(1,0)}$
(the bases of all its cells are horizontal).

Let $R$ be a region in a $(b,\mathcal{D})$-diagram~$\Omega$.
A {\em hole} in $R$ is the closure of any bounded connected component of~$\mathbb{R}^2 \setminus R$.
In particular, every hole of $R$ is itself a region in~$\Omega$.
Since no four cells of the diagram $\Omega$ meet in a single point and no point of~$\partial B$ belongs to more than two cells (Property~\ref{item:no-four-cells-touch}),
all holes in $R$ are pairwise disjoint.
Recall that the boundary of $R$ consists of the points of $R$ that are not in its interior (as $R$~is closed) and $\partial R$ denotes only the outer boundary of~$R$ (see \Cref{sec:prelim:geometry}).
Since the holes of $R$ are pairwise disjoint, the boundary of the region~$R$ consists of the following connected components:
\begin{itemize}
  \item the \emph{outer boundary} of~$R$, comprising the points adjacent to the unbounded component of~$\mathbb{R}^2 \setminus R$,
  \item the \emph{inner boundaries} of $R$, each coinciding with the outer boundary of a hole in the region~$R$.
\end{itemize}
The outer and inner boundaries of~$R$ are closed polylines composed of~$\mathcal{D}$-segments.

\begin{figure}[h!]
\centering
\includegraphics[width=8cm,height=6cm]{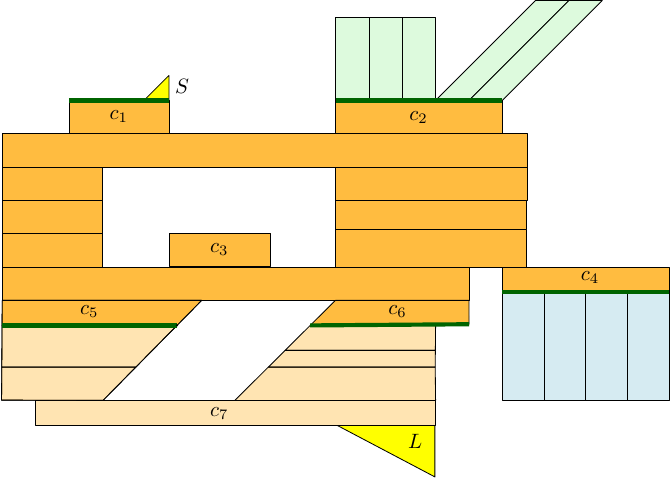}
\caption{
The cells shown in orange form a maximal horizontal region $R$, while the dark orange cells form a subregion $R'$ of~$R$.
The cells $c_1$, $c_2$, $c_4$, $c_5$, and $c_6$ are external in $R'$, with their external bases highlighted in green, whereas $c_1$, $c_2$, $c_4$, and $c_7$ are external in~$R$.
The cell $c_3$ is not external in either $R$ or $R'$, since none of its bases is contained in the corresponding outer boundary.
Since $R$ is maximal, every cell incident to an external base of $R$ is adjacent either to a cell in $S$ (as $c_1$), to a cell in $L$ (as $c_7$), or to a comb (as $c_2$ and $c_4$), or its external base lies on~$\partial B$.
}
\label{fig:external-cells}
\end{figure}

Let~$R$ be a $v$-homogeneous region for some $v\in\mathcal{D}$.
A base $s$ of a cell $c$ in $R$ is called \emph{external} if it is contained in the outer boundary of~$R$.
Furthermore, $s$ is called \emph{min-external} (respectively, \emph{max-external}) if it is a $v$-minimal (respectively, $v$-maximal) base of $c$.
A cell $c$ in $R$ is called \emph{external} if one of its bases is external.
It is called \emph{min-external} (respectively, \emph{max-external}) in $R$ if it has a min-external (respectively, max-external) base.
For example, if $R$ is a horizontal region, then the maximal (respectively, minimal) base of every max-external (respectively, min-external) cell is not touched by any other cell of~$R$.
If $R$ is simple, the converse holds as well; if $R$ has holes, a base not touched by any other cell of~$R$ may lie on the boundary of a hole, and then it is not external.
Every external cell of $R$ is either min-external or max-external in $R$, and it is both if and only if $R$ consists of a single cell.
Moreover, every $v$-homogeneous region contains at least one min-external and at least one max-external cell.
See~\Cref{fig:external-cells} for an illustration.

\subsection{Properties of regions}
\begin{lemma}\label{lem:complexity-full-d-dir}
There exists a function $f_{\ref{lem:complexity-full-d-dir}}(b) \in \Oh(b^2)$ such that the complexity of a $(b, \mathcal{D})$-diagram~$\Omega$ is at most $f_{\ref{lem:complexity-full-d-dir}}(b)$.
\end{lemma}
\begin{proof}
Since the cells in $S \cup L$ are pairwise disjoint and since~$|S|, |L| \leq \ell$, there are at most~$2\ell$ homogeneous regions that consist solely of a single small or large cell.

We divide the set of all maximal homogeneous regions
composed of cells of~$C$ into those that contain a cell whose base is contained in the boundary of~$B$ (type~1),
and those that do not contain such a cell (type~2).
Next, we subdivide all type~2 regions into those that have a max-external cell whose max-external base shares a non-degenerate segment with a side of some cell from $S$ or $L$ (type~2.1),
and those that do not contain such a cell (type~2.2).
See \Cref{fig:external-cells} for an illustration.

Note that every region of type~1 is either horizontal or vertical.
Clearly, there are~ at most $4b/\rho$
homogeneous regions of type~1, since that is the maximum number of cells whose bases lie on the boundary of~$B$.

Let us now estimate the number of type~2 regions.
Fix $v\in\dcal$, and let $R$ be a $v$-homogeneous region of type~2.1, with a max-external base sharing a segment with a side of a cell $c\in S\cup L$.
This side is the $v$-minimal side of~$c$ and lies in the base of a single cell, so we can charge $R$ to~$c$, and distinct regions are charged to distinct cells of~$S\cup L$.
Hence there are at most $2\ell$ such regions for each~$v$, and at most $2d\ell$ type~2.1 regions in total.

Finally, let us estimate the number of type~2.2 regions.
For this fix an arbitrary direction $v \in \dcal$.
Let $R$ be a $v$-homogeneous region in $\Omega$ of type~2.2.
Note that, since $R$ is a maximal homogeneous region, any max-external cell~$c$ in $R$ forms a comb together with the cells adjacent to $c$ along the maximal $v_i$-side of $c$.
Indeed, the cells adjacent to the relative interior of the max-external base~$x$ of~$c$ are not $v$-cells, as $R$ is maximal; they are not in $S\cup L$, as $R$ is not of type~2.1; and $x\not\subseteq\partial B$, as $R$ is not of type~1.
We assign one of such combs to $R$.
Observe that the combs assigned to distinct
$v$-homogeneous regions are disjoint.
Since the area of a comb is at least $\gamma$ by \Cref{lem:area-of-a-comb-d-dir}, we have at most $b^2/\gamma$ $v$-homogeneous regions of type~2.2.

Altogether, there are at most $2d\ell + db^2/\gamma$ type~2 homogeneous regions, and at most $2\ell$ homogeneous regions consisting of a single cell of~$S \cup L$.
Since $\dcal$ is fixed and $\ell \in \Oh(b^2)$, it follows that the number of type~2 homogeneous regions is $\Oh(b^2)$.

Finally, since the number of type~1 homogeneous regions is $\Oh(b)$, it follows that the total complexity of the diagram~$\Omega$ is $\Oh(b^2)$.
\end{proof}

\begin{lemma}\label{lem:holes-count}
Let $R$ be a homogeneous region in a $(b,\mathcal{D})$-diagram.
Then the number of holes in $R$ is $\Oh(b^2)$.
\end{lemma}
\begin{proof}
Observe that every hole in $R$ contains some maximal homogeneous region in~$\Omega$.
By \Cref{lem:complexity-full-d-dir},
there are at most $\Oh(b^2)$ maximal homogeneous regions in $\Omega$.
Consequently, the number of holes of $R$ is of the same order.
\end{proof}

\begin{figure}[h!]
\centering
\includegraphics[width=9cm]{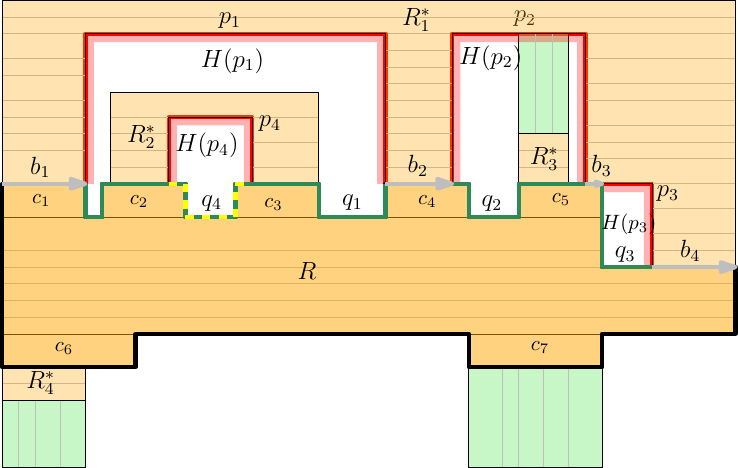}
\caption{
Region $R$ consists of the dark orange cells, while $R'$ consists of all orange cells.
The set $\mathcal{R}^*$ consists of the four regions $R^*_1$, $R^*_2$, $R^*_3$, and $R^*_4$. Since $R^*_1 \cap R$ consists of the four segments $b_1$, $b_2$, $b_3$, and $b_4$, we have $R^*_1 \in \mathcal{R}^*_m$. Similarly, $R^*_2 \in \mathcal{R}^*_m$, while $R^*_3,R^*_4 \in \mathcal{R}^*_s$.
The external cells $c_4$, $c_6$, and $c_7$ are of type~1, as they are adjacent to regions in $\mathcal{R}^*_s$, whereas the external cells $c_1$, $c_2$, $c_3$, and $c_5$ of $R$ are of type~2, as they are adjacent to regions in $\mathcal{R}^*_m$.
The set $p(R^*_1)$ consists of the three red polylines $p_1$, $p_2$, and $p_3$; the corresponding polylines $q_1$, $q_2$, and $q_3$ are shown in green.
The set $p(R^*_2)$ consists of the red polyline $p_4$, and the corresponding polyline $q_4$ is shown as a dashed yellow polyline. Each polyline $p_i$ is associated with a hole $H(p_i)$; the cells of $H(p_i)$ lying to the right of $p_i$ are shaded in red.
}
\label{fig:external-cell-count}
\end{figure}

\begin{lemma}\label{lem:external-cells-count}
Let $R$ be a simple $v$-homogeneous region in a $(b,\mathcal{D})$-diagram for some $v \in \dcal$.
Then $R$ has $\Oh(b^2)$ external cells.
\end{lemma}
\begin{proof}
Without loss of generality we assume that $R$ is horizontal.
Let $R'$ be a maximal horizontal region containing the region $R$.
If $R$ is not maximal, some external cells of $R$ can be adjacent to cells in $R' \setminus R$.
See \Cref{fig:external-cells}.

Applying the same arguments as in the proof of \Cref{lem:complexity-full-d-dir}, the number of horizontal cells whose maximal (respectively, minimal) base is not touched by any other horizontal cell is $\Oh(b^2)$; such a base may also lie on the boundary of a hole of~$R'$, but it is still contained in~$\partial B$, or adjacent to a cell of $S\cup L$, or to a comb, and the combs of distinct cells have disjoint interiors, as a cell lies beyond the maximal base of at most one horizontal cell.
In particular, the external base of an external cell of~$R$ that is not adjacent to cells in~$R'\setminus R$ is not touched by any other horizontal cell, by the maximality of~$R'$, so there are $\Oh(b^2)$ such cells.
It remains to show that the number of external cells of~$R$ adjacent to cells in~$R' \setminus R$ is also~$\Oh(b^2)$.

Let $\mathcal{R}^*$ denote the collection of all maximal regions contained in the closure of $R' \setminus R$.
Clearly, each region in $\mathcal{R}^*$ is adjacent to the boundary of~$R$.
Furthermore, every two distinct regions in~$\mathcal{R}^*$ are pairwise disjoint, and $\mathcal{R}^*$ and $R$ partition the region~$R'$.

Let $R^* \in \mathcal{R}^*$.
We claim that every maximal connected component of $R \cap R^*$ is a segment equal to the intersection of a base of a cell of $R$ and a base of a cell of $R^*$; where one of these bases is maximal and the other is minimal.

Let $c$ and $c^*$ be two touching cells from $R$ and $R^*$.
By \Cref{lem:diagram-adjacent-cells}, $c \cap c^* = s$, where
$s$ is the intersection of a base of $c$ and a base of $c^*$; moreover, one of these bases is maximal and the other minimal.
Clearly, $s$ is contained in some maximal connected component of $R \cap R^*$.
One can check that, regardless of how the corresponding bases of $c$ and $c^*$ intersect, the segment $s$ itself is a maximal connected component of $R \cap R^*$.
See~\Cref{fig:boundary-of-two-regions} for an illustration.
\begin{figure}[h!]
\centering
\includegraphics[width=12cm]{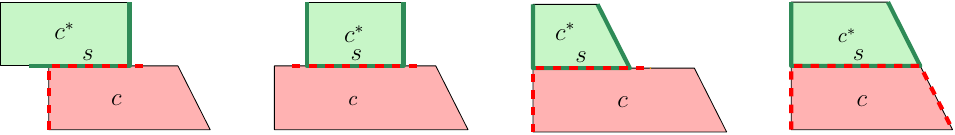}
\caption{
The intersection of two touching cells $c$ and $c^*$ from $C_v$ is a segment $s$, which is the intersection of a base of $c$ and a base of $c^*$.
The figure shows the four possible configurations of the two bases containing $s$: the bases overlap, one is contained in the interior of the other, they share one endpoint, or they share both endpoints (from left to right).
Assume that $c$ and $c^*$ belong to the regions $R$ and $R^*$, respectively.
The green and dashed red polylines indicate the portions of the boundaries of $R$ and $R^*$ containing $s$.
In each case, $s$ is a maximal connected component of $R\cap R^*$.
}
 \label{fig:boundary-of-two-regions}
\end{figure}

We partition the regions in $\mathcal{R}^*$ into two classes.
A region $R^*\in\mathcal{R}^*$ belongs to $\mathcal{R}^*_s$ if the set of maximal connected components of $R\cap R^*$ consists of a single segment; otherwise, it belongs to $\mathcal{R}^*_m$.

Our goal is to bound the number of external cells of $R$ whose external bases are adjacent to regions from $\mathcal{R}^*$.
We distinguish two types of such cells:
\begin{itemize}
\item \emph{type 1:} the external base of the cell is adjacent to a region from $\mathcal{R}^*_s$;
\item \emph{type 2:} the external base of the cell is adjacent to a region from $\mathcal{R}^*_m$.
\end{itemize}

A cell may belong to both types simultaneously.
We prove that the number of max-external cells of each type is $\Oh(b^2)$, which implies the desired bound and completes the proof of the lemma.

We first bound the number of type~1 max-external cells.
Let $c$ be a type~1 max-external cell.
Since the external base of $c$ is adjacent to a region $R^*\in\mathcal{R}^*_s$, we can choose a max-external cell~$c'$ in $R^*$.
Since $c$ is max-external in $R$, the maximal base of $c'$ is not touched by a cell of $R$.
It is not touched by another cell of~$R^*$ either, as $c'$ is max-external in~$R^*$, nor by a cell of another region of~$\mathcal{R}^*$, as these regions are pairwise disjoint, nor by a horizontal cell outside~$R'$, by the maximality of~$R'$.
Since the cells assigned to distinct type~1 max-external cells are pairwise distinct, the number of type~1 max-external cells in $R$ is upper bounded by the number of horizontal cells whose maximal base is not touched by any other horizontal cell, which is~$\Oh(b^2)$.
By symmetry, the same bound holds for the number of type~1 min-external cells.

We now show that the number of type~2 external cells is at most twice the number of holes of $R'$.
By \Cref{lem:holes-count}, this implies that the number of such cells is $\Oh(b^2)$.
See \Cref{fig:external-cell-count} for an illustration.

Consider a region $R^* \in \mathcal{R}^*_m$.
Then $R \cap R^*$ consists of at least two segments.
Since $R$ is simple, its interior is connected; as it is disjoint from~$R^*$, the region~$R$ lies in the closure of a single connected component of $\mathbb{R}^2 \setminus R^*$.
Hence all segments of $R \cap R^*$ lie on a single closed polyline~$\beta$, which is either the outer boundary of~$R^*$ or the boundary of a hole of~$R^*$.
Traverse~$\beta$ so that $R^*$ lies to its left, orienting each segment of $R \cap R^*$ according to the direction of the traversal, and let $b_1,\ldots,b_k$ be the segments of $R \cap R^*$ in the order of this traversal.
If $\beta$ is the outer boundary of~$R^*$, we choose~$b_1$ so that the part of~$\beta$ from the head of~$b_k$ to the tail of~$b_1$ lies on the outer boundary of $R \cup R^*$; otherwise, $b_1$ is arbitrary.
For each $i=1,\ldots,k-1$, let $p_i$ be the part of~$\beta$ connecting the head of $b_i$ to the tail of $b_{i+1}$.
Define \[ p(R^*)=\{p_1,\ldots,p_{k-1}\}. \]
Note that the polylines in $p(R^*)$ are pairwise disjoint.
Similarly, traverse the boundary of~$R$ clockwise and, for each $i=1,\ldots,k-1$, let $q_i$ be the part of the boundary of $R$  connecting the head of $b_i$ with the tail of $b_{i+1}$.
Then $p_i \cup q_i$ is a simple closed polyline, and the polygons $P(p_i \cup q_i)$ that it bounds are pairwise disjoint.

We claim that each polyline $p_i$ is adjacent to the boundary of a hole of $R'$ contained in the polygon $P(p_i \cup q_i)$.
We denote this hole by $H(p_i)$.

Indeed, when traversing $p_i$ from the head of~$b_i$ to the tail of~$b_{i+1}$ and then $q_i$ backwards, all cells lying to the left belong to $R \cup R^*$.
On the other hand, when traversing the polyline~$p_i$, the cells lying to its right belong neither to $R$ nor to $R^*$.
Moreover, by the maximality of $R^*$, they do not belong to any other region in $\mathcal{R}^*$.
Hence, these cells do not belong to $R'$.
Since they lie inside the polygon $P(p_i \cup q_i)$, they belong to a hole of $R'$, proving our claim.

Let \[ p(\mathcal{R}^*_m)=\bigcup_{R^*\in\mathcal{R}^*_m} p(R^*). \]
Observe that the polylines in $p(\mathcal{R}^*_m)$ are pairwise disjoint.

We claim that distinct polylines in $p(\mathcal{R}^*_m)$ are associated with distinct holes of~$R'$.
Let $p,p'\in p(\mathcal{R}^*_m)$ be distinct, and let $q,q'$ be the corresponding polylines on the boundary of~$R$.
There are two cases.
If $q$ and $q'$ are disjoint, then the polygons $P(p\cup q)$ and $P(p'\cup q')$ are disjoint, and therefore $H(p)\neq H(p')$. Otherwise, one of $q$ and $q'$ is contained in the other.
Without loss of generality, suppose that $q$ contains $q'$.
Then $P(p'\cup q')\subseteq P(p\cup q)$, and the holes $H(p')$ and $H(p)$ are contained in the internally disjoint polygons $P(p'\cup q')$ and $P(p\cup q)\setminus P(p'\cup q')$, respectively.
Hence, $H(p)\neq H(p')$.

To conclude, every type~2 external cell is adjacent to a polyline in $p(\mathcal{R}^*_m)$, and each polyline in $p(\mathcal{R}^*_m)$ is adjacent to at most two type~2 external cells.
Moreover, distinct polylines in $p(\mathcal{R}^*_m)$ are associated with distinct holes of $R'$.
Hence, \[ |p(\mathcal{R}^*_m)|\leq \text{the number of holes of }R', \] which is $\Oh(b^2)$ by \Cref{lem:holes-count}.
Consequently, the number of type~2 external cells is~$\Oh(b^2)$, completing the proof.
\end{proof}

\begin{figure}[h!]
\centering
\includegraphics[width=8cm]{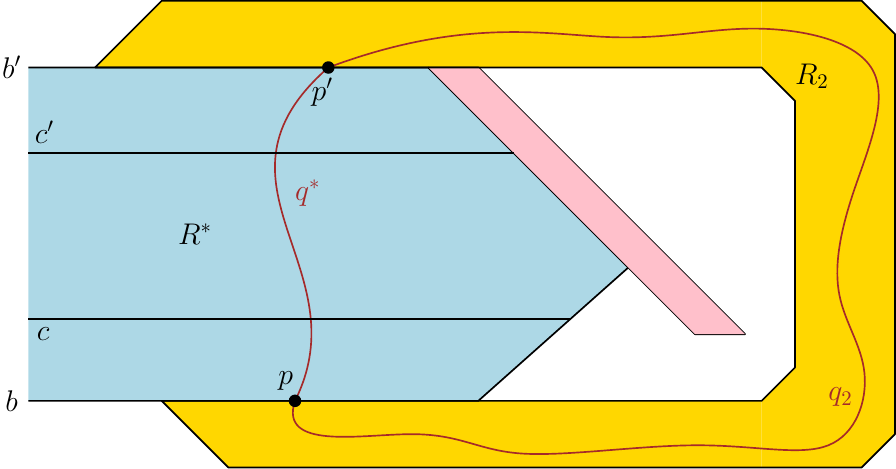}
\caption{Region $R^*$ (in blue) being a connected component of $R_1 \sm R_2$ and the region $R_2$ (in yellow), together with the closed polyline $q^* \cup q_2$ inside $R_1$ that surrounds a non-horizontal cell (in pink), certifying that $R_1$ is not a simple region.}
\label{fig:reg1-reg2}
\end{figure}

\begin{lemma}\label{lem:break-d-dir}
Let $R_2 \sub R_1$ be simple homogeneous regions in a $(b,\mathcal{D})$-diagram.
Then $R_1 \sm R_2$ has at most $f_{\ref{lem:break-d-dir}}(b) \in \Oh(b^2)$
connected components and each is a simple region.
\end{lemma}
\begin{proof}
If $R_1$ consists of a single cell from $S \cup L$, the lemma is immediate.
Otherwise, we claim that every connected component of $R_1 \setminus R_2$ contains a cell that is external in~$R_1$.
Since~$R_1$ has~$\Oh(b^2)$ external cells by \cref{lem:external-cells-count}, the lemma follows immediately.

Without loss of generality, assume that~$R_1$ is a horizontal region, the proof is symmetric otherwise.
We refer to \cref{fig:reg1-reg2} for an illustration.
Consider an arbitrary connected component~$R^*$ of $R_1 \setminus R_2$.
Let $c$ be an external cell of $R^*$ such that its base, say $b$, is min-external in $R^*$.
Similarly, let $c'$ be an external cell of $R^*$ such that its base, say $b'$, is max-external in $R^*$.
To prove our claim, it suffices to show that
some segment $x \in \{b, b'\}$ is disjoint from the region $R_2$.
Then, by the simplicity of $R_1$, $x$ is external in $R_1$.

Suppose, to the contrary, that $b$ and $b'$ both have a non-empty intersection with $R_2$.
Choose points $p \in b \cap R_2$ and $p' \in b' \cap R_2$.
Since $R^*$ is connected, there exists a polyline~$q^*$ connecting $p$ and $p'$ such that all points of $q^*$, except for its endpoints, lie in the interior of~$R^*$.
Likewise, since $R_2$ is connected, there exists a polyline $q_2$ connecting $p$ and $p'$ that lies, except for its endpoints, in the interior of~$R_2$.

The union $q^* \cup q_2$ forms a closed polyline contained entirely in~$R_1$.
This polyline separates the plane into two regions, one of which is bounded.
The bounded region contains a cell of~$C$ adjacent to a leg of~$c'$ incident to~$b'$.
Indeed, the polyline $q^*\cup q_2$ meets~$b'$ only at~$p'$, where it passes from~$c'$ to the other side of~$b'$; hence one endpoint~$w$ of~$b'$ lies in the bounded region (we may choose $q^*$ to avoid a neighbourhood of the endpoints of~$b'$).
The leg of~$c'$ incident to~$w$ lies on the boundary of~$R_1$ and is therefore disjoint from $q^*\cup q_2$, so the cell on the other side of this leg also lies in the bounded region.
Since this cell has a different type from~$c'$, it does not belong to~$R_1$.
Hence, it is contained in a hole of~$R_1$, contradicting the assumption that~$R_1$ is simple.

Finally, every connected component~$R^*$ of $R_1\setminus R_2$ is simple.
Otherwise, let $H$ be a hole of~$R^*$.
As $R_1$ is simple, $H$ is not a hole of~$R_1$, so $H$ contains a cell of~$R_2$, and hence $R_2\subseteq H$, as $R_2$ is connected and its interior is disjoint from~$R^*$.
A leg of a cell of~$R_2$ is not contained in~$\partial B$, as a hole does not meet~$\partial B$, so by Property~\ref{item:leg-contained} it lies in the base of a non-horizontal cell~$d$.
Then $d\not\subseteq R_1$ and $d\subseteq H$, so $d$ lies in a hole of~$R_1$, a contradiction.
\end{proof}

\begin{figure}[h!]
\centering
\includegraphics[width=9cm]{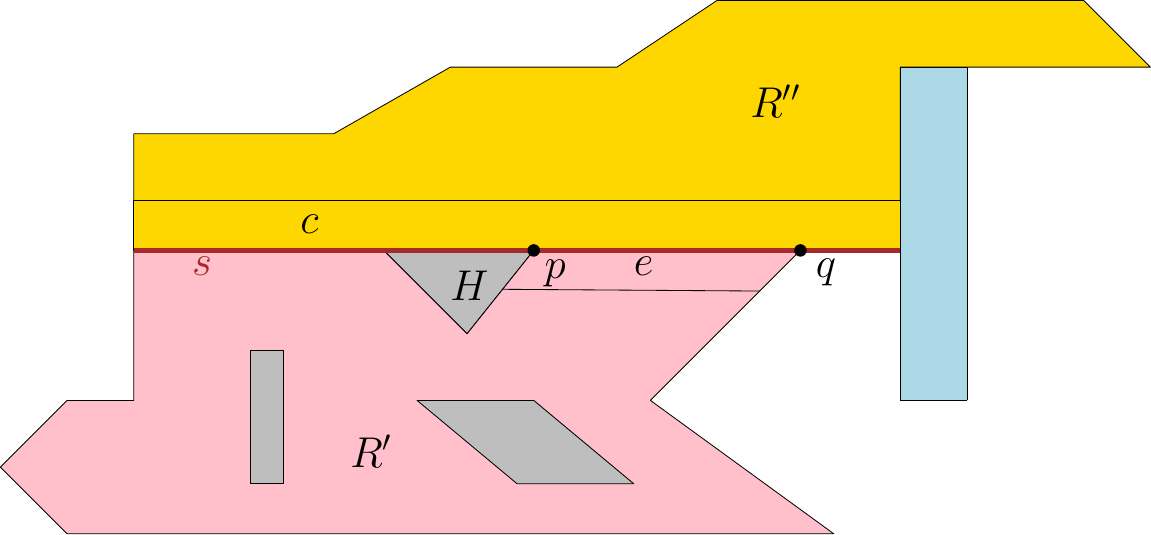}
\caption{The regions $R'$ (in red) and $R''$ (in yellow) obtained by splitting the region $R$ along the cell $c$.
The holes of $R$ are gray.
The segment $s$, containing the points $p$ and $q$, is drawn as thick and brown.
The hole $H$ is chosen as the ``highest rightmost'' possible, hence $q$ lies on the outer boundary of $R$.
}
\label{fig:hole-reduction}
\end{figure}

\begin{lemma}\label{lem:simplify-d-dir}
Let $R$ be a homogeneous region in a $(b,\mathcal{D})$-diagram.
Then $R$ is an internally disjoint union of at most
$f_{\ref{lem:simplify-d-dir}}(b) \in \Oh(b^2)$
simple regions.
\end{lemma}
\begin{proof}
Without loss of generality we assume that $R$ is horizontal and let $k$ denote the number of holes in $R$.
We will show that $R$ can be partitioned into at most $k+1$ simple regions.
The lemma then follows directly by \cref{lem:holes-count}.

First note that all horizontal segments of any hole $H$ in $R$ are non-degenerate; otherwise, we would have two cells in $R$ intersecting in a single point, contradicting \Cref{lem:diagram-adjacent-cells}.

From the set of all holes in the region~$R$, first choose a hole $H$ according to the following rule:
we select the hole that has one of its horizontal sides as high as possible.
If several holes satisfy this criterion, we choose the one with the horizontal side furthest to the right.
Let $H$ denote this hole,
let $x$ be the rightmost maximal horizontal side of $H$,
let $c$ denote the cell of $R$ adjacent
to $x$, and let $s$ denote the lower horizontal base of~$c$.
Now we choose two points $p$ and $q$ on the segment~$s$ such that $p$ is the right endpoint of $x$,
and~$q$ is the point of the segment~$s$ that is closest to $p$ and that is adjacent to the outer boundary of~$R$.
Such a point exists, since the long cell containing the non-base side of $c$ adjacent to $s$ on its right endpoint cannot belong to the set $R$ (by Property~\ref{item:leg-contained} of the diagram)
and cannot belong to a hole of $R$ (by the choice of the hole~$H$).
Therefore, this side of $s$ is adjacent to the external boundary of $R$ and $q$ is properly defined.
Moreover, by the choice of~$H$, no hole of~$R$ touches~$s$ to the right of~$p$, as such a hole would have a horizontal side contained in~$s$ (by \Cref{lem:diagram-adjacent-cells}), i.e., as high as~$x$ and further to the right.
Hence, every cell below~$s$ to the right of~$p$ either belongs to~$R$ or lies outside~$R$ and its holes; in particular, $q$ lies on the outer boundary of~$R$.
See \cref{fig:hole-reduction} for an illustration.
Note that when we traverse the segment $s$ from $p$ to $q$, on the right side we have a cell from~$R$. 
We denote this cell by $e$.

Now consider the connected components of~$R \sm c$.
Let $R'$ be the connected component of $R \sm c$ containing~$e$.
Further, each of the remaining connected components of $R \sm c$ is adjacent to~$c$ as $R$ is connected.
Let $R'' = R \setminus R'$.
Since $c$ is a cell of~$R''$, and since all maximal regions in $R \setminus c$ are adjacent to~$c$, the set~$R''$ is connected, i.e., it is a region.

Since the segment $pq$ lies on the boundary of both $R'$ and~$R''$, the hole $H$ is no longer a hole of either region: $H$ is adjacent to $c\in R''$ and to $e\in R'$, and both $c$ and $e$ are adjacent to the outer boundary of~$R$ at~$q$.
Moreover, every hole of $R'$ or~$R''$ is also a hole of~$R$; in particular, no new holes are created, since both $R'$ and $R''$ are adjacent to the outer boundary of~$R$.
Therefore, $R'$ and $R''$ are homogeneous regions with at most $k-1$ holes in total.

Repeating the above argument at most $k$ times, we partition $R$ into at most $k+1$ simple regions.\end{proof}

\subsection{Traversability of homogeneous regions}

In the remainder of this section, we prove \cref{lem:polyline-traverse}, which states that, for every $v$-homogeneous region~$R$, any two boundary points of~$R$ that belong to~$\grain(X)$ can be connected by a low-order polyline contained in~$R$ whose vertices belong to~$\grain(X)$.
To this end, we construct the \emph{skeleton tree} of~$R$: a connected set of $\Oh(b^3)$ segments contained in~$R$ with endpoints in~$\grain(X)$ that spans all cells of~$R$ (see \Cref{def:skeleton-tree} for the formal definition).

Assume that $R$ is $v$-homogeneous for some $v\in\dcal$.
Recall from \Cref{subsec:accomodating-lines-and-grain} that
$\mathcal{L}(X)$ contains $\Oh(b)$ lines from $\mathcal{L}^\perp_v$, perpendicular
to~$v$, such that consecutive lines are at distance at most~$\rho/4$ (see \Cref{def:grain:L-perp-v}).
These lines partition the box~$B$ into strips of width at most~$\rho/4$.
We construct the skeleton tree using the intersections of these lines with~$R$.

\begin{observation}
\label{obs:perp-no-vertex}
Let $\Omega$ be an $(\mathcal{L}(X),\grain^1(X))$-anchored $(b,\mathcal{D})$-diagram, and let $v\in\dcal$.
No line of~$\mathcal{L}^\perp_v$ passes through a vertex of a cell of~$\Omega$.
In particular, no side of a cell of~$\Omega$ lies on a line of~$\mathcal{L}^\perp_v$.
\end{observation}
\begin{proof}
Every side of every cell of~$\Omega$ lies on a line in $\mathcal{L}(B) \cup \bigcup_{s \in X} \mathcal{L}(s)$.
Hence every vertex of a cell is the intersection point of two non-parallel lines in this set.
By \Cref{def:grain:L-perp-v}\eqref{item:grain:L-perp-avoids}, no line of~$\mathcal{L}^\perp_v$ passes through such a point.
The second statement follows, as the endpoints of a side of a cell are vertices of that cell.
\end{proof}

\begin{figure}[h!]
\centering
\includegraphics[width=6cm]{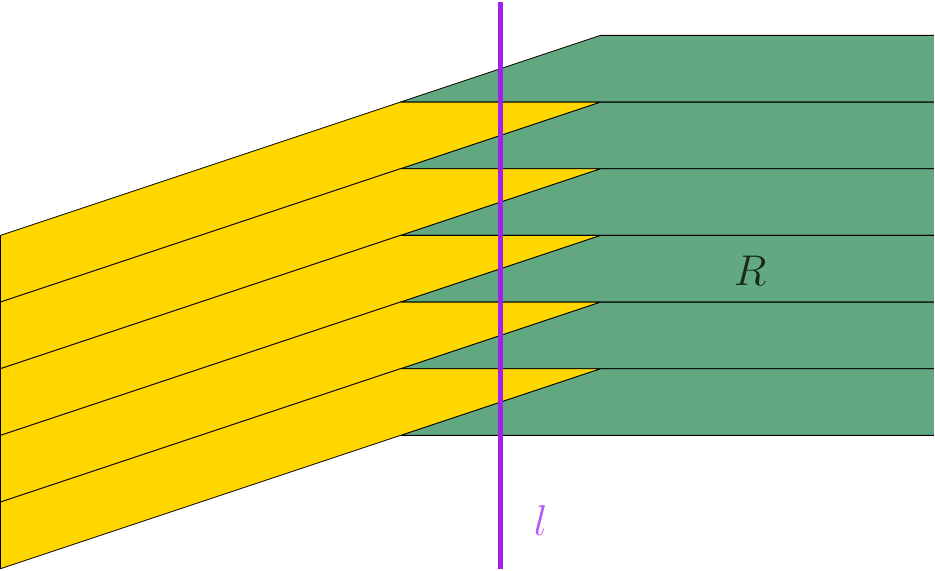}
\caption{An example of a homogeneous region~$R$ (in green) that intersects a line~$l$ perpendicular to~$v$ (in purple) arbitrarily many times, forming a ``fir'' shape.
}
\label{fig:perp-line-weak-intersections}
\end{figure}

We first examine the intersection of $R$ with a line
$l\in\mathcal{L}^\perp_v$.
Every connected component of $R\cap l$ is a segment; it is non-degenerate by \Cref{obs:perp-no-vertex}, and we refer to such a component as a \emph{segment of $R\cap l$}.
The natural approach is to use these segments to construct the skeleton tree of~$R$.
However, as shown in \Cref{fig:perp-line-weak-intersections}, the set $R\cap l$ may contain arbitrarily many segments.
To address this issue, we focus on those segments whose removal separates~$R$ into two sufficiently wide parts.

Every maximal $v$-segment contained in~$R$ has length at least~$\rho$, as it contains a maximal $v$-segment contained in one of the cells of~$R$, whose length is at least~$\rho$ by \Cref{obs:maximal-vi-segment}.

Let $l \in \mathcal{L}^\perp_v$.
Let $s$ be a segment of $R\cap l$, and let $z$ be a maximal $v$-segment contained in~$R$ intersecting~$s$.
We say that $s$ \emph{strongly intersects} $z$ if $s$ divides $z$ into two subsegments, each of length at least~$\rho/4$.
We say that $s$ \emph{strongly intersects} $R$ if it strongly intersects some maximal $v$-segment contained in~$R$.

For each line $l\in\mathcal{L}^\perp_v$, let $V_l(R)$ denote the set of all segments of $R\cap l$ that strongly intersect~$R$, and define
\[
V(R)=\bigcup_{l\in\mathcal{L}^\perp_v}V_l(R).
\]

\begin{lemma}
\label{lem:perpendicular-lines-region}
Let $R$ be a $v$-homogeneous region in an $(\mathcal{L}(X),\grain^1(X))$-anchored $(b,\mathcal{D})$-diagram~$\Omega$, for some~$v \in \mathcal{D}$.
Let $l$ be a line perpendicular to $v$ from the set $\mathcal{L}^\perp_v$.
Then, the set $V_l(R)$ has size $\Oh(b^2)$.
\end{lemma}
\begin{proof}
Without loss of generality, assume that $R$ is horizontal, so that $l$ is vertical.

For each $s \in V_l(R)$, fix a maximal horizontal segment $z(s)$ contained in~$R$ that is strongly intersected by~$s$.
We call $z(s)$ a \emph{witness} for the strong intersection of~$s$ with~$R$.

Order the segments of $V_l(R)$ from bottom to top along~$l$. Let $s'$ and $s$ be two consecutive segments in this order, with $s'$ below~$s$. We say that $s'$ and $s$ are \emph{strongly separated} if some point of~$l$ between them belongs to a non-horizontal region; otherwise, they are \emph{weakly separated}.
A \emph{block} is a maximal consecutive subset of $V_l(R)$ whose consecutive segments are weakly separated.

\begin{claim}
\label{claim:blocks-count}
The number of blocks is $\Oh(b^2)$.
\end{claim}
\begin{innerproof}
Each block either starts with the first segment of $V_l(R)$ or with the upper segment of a strongly separated consecutive pair.
Therefore, it suffices to bound the number of such pairs.

We first bound the number of pairs separated by a cell of $S\cup L$.
Since every cell of $S\cup L$ is convex and every segment of $V_l(R)$ has a witness, each such cell can separate at most one consecutive pair.
As $|S\cup L|\le 2\ell$, there are at most $2\ell$ such pairs.

It remains to bound the number of pairs separated by a non-horizontal cell of~$C$.
We show that, for every such pair $s',s$, the vertical distance between the witnesses $z(s')$ and $z(s)$ is at least $\tau/4$.
Since the diameter of the box is $\sqrt2 b$, this implies that there are at most $\frac{4\sqrt2\,b}{\tau}=\Oh(b)$ such pairs.

Assume that $s'$ lies below~$s$.
Let $p$ be a point of~$l$ between $s'$ and~$s$ that belongs to the interior of a non-horizontal cell~$c$; it exists, as $l$ intersects every cell it meets in a non-degenerate segment by \Cref{obs:perp-no-vertex}.
See \cref{fig:strongly-separated-cells} for an illustration.
Let $t$ be the maximal segment in~$c$ parallel to its bases and passing through~$p$.
By \Cref{obs:maximal-vi-segment}, the length of $t$ is at least $\rho$.

If $t$ is vertical, then the vertical distance between $z(s')$ and $z(s)$ is at least $\rho\ge\tau/4$, and we are done.
Assume therefore that $t$ is not vertical.
One of the two subsegments of $t$ determined by $p$ has length at least $\rho/2$; without loss of generality, suppose it is the right subsegment, and let $r(t)$ be the ray starting at $p$ and containing it.

The ray $r(t)$ intersects one of the horizontal lines containing $z(s)$ and $z(s')$.
Assume it intersects the line containing $z(s)$ at a point~$y$; the other case is symmetric.
We first show that $|py|\ge\rho/4$.
Suppose otherwise.
As $|py|<\rho/2$, the point~$y$ lies in the interior of~$t$, and hence in the interior of~$c$.
Moreover, $y$ lies to the right of~$l$ at distance less than~$\rho/4$ from~$l$.
Since $s$ strongly intersects $z(s)$, the portion of $z(s)$ to the right of~$l$ has length at least~$\rho/4$, so $y\in z(s)\subseteq R$, which contradicts the fact that the interior of~$c$ is disjoint from~$R$.

Let $u$ be the point of~$py$ at distance~$\rho/4$ from~$y$; it lies between $p$ and~$y$, as $|py|\ge\rho/4$.
Let $T$ be the isosceles triangle with apex~$y$ whose equal sides have length~$\rho/4$, one of them being~$uy$ and the other lying on the line containing~$z(s)$ to the left of~$y$.
Because the angle between its equal sides is at least $\alpha$, its altitude from~$u$ is at least $\tau/4$.
Hence the distance from~$p$ to the line containing~$z(s)$, and thus the vertical distance between $z(s')$ and~$z(s)$, is at least~$\tau/4$.
\end{innerproof}

\begin{figure}[h!]
\centering
\includegraphics[width=8cm]{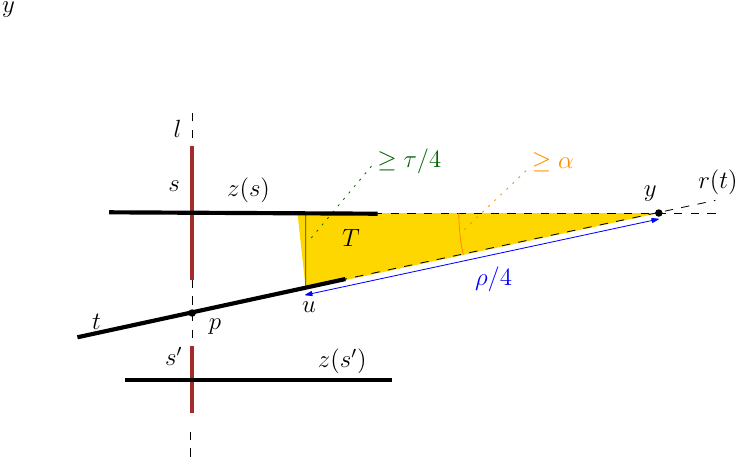}
\caption{Illustration of the claim that the witnesses of two strongly separated segments $s$ and~$s'$ (brown) are at a distance at least $\tau/4$.}
\label{fig:strongly-separated-cells}
\end{figure}

It remains to bound the number of middle segments of the blocks of $V_l(R)$.
\begin{claim}
\label{claim:middle-segments-of-the-blocks}
There are at most $\Oh(b^2)$ middle segments in the blocks of~$V_l(R)$.
\end{claim}
\begin{innerproof}
Let $s$ be a middle segment of a block of $V_l(R)$.
Let $s'$ and $s''$ be the consecutive segments of $V_l(R)$ immediately below and above~$s$, respectively.
Then the pairs $s',s$ and $s,s''$ are weakly separated.

Let $q$ and $p$ denote the lower and upper endpoints of~$s$, respectively.
Since $s$ is a maximal connected component of $R\cap l$, both $p$ and $q$ lie on the boundary of~$R$.

Starting from $p$, let $T_L(p)$ (respectively, $T_R(p)$) be the traversal of the boundary of~$R$ that keeps~$R$ on its left (respectively, right) until it first reaches a point $p_L$ (respectively, $p_R$) on~$l$ outside the interior of~$s$.
See \Cref{fig:weakly-separated-triple,fig:region-traversals} for an illustration.

We first show that the points $p_L$ and $p_R$ are well defined and satisfy
$p_L\neq p$ and $p_R\neq p$.
See \Cref{fig:weakly-separated-triple}.

Let $c$ be the horizontal cell immediately above~$s$.
Since $s$ and $s''$ are weakly separated, the cell $c$ does not belong to~$R$, and the minimal base of~$c$ contains $p$ in its interior; otherwise, the non-horizontal cell adjacent to the corresponding leg of~$c$ would intersect~$l$ at~$p$.

Consider the trapezoid $t$ whose right leg is contained in~$l$, whose upper base is the portion of the minimal base of~$c$ to the left of~$l$, and whose lower base is the portion of the witness~$z(s)$ to the left of~$l$.
The traversal $T_L(p)$ starts at the upper-right corner of~$t$ and can leave~$t$ only through its left leg, since both $s$ and its witness~$z(s)$ lie in~$R$, whereas the interior of~$c$ is disjoint from~$R$.
Hence, $T_L(p)$ eventually reaches the first point $p_L$ on~$l$ outside the interior of~$s$.
Moreover, $p_L\neq p$.
Indeed, the traversal cannot return to~$p$ from above or along the minimal base of~$c$, because $c$ is not contained in~$R$.
Nor can it return from below, since otherwise two horizontal cells of~$R$ would intersect only at~$p$, contradicting \Cref{lem:diagram-adjacent-cells}\eqref{item:two-v-cells-intersection}.

Analogously, we define the traversals $T_L(q)$ and $T_R(q)$, together with the corresponding endpoints $q_L$ and $q_R$.

We next show that at least one of the following inequalities holds:
\[
p<p_L,\qquad p<p_R,\qquad q_R<q,\qquad q_L<q.
\]
See \Cref{fig:region-traversals} (left and middle).

Suppose that neither $p_L$ nor $p_R$ lies above~$p$.
If $p_L=p_R=q$ (see \Cref{fig:region-traversals}, right), then the traversals $T_L(p)$ and $T_R(p)$ together form the outer boundary of~$R$.
Hence, $|V_l(R)|=1$, contradicting the assumption that $s$ is a middle segment of a block.
Therefore, at least one of $p_L$ and $p_R$ lies strictly below~$q$.

If $p_L<q$, then necessarily $q_R<q$.
Similarly, if $p_R<q$, then $q_L<q$.
This proves the claim.

Accordingly, every middle segment belongs to at least one of the following four types:
\begin{itemize}
\item \emph{type~1} if $p<p_L$,
\item \emph{type~2} if $p<p_R$,
\item \emph{type~3} if $q_R<q$, and
\item \emph{type~4} if $q_L<q$.
\end{itemize}
A segment may belong to more than one type.

Let $s$ be a type~1 segment, so that $p_L$ lies above~$p$.
We assign to~$s$ a portion of~$R$ adjacent to the traversal~$T_L(p)$, formed by maximal horizontal segments contained in~$R$ with an endpoint on~$T_L(p)$, of area at least~$\rho\tau/4$ (see \Cref{fig:weakly-separated-triple}).
Since the traversals $T_L(p)$ are pairwise disjoint and every maximal horizontal segment has two endpoints, every point of~$R$ belongs to at most two assigned portions, and the area of~$R$ is at most~$b^2$, the number of type~1 segments is $\Oh(b^2)$.
By symmetry, the same bound holds for the remaining three types.
Hence, the total number of middle segments of the blocks of~$V_l(R)$ is $\Oh(b^2)$.

Recall that $c$ is a horizontal cell whose minimal base~$b$ contains the point~$p$ in its interior. Through the leg adjacent to~$b$, the cell~$c$ is adjacent to a non-horizontal cell~$c'$ in~$C$.
Let $b'$ denote the base of~$c'$ adjacent to~$c$.
The base $b'$ either lies entirely to the left of the line~$l$ or intersects~$l$.
These two cases are illustrated in \Cref{fig:weakly-separated-triple}, on the left and on the right, respectively.
We assign to~$s$ the portion of~$R$ formed by maximal horizontal segments contained in~$R$ with an endpoint on the traversal~$T_L(p)$ lying between the horizontal line passing through the lower endpoint of~$b'$ and the horizontal line passing through the upper endpoint of~$b'$ in the first case, or passing through the intersection of~$b'$ with~$l$ in the latter case.
We claim that the assigned portion has area at least~$\rho\tau/4$.

Suppose first that $b'$ intersects~$l$ (see \Cref{fig:weakly-separated-triple}, right).
The intersection point of~$b'$ with~$l$ lies between the upper endpoint of~$s''$ and~$p_L$.
We claim that this point is at vertical distance at least~$\tau/4$ from the lower endpoint of~$b'$.
Since every maximal horizontal segment contained in~$R$ has length at least~$\rho$, the assigned portion then has area at least~$\rho\tau/4$.

Indeed, $b'$ does not intersect the interior of the witness~$z(s'')$, and the left endpoint of~$z(s'')$ is at distance at least~$\rho/4$ from~$l$.
Hence, the lower endpoint of~$b'$ is also at distance at least~$\rho/4$ from~$l$.
Furthermore, the angle between~$b'$ and the horizontal line through its lower endpoint belongs to~$[\alpha,\pi-\alpha]$.
Therefore, the vertical distance from the lower endpoint of~$b'$ to its intersection with~$l$ is at least~$\tau/4$, proving the claim.

If $b'$ does not intersect~$l$ (see \Cref{fig:weakly-separated-triple}, left), then the vertical distance between the endpoints of~$b'$ is at least~$\tau$.
Hence, the assigned portion of $R$ has area at least~$\rho\tau$.
\end{innerproof}

\begin{figure}[h!]
\centering
\includegraphics[width=11cm]{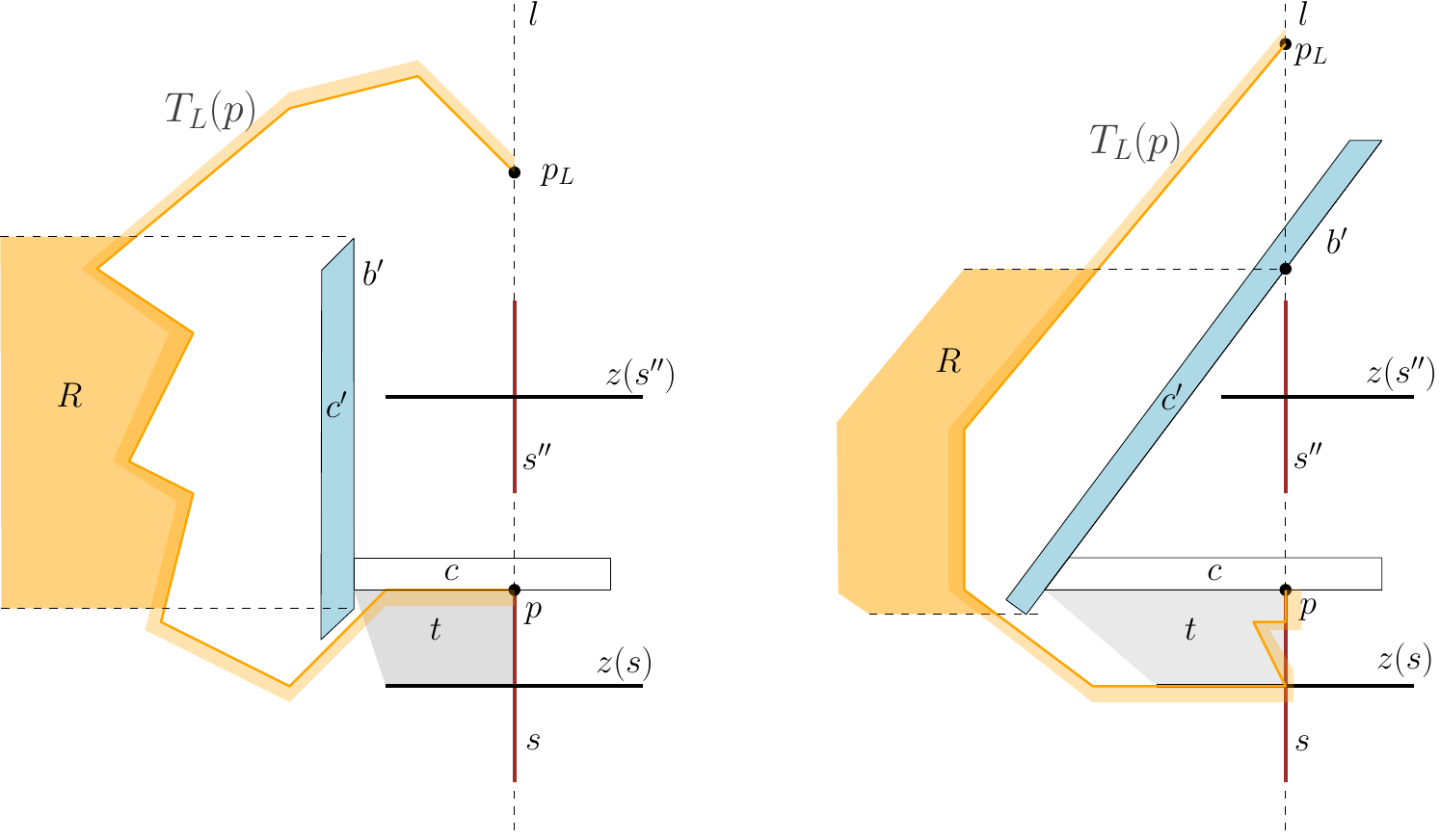}
\caption{An illustration to the two cases in the proof that the subregion of $R$ assigned to type 1 segment $s$ has area at least $\rho \tau /4$.}
\label{fig:weakly-separated-triple}
\end{figure}
\begin{figure}[h!]
\centering
\includegraphics[width=11cm]{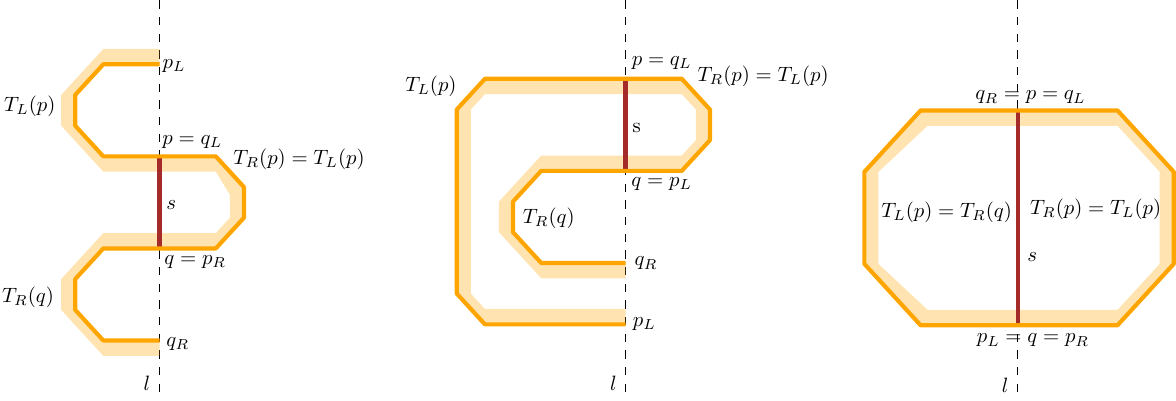}
\caption{Examples of the traversals $T_L(p)$, $T_R(p)$, $T_L(q)$, and $T_R(q)$ for the segment $s=pq$.
If $q = p_L = p_R$ (the rightmost figure), then $T_L(p) \cup T_R(p)$ is the outer boundary of $R$ and $s$ is the only segment in $V_l(R)$.
}
\label{fig:region-traversals}
\end{figure}

In summary, since there are $\Oh(b^2)$
blocks in $V_l(R)$ and $\Oh(b^2)$ segments that are in the middle of the blocks of $V_l(R)$, the total number of segments in the set $V_l(R)$ is at most~$\Oh(b^2)$.
\end{proof}

Let us now list some simple but useful properties of the segments in the set~$V(R)$.
\begin{lemma}
\label{lem:V(R)-set-properties}
Let $R$ be a $v$-homogeneous region in an $(\mathcal{L}(X),\grain^1(X))$-anchored $(b,\mathcal{D})$-diagram~$\Omega$, for some $v \in \mathcal{D}$.
Then:
\begin{enumerate}
\item \label{item:V(R)-set-size} $|V(R)| = \Oh(b^3)$.
\item \label{item:V(R)-set-cell} The interior of every cell of~$R$ is intersected by at least two segments in~$V(R)$.
\item \label{item:V(R)-set-grain-1} The endpoints of all segments in~$V(R)$ belong to~$\grain^1(X)$.
Moreover, for every cell~$c$ of~$R$ and every segment $t \in V(R)$ intersecting~$c$, the endpoints of $t \cap c$ belong to~$\grain^1(X)$ (cf.~\Cref{def:grain:L-X-grain-X}).
\item \label{item:V(R)-set-interior} The interior of every segment in~$V(R)$ is contained in the interior of~$R$.
\end{enumerate}
\end{lemma}
\begin{proof}
By \Cref{lem:perpendicular-lines-region}, $|V_l(R)| = \Oh(b^2)$ for every $l \in \mathcal{L}^\perp_v$.
Since $|\mathcal{L}^\perp_v| = \Oh(b)$ (see the proof of \Cref{lem:anchor-lines}), \Cref{item:V(R)-set-size} follows.

We prove \Cref{item:V(R)-set-cell}.
Let $c$ be a cell of~$R$, and let $z$ be a maximal $v$-segment contained in~$c$ that passes through an interior point of~$c$.
By \Cref{obs:maximal-vi-segment}, $z$ has length at least~$\rho$, so the points of~$z$ at distance at least~$\rho/4$ from both endpoints of~$z$ form a segment of length at least~$\rho/2$.
Since consecutive lines of~$\mathcal{L}^\perp_v$ are at distance at most~$\rho/4$, at least two lines $l, l' \in \mathcal{L}^\perp_v$ intersect this segment, and each of them splits~$z$ into two segments of length at least~$\rho/4$.
Moreover, $z$ is a maximal $v$-segment contained in~$R$: its endpoints lie on legs of~$c$, and by Property~\ref{item:leg-contained} the cells adjacent to~$c$ along its legs do not belong to~$C_v$.
Hence the segments of $R \cap l$ and $R \cap l'$ that intersect~$z$ strongly intersect~$z$, and thus belong to~$V(R)$.
They intersect the interior of~$c$, since $l \cap z$ and $l' \cap z$ lie in the relative interior of~$z$, which is contained in the interior of~$c$.

We prove \Cref{item:V(R)-set-grain-1}.
Let $t \in V(R)$, and let $l \in \mathcal{L}^\perp_v$ be the line containing~$t$.
Let $p$ be an endpoint of~$t$, or an endpoint of $t \cap c$ for a cell~$c$ of~$R$ intersecting~$t$.
In the first case, $p$ lies on the boundary of~$R$, as $t$ is a connected component of $R \cap l$; in the second case, $p$ lies on the boundary of~$c$.
In both cases, $p$ lies on a side~$e$ of a cell of~$R$.
By \Cref{obs:perp-no-vertex}, $e$ does not lie on~$l$.
Since $e$ lies on a line of~$\mathcal{L}(X)$ and $l \in \mathcal{L}(X)$, the point~$p$ is the intersection point of two distinct, and hence non-parallel, lines in~$\mathcal{L}(X)$.
Therefore $p \in \grain^1(X)$.

We prove \Cref{item:V(R)-set-interior}.
Let $t \in V(R)$, and let $l \in \mathcal{L}^\perp_v$ be the line containing~$t$.
Suppose, for a contradiction, that some point~$p$ in the interior of~$t$ lies on the boundary of~$R$.
By \Cref{obs:perp-no-vertex}, $p$ is not a vertex of any cell of~$\Omega$.
Hence $p$ lies in the interior of a side~$e$ of a cell $c \subseteq R$.
Near~$p$, the other side of~$e$ is covered by a single cell of~$\Omega$ or lies outside~$B$.
Since $p$ lies on the boundary of~$R$, this cell does not belong to~$R$.
Thus all points sufficiently close to~$p$ on the other side of the line containing~$e$ lie outside~$R$.
By \Cref{obs:perp-no-vertex}, $e$ does not lie on~$l$, so $l$ crosses~$e$ at~$p$.
Hence $p$ is an endpoint of the connected component~$t$ of $R \cap l$, a contradiction.
\end{proof}

These properties can be used to construct the skeleton tree of the region~$R$, defined as follows.

\begin{figure}[h!]
\centering
\includegraphics[width=12cm]{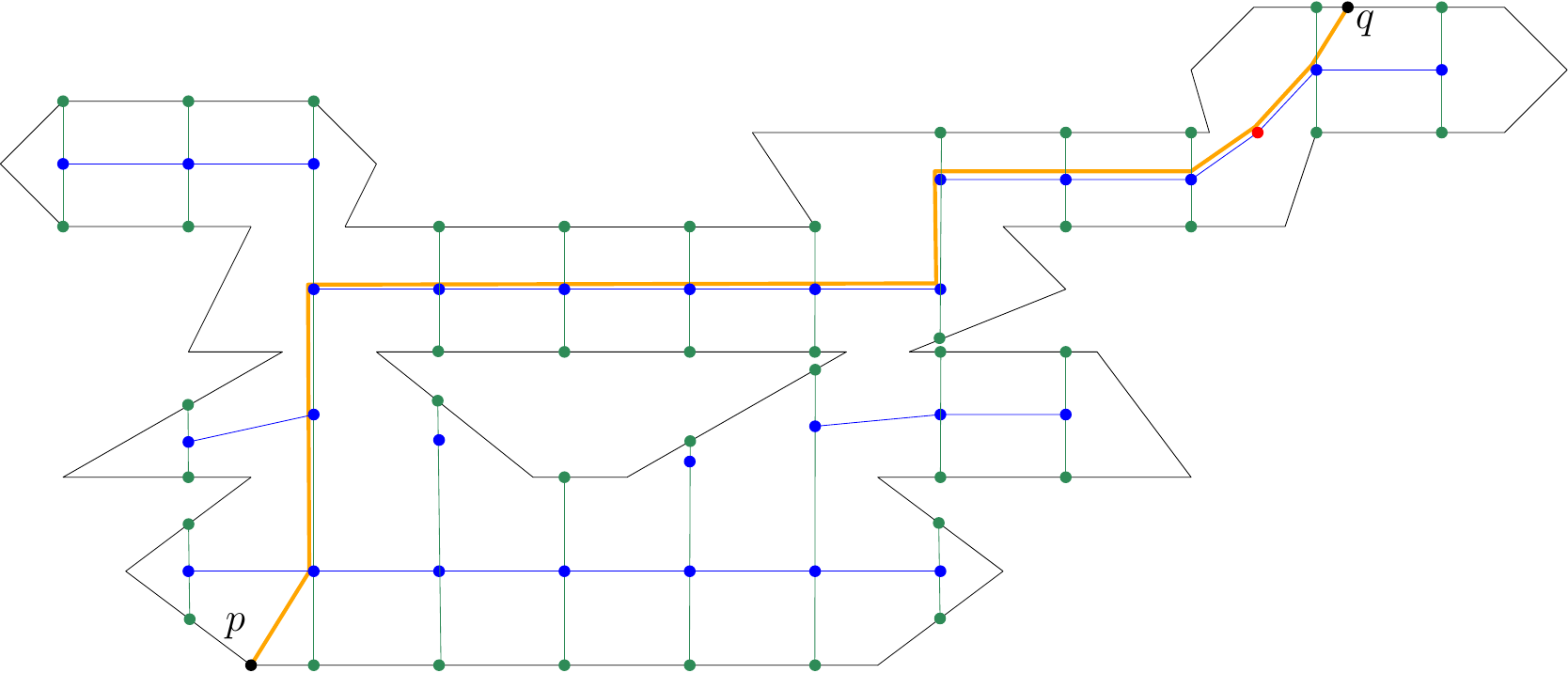}
\caption{A skeleton tree of a horizontal region $R$.
The vertical segments $V(R)$ strongly intersecting~$R$ are green, the remaining segments of the tree are blue.
Some of the segments between consecutive blue points in the same cell were discarded in the construction to ensure acyclicity.
An orange path from $p$ to $q$ goes alongside the tree.}
\label{fig:skeleton-tree-path}
\end{figure}

\begin{definition}
\label{def:skeleton-tree}
Let $R$ be a $v$-homogeneous region for some $v \in \mathcal{D}$. The \emph{skeleton tree} $T(R)$ of the region~$R$ is a collection of segments that satisfies the following properties.
\begin{enumerate}
\item $V(R) \subseteq T(R)$.
\item $|T(R)| = \Oh(b^3)$.
\item All segments in $T(R) \setminus V(R)$ lie in the interior of $R$.
\item The segments in $T(R)$ are internally disjoint.
\item The set $\bigcup T(R)$ is connected and
acyclic.
\item All segments in $T(R)$ have their endpoints in the set $\grain(X)$.
\end{enumerate}
\end{definition}
See \cref{fig:skeleton-tree-path} for an illustration.

To construct a skeleton tree, we first describe how points of a single cell are connected to the segments of~$V(R)$.
Let $R$ be a $v$-homogeneous region for some $v \in \mathcal{D}$, and let $c$ be a cell of~$R$.
Let $V(c)$ denote the set of segments in~$V(R)$ that intersect the interior of~$c$.
The restrictions of the segments of~$V(c)$ to~$c$ are called the \emph{chords} of~$c$; the chord obtained from $s \in V(c)$ is $l \cap c$, where $l$ is the line containing~$s$.
The chords of~$c$ lie on distinct lines perpendicular to~$v$.
We denote them by $t_1,\ldots,t_r$ so that, for every $j \in [r-1]$, the line containing~$t_{j+1}$ is obtained from the line containing~$t_j$ by a translation by the vector~$\gamma_j v$ for some $\gamma_j > 0$.
By \Cref{lem:V(R)-set-properties}\eqref{item:V(R)-set-cell}, we have $r \geq 2$.
For $j \in [r]$, let $m_j$ be the midpoint of~$t_j$.
Since $t_j$ is the intersection of~$c$ with a line that intersects the interior of the convex cell~$c$, the interior of~$t_j$, and in particular the point~$m_j$, lies in the interior of~$c$.
Moreover, by \Cref{lem:V(R)-set-properties}\eqref{item:V(R)-set-grain-1}, the endpoints of~$t_j$ belong to~$\grain^1(X)$, and hence $m_j \in \grain(X)$.

\begin{figure}[h!]
\centering
\includegraphics[width=12cm]{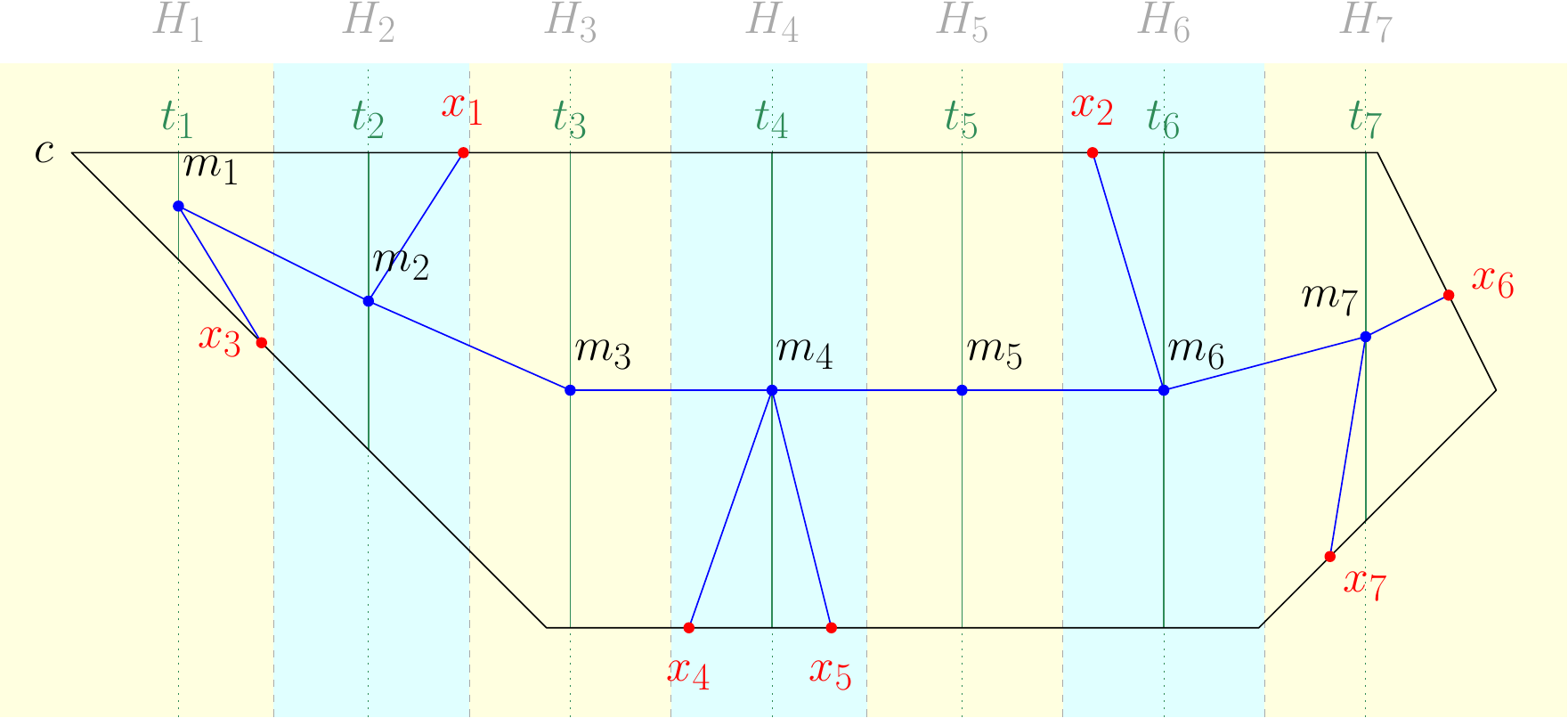}
\caption{An illustration of \Cref{lem:cell-spokes} for a horizontal cell~$c$.
The chords $t_1,\ldots,t_7$ of~$c$ are green, and the lines $l_1,\ldots,l_7$ containing them are dotted outside~$c$; the strips $H_1,\ldots,H_7$ are shaded alternately and separated by dashed lines.
The set $Y=\{x_1,\ldots,x_7\}$ is red.
The segments of $S_c(Y)$ are blue: the segments $m_jm_{j+1}$ joining the midpoints of consecutive chords, and the spokes $x\alpha_c(x)$, each contained in the strip of its anchor.
The spokes of $x_4$ and~$x_5$ share their common endpoint~$m_4$.}
\label{fig:cell-spokes}
\end{figure}

Let $x \in c$ be a point that lies on no chord of~$c$.
The \emph{anchor} of~$x$ in~$c$, denoted $\alpha_c(x)$, is the midpoint of the chord of~$c$ whose line is closest to~$x$, with ties broken in favour of the chord with the smaller index.
The segment $x\alpha_c(x)$ is called the \emph{spoke} of~$x$ in~$c$.
See \Cref{fig:cell-spokes} for an illustration.

\begin{lemma}
\label{lem:cell-spokes}
Let $c$ be a cell of~$R$ with chords $t_1,\ldots,t_r$,
let $Y$ be a finite set of points on the boundary of~$c$ none of which lies on a chord of~$c$,
and let
\[
S_c(Y) = \{ m_j m_{j+1} \mid j \in [r-1] \} \cup \{ x\alpha_c(x) \mid x \in Y \}.
\]
Then the following hold:
\begin{enumerate}
\item \label{item:cell-spokes-interior}
Every segment of~$S_c(Y)$, except for its endpoint in~$Y$ (if any), is contained in the interior of~$c$.
\item \label{item:cell-spokes-chords}
Every segment of~$S_c(Y)$ intersects the chords of~$c$ only at its endpoints of the form~$m_j$.
\item \label{item:cell-spokes-disjoint}
Any two distinct segments of~$S_c(Y)$ intersect in at most one point, which is a common endpoint of both.
\end{enumerate}
\end{lemma}
\begin{proof}
For $j \in [r]$, let $l_j$ be the line containing~$t_j$, and let $H_j$ be the strip of points of the plane for which $l_j$ is the closest of the lines $l_1,\ldots,l_r$, with ties broken as in the definition of the anchor.
The strips $H_1,\ldots,H_r$ are convex and pairwise disjoint, and $H_j$ intersects no line~$l_i$ with $i \neq j$.
Moreover, for every point $x \in c$ that lies on no chord of~$c$, we have $\alpha_c(x) = m_j$ if and only if $x \in H_j$
(see \Cref{fig:cell-spokes}).

\Cref{item:cell-spokes-interior} follows from the convexity of~$c$, as every segment of~$S_c(Y)$ has an endpoint~$m_j$ in the interior of~$c$.

To prove \Cref{item:cell-spokes-chords}, consider a spoke $x\alpha_c(x)$ with $\alpha_c(x) = m_j$.
Both its endpoints lie in the convex set~$H_j$, so the whole spoke lies in~$H_j$.
Hence it intersects no line~$l_i$ with $i \neq j$, and it intersects~$l_j$ only at~$m_j$, since $x \notin l_j$.
The segment $m_j m_{j+1}$ lies between $l_j$ and~$l_{j+1}$, and it intersects these lines only at $m_j$ and~$m_{j+1}$, respectively.

To prove \Cref{item:cell-spokes-disjoint}, let $s \neq s'$ be intersecting segments of~$S_c(Y)$.
Two segments $m_i m_{i+1}$ and $m_{i'} m_{i'+1}$ intersect at most in a common endpoint, as they lie between $l_i, l_{i+1}$ and $l_{i'}, l_{i'+1}$, respectively.
Otherwise, one of the segments, say~$s$, is a spoke contained in some strip~$H_j$, and $s'$ intersects~$H_j$.
Hence $s'$ is either a spoke contained in~$H_j$ or one of the segments $m_{j-1} m_j$, $m_j m_{j+1}$.
In both cases, $s$ and~$s'$ share the endpoint~$m_j$.
If they intersected in another point, they would lie on a common ray starting at~$m_j$.
Since $m_j$ lies in the interior of the convex cell~$c$, this ray intersects the boundary of~$c$ in exactly one point.
Thus $s'$ cannot be another spoke, as its endpoint in~$Y$ would be a second such point.
If $s' = m_j m_{j+1}$, then the endpoint of~$s$ in~$Y$ would lie on the ray beyond~$m_{j+1}$, as $m_j m_{j+1}$ lies in the interior of~$c$ by \Cref{item:cell-spokes-interior}.
It would therefore lie beyond~$l_{j+1}$, and hence outside~$H_j$, a contradiction.
The case $s' = m_{j-1} m_j$ is symmetric.
\end{proof}

Two cells $c$ and~$c'$ of~$R$ are called \emph{neighbours} if $c \cap c'$ is a non-degenerate segment;
this segment is called the \emph{common segment} of $c$ and~$c'$.

\begin{lemma}
\label{lem:skeleton-tree-construction}
Let $R$ be a $v$-homogeneous region in an $(\mathcal{L}(X),\grain^1(X))$-anchored $(b,\mathcal{D})$-diagram~$\Omega$.
Then $R$ admits a skeleton tree~$T(R)$.
Moreover, $T(R)$ can be chosen so that every segment of $T(R) \setminus V(R)$ is contained in a cell~$c$ of~$R$ and belongs to~$S_c(Y_c)$, where $Y_c$ is a finite set of points in the interior of~$R$ that lie on the boundary of~$c$ but on no chord of~$c$.
\end{lemma}
\begin{proof}
We construct the skeleton tree in two steps.
First, we augment the set $V(R)$ with additional segments so that its union becomes connected.
Then we select a subset of the added segments that yields a tree.

For each cell~$c$ of~$R$, let
\[
C(c) = \{ m_j m_{j+1} \mid j \in [r-1] \},
\]
where $t_1,\ldots,t_r$ are the chords of~$c$ and $m_1,\ldots,m_r$ are their midpoints; see \Cref{fig:skeleton-tree-two-adjacent-cells}.

Next, let $c$ and~$c'$ be neighbours, let $s$ be their common segment, and let $p$ be the midpoint of~$s$.
Every endpoint of~$s$ is a vertex of $c$ or of~$c'$, and hence belongs to~$\grain^1(X)$; moreover, $s$ lies on a line of~$\mathcal{L}(X)$.
Therefore $p \in \grain(X)$.
Since $p$ lies in the interiors of a side of~$c$ and a side of~$c'$, and the cells $c$ and~$c'$ lie on opposite sides of the line containing~$s$, the point~$p$ lies in the interior of $c \cup c' \subseteq R$.
If $V(c)$ and~$V(c')$ share a segment (\Cref{fig:skeleton-tree-two-adjacent-cells}, left), we set $C(c,c') = \emptyset$.
Otherwise, we claim that $p$ lies on no chord of~$c$ and on no chord of~$c'$.
Indeed, suppose that $p$ lies on a segment $t \in V(c)$, and let $l$ be the line containing~$t$.
By \Cref{obs:perp-no-vertex}, the line~$l$ does not contain~$s$, so it crosses~$s$ at~$p$.
Since $p$ lies in the interior of~$R$ and $t$ is a connected component of $R \cap l$, the segment~$t$ contains points of~$l$ on both sides of~$s$ arbitrarily close to~$p$.
Hence $t$ intersects the interior of~$c'$, that is, $t \in V(c')$, a contradiction.
By symmetry, the claim follows, and we set
\[
C(c,c') = \{ p\alpha_c(p),\, p\alpha_{c'}(p) \};
\]
see \Cref{fig:skeleton-tree-two-adjacent-cells}, right.

\begin{figure}[ht!]
\centering
\includegraphics[width=10cm]{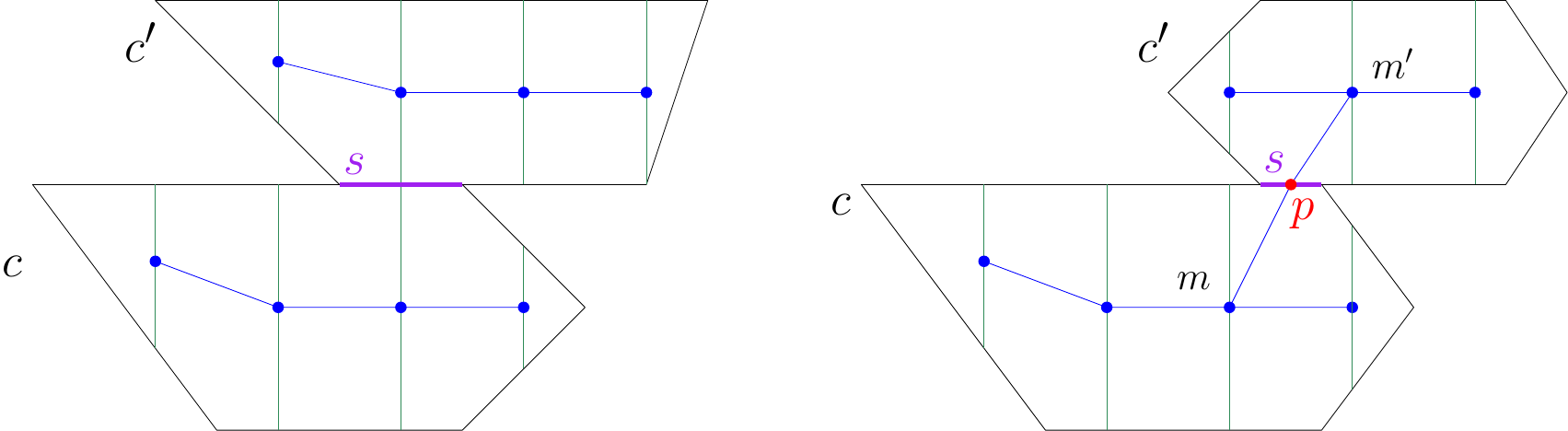}
\caption{Examples of two cells in $R$ that touch each other: the cells on the left share a segment from $V(R)$, while the cells on the right do not share such a segment and are connected by segments whose common endpoint is $p$, the midpoint of their common segment.}
\label{fig:skeleton-tree-two-adjacent-cells}
\end{figure}

For a cell~$c$ of~$R$, let $Y_c$ be the set of midpoints of the common segments of~$c$ with all its neighbours~$c'$ such that $C(c,c') \neq \emptyset$.
The points of~$Y_c$ lie in the interior of~$R$ and on the boundary of~$c$, but on no chord of~$c$.
Moreover, every segment of~$C(c)$, as well as every segment of a set $C(c,c')$ that is contained in~$c$, belongs to~$S_c(Y_c)$.
Let
\[
C(R) = \bigcup \{ C(c) \mid c \text{ is a cell of } R \} \cup \bigcup \{ C(c,c') \mid c \text{ and } c' \text{ are neighbours in } R \}.
\]

Using \cref{lem:V(R)-set-properties,lem:cell-spokes,obs:perp-no-vertex}, we easily verify the following properties of the segments of $V(R) \cup C(R)$:
\begin{enumerate}[(a)]
\item \label{item:skeleton-C-interior}
Every segment of~$C(R)$ is contained in the interior of~$R$.
 \item \label{item:skeleton-C-V}
Every segment in $C(R)$ intersects~$\bigcup V(R)$ only at the
midpoints of the chords of the cells of $R$.
\item \label{item:skeleton-disjoint}
The segments of $V(R) \cup C(R)$ are pairwise internally disjoint; moreover, any two segments of~$C(R)$ intersect in at most one point, which is a common endpoint of both.
\item \label{item:skeleton-grain}
All endpoints of the segments in $V(R) \cup C(R)$ belong to~$\grain(X)$.
\item \label{item:skeleton-cover}
Every segment $t \in V(R)$ belongs to~$V(c)$ for some cell~$c$ of~$R$.
\end{enumerate}
We call every segment of~$C(c)$, for a cell~$c$ of~$R$, and every non-empty set~$C(c,c')$, for neighbours $c$ and~$c'$, a \emph{unit}.
The endpoints of every unit lie on two distinct segments of~$V(R)$.
For a unit of~$C(c)$, this holds because distinct chords of~$c$ lie on distinct lines.
For a unit~$C(c,c')$, it holds because $V(c) \cap V(c') = \emptyset$.
By~\ref{item:skeleton-C-V} and~\ref{item:skeleton-disjoint}, every unit intersects $\bigcup V(R)$ and the other units only at its endpoints.

Let $T(R) = V(R) \cup C(R)$.
The set $\bigcup T(R)$ is connected, for the following reasons.
Within a cell~$c$, the units of~$C(c)$ connect all segments of~$V(c)$.
For neighbours $c$ and~$c'$, the sets $V(c)$ and~$V(c')$ share a segment or are connected by the unit~$C(c,c')$.
Any two cells of~$R$ are joined by a sequence of cells of~$R$ in which every two consecutive cells are neighbours, since $R$ is connected and, by \Cref{lem:diagram-adjacent-cells}\eqref{item:two-v-cells-intersection}, any two touching cells of~$R$ are neighbours.
Finally, every segment of~$V(R)$ belongs to some~$V(c)$ by~\ref{item:skeleton-cover}.

As long as $\bigcup T(R)$ contains a closed curve, we remove from~$T(R)$ the segments of a unit containing a point of this curve other than its endpoints.
Such a unit exists, as the segments of~$V(R)$ are pairwise disjoint.
Since a unit intersects the rest of $\bigcup T(R)$ only at its endpoints, the curve contains the whole unit, so $\bigcup T(R)$ remains connected.
When this process stops, $\bigcup T(R)$ is connected and acyclic.
Consequently, the remaining units, viewed as edges joining the segments of~$V(R)$ that contain their endpoints, form a spanning tree on~$V(R)$.
Hence at most $|V(R)| - 1$ units remain, that is, at most $2(|V(R)| - 1)$ segments of~$C(R)$.

We verify the conditions of \Cref{def:skeleton-tree}.
Condition~(1) holds by construction, and Condition~(5) holds by the above.
By \Cref{lem:V(R)-set-properties}\eqref{item:V(R)-set-size}, we have $|T(R)| \leq |V(R)| + 2(|V(R)| - 1) = \Oh(b^3)$, which gives Condition~(2).
Conditions~(3), (4), and~(6) follow from~\ref{item:skeleton-C-interior}, \ref{item:skeleton-disjoint}, and~\ref{item:skeleton-grain}, respectively.
Finally, every segment of $T(R) \setminus V(R)$ belongs to some $C(c)$ or $C(c,c')$, and is therefore contained in a cell~$c$ and belongs to~$S_c(Y_c)$.
\end{proof}

Before stating the main result of this subsection, we define when two polylines connecting points on the outer boundary of a region do not cross.
Let $R$ be a $v$-homogeneous region for some $v \in \dcal$; by \Cref{lem:diagram-adjacent-cells}\eqref{item:two-v-cells-intersection} and Property~\ref{item:no-four-cells-touch}, its outer boundary is a simple closed polyline.
Let $\widehat{R}$ denote the region bounded by the outer boundary of~$R$, that is, $R$ together with all its holes.
Let $\Gamma$ be a simple polyline whose endpoints $p \neq q$ lie on the outer boundary of~$R$ and whose interior is contained in the interior of~$R$.
The points $p$ and~$q$ split the outer boundary of~$R$ into two open polylines $\beta$ and~$\beta'$.
By the Jordan curve theorem, the set $\mathrm{int}(\widehat{R}) \setminus \Gamma$ has exactly two connected components, namely the interiors of the closed polylines $\Gamma \cup \beta$ and $\Gamma \cup \beta'$; we call them the \emph{sides} of~$\Gamma$.

\begin{definition}
\label{def:non-crossing}
Two polylines $\Gamma_1$ and~$\Gamma_2$ as above are \emph{non-crossing} if $\Gamma_2$ is contained in the closure of a side of~$\Gamma_1$, and $\Gamma_1$ is contained in the closure of a side of~$\Gamma_2$.
\end{definition}

\begin{figure}[h!]
\centering
\includegraphics[width=14cm]{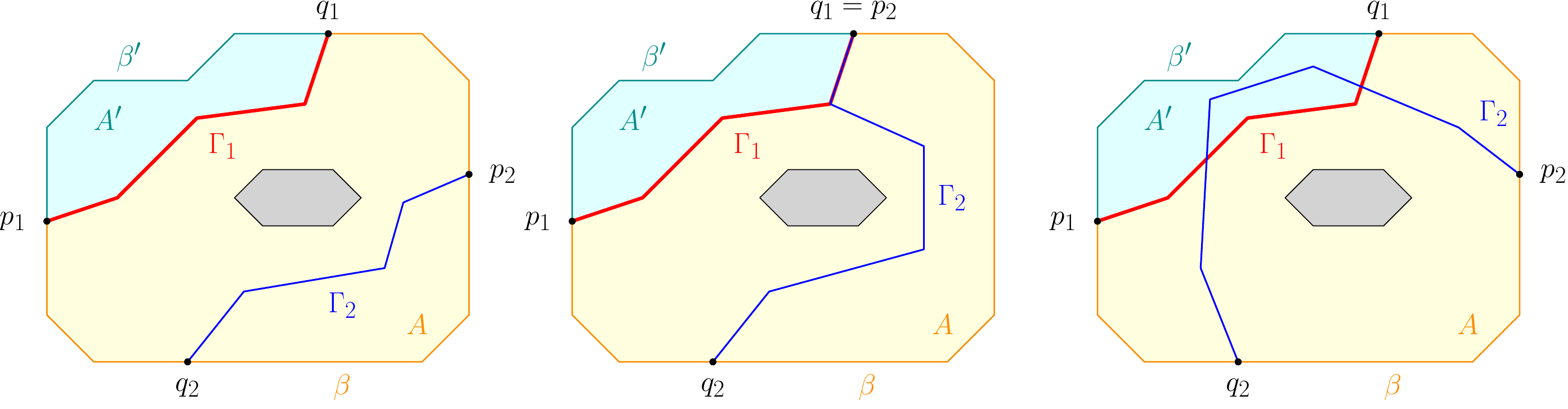}
\caption{Polylines $\Gamma_1$ (red) and $\Gamma_2$ (blue) in a region~$R$ with one hole (gray), with $p_1,q_1,p_2,q_2$ appearing clockwise along the outer boundary of~$R$.
The points $p_1$ and~$q_1$ split the outer boundary of~$R$ into the polylines~$\beta$ (orange), traversed clockwise from~$q_1$ to~$p_1$, and~$\beta'$ (cyan).
The two sides of~$\Gamma_1$ are shaded: $A$ is bounded by $\Gamma_1\cup\beta$, and $A'$ by $\Gamma_1\cup\beta'$.
(a)~Disjoint non-crossing polylines.
(b)~Non-crossing polylines with $q_1=p_2$ that share a segment.
(c)~Crossing polylines: $\Gamma_2$ is not contained in the closure of a side of~$\Gamma_1$, as it enters~$A'$ and returns to~$A$.}
\label{fig:non-crossing}
\end{figure}

Note that non-crossing polylines may share endpoints and even segments; in particular, every such polyline is non-crossing with itself.
See \Cref{fig:non-crossing} for an illustration.

\begin{lemma}
\label{lem:polyline-traverse}
Let $\Omega$ be an $(\mathcal{L}(X),\grain^1(X))$-anchored $(b,\dcal)$-diagram, and let $R$ be a $v$-homogeneous region of~$\Omega$ for some $v \in \dcal$.
Then one can assign to every two distinct points $p,q \in \grain(X)$ on the boundary of~$R$ a polyline $\Gamma_R(p,q) = \Gamma_R(q,p)$ connecting $p$ and~$q$ such that the following hold:
\begin{enumerate}
\item \label{item:polyline-traverse-order}
$\Gamma_R(p,q)$ is a simple polyline of order $\Oh(b^3)$, all its vertices belong to~$\grain(X)$, and its interior is contained in the interior of~$R$;
\item \label{item:polyline-traverse-non-crossing}
for all points $p_1,q_1,p_2,q_2 \in \grain(X)$ on the outer boundary of~$R$ such that $p_1 \neq q_1$, $p_2 \neq q_2$, and, going clockwise along the outer boundary of~$R$, we meet $p_1,q_1,p_2,q_2$ in this order, where $q_1 = p_2$ or $q_2 = p_1$ is allowed, the polylines $\Gamma_R(p_1,q_1)$ and $\Gamma_R(p_2,q_2)$ are non-crossing.
\end{enumerate}
\end{lemma}
\begin{proof}
Let $T(R)$ and the sets~$Y_c$ be as in \Cref{lem:skeleton-tree-construction}.
Let $p \in \grain(X)$ be a point on the boundary of~$R$.
If $p$ lies on a segment of~$V(R)$, then $p$ is an endpoint of this segment by \Cref{lem:V(R)-set-properties}\eqref{item:V(R)-set-interior}, and we set $\alpha(p) = p$.
Otherwise, we fix a cell~$c_p$ of~$R$ containing~$p$ and set $\alpha(p) = \alpha_{c_p}(p)$.
We define
\[
\Gamma_R(p,q) = p\alpha(p) \cup P(p,q) \cup \alpha(q)q,
\]
where $P(p,q)$ is the unique path in the tree $\bigcup T(R)$ connecting $\alpha(p)$ and~$\alpha(q)$.

We claim that every spoke $p\alpha(p)$ with $p \neq \alpha(p)$ intersects $\bigcup T(R)$ only at~$\alpha(p)$, and intersects any other such spoke at most at a common endpoint~$\alpha(p)$.
Indeed, for every cell~$c$ of~$R$, the segments of $T(R) \setminus V(R)$ and the spokes contained in~$c$ belong to~$S_c(Y)$, where $Y$ consists of~$Y_c$ and all points~$p$ with $c_p = c$.
Within~$c$, the claim follows from \Cref{lem:cell-spokes}.
Moreover, $p\alpha(p) \setminus \{p\}$ lies in the interior of~$c_p$, while $p$ lies on the boundary of~$R$, so $p\alpha(p)$ is disjoint from the segments contained in other cells.

\smallskip\noindent To prove \Cref{item:polyline-traverse-order}, note that by the claim, $\Gamma_R(p,q)$ is a simple polyline.
Since $\bigcup T(R)$ is a tree, the path $P(p,q)$ intersects every segment of~$T(R)$ in a connected (possibly empty) set, so it consists of at most $|T(R)|$ straight pieces.
Hence $\Gamma_R(p,q)$ consists of at most $|T(R)|+2$ segments, so its order is at most $|T(R)|+3|=\Oh(b^3)$.
Its vertices are $p$, $q$, $\alpha(p)$, $\alpha(q)$, and endpoints of segments of~$T(R)$, all of which belong to~$\grain(X)$.
The segments $p\alpha(p)$ and $\alpha(q)q$, except for $p$ and~$q$, lie in the interior of~$R$ by \Cref{lem:cell-spokes}\eqref{item:cell-spokes-interior}.
The only points of $\bigcup T(R)$ on the boundary of~$R$ are the endpoints of the segments of~$V(R)$, by \Cref{lem:V(R)-set-properties}\eqref{item:V(R)-set-interior} and Property~\ref{item:skeleton-C-interior}.
These points are leaves of $\bigcup T(R)$, so they can lie on $P(p,q)$ only as $\alpha(p) = p$ or $\alpha(q) = q$.

\smallskip\noindent To prove \Cref{item:polyline-traverse-non-crossing}, note that by the claim, $T^+ = \bigcup T(R) \cup \bigcup_p p\alpha(p)$ is a tree, so $\Gamma_R(p,q)$ is the unique simple polyline in~$T^+$ connecting $p$ and~$q$.
Let $\Gamma_i = \Gamma_R(p_i,q_i)$ for $i \in \{1,2\}$.
Since the order $p_2,q_2,p_1,q_1$ is also clockwise, it suffices to show that $\Gamma_2$ lies in the closure of a side of~$\Gamma_1$.
See \Cref{fig:non-crossing}(c) for the situation excluded below.
Let $\beta$ be the open part of the outer boundary of~$R$ traversed clockwise from~$q_1$ to~$p_1$, let $\beta'$ be the other open part, and let $A$ and~$A'$ be the sides of~$\Gamma_1$ bounded by $\Gamma_1 \cup \beta$ and $\Gamma_1 \cup \beta'$, respectively.

Suppose, for a contradiction, that $\Gamma_2 \not\subseteq \overline{A}$, and let $z$ be a point of~$\Gamma_2$ outside~$\overline{A}$.
Since $\Gamma_1 \subseteq \overline{A}$ and every endpoint of~$\Gamma_2$ lies on $\Gamma_1$ or on~$\beta \subseteq \overline{A}$, the point~$z$ is an interior point of~$\Gamma_2$ not lying on~$\Gamma_1$.
By \Cref{item:polyline-traverse-order}, $z$ lies in $\mathrm{int}(R) \setminus \Gamma_1 \subseteq A \cup A'$, and hence $z \in A'$.

Starting from~$z$, we traverse~$\Gamma_2$ in each of the two directions until we first reach a point of~$\Gamma_1$ or an endpoint of~$\Gamma_2$.
All points visited before this moment are interior points of~$\Gamma_2$ not lying on~$\Gamma_1$, so they lie in $\mathrm{int}(R) \setminus \Gamma_1$.
As they form a connected set containing~$z$, they all lie in~$A'$.
Hence the point at which a traversal stops belongs to the closure of~$A'$.
This point cannot be an endpoint of~$\Gamma_2$ that does not lie on~$\Gamma_1$: such an endpoint lies on~$\beta$, which is disjoint from the closure $A' \cup \Gamma_1 \cup \beta'$ of~$A'$.
Therefore both traversals stop at points $u$ and~$w$ of~$\Gamma_1$, and $u \neq w$, since $\Gamma_2$ is simple.

The part of~$\Gamma_2$ between $u$ and~$w$ intersects~$\Gamma_1$ only at $u$ and~$w$.
Together with the part of~$\Gamma_1$ between $u$ and~$w$, it forms a closed polyline in~$T^+$, contradicting the fact that $T^+$ is a tree.
\end{proof}

\section{Region decomposition}
\label{sec:region-decomp}

\subsection{Properties of the outer layer}

As sketched in the outline, a ``region decomposition'' (which will be defined in \cref{def:decomposition-d-dir}) used by the algorithm will heavily rely on a certain ``layering'' of the diagram where each layer, among others, has low outerplanarity. For this reason, the outer layer $\nabla R$ of a region~$R$ is of high relevance. So we start by proving two important properties of $\nabla R$. First, we show that for a simple region $R$ of bounded complexity, we can decompose each of $R$ and~$\nabla R$ into a small number of simple homogeneous regions.
\begin{lemma}\label{lem:nabla-into-simple-d-dir}
There exists a function $f_{\ref{lem:nabla-into-simple-d-dir}}(b) \in \Oh(b^4)$ with the following properties.
Let $k$ be an integer and let $R$ be a simple region of complexity at most $k$ in a $(b, \dcal)$-diagram. 
Then there exist collections ${\cal C}_R, {\cal C}_\nabla$ of simple homogeneous regions with the following properties:
\begin{enumerate}
    \item $R$ is an internally disjoint union of  ${\cal C}_R$.
    \item $\nabla R$ is an internally disjoint union of  ${\cal C}_\nabla$.
    \item For every region $F_1 \in {\cal C}_\nabla$ there exists a region $F_2 \in {\cal C}_R$ with $F_1 \subseteq F_2$,
    \item And $|{\cal C}_R|, |{\cal C}_\nabla| \le k\cdot f_{\ref{lem:nabla-into-simple-d-dir}}(b)$.
\end{enumerate}
\end{lemma}

\begin{proof}
    We define the function $f_{\ref{lem:nabla-into-simple-d-dir}}(b) = 6 \cdot \left(f_{\ref{lem:simplify-d-dir}}(b)\right)^2 \in \Oh(b^4)$.
    Let ${\cal C}_H$ be the family of at most~$k$ homogeneous regions whose disjoint union yield $R$.
    For each $J \in {\cal C}_H$ we apply \Cref{lem:simplify-d-dir} to replace $J$ with its decomposition into at most $f_{\ref{lem:simplify-d-dir}}(b)$ simple regions.
    This gives the family ${\cal C}_R$ of size at most $k\cdot f_{\ref{lem:simplify-d-dir}}(b)$ whose internally disjoint union is $R$ such that each element of this family is a simple homogeneous region.
    For a region $F \in {\cal C}_R$, define $ {\cal C}_\nabla(F)$ as the connected components of $F \cap \nabla R$.

    \begin{figure}[t]
        \centering
        \includegraphics[width=7cm]{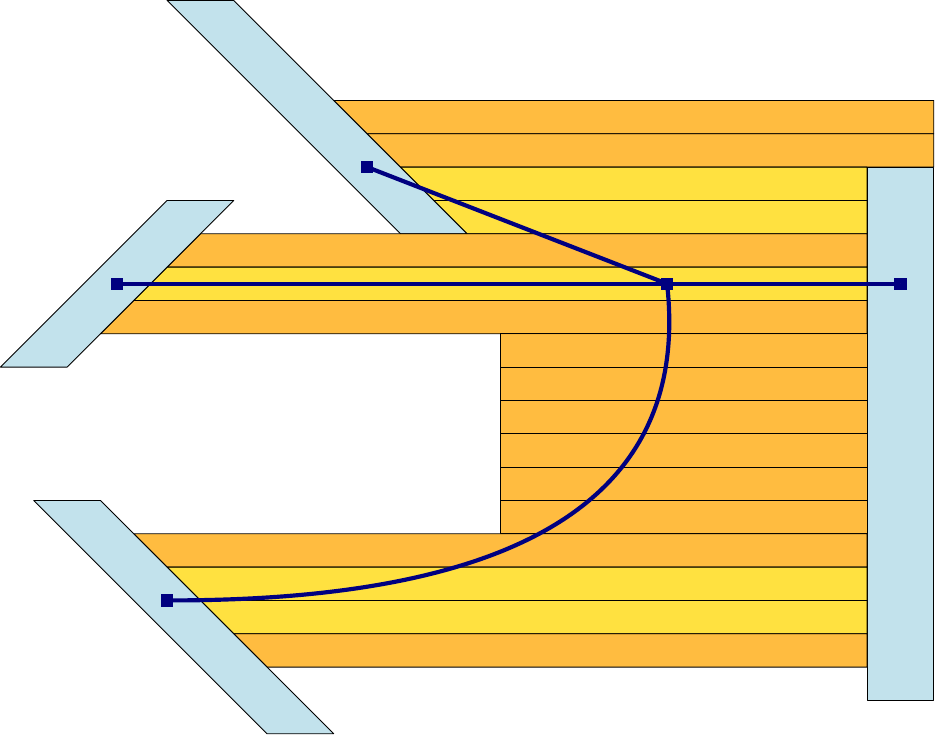}
        \caption{A simple region $R$ is partitioned into five homogeneous regions forming the family $\mathcal{C}_R$: four blue ones and a region $F$ in orange and yellow. All cells of $F$ belong the outer layer $\nabla F$ of $F$. In orange we have the intersection $F \cap \nabla R$, i.e., the cells of $F$ that belong to the outer layer of $R$, they form the family $\mathcal{C}_{\nabla}(F)$. Between any two orange regions consecutive along the boundary~$\partial F$ of~$F$, there is a blue region from $\mathcal{C}_R$ adjacent to some cell of $F$ between them---the corresponding plane graph $H$ is sketched in dark blue.} 
        \label{fig:outer-layer-complexity}
    \end{figure}

    We aim to estimate the sum $\sum_{F \in {\cal C}_R} |{\cal C}_\nabla(F)|$, by constructing a plane graph $H$ with node set ${\cal C}_R$ and edges given by adjacency of regions, we refer to \cref{fig:outer-layer-complexity} for an illustration.
    Euler's formula implies $|E(H)| \le 3 \cdot |V(H)| \le 3k \cdot f_{\ref{lem:simplify-d-dir}}(b)$.
    Fix $F \in {\cal C}_R$.
    We claim that if~$|{\cal C}_\nabla(F)| > 1$, then
    between each consecutive pair $F_1,F_2 \in {\cal C}_\nabla(F)$, region $F$ must touch some other $F' \in {\cal C}_R$.
    To see this, recall that no four cells can touch 
    in a diagram, so $\nabla F$ must contain at least one cell $c$ adjacent to $\partial F$ between $F_1,F_2$. It follows that $c \not\in \nabla R$ and so $c$ is adjacent to some cell $c' \in R \sm F$, justifying the claim.
    Also note that for every pair~$F_1, F_2$, the cell $c'$ belongs to a different region from $\mathcal{C}_R \setminus F$ as otherwise $F_1$ or $F_2$ would not belong to $\nabla R$. 
    So we infer that $|{\cal C}_\nabla(F)|$ is bounded by the degree of $F$ in $H$, or it equals 1 while its degree is zero, i.e., if $F$ is isolated (which is only possible when $F=R$).
    The sum of all~$|{\cal C}_\nabla(F)|$ is thus bounded by $2|E(H)| \le 6k \cdot f_{\ref{lem:simplify-d-dir}}(b)$.

    We obtain ${\cal C}_\nabla$ by decomposing each $J \in \bigcup_{F \in {\cal C}_R} {\cal C}_\nabla(F)$
    into simple regions, again with \Cref{lem:simplify-d-dir}.
    This incurs additional factor $f_{\ref{lem:simplify-d-dir}}(b)$.
    Clearly, each  $F_1 \in {\cal C}_\nabla$ has originated from decomposing $F_2 \cap \nabla R$ for some $F_2 \in {\cal C}_R$, implying condition (3).
\end{proof}

Second, we show that after the removal of the outer layer, a simple region of bounded complexity falls apart into a small number of simple connected components:
\begin{lemma}\label{lem:minus-nabla-d-dir}
There exists a function $f_{\ref{lem:minus-nabla-d-dir}}(b) \in \Oh(b^6)$ with the following properties.
Let $R$ be a simple region of complexity $k$ in a  $(b,  \dcal)$-diagram. 
Then  $R \sm \nabla R$ is an internally disjoint union of simple regions of total complexity $\le k \cdot f_{\ref{lem:minus-nabla-d-dir}}(b)$.
\end{lemma}
\begin{proof}
    We define the function $f_{\ref{lem:minus-nabla-d-dir}}(b) = f_{\ref{lem:break-d-dir}}(b) \cdot f_{\ref{lem:nabla-into-simple-d-dir}}(b) \in \Oh(b^6)$.

    We consider the collections ${\cal C}_R$ and ${\cal C}_\nabla$ from \Cref{lem:nabla-into-simple-d-dir}.
    Each of the two collections has at most $k\cdot f_{\ref{lem:nabla-into-simple-d-dir}}(b)$ elements. 
    And for every $F_1 \in {\cal C}_\nabla$ there exists a unique $F_2 \in {\cal C}_R$ with $F_1 \subseteq F_2$.
    Thus, if we remove from $F_2$ some cells internally disjoint from $F_1$, then $F_1$ is contained in the unique connected component of the remainder---we will use this property for the correctness of our approach below.    
    From the family ${\cal C}_R$ we construct a family  ${\cal C}_{R \sm \nabla R}$ of homogeneous regions partitioning $R \sm \nabla R$ as follows.
    Recall that ${\cal C}_\nabla$ is a partition of $\nabla R$ and ${\cal C}_R$ is a partition of $R$.
    For every region $F_1 \in {\cal C}_\nabla$ (one after another), we locate the unique $F_2 \in {\cal C}_R$ satisfying $F_1 \sub F_2$ and replace $F_2$ in ${\cal C}_R$ with the connected components of $F_2 \sm F_1$.
    Observe that for every $F_1 \in {\cal C}_\nabla$ at any moment at which $F_1$ is not processed yet, it is, first, contained in $\bigcup_{F_2 \in {\cal C}_R} F_2$ and second, since $F_1$ is connected, it is contained in precisely one $F_2 \in {\cal C}_R$ so the process is indeed correct.
    Let ${\cal C}_{R \sm \nabla R}$ denote the family obtained from ${\cal C}_R$ in the end of this process. 
    By \Cref{lem:break-d-dir}, every region in ${\cal C}_{R \sm \nabla R}$ is simple.
    Also, processing each $F_1 \in {\cal C}_\nabla$ increases the size of the family ${\cal C}_{R \sm \nabla R}$ by at most $f_{\ref{lem:break-d-dir}}(b) - 1$.
    So in the end we will obtain family ${\cal C}_{R \sm \nabla R}$ of size bounded by $|{\cal C}_R| + |{\cal C}_\nabla| \cdot (f_{\ref{lem:break-d-dir}}(b) - 1) \le k \cdot f_{\ref{lem:minus-nabla-d-dir}}(b)$.
    Recall that the union of regions from ${\cal C}_\nabla$ is $\nabla R$ so the union of regions from  ${\cal C}_{R \sm \nabla R}$ will be exactly ${R \sm \nabla R}$.
    Since every region in  ${\cal C}_{R \sm \nabla R}$ is homogeneous, this upper bounds the total complexity of the connected components of ${R \sm \nabla R}$.
\end{proof}

\subsection{Main decomposition lemmas}

To keep the layers of the future region decomposition of low outerplanarity, we will allow to sacrifice a small-weight fraction of an optimal solution. For this, we will sometimes take a simple homogeneous region (which potentially contributes a lot to outerplanarity) and replace it with a single dummy cell, i.e., remove all boundaries of the cells in this region except for those which belong to the outer boundary of the region. Then the dummy cell is a single face and contributes only one to outerplanarity.

Formally, a {\em contraction} of a $(b, \dcal)$-diagram is obtained by taking a family of pairwise internally disjoint (but possibly adjacent) simple homogeneous regions and replacing each of those regions with a {\em dummy cell} of weight zero.
Note that for a direction $v \in \dcal$, a union of $v$-cells is in general, not a $v$-cell. 
In fact, a dummy cell does not even have to be convex. 
Also note that the simplicity of each contracted region ensures that no dummy cell contains a hole. 
When computing the boundaries or the depth of a region, a dummy cell is treated as a single object.

A key ingredient, representing one step of the future decomposition, will be the so-called decomposing collection of a simple region:
\begin{definition}\label{def:decomposing-collection-d-dir}
    Let $R$ be a simple region in a $(b, \dcal)$-diagram and let $t$ be an integer.
    We say that an (ordered) collection $O, R_1, \dots, R_t$ is a \emph{decomposing collection} for $R$ if the following properties hold:
    \begin{enumerate}
        \item $R = O \cup R_1 \cup \dots \cup R_t$,
        \item $O$ is a region,
        \item $O$ contains $\nabla R$ as a subset,
        \item $R_1, \dots, R_t$ are pairwise disjoint simple regions,
        \item for every $i \in [t]$, the regions $R_i$ and $O$ are internally disjoint.
    \end{enumerate}
\end{definition}
The region $O$ should be thought of as an outer region of low outerplanarity while $R_1, \dots, R_t$ are the ``children'' of $R$ to be recursively decomposed.
To bound the number of children~$R_1, \dots, R_t$, in the definition of a region decomposition (cf.\ \cref{def:decomposition-d-dir}) we will ensure that each of the children $R_1, \dots, R_t$ is ``heavy''.
Formally, a region $Q$ in a $(b, \dcal)$-diagram $\Omega$ is called \emph{heavy} if 
\begin{itemize}
    \item it contains a cell from $S \cup L$,
    \item or it contains a cell adjacent to a cell from $S \cup L$ in $\Omega$,
    \item or it contains a cell such that $\Omega$ contains a comb attached to a base of this cell.
\end{itemize}
A region $Q$ is \emph{light} if it is not heavy.
In \cref{lem:number-of-heavy-nodes-d-dir} we will show that if each of the regions~$R_1, \dots, R_t$ is heavy, then their number $t$ is indeed bounded.

Now we are ready to formally define the region decomposition on which our algorithm relies:
\begin{definition}\label{def:decomposition-d-dir}
For integers $k_1, k_2$ and a simple region $R$ in a possibly contracted $(b, \dcal)$-diagram $\Omega$, a $(k_1, k_2)$-region decomposition of $R$ is pair $(T,\chi)$ where $T$ is a rooted tree and~$\chi$ is a function which maps every node in $V(T)$ to a region in $\Omega$ such that the following properties are satisfied:
\begin{enumerate}
    \item \label{def:decomposition:root-d-dir} For the root $r$ of $T$ we have $\chi(r) = R$.
    \item \label{def:decomposition:children-outside-outer-layer-d-dir} For every node $t \in V(T)$ with children $t_1,\dots, t_\ell$, 
    the ordered collection $\Bigl(\chi(t) \setminus \bigcup_{i \in [\ell]} \chi(t_i)\Bigr)$, $\chi(t_1), \dots, \chi(t_\ell)$ is a decomposing collection of $\chi(t)$. 
    \item \label{def:decomposition:comb-or-little-d-dir} 
    For every node $t \in V(T)$ with children $t_1,\dots, t_\ell$, each of $\chi(t_1), \dots, \chi(t_\ell)$ is heavy. 
    \item \label{def:decomposition:no-contractions-outer-layer-d-dir} For every node $t \in V(T)$, no contractions occur in $\nabla (\chi(t))$.
    \item \label{def:decomposition:number-of-children-d-dir} Each node $t \in V(T)$ has at most $k_1$ children.
    \item \label{def:decomposition:complexity-d-dir} For every node $t \in V(T)$, the region $\chi(t)$ has complexity $\le k_1$.
    \item \label{def:decomposition:depth-d-dir} 
    For every node $t \in V(T)$ with children $t_1,\dots, t_\ell$,
    the depth of $\chi(t) \setminus \bigcup_{i \in [\ell]} \chi(t_i)$ 
    is at most~$k_2$. 
    In particular, if $t$ is a leaf, then $\chi(t)$ has depth at most $k_2$.
\end{enumerate}
\end{definition}
For a possibly contracted $(b, \dcal)$-diagram $\Omega$, a \emph{$(k_1, k_2)$-region decomposition} of $\Omega$ is a $(k_1, k_2)$-decomposition of $\Omega$ treated as a region containing all cells of $\Omega$.

The main technical result of this section states that in any $(b, \dcal)$-diagram it is possible to contract some cells of small total weight so that the result admits a $(k, k)$-region decomposition for a bounded value of $k$:
\begin{restatable}{theorem}{thmDecomposition}
\label{thm:decomposition-theorem-d-dir}
For every $0 < \eps \leq 1$,
there exists a value $k = f_{\ref{thm:decomposition-theorem-d-dir}}(b, \eps) \in \Oh(b^8 \cdot {\frac 1 \eps})$ with the following property.
Every $(b, \dcal)$-diagram $\Omega$ admits a contraction obtained by contracting cells of total weight at most $\eps \cdot w(\Omega)$ such that there is a $(k, k)$-region decomposition of this contraction. 
\end{restatable}
The next subsection will be devoted to the proof of this theorem.
But before that, we prove the following important implication of this theorem.
It states that for a region decomposition of $\Omega$ we may additionally assume that the total weight of the outer layers of the non-root nodes is small. Our future algorithm will make use of this property to sacrifice those outer layers. To prove this property, we take the decomposition $(T, \chi)$ satisfying \cref{thm:decomposition-theorem-d-dir}, partition the nodes of $T$ into groups based on the remainder of their depth modulo $\lceil \frac 1 \eps \rceil$, and only keep the root of $T$ together with the nodes from the group with the lowest total weight of the outer layers. 
To obtain the desired tree $T'$, we suppress the paths of length at most $\lceil \frac 1 \eps \rceil$ consisting of discarded nodes of $T$.

\begin{lemma}\label{lem:decomp:baker-d-dir}
    For every $\eps \in (0,1)$, there exists a value $k = f_{\ref{lem:decomp:baker-d-dir}}(b, \eps) \in \Oh(b^8 \cdot ({\frac 1 \eps})^2)$ with the following property.
    Every $(b, \dcal)$-diagram $\Omega$ admits a contraction obtained by contracting cells of total weight at most $\eps \cdot w(\Omega)$ such that there is a $(k, k)$-region decomposition $(T', \chi')$ of this contraction
    rooted at $r \in V(T')$, such that $\sum_{t \in T' \sm \{r\}} w(\nabla(\chi'(t))) \le \eps \cdot w(\Omega)$.
    \end{lemma}
\begin{proof}
    %
    Let $k = f_{\ref{lem:decomp:baker-d-dir}}(b, \eps) \coloneqq (\lceil1/\varepsilon\rceil + 1) \cdot f_{\ref{thm:decomposition-theorem-d-dir}}(b,  \varepsilon) \in \Oh(b^8 \cdot ({\frac 1 \eps})^2)$. 
    Consider a contraction, say~$\contraction$, of $\Omega$ contracting cells of total weight $\leq \varepsilon \cdot w(\Omega)$ together with a $(f_{\ref{thm:decomposition-theorem-d-dir}}(b, \eps), f_{\ref{thm:decomposition-theorem-d-dir}}(b, \eps))$-region decomposition, say $\decomposition = (T, \chi)$, of $\contraction$ satisfying~\cref{thm:decomposition-theorem-d-dir}.
    Let $r$ denote the root of $T$.
    We will now show how to change $\decomposition$ to obtain a decomposition of the same contraction $\contraction$ of $\Omega$ satisfying the desired conditions.

    Let $h \coloneqq \lceil 1/\varepsilon \rceil$.    
    For every $0 \leq i \leq h - 1$ we define the set $Q_i$ of all nodes $t$ in $T$ other than the root $r$ whose depth has the remainder $i$ modulo $h$.
    And we define the set 
    $U_i = \bigcup_{t \in Q_i} \nabla(\chi(t))$.
    Observe that by property \ref{def:decomposition:children-outside-outer-layer-d-dir}, for any two nodes $x$ and $y$ of $T$ such that $x \neq y$ and $x$ is an ancestor of $y$ in $T$, we have $\chi(y) \subseteq \chi(x) \setminus \nabla(\chi(x))$.
    And 
    for any two nodes $x$ and $y$ incomparable in terms of the ancestor-descendant relation in $T$, the regions $\chi(x)$ and $\chi(y)$ are disjoint.
    Altogether, the sets $U_0, \dots, U_{h-1}$ are pairwise disjoint.
    Hence, by definition of~$h$ there exists an index $j \in \{0, \dots, h-1\}$ such that $w(U_j) \leq \varepsilon \cdot w(\Omega)$.
    To obtain the new decomposition we, informally speaking, will only keep the nodes from $Q_j$ as well as the root~$r$ and ``merge'' the paths of length at most $h$ that ``live'' between those nodes.
    
    Formally we define the pair $\decomposition' = (T', \chi')$ as follows.
    To simplify the definition, let $L_0 = \{r\}$ and let $L_1, \dots, L_z$ (for some $z \in \mathbb{N}$) be the partition of $Q_j$ by the depth in $T$ so that the depth increases from $L_1$ to $L_z$.
    The rooted tree $T'$ has the node set $Q_j \cup \{r\}$, the root $r$, and for every $i \in [z]$ and every node $w \in L_i$, the parent of $w$ is the unique node in $L_{i-1}$ that is an ancestor of $w$ in $T$.
    The mapping $\chi'$ is simply the restriction of $\chi$ to the nodes of $T'$, i.e., $\chi'(t) = \chi(t)$ for every node $t$ of $T'$.
 
    Then we have:
    \[
        \sum_{t \in T' \setminus \{r\}} w(\nabla(\chi(t)) = w(U_j) \leq \varepsilon \cdot w(\Omega).
    \]
    So it remains to show that $\decomposition'$ is a $(k, k)$-decomposition of $\contraction$ (cf. \cref{def:decomposition-d-dir}).
    The property \ref{def:decomposition:root-d-dir} from \cref{def:decomposition-d-dir} clearly holds.
    Recall for any two nodes $x$ and $y$ of $T$ such that $x \neq y$ and $x$ is an ancestor of $y$ in $T$, we have $\chi(y) \subseteq \chi(x) \setminus \nabla(\chi(x))$, and 
    for any two nodes $x_1$ and $x_2$ that are not in an ancestor-descendant relation, the regions $\chi(x_1)$ and $\chi(x_2)$ are disjoint. 
    So property \ref{def:decomposition:children-outside-outer-layer-d-dir} is also satisfied by $\decomposition'$.
    The properties \ref{def:decomposition:comb-or-little-d-dir}, \ref{def:decomposition:no-contractions-outer-layer-d-dir}, and \ref{def:decomposition:complexity-d-dir} are trivially satisfied as well as they are satisfied by $\decomposition$.
    And it remains to argue that the properties \ref{def:decomposition:number-of-children-d-dir} and \ref{def:decomposition:depth-d-dir} hold.

    To bound the degree of $T'$, consider an arbitrary non-leaf node $x$ of $T'$.
    By construction, there exists an index $i \in [z]$ so that all children of $x$ belong to $L_i$.
    Since all nodes in $L_i$ have the same depth in $T$, no two distinct nodes from $L_i$ are in ancestor-descendant relation in $T$.
    So, as noted above, the regions $\chi(y_1)$ and $\chi(y_2)$ are disjoint for every $y_1 \neq y_2 \in L_i$.
    Since $\decomposition$ satisfies property \ref{def:decomposition:comb-or-little-d-dir}, for every $y \in L_i$, the region $\chi(y)$ 
    is heavy.
    Recall that if a region is heavy, then any region containing it as a subset is also heavy.
    So \cref{lem:number-of-heavy-nodes-d-dir} (proven below and bounding the number of pairwise disjoint heavy regions), in particular, implies that we have $|L_i| \leq f_{\ref{lem:number-of-heavy-nodes-d-dir}}(b)$.
    By checking the definitions of the following functions, one can verify that we have $|L_i| \leq f_{\ref{lem:number-of-heavy-nodes-d-dir}}(b) \leq f_{\ref{lem:one-step-of-the-decomposition-d-dir}}(b, \eps) \leq f_{\ref{thm:decomposition-theorem-d-dir}}(b,\eps) \leq f_{\ref{lem:decomp:baker-d-dir}}(b, \varepsilon)$, i.e., property~\ref{def:decomposition:number-of-children-d-dir} applies.
    To show that property \ref{def:decomposition:depth-d-dir} holds as well, 
    we will use the following claim:
    \begin{claim}\label{claim:depth-remove-j-th-ancestors-d-dir}
        Let $x$ be a non-leaf node of $T$ and let $j > 0$ be an integer.
        Let $A_j$ denote the set of all nodes of depth exactly $j$ together with the leaves of depth at most $j$ in the subtree of $T$ rooted at $x$---we emphasize that the depth here is measured relative to the root $x$ of this subtree.
        Then $\chi(x) \setminus \bigcup_{y \in A_j} \chi(y)$ has depth at most $j \cdot f_{\ref{thm:decomposition-theorem-d-dir}}(b,\eps)$.
    \end{claim}
    \begin{innerproof}
        We prove the statement by induction.
        Since $x$ is not a leaf, the set $A_1$ is precisely the set of children of $x$ and the claim holds since $\decomposition$ satisfies property~\ref{def:decomposition:depth-d-dir}.
        So now let $j \geq 1$ be arbitrary but fixed. 
        By definition $A_{j+1}$ is obtained from $A_j$ as follows.
        For every non-leaf node $w \in A_j$, replace $w$ by the set, say $X_w$, of its children in $T$.
        By definition, the regions $(\chi(v))_{v \in X_w}$ are simple disjoint subsets of $\chi(w) \setminus \nabla(\chi(w))$.
        Thus, we can bound the depth of $\chi(x) \setminus \bigcup_{y \in A_{j+1}} \chi(y)$ as follows.
        First, by induction hypothesis, the depth of $\chi(x) \setminus \bigcup_{y \in A_{j}} \chi(y)$ is at most $j \cdot f_{\ref{thm:decomposition-theorem-d-dir}}(b,  \eps)$.
        So starting with $\chi(x)$, in at most that many iterations of removing some (not necessarily all) cells from the outer layer, we can obtain the family of regions $(\chi(y))_{y \in A_j}$.
        And then, since $T$ satisfies property~\ref{def:decomposition:depth-d-dir}, for every non-leaf node $w$ from $A_j$, it takes at most $f_{\ref{thm:decomposition-theorem-d-dir}}(b, \eps)$ further iterations to obtain the family $(\chi(v))_{v \in X_w}$ from $\chi(w)$.
        Recall that the sets $(\chi(y))_{y \in A_j}$ are disjoint (as the corresponding nodes are pairwise incomparable in terms of ancestor-descendant relation) so in fact, it takes at most $f_{\ref{thm:decomposition-theorem-d-dir}}(b,\eps)$ iterations in total (and not per non-leaf node $w \in A_j$) to obtain the family $(\chi(y))_{y \in A_{j+1}}$.
        So the claim holds for~$j+1$.
    \end{innerproof}
    Finally, consider an arbitrary node $x$ of $T'$.
    If $x$ is a leaf of $T$, $\chi(x)$ has the depth at most $f_{\ref{thm:decomposition-theorem-d-dir}}(b, \eps)$ by property~\ref{def:decomposition:depth-d-dir}. 
    Otherwise, let $X_x$ denote the (possibly empty) set of the children of $x$ in $T'$.
    We aim at bounding the depth of $\chi(x) \setminus \bigcup_{y \in X_x} \chi(y)$.
    We define the value $h_x$ as
    \[
        h_x =
        \begin{cases}
            h & \text{if } x \neq r \text{ or } j = 0 \\
            j & \text{if } x = r \text{ and } j \neq 0. \\
        \end{cases}
    \]
    Let $A_{h_x}$ be the set of all nodes of depth exactly $h_x$ as well as the leaves of depth at most $h_x$ in the subtree of $T$ rooted at $x$.
    Observe that we have $X_x \subseteq A_{h_x}$ by construction of the tree $T'$ together with the choice of $h_x$.
    Thus we can bound the depth of $\chi(x) \setminus \bigcup_{y \in X_x} \chi(y)$ as follows.
    We start with $\chi(x)$.
    First, by the above claim, it takes at most $h_x \cdot f_{\ref{thm:decomposition-theorem-d-dir}}(b, \eps)$ iterations of removing (some) cells of the outer layer to reach $\bigcup_{y \in A_{h_x}} \chi(y)$.
    Every element of $A_{h_x} \setminus X_x$ is a leaf of $T$ so by property~\ref{def:decomposition:depth-d-dir} of $\decomposition$, for every $y \in A_{h_x} \setminus X_x$, further $f_{\ref{thm:decomposition-theorem-d-dir}}(b, \eps)$ iterations suffice to eliminate $\chi(y)$.
    The family $(\chi(y))_{y \in A_{h_x}}$ consists of pairwise disjoint sets (due to the incomparability of the corresponding nodes in $T$) so the depth of~$\chi(x) \setminus \bigcup_{y \in X_x} \chi(y)$ is bounded by $(h+1) \cdot f_{\ref{thm:decomposition-theorem-d-dir}}(b, \eps)$.
    This proves that $\decomposition'$ indeed satisfies the required conditions.
\end{proof}

\subsection{Auxiliary lemmas}
To prove the decompositional \cref{thm:decomposition-theorem-d-dir}, we start with some definitions and technical lemmas.
For a direction $v \in \dcal$, a region $Q$ in a $(b,  \dcal)$-diagram is called \emph{$v$-mixed} if it does not contain any $v$-cell.
Let $R$ be a simple region in a $(b,  \dcal)$-diagram and let $v \in \cal{D}$ be a direction.
We define the graph~$G_R^v$ whose node set consists of all maximal non-empty~$v$-homogeneous regions of $R$ as well as all maximal non-empty~$v$-mixed regions of $R$, 
and the edge set is determined by the adjacencies between those regions.
Observe that because no four cells touch (cf.\ property~\ref{item:no-four-cells-touch} in \Cref{def:diagram-cells}), any two adjacent regions share a straight-line segment of positive length. 
First, this implies that no two maximal $v$-homogeneous (resp.~$v$-mixed) regions of~$R$ share a point---in particular, the graph $G_R^v$ is bipartite.
Second, if two $v$-homogeneous (resp.\ $v$-mixed) regions in $R$ share a point, then they are contained in the same maximal $v$-homogeneous (resp.\ $v$-mixed) region of $R$---we will actively use this property in the proofs.
We sometimes call $v$-mixed regions \emph{mixed} if $v$ is clear from the context.
First, we show that the graph $G_R^v$ is, in fact, a tree:
\begin{lemma}\label{lem:g-r-is-a-tree-d-dir}
    For a simple region $R$ in a $(b,   \dcal)$-diagram and a direction $v \in \cal{D}$, the graph~$G^v_R$ is a tree.
\end{lemma}
\begin{proof}
    Because $R$ is a region, the graph $G^v_R$ is connected and it remains to prove acyclicity.
    Let $H$ be a plane graph whose embedding consists of the boundaries of all maximal $v$-homogeneous and all maximal $v$-mixed regions of $R$,  
    i.e., there is a vertex for every bend of those boundaries as well as for every endpoint of a maximal segment shared by those boundaries, and there is an edge for every straight-line segment between two bends/such endpoints.
    Let $H^D$ denote a plane graph which is a dual graph of $H$. 
    Since the region $R$ is simple (i.e., contains no holes), the inner faces of~$H$ are precisely the nodes of $G_R^v$. 
    Furthermore, no four cells touch in the diagram (cf.\ property~\ref{item:no-four-cells-touch}) 
    so any two touching inner faces of $H$ share an edge.
    Thus, the graph~$G_R^v$ is obtained from $H^D$ by removing the outer face (together with incident edges) and eliminating multi-edges.

    So the graph $H^D$ without the outer face of $H$ is also bipartite.
    Now suppose $G^v_R$ contains a cycle.
    Then $H^D$ also contains a cycle of length more than two such that all nodes on it are inner faces of $H$.
    Due to the bipartiteness this cycle has length at least four.
    Thus, the plane graph $H^D$ without the outer face also contains a cycle of length at least four bounding an inner face of $H^D$.
    Since $H^D$ is the dual graph of $H$, the graph $H$ contains a vertex of degree at least four, i.e., there is a point in the diagram shared by four cells contradicting the definition of a diagram (cf.\ property \ref{item:no-four-cells-touch}).
\end{proof}

Next we prove a bound on the number of heavy nodes in the tree $G^v_R$ and, more generally, in a family of such graphs satisfying some disjointness preconditions.
This result will, in particular, later be used to bound the number of children of any node of the region decomposition (cf.\ \cref{def:decomposition-d-dir} property~\ref{def:decomposition:comb-or-little-d-dir}).
\begin{lemma}\label{lem:number-of-heavy-nodes-d-dir}
    There exists a function $f_{\ref{lem:number-of-heavy-nodes-d-dir}}(b) \in \Oh(b^2)$ with the following property.
    Let~$R_1, \dots, R_t$ be internally disjoint simple regions in a $(b,   \dcal)$-diagram $\Omega$ and let $v \in \dcal$ be a direction. 
    Then in total the graphs in the family $(G_{R_i}^v)_{i \in [t]}$ contain at most 
    $f_{\ref{lem:number-of-heavy-nodes-d-dir}}(b)$
    heavy nodes. 
\end{lemma}
\begin{proof}
    The regions $R_1, \dots, R_t$ are internally disjoint so every cell of $\Omega$ belongs to at most one of those regions.
    By definition of $\ell$ (cf.\ \cref{def:ell}), there are at most $\ell$ nodes of~$G_{R_1}^v, \dots, G_{R_t}^v$ containing a cell from $S$ and at most $\ell$ nodes of $G_{R_1}^v, \dots, G_{R_t}^v$ containing a cell from $L$---recall that we have $\ell \in \Oh(b^2)$.
    Further, every cell from $S \cup L$ is a $\cal{D}$-polygon so it contains at most $2d$ sides, and every side of this cell is contained in a side of a cell from $C$.
    Therefore, there are at most $2 d \cdot 2 \ell$ cells in~$\Omega$ adjacent to cells from $S \cup L$, i.e.,
    there are at most $2 d \cdot 2 \ell$ nodes of $G_{R_1}^v, \dots, G_{R_t}^v$ adjacent to a cell from $S \cup L$.
    Finally, only cells from $C$ are contained in combs, every cell from $C$ participates in at most $2d$ combs (namely, at most once with each of its sides), and by \cref{lem:area-of-a-comb-d-dir}, every comb has the area of at least $\gamma$.
    Hence, there exist at most $2d \cdot b^2 / \gamma$ cells in $R_1 \cup \dots \cup R_t$ to which combs are attached.
    Because $d$ and $\gamma$ are fixed by $\dcal$, the graphs in the family~$(G_{R_i}^v)_{i \in [t]}$ contain at most $\Oh(b^2)$ heavy nodes as claimed.
\end{proof}

The following two technical lemmas show that if for two adjacent nodes $A$ and $A'$ of $G^v_R$, the region $A$ is surrounded by $A'$, then the surrounded node $A$ is heavy. 
To show this, in the next lemma we start with the case that $A$ is homogeneous.
The adjacency of $A$ and~$A'$ implies that their boundaries share a straight-line segment. 
We show that, in fact, the outer boundary of $A$ is precisely the boundary of the corresponding hole of $A'$ (see \cref{fig:homogeneous-surrounded}).
From this we deduce that the adjacency of $A$ and $A'$ necessarily involves a cell from $S \cup L$ or a comb.
\begin{lemma}\label{lem:homogeneous-region-surrounded-homogeneous-d-dir}
    Let $R$ be a simple region in a $(b,   \dcal)$-diagram $\Omega$, let $v \in \cal{D}$ be a direction, and let $A$ and $A'$ be two nodes of $G_R^v$ with the following properties:
    $A'$ is not simple, $A$ is contained inside one of the holes of $A'$, and $A$ and $A'$ are adjacent.
    If $A$ is $v$-homogeneous, then $A$ is heavy. 
\end{lemma}
\begin{proof}
    \begin{figure}[t]
        \centering
        \includegraphics[width=13cm]{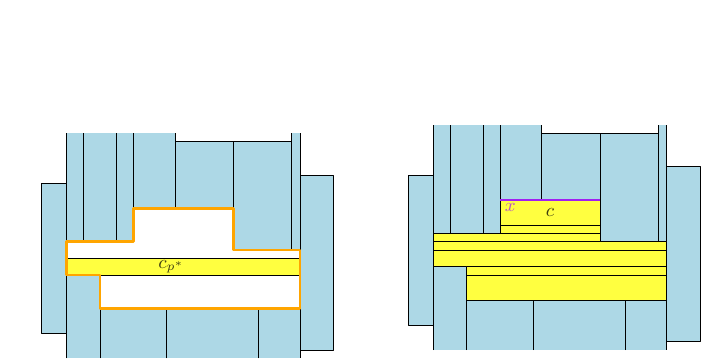}
        \caption{On the left: The maximal $(1, 0)$-mixed region $A'$ (in blue) contains a hole and there is a $(1,0)$-cell (i.e., a horizontal cell) $c_{p^*}$ adjacent to $A'$ that is contained inside this hole. The cell $c_{p^*}$ belongs to some maximal $(1,0)$-homogeneous (i.e., horizontal) region $A$. Along the orange boundary of the hole, the maximal mixed region $A'$ can only be adjacent to horizontal cells due to its maximality. On the right: All~$(1, 0)$-cells adjacent to the orange boundary belong to the same maximal horizontal region as $c_{p^*}$, namely to $A$ (in yellow). Thus, the ``topmost'' of these cells $c$ has a comb attached to it, or it is adjacent to a cell from $S \cup L$ along its purple base $x$. So $A$ is heavy.} 
        \label{fig:homogeneous-surrounded}
    \end{figure}

    We refer to \cref{fig:homogeneous-surrounded} for an illustration.
    Because $A$ is $v$-homogeneous, it contains no cells from $S \cup L$.
    If $A$ is adjacent to a cell from $S \cup L$ the claim follows immediately.
    So in the remainder we may assume that this is not the case.
    Because $A$ is $v$-homogeneous and $A'$ is adjacent to $A$ in $G_R^v$, the region $A'$ is $v$-mixed, i.e., it contains no $v$-cells, and it is maximal with such property.

    Let $\beta$ be a hole boundary of $A'$ such that $A$ is contained inside the area enclosed by~$\beta$, and let $R_\beta$ denote the area bounded by $\beta$.
    Since $\beta$ is a hole boundary of $A'$, $A'$ is a region, i.e., connected, and no four cells touch in $\Omega$, no cell from $A'$ is contained inside $R_\beta$.
    The region $R$ is simple so for every point $p$ of $\beta$, there exists a cell inside $R_\beta$ such that $p$ lies on the boundary of this cell. 
    
    We now argue that each such cell belongs to the region $A$. 
    For this let $p$ be an arbitrary point on $\beta$ and let $c_p$ be a cell inside $R_\beta$ such that $p$ belongs to the boundary of $c_p$.
    Let us remark that since $p$ belongs to a boundary of a cell from $A'$ and no four cells touch in the diagram, there exist at most two such cells $c_p$ and each of them has the following property.
    The cell $c_p$ inside $R_\beta$ does not belong to $A'$ since $\beta$ is a hole boundary of $A'$.
    Furthermore, since $p$ belongs to the boundary of $A'$, and $A'$ is a maximal $v$-mixed region, if $c_p$ would not be a $v$-cell, it would belong to the same maximal $v$-mixed region $A'$.
    So $c_p$ is a $v$-cell.
    Further, all the cells $c_p$ (for $p$ on $\beta$) belong to the same maximal $v$-homogeneous region as we can follow the polyline $\beta$ to reach one of these cells from any other: this indeed ensures connectivity because no four cells touch in $\Omega$ (cf.\ property~\ref{item:no-four-cells-touch}).
    Finally, recall that $A$ and $A'$ are adjacent, hence there is a point, say $p^*$, on $\beta$ and a cell $c_{p^*} \in A$ such that $p^*$ belongs to the boundary of $c_{p^*}$.
    Therefore, all the cells $c_p$ (for $p$ on $\beta$) belong to the same maximal $v$-homogeneous region $A$. 
    Let now $A^*$ denote the union of such cells.
    As just argued, $A^*$ is a region, it is a subset of $A$, and its outer boundary is precisely $\beta$.

    Because all cells in $A^*$ are $v$-cells, each base of a cell in $A^*$ is parallel to $v$.
    Let~$v^\perp$ be a vector of non-zero length perpendicular to $v$.
    So the projection of each base of a cell from $A^*$ to a line parallel to $v^\perp$ is a single point. 
    Over all bases of cells from $A^*$ let $x$ be a base whose projection is maximal in direction $v^\perp$, 
    and let $c \in A^*$ be a cell one of whose bases is $x$.
    We claim that $x$ is contained in the outer boundary $\beta$ of $A^*$.
    For the sake of contradiction suppose there is a cell $c' \neq c$ in $A^*$ whose boundary contains an internal point of $x$.
    Because no four cells touch (cf.\ property~\ref{item:no-four-cells-touch}), a base of~$c'$ shares a straight-line segment with $x$.
    But then the other base of $c'$ is larger in direction $v^\perp$ than $x$---a contradiction to the choice of $x$.
    
    Now consider the set $Q$ of all cells adjacent to $c$ along the interior of $x$.
    Because $x$ is contained in the hole boundary $\beta$ of $A'$ and no four cells touch, all cells of $Q$ belong to $A'$, i.e., none of them is a $v$-cell.
    Further, recall that no cell of $A$ is adjacent to cell from $S \cup L$ so no cell in $Q$ is a cell from $S \cup L$.
    Therefore, $c$ and $Q$ form a comb attached to $c$ along its base $x$.
    Since $c$ is contained in $A$, the region $A$ is indeed heavy.
\end{proof} 

From this we derive the general case, namely when the surrounded node is also allowed to be mixed. 
For this, we show that if a surrounded node of $G_R^v$ is mixed, then it contains a homogeneous node of $G_R^w$ for some $w \in \dcal$ as a subset. This homogeneous node is then heavy by the previous lemma.
\begin{lemma}\label{lem:homogeneous-region-surrounded-d-dir}
    Let $R$ be a simple region in a $(b,   \dcal)$-diagram, let $v \in \cal{D}$ be a direction, and let $A$ and $A'$ be two nodes of $G_R^v$ with the following properties:
    $A'$ is not simple, $A$ is contained inside one of the holes of $A'$, and $A$ and $A'$ are adjacent.
    Then $A$ is heavy. 
\end{lemma}
\begin{proof}
    If $A$ is $v$-homogeneous, then the claim follows by \cref{lem:homogeneous-region-surrounded-homogeneous-d-dir}.
    So we may assume that~$A$ is $v$-mixed.
    Then $A'$ is $v$-homogeneous.
    If $A$ contains a cell from $S \cup L$, then $A$ is heavy as claimed.
    Otherwise, because $A$ and $A'$ are adjacent and $A$ is non-empty, there exists a direction~$w \neq v \in \mathcal{D}$ such that $A$ contains a $w$-cell, say $c_A$, adjacent to a cell, say $c_{A'}$, from~$A'$.
    So let $A_w$ be a maximal $w$-homogeneous region in $R$ containing $c_A$.
    Then $A_w$ is a subset of $A$.
    And let $A'_w$ be the maximal $w$-mixed region of $R$ containing $A'$.
    Note that because $A'$ is a $v$-homogeneous region, it is also $w$-mixed so $A'_w$ is well-defined.
    Now $A_w$ and $A'_w$ are two nodes of $G^w_R$, $A'_w$ is not simple, $A_w$ is contained in one of the holes of $A'_w$, the regions $A_w$ and $A'_w$ are adjacent due to adjacent cells $c_A$ and $c_{A'}$, and $A_w$ is $w$-homogeneous.
    Then by \cref{lem:homogeneous-region-surrounded-homogeneous-d-dir}, the region $A_w$ is heavy.
    The inclusion $A_w \subseteq A$ implies that $A$ is also heavy.
\end{proof}

The next lemma states that for a light $v$-homogeneous node $A$ and an edge $(A, A')$ of~$G_R^v$, every cell of $A$ has a leg (i.e., a non-base side) not adjacent to~$A'$. This property will be one of the crucial ingredients in the construction of a region decomposition. In particular, it implies that if~$A$ is a leaf of the tree~$G_R^v$, i.e., $A'$ is its only neighbor, then every cell of~$A$ contains a leg non-adjacent to any other cell.
In this case, the simplicity of the region $R$ guarantees that every cell of $A$ belongs to the outer layer $\nabla R$, and the region $A$ contributes only one to outerplanarity.

\begin{restatable}{lemma}{lemmaFreeLeg}
\label{lem:light-edge-shorter-side-d-dir}
    Let $R$ be a simple region in a $(b,   \dcal)$-diagram, let $v \in \mathcal{D}$, and let $(A,A')$ be an edge of $G^v_R$ such that the region $A$ is light and $v$-homogeneous.
    Then for every cell $c \in A$, there exists a leg of $c$ not adjacent to $A'$.
\end{restatable}

\begin{proof}[Sketch]
    \begin{figure}[t]
        \centering
        \includegraphics[width=12cm]{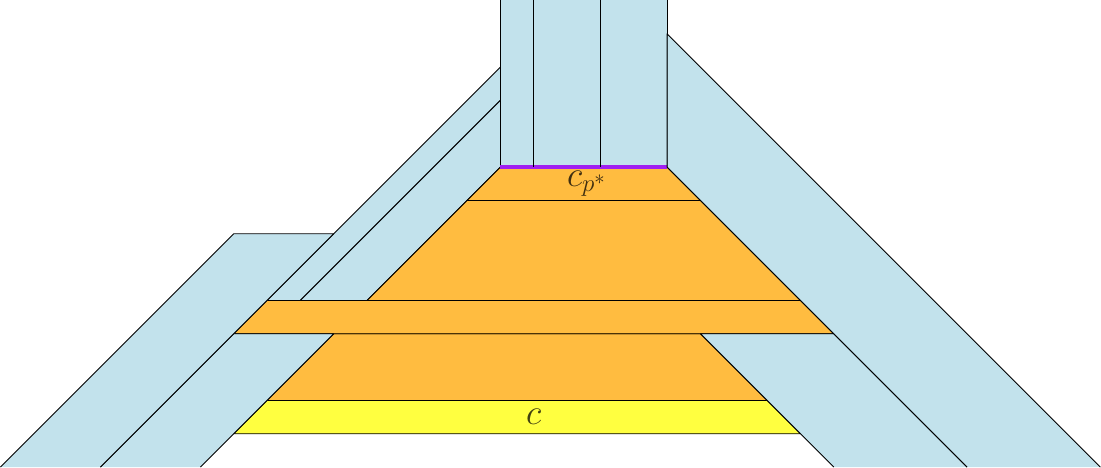}
        \caption{A sketch of a simple region $R$. In orange and yellow a $(1,0)$-homogeneous (i.e., horizontal) region~$A$. All legs of the cell $c$ (in yellow) are adjacent to a maximal $(1, 0)$-mixed region~$A'$ (in blue). Because~$A'$ is connected and there are no holes in $R$, the boundary of~$A'$ has to contain a base (in purple) of some cell $c_{p^*}$ implying that $c_{p^*}$ is adjacent to a cell from $S \cup L$ or to a comb. So $A$ is heavy.} 
        \label{fig:light-node-legs}
    \end{figure}

    For the sake of contradiction suppose that such a leg does not exist for some cell~$c \in A$.
    Then we consider the bases $x_1$ and $x_2$ of the cell $c$ and the two legs $l$ and $r$ of~$c$ preceding and following, respectively, $x_1$ on the boundary of $c$.
    Even though the formal proof deferred to \cref{sec:technical} is quite technical, we essentially proceed as follows.
    If $A$ is contained inside a hole of $A'$, then it would be heavy by \cref{lem:homogeneous-region-surrounded-homogeneous-d-dir} leading to a contradiction.
    So~$A$ is adjacent to the outer boundary of $A'$.
    Because this boundary touches both legs $l$ and~$r$, it separates at least one of the bases $x_1$ and $x_2$ of $c$ from the outer layer $\nabla R$ (see \cref{fig:light-node-legs} for an illustration).
    We show that, in fact, this boundary also separates a base $x^*$ of some cell $c_{p^*} \in \nabla A$  from the outer layer~$\nabla R$, and furthermore we use the maximality of the $v$-homogeneous region to ensure that the cell~$c_{p^*}$ is non-adjacent to cells from~$A$ along~$x^*$. 
    The region $R$ contains no holes so every point on $x^*$ is then adjacent to some non-$v$-cell (i.e., a cell outside $C_v$).
    Hence, the adjacency along~$x^*$ involves a cell from~$S \cup L$ or a comb contradicting the lightness of $A$.
\end{proof}


The following lemma will later be useful to bound the depth of the ``outer region'' obtained in one step of region decomposition in the proof of \cref{lem:one-step-of-the-decomposition-d-dir}:
\begin{lemma}\label{lem:depth-lemma-for-B-d-dir}
    Let $R$ be a simple region in a possibly contracted diagram.
    Let $A_0 = \nabla R$, let $t$ be an integer, and let $A_1, \dots, A_t$ be pairwise internally disjoint regions in $R$, each internally disjoint from $\nabla R$, with the following property for every $i \in [t]$:
    $A_i$ is either a single dummy cell sharing a point with $A_0 \cup \dots \cup A_{i-1}$, or it is a union of not contracted cells such that each of these cells shares a point with $A_0 \cup \dots \cup A_{i-1}$.
    Then $A_0 \cup \dots \cup A_t$ is a region of depth at most $t + 1$.
\end{lemma}

\begin{proof}
    We claim that if we iteratively (starting with iteration $0$) remove the outer layer of $A_0 \cup \dots \cup A_t$, then for every $i \in [t]_0$, every cell of $A_i$ will be removed in some iteration~$j$ with~$j \leq i$---from this the statement of the lemma follows as every cell of $A_0 \cup \dots \cup A_t$ is then removed in one of the iterations $0, 1, \dots, t$.
    If $R$ is empty, the claim trivially holds.
    Otherwise, we prove it by induction.
    The claim is true for $i = 0$ as $A_0 = \nabla R$, i.e., the outer layer of $R$.
    Let now the claim be true for some $i \in [t-1]_0$.
    We distinguish the cases based on the ``type'' of $A_{i+1}$: only two are possible by assumption on $A_{i+1}$.
    If $A_{i+1}$ is a dummy cell, by assumption it has a point, say $p$, shared with $A_0 \cup \dots \cup A_i$.
    Recall that by definition of the depth of the contracted regions, a dummy cell is removed ``at once''.
    Thus, in the iteration $i+1$ either the dummy cell $A_{i+1}$ was already removed before, or the point $p$ lies on the outer boundary---indeed, by induction, the region $A_0 \cup \dots \cup A_i$ was completely removed in iterations $0, \dots, i$---and therefore, the dummy cell $A_{i+1}$ is removed in the iteration $i+1$.
    So it remains to consider the case that~$A_{i+1}$ is a union of not contracted cells and every cell in~$A_{i+1}$ shares a point with $A_0 \cup \dots \cup A_i$.
    So consider a cell $c \in A_{i+1}$.
    Similarly to the previous case, in the iteration $i+1$ either the cell $c$ was already removed before, or there is a point of $c$ (shared with $A_0 \cup \dots \cup A_i$) that lies on the outer layer---indeed, by induction, the region $A_0 \cup \dots \cup A_i$ was completely removed in iterations $0, \dots, i$---and therefore, the cell $c$ is removed in the iteration $i+1$.
\end{proof}

The next lemma formalizes the fact that a light homogeneous leaf belongs to the outer layer of a region. To carry out one step of the region decomposition in the proof of \cref{lem:one-step-of-the-decomposition-d-dir}, we will use this property by exhaustively eliminating light homogeneous leaves and adding them to the outer region $O$ of a certain decomposing collection.
\begin{lemma}\label{lem:adding-a-light-leaf-to-a-decomposing-collection-d-dir}
    Let $R$ be a simple region.
    And let $O, R_1, \dots, R_t$ be a decomposing collection for~$R$. 
    Further, let $v \in \mathcal{D}$ be a direction, let $i \in [t]$ be an integer, and let $A$ be a light $v$-homogeneous leaf of $G^v_{R_i}$. 
    Then the following hold:
    \begin{enumerate}
        \item For every $j \in [t] \setminus \{i\}$, it holds that $R_j \setminus A = R_j$.
        \item The sequence $O \cup A, R_1 \setminus A, R_2 \setminus A, \dots, R_t \setminus A$ is a decomposing collection for $R$.
        \item Every cell in $A$ contains a point on its boundary shared with the boundary of $O$.
    \end{enumerate}
\end{lemma}

\begin{proof}
    The regions $R_1, \dots, R_t$ are pairwise disjoint simple regions so $A \cap R_j = \emptyset$ holds for every $j \in [t] \setminus \{i\}$ and the first claim follows.
    In particular, this implies that $R_j \setminus A$ is a simple region for $j \neq i \in [t]$.
    Now we prove the remaining two claims.
    First of all, $O$ contains $\nabla R$ as a subset so $O \cup A$ does as well.
    Further, $R_1, \dots, R_t$ are pairwise disjoint so $R_1 \setminus A, \dots, R_t \setminus A$ are as well.
    And similarly, for every $i \in [t]$, the regions $O$ and $R_i$ are internally disjoint so $O \cup A$ and $R_i \setminus A$ are as well.
    Also, $R = O \cup R_1 \cup \dots \cup R_t$ implies $R = (O \cup A) \cup (R_1 \setminus A) \cup \dots \cup (R_t \setminus A)$.
    
    Now let $A'$ be the unique neighbor of $A$ in $G^v_{R_i}$ if it exists.
    Consider an arbitrary cell $c$ in $A$.
    By \cref{lem:light-edge-shorter-side-d-dir}, there exists a leg, say $x$, of $c$ not adjacent to the region $A'$.
    Because the cell $c$ does not belong to $O$ and we have $\nabla R \subseteq O$, the leg $x$ is disjoint from $\partial R$.
    The region $R$ is simple so along the leg $x$ the cell $c$ is adjacent to some cell in $R$.
    By the property \ref{item:leg-contained} of the diagram the leg $x$ is contained in a side of some cell, say $c_x$ such that $c_x$ is not a $v$-cell.
    First, $c_x$ does not belong to the maximal $v$-mixed region $A'$ of $R_i$ by the choice of $x$.
    Now since $A$ is a leaf of $G^v_{R_i}$, $c_x$ does not belong to any maximal $v$-mixed region of $R_i$,
    i.e., the cell $c_x$ does not belong to $R_i$.
    Next, since $R_1, \dots, R_t$ are disjoint, 
    the cell $c_x$ does not belong to a region $R_j$ for any $j \neq i \in [t]$.
    So $R = O \cup R_1 \cup \dots \cup R_t$ implies that the cell $c_x$ belongs to $O$. 
    In particular, this implies that the leg $x$ and the boundary of the region $O$ share a point proving the last item.
    This, in turn, implies that $O \cup A$ is a region.

    It remains to show that $R_i \setminus A$ is a simple region.
    If $R_i \setminus A$ is empty, we are done.
    Otherwise, the connectivity follows from the fact that $A$ is the leaf of $G^v_{R_i}$ as follows. 
    Consider two points $a$ and $b$ inside~$R_i \setminus A$.
    We will show that there is a curve connecting them inside~$R_i \setminus A$.
    $R_i$ is a region so there exists a curve connecting $a$ and $b$ and lying inside $R_i$. 
    If this curve does not visit any internal point of $A$, we are done.
    Otherwise, consider the first time it enters $A$.
    Since $A$ is a leaf of $G^v_{R_i}$, the curve enters from the 
    region $A'$.
    On the other hand,~$b$ is not an internal point of $A$ so at some point the curve leaves $A$ and enters $A'$ again.
    $A'$ is a region so, in particular, it is connected.
    Then we can replace the subcurve between the first and last visit of $A$ by a curve between those 
    points that lies inside $A'$.
    This results in a desired curve.
    So $R_i \setminus A$ is indeed a region.
    
    Now suppose that $R_i \setminus A$ contains a hole (i.e., it is not simple). 
    The region $R_i$ is simple and the region~$R_i \setminus A$ arises from it by removing the region $A$, i.e., $A$ is the (unique) hole of~$R_i \setminus A$.
    On the other hand, the properties of the decomposing collection $O, R_1, \dots, R_t$ imply that each of $R_1, \dots, R_t$ (and in particular $R_i$) corresponds to a hole in $O$.
    These two facts contradict the fact that $O \cup A$ is a region.
    Thus $R_i \setminus A$ is indeed simple.
\end{proof}

The last missing piece required to carry out one step of the region decomposition is the following lemma.
It shows that if the tree $G_R^v$ contains a light leaf, then for some direction~$w \in \dcal$, possibly different from $v$, the graph $G_R^w$ has a light $w$-homogeneous leaf. This will ensure that as long as some light (but not necessarily homogeneous) leaf~$X$ exists in~$R$, we can apply the above lemma to add some light homogeneous leaf, possibly different from~$X$, to the outer region~$O$ of the decomposing collection.
In other words, we can exhaustively eliminate light leaves. 
\begin{restatable}{lemma}{lemmaLightHomogeneousLeaf}\label{lem:light-leaf-implies-light-homogeneous-leaf-d-dir}
    Let $R$ be a simple region and let $v \in \mathcal{D}$ be a direction such that $G_R^v$ 
    contains a light leaf $A$.
    Then there exists a direction $w \in \mathcal{D}$ such that $G_R^w$ contains a light $w$-homogeneous leaf which is a subset of $A$.
\end{restatable}
\begin{proof}[Sketch]
    We refer to \cref{fig:light-homogeneous-leaf} on page~\pageref{fig:light-homogeneous-leaf} for an illustration.
    The full proof is provided in \cref{sec:technical} and it can be summarized as follows.
    If $A$ is $v$-homogeneous, the claim follows immediately.
    Otherwise, we analyze maximal homogeneous regions of the maximal $v$-mixed region $A$.
    We show that for some maximal $w$-homogeneous region $X$ of $A$, all cells of $R \setminus X$ adjacent to $X$ form a region and thus belong to the same maximal $w$-mixed region of $R$.
    This implies that $X$ is the desired homogeneous leaf of $G_R^w$ and the lightness of $X$ follows from the lightness of $A$ by $X \subseteq A$. 
    On a high level, we proceed as follows to establish this.
    First, we argue that there exist at least two maximal homogeneous regions $X_1$ and $X_2$ of $A$ whose intersection with the outer boundary of $R$ is consecutive.
    This consecutiveness ensures that the adjacencies of $X_1$ and $X_2$, respectively, with the remainder of the leaf $A$ happen in a controlled way.
    Then we handle the possible adjacency to the unique neighbor $A'$ of $A$ in $G_R^v$ as well as the case that the region $A$ is not simple, i.e., it contains holes, to show that for at least one of $X_1$ and $X_2$, the adjacency to $A'$ does not destroy the connectivity of adjacent cells.
\end{proof}

With these auxiliary lemmas in hand, we are ready to provide one step of region decomposition. 
The proof of the existence of the decomposition (cf.\ \cref{thm:decomposition-theorem-d-dir}) will boil down to recursively decomposing the $(b, \dcal)$-diagram $\Omega$ using this step.
\begin{restatable}{lemma}{lemmaOneStepDecomposition}\label{lem:one-step-of-the-decomposition-d-dir}
Let $0 < \eps \leq 1$.
Then there exists a value $k = f_{\ref{lem:one-step-of-the-decomposition-d-dir}}(b, \eps) \in \Oh(b^2 \cdot \frac 1 \eps)$ with the following property.
Let $R$ be a non-empty simple region of complexity $r$ in a $(b,   \dcal)$-diagram $\Omega$. 
Then there exist an integer $\lambda \leq k$, regions $R_1, \dots, R_\lambda$, and a contraction $\hat R$ of $R$ with the following properties.
Let $O = R \sm \bigcup_{i \in [\lambda]} R_i$, then:
\begin{enumerate}
    \item $O, R_1, \dots, R_\lambda$ is a decomposing collection of $R$.
    \item For every $i \in [\lambda]$, the region $R_i$ has complexity at most $k$.
    \item For every $i \in [\lambda]$, the region $R_i$ is heavy. 
    \item The contractions in $\hat R$ only involve cells from $O \setminus \nabla R$ and the total weight of contracted cells is at most $\eps \cdot w(O \setminus \nabla R)$. 
    \item After contractions the depth of $O$ is at most $r \cdot f_{\ref{lem:minus-nabla-d-dir}}(b) + 1$.
\end{enumerate}
\end{restatable}

\begin{proof}[Sketch]
    Recall that we have $d = |\dcal|$.
    We define the value $k = f_{\ref{lem:one-step-of-the-decomposition-d-dir}}(b,  \varepsilon) = 2 \cdot \ell + d \cdot (2 \cdot f_{\ref{lem:number-of-heavy-nodes-d-dir}}(b) + 3 \cdot f_{\ref{lem:number-of-heavy-nodes-d-dir}}(b) \cdot (2 \cdot \lceil 1 / \varepsilon \rceil + 2)) \in \Oh(b^2 \cdot \frac 1 \eps)$.
    The construction can be summarized as follows: we refer to \cref{fig:outline:arms} on page~\pageref{fig:outline:arms} for an illustration in the axis-aligned case.
    We start with~$O' = \nabla R$ and the connected components $R'_1, \dots, R'_t$ of $R \setminus \nabla R$.
    Then initially $O'$ has depth one.
    By \cref{lem:minus-nabla-d-dir} we have $t \leq r \cdot f_{\ref{lem:minus-nabla-d-dir}}(b)$, and the total complexity of regions in $R'_1, \dots, R'_t$ is at most~$r \cdot f_{\ref{lem:minus-nabla-d-dir}}(b)$.
    In the construction, we will iteratively choose a maximal homogeneous region~$X$ of some~$R'_i$, possibly contract it, then remove it from $R'_i$, and add to $O'$ instead.
    The choice of $X$ and its possible contraction will ensure that one such step increases the depth of $O'$ by one.
    Then the initial bound on the total complexity of $R'_1, \dots, R'_t$ ensures that the depth of $O'$ never exceeds $r \cdot f_{\ref{lem:minus-nabla-d-dir}}(b)$.
    Also, the choice of $X$ ensures that after each step we still have a decomposing collection.

    Now we provide some details on the choice of $X$.
    By \cref{lem:g-r-is-a-tree-d-dir}, each graph in the family~$(G_{R'_i}^v)_{i \in [t], v \in \dcal}$ is a tree.
    First, as long as at least one of these trees contains a light leaf, by \cref{lem:light-leaf-implies-light-homogeneous-leaf-d-dir} one of the trees also contains a light homogeneous leaf $X$.
    By \cref{lem:adding-a-light-leaf-to-a-decomposing-collection-d-dir}, we can indeed add $X$ to $O'$ and maintain a decomposing collection.
    Furthermore, the depth of $O'$ increases by at most one by \cref{lem:depth-lemma-for-B-d-dir}.
    So we exhaustively eliminate light leaves of the trees in this family.

    Now we may assume that each tree $G_{R'_i}^v$ contains heavy leaves only. 
    By \cref{lem:number-of-heavy-nodes-d-dir}, the number of leaves, and therefore also the number of nodes of degree at least three, is bounded by $f_{\ref{lem:number-of-heavy-nodes-d-dir}}(b)$ in $G_{R'_i}^v$.
    Hence, the tree consists of such nodes, heavy nodes, and, between them, a bounded number of possibly long paths on light nodes.
    If such a path has length at most $\Oh(\frac 1 \eps)$, we just keep it in $R'_i$.
    Otherwise, the path is sufficiently long so it contains a $v$-homogeneous node $X$ whose weight is only an $\eps$-fraction of the path weight restricted to $v$-cells.
    We contract $X$ and add it to $O'$---the single contracted cell increases the depth of $O'$ by at most one.
    We show that adding $X$ to $O'$ indeed preserves all properties of a decomposing collection: for this we, in particular, show that the lightness of $X$ implies the adjacency to $O'$, i.e., the connectivity of $O'$ is maintained. 
    Because for every direction~$v \in \dcal$, we contract only a small-weight fraction of all~$v$-cells, in total we contract only a small-weight fraction of $R$.
    Note that the two neighbors of $X$ on the corresponding long path are light leaves now and can be eliminated next.

    So after this contraction is carried out for every long light path of $(G_{R'_i}^v)_{i \in [t], v \in \dcal}$, we make another round of exhaustive elimination of light leaves.
    Crucially, this procedure removes all remaining nodes of the long paths because each of those nodes becomes a leaf after some iterations.
    In the end we discard the empty regions from~$R'_1, \dots, R'_t$ and let the resulting decomposing collection be $O, R_1, \dots, R_\lambda$.
    Now every tree~$G_{R_i}^v$ is non-empty and contains at least one heavy leaf, i.e., $R_i$ itself is heavy.
    Therefore, $\lambda$ is bounded by $f_{\ref{lem:number-of-heavy-nodes-d-dir}}(b)$.
    Furthermore, the tree $G_{R_i}^v$ consists of a bounded number of heavy nodes, bounded number of vertices of degree at least three, and a bounded number of paths of length at most $\Oh(\frac 1 \eps)$.
    This bounds the total number of nodes in the tree $G_{R_i}^v$ and in particular, the number of maximal~$v$-homogeneous regions of $R_i$.
    Since this bound applies to every direction $v \in \dcal$, and the number of cells in $S \cup L$ is limited, the bound on the complexity of $R_i$ follows.

    We provide all technical details in \cref{sec:technical}.
\end{proof}

Finally we are ready to prove our main decompositional theorem:
\thmDecomposition*
\begin{proof}
    We define $k_1 = \max(f_{\ref{lem:complexity-full-d-dir}}(b)$, $f_{\ref{lem:one-step-of-the-decomposition-d-dir}}(b, \eps)) \in \Oh(b^2 \cdot {\frac 1 \eps})$ and $k = k_2 = f_{\ref{thm:decomposition-theorem-d-dir}}(b, \eps) = k_1 \cdot f_{\ref{lem:minus-nabla-d-dir}}(b) + 1 \in \Oh(b^8 \cdot {\frac 1 \eps})$.
    To prove the theorem, we prove the following claim by induction over the integers $N$: Every simple region $R$ in $\Omega$ consisting of at most $N$ cells and having the complexity of at most $k_1$ 
    admits a contraction admitting a $(k_1, k_2)$-region decomposition such that the total weight of contracted cells is upper-bounded by $\varepsilon \cdot w(R \setminus \nabla R)$.
    By \cref{lem:complexity-full-d-dir}, the full diagram $\Omega$ has the complexity of at most $f_{\ref{lem:complexity-full-d-dir}}(b) \leq k_1$ and hence, by the (still to be proven) claim it admits a $(k_1, k_2)$-region decomposition which is, in particular, a $(k, k)$-decomposition of $\Omega$.
    
    So it remains to prove the claim.
    If $R$ consists of at most one cell, then the tree $T$ with the unique node $r$ such that $\chi(r) = R$ is the desired $(k_1, k_2)$-decomposition of $R$.
    So now let $N \geq 2$ be an arbitrary integer, let $R$ be a region consisting of $N$ cells satisfying the preconditions of the claim, and assume the claim holds for every integer smaller than $N$.
    Consider the decomposing collection $O, R_1, \dots, R_{\lambda}$ of $R$ together with the contraction, say $\contraction'$, of $R$ satisfying \cref{lem:one-step-of-the-decomposition-d-dir}.
    In particular, all contractions in $\contraction'$ are carried out inside $O \setminus \nabla R$ only and their total weight is at most $\varepsilon \cdot w(O \setminus \nabla R)$.
    We have $\lambda \leq f_{\ref{lem:one-step-of-the-decomposition-d-dir}}(b,  \eps) \leq k_1$.
    Also, $\nabla R \subseteq O$: so first, each of $R_1, \dots, R_{\lambda}$ is internally disjoint from $\nabla R$, and second, each of $R_1, \dots, R_\lambda$ contains fewer than $N$ cells.
    Each of the regions $R_1, \dots, R_{\lambda}$ is also simple, it has the complexity of at most $f_{\ref{lem:one-step-of-the-decomposition-d-dir}}(b,\eps) \leq k_1$, and it is heavy. 
    Then by induction, for every $i \in [\lambda]$, there exists a contraction, say $\contraction_i$, of $R_i$ and a $(k_1, k_2)$-region decomposition, say $(T_i, \chi_i)$ of this contraction.
    We consider the contraction, say $\contraction$, of $R$ which performs all contractions from $\contraction', \contraction_1, \dots, \contraction_{\lambda}$.
    Note that since $O, R_1 \setminus \nabla R_1, \dots, R_{\lambda} \setminus \nabla R_{\lambda}$ are pairwise disjoint subsets of $R$, the contraction $\contraction$ is well-defined, no contractions occur in $\nabla(R)$, the dummy cells defined by $\contraction$ are precisely the union of dummy cells defined by $\contraction', \contraction_1, \dots, \contraction_{\lambda}$, and the total weight of the contractions is at most $\varepsilon \cdot w(R \setminus \nabla R)$.
    Let $T$ be a rooted tree with a root $r$ such that the subtrees rooted at the children of $r$ correspond to the trees $T_1, \dots, T_{\lambda}$, let $\chi(r) = R$, and let $\chi(x) = \chi_i(x)$ for every $i \in [\lambda]$ and every node $x$ of $T_i$.
    Recall that by \cref{lem:one-step-of-the-decomposition-d-dir}, the depth of $O$ (with respect to the contraction $\contraction$) is at most $k_1 \cdot f_{\ref{lem:minus-nabla-d-dir}}(b) + 1 = k_2$.
    Hence, $(T, \chi)$ is a $(k_1, k_2)$-region decomposition of $R$ with respect to the contraction $\contraction$, proving the claim.
\end{proof}

\section{From decomposition to algorithm}
\label{sec:algo}

\subsection{Sphere-cut decomposition}

We introduce three types of graph decompositions that will come in useful in our analysis.

For a graph $G$, a {\em tree decomposition} of $G$ is a pair $(T,\beta)$ where $T$ is a tree and $\beta: V(T) \to 2^{V(G)}$ satisfies the following properties.
    \begin{itemize}
        \item For each $uv \in E(G)$, there exists $t \in V(T)$ such that $u,v \in \beta(t)$.
        \item For each $v \in V(G)$, $T[\{t: t \in V(T), v \in \beta(t)\}]$ is non-empty and connected.
    \end{itemize}
For a node $t \in V(T)$, the set $\beta(t)$ is called a {\em bag} of the tree decomposition $(T,\beta)$.
The {\em  width} of $(T,\beta)$ is defined as $\max_{t \in V(T)} |\beta(t)|-1$.
The {\em treewidth} of $G$, denoted $\tw(G)$, is the minimum width over all tree decompositions of $G$.

A plane graph $G$ is called {\em 1-outerplanar} (or just outerplanar) if every vertex of $G$ is incident to the outer face. For $k \ge 2$, we say that $G$ is $k$-outerplanar if the graph $G'$, obtained from $G$ by removing the vertices incident to the outer face, is $(k-1)$-outerplanar.

\begin{proposition}[{\cite[Theorem 83]{Bodlaender98}}]
\label{prop:outerplanar}
    Treewidth of a $k$-outerplanar graph is at most $3k-1$.
\end{proposition}

For a graph $G$, a pair $(T, \eta)$ is a {\em branch decomposition} of $G$ if $T$ is an unrooted ternary tree
and $\eta$ is a bijection from $E(G)$ to the set of leaves of $T$.
For an edge $e \in E(T)$, we define the {\em  middle
set} of $e$, denoted $mid(e)$, as follows.
Suppose that removal of $e$ breaks $T$ into two trees $T_1$, $T_2$, and
let $F_1, F_2$ be the sets of edges of $G$ mapped to the leaves of $T$ contained in $T_1$ and $T_2$, respectively.
Then $(F_1, F_2)$ is a partition of $E(G)$.
The set $mid(e)$ consists of all the vertices of $G$ that are incident
both to an edge in $F_1$ and to an edge in $F_2$.
The width of the edge $e \in E(T)$ is then defined as $|mid(e)|$, and the
width of the decomposition $(T, \eta)$ is the maximum width among the edges of $T$.
The {\em branchwidth} of $G$,
denoted $\bw(G)$, is the minimum width over all branch decompositions of $G$.

\begin{proposition}[{\cite[Lemma 5.1]{RobertsonS91}}]
\label{prop:bw-tw}
    For every graph $G$ with $\bw(G)\ge 2$ it holds that $\bw(G) \le \tw(G) + 1 \le \frac 3 2 \cdot \bw(G)$.
\end{proposition}

Suppose now that $G$ is a connected graph embedded on the sphere.
A {\em $G$-noose} is a simple closed curve that intersects $G$ only at vertices and traverses each face at most once. 
A {\em sphere-cut decomposition}~\cite{dorn2010efficient}  of $G$ is a triple $(T, \eta, \gamma)$, where $(T, \eta)$ is a branch decomposition of $G$ and $\gamma$ is a function that assigns to each edge $e \in E(T)$ a $G$-noose $\gamma(e)$ such that $\gamma(e) \cap G = mid(e)$.
Moreover, $\gamma(e)$ bounds two open disks $\Delta_e^1, \Delta_e^2$, such that $\Delta_e^i \cap E(G) = F_i$, $i=1,2$,
where $(F_1, F_2)$ is the partition of $E(G)$ given by $e$.
See \Cref{fig:outline:branch} on page \pageref{fig:outline:branch}.

\begin{figure}[t]
\centering
\includegraphics[width=0.7\textwidth]{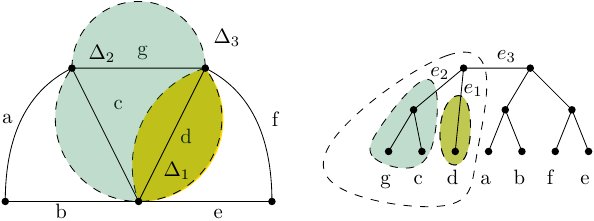}
\caption{An illustration of the faithfulness property of a sphere cut decomposition.
The edges $e_1,e_2,e_3$ are incident to a single node $t$ in the decomposition tree.
The three disks $\Delta_1, \Delta_2,\Delta_3$ are boundaried by the curves $\gamma(e_1), \gamma(e_2), \gamma(e_3)$.
The disks $\Delta_1,\, \Delta_2$ are disjoint and they have different colors.
The disk $\Delta_3$ is a union of $\Delta_1,\, \Delta_2$, and $(\gamma(e_1) \cap \gamma(e_2)) \sm \gamma(e_3)$.
}
    \label{fig:algo:faithful}
\end{figure}

A  sphere-cut decomposition $(T, \eta, \gamma)$ is called {\em faithful} if the following condition holds for every internal node $t \in V(T)$.
Let $e_1,e_2,e_3 \in E(T)$ be the edges incident to $t$ and $\Delta_1,\Delta_2,\Delta_3$ be open disks boundaried by $\gamma(e_1), \gamma(e_2), \gamma(e_3)$, chosen in such a way that $(\Delta_1 \cap E(G)) \cup (\Delta_2 \cap E(G)) = \Delta_3 \cap E(G)$.
Then $\Delta_3$ is a disjoint union of $\Delta_1,\, \Delta_2$, and $(\gamma(e_1) \cap \gamma(e_2)) \sm \gamma(e_3)$ (see \Cref{fig:algo:faithful}).
In particular, the faithfulness property ensures that the curves $\gamma(e)$ are pairwise non-crossing (formalized in the next subsection).

\begin{proposition}[\cite{PilipczukLW20}]
\label{lem:algo:sc-bound}
    Let $G$ be a sphere-embedded graph that is connected, bridgeless, and has branchwidth~$\bw$.
    Then $G$ has a faithful sphere-cut decomposition of width $\bw$.
\end{proposition}

\subsection{Polygonal decomposition}

We will use \cref{lem:polyline-traverse} to translate a sphere-cut decomposition of a graph $G$ into a ``polygonal'' decomposition made of low-order polygons.
First, we will formalize the properties provided by that lemma in a slightly more general language.

\begin{definition}
We say that two  closed polylines $\gamma_1,\gamma_2$ {\em cross} if there are two points on $\gamma_1 \sm \gamma_2$ that lie in different connected components of $\rr^2 \sm \gamma_2$, or vice versa.
Otherwise, we say that  $\gamma_1,\gamma_2$ are {\em non-crossing}.
For a closed polyline $\gamma_1$, an {\em interval} of $\gamma_1$ is a polyline $\gamma_2 \sub \gamma_1$ with $\gamma_2 \ne \gamma_1$.
We say that two intervals of $\gamma_1$ are {\em non-crossing} if they are either internally disjoint or one is contained in the other one.
\end{definition}

Recall that the order of a polyline is the number of its vertices.
For a subset $A \sub \rr^2$ we say that a plane graph $G$ or a polygon/polyline $Q \sub \rr^2$ is $A$-anchored if each vertex of $G$ (resp.\ $Q$) belongs to $A$.
An $(A, \tau)$-polygon is a
polygon that is $A$-anchored and whose boundary is of order at most $\tau$.

\begin{definition}\label{def:algo:traverse}
A simple polygon $Q$ is  $(A, \tau)$-traversable if it is $A$-anchored and there is a mapping $\Gamma_Q$ with the following properties.
\begin{enumerate}
    \item For every pair of vertices $p \ne q$ of $Q$ it holds that $\Gamma_Q(p,q) = \Gamma_Q(q,p)$ is an $A$-anchored polyline $\gamma$ of order at most $\tau$ with endpoints $p,q$ such that $\gamma \sm \{p,q\}$ is contained in the interior of $Q$.
    \item For all vertices $p_1,q_1,p_2,q_2$ of $Q$ such that $p_1 \neq q_1$, $p_2 \neq q_2$, and the interval $[p_1,q_1]$, $[p_2,q_2]$ are non-crossing on $\partial Q$, it holds that
    the closed polylines $[p_1,q_1] + \Gamma_Q(p_1,q_1)$ and $[p_2,q_2] + \Gamma_Q(p_2,q_2)$ are non-crossing.
\end{enumerate}
\end{definition}

Intuitively, the last conditions ensures that the closure of one component of $Q \sm \Gamma_Q(p_1,q_1)$ contains one of the components of $Q \sm \Gamma_Q(p_2,q_2)$.
Recall that in \Cref{lem:polyline-traverse} we showed that a $v$-homogeneous region in a diagram forms an $(A, \tau)$-traversable polygon for $A = \grain(X)$ and $\tau = \Oh(b^3)$.

There are two subtleties involved in our plan.
First, we need to cast an unrooted decomposition on a sphere into a rooted decomposition on a plane.
For this purpose, we will subdivide one edge of the  sphere-cut decomposition corresponding to an edge $e$ of $G$ lying on the outer face and use the new node to root the decomposition.
Then only the curve surrounding $e$ needs to be updated.
Second, we need to be careful when traversing the outer face of $G$ to keep the clockwise/anticlockwise direction of curves so that we do not swap the sides of the curves (bounded/unbounded).
To facilitate this operation, we exploit the fact that the graph
we will work on has rectangular outer face -- more precisely, it is the boundary of the bounding box.

\begin{definition}
\label{def:algo:cast}
For a set $A \sub \rr^2$ and an axis-aligned rectangle $R$ let $\texttt{cast}(A,R) \supseteq A$ be a set constructed as follows.
We start with the four corners of $R$.
Then for every horizontal or vertical line $\ell$ passing through a point $p \in A$ we insert $p$ and the intersections of $\ell$ with $\partial R$ to $\texttt{cast}(A,R)$.
\end{definition}

Note that $|\texttt{cast}(A,R)| \le 5\cdot |A| + 4$.
Next, we need to extend the notion of traversability to a frame between two rectangles.

\begin{lemma}\label{lem:algo:outer}
    Let $A \sub \rr^2$.
    Consider axis-aligned $A$-anchored rectangles  $I, O$
    such that $I$ is contained in the interior of $O$.
    Let $\widehat A = \texttt{cast}(A,O)$ and
     $\rho_1, \dots, \rho_\ell$ be $A$-anchored intervals of $\partial I$ that are pairwise non-crossing.
    Then there exist $\widehat A$-anchored polylines $\zeta_1,\dots,\zeta_\ell$ such that
    \begin{itemize}
        \item for $i \in [\ell]$ the endpoints of $\rho_i$ and $\zeta_i$ coincide,
        \item for $i \in [\ell]$ the polyline $\zeta_i$ is contained in $O$ and has order at most 8,
        \item for $i \in [\ell]$ the concatenation $\rho_i + \zeta_i$ is a  closed polyline that surrounds a region disjoint from $I$,
        \item the polylines $(\rho_1+\zeta_1), \dots, (\rho_\ell+\zeta_\ell)$ are pairwise non-crossing.
    \end{itemize}
\end{lemma}
\begin{proof}

Let $\eta \colon \partial I \to \partial O$ be a natural mapping such that for each of the horizontal (resp.\ vertical) sides of $I$ a point $v \in \partial I$ is cast to a point on the corresponding side of $O$ while maintaining the $x$-coordinate (resp.\ $y$-coordinate).
For the sake of clarity, 
we assume that each of the corners of $I$ belongs to a horizontal side of $I$.

For fixed $i \in [\ell]$, let $u,v \in \partial I$ be the endpoints of $\rho_i$.
We consider the interval $\rho^O_i$ of $\partial O$ between $\eta(u)$ and $\eta(v)$ that covers all the points $\eta(\rho_i)$ -- there is exactly one of the two with this property.
Note that $\rho^O_i$ is a polyline of order at most 6.
We define $\zeta_i$ as the concatenation of the segment $[u,\eta(u)]$, the polyline $\rho^O_i$, and the segment $[\eta(v), v]$, as demonstrated in orange in \Cref{fig:algo:branch}.
This is an  $\widehat A$-anchored polyline of order at most 8.
By the choice of  $\rho^O_i$ we obtain that the region surrounded by $\rho_i + \zeta_i$ is contained in $O \sm I$.
Next, $\eta$ maps non-crossing intervals into non-crossing ones, hence the intervals $\rho^O_1, \dots, \rho^O_\ell$ are pairwise non-crossing, and consequently the polylines  $(\rho_1+\zeta_1), \dots, (\rho_\ell+\zeta_\ell)$ are pairwise non-crossing as well.
 %
%
\end{proof}

We are ready to show how a sphere-cut decomposition decorated with curves can be transformed into a rooted decomposition decorated with low-order polylines.
This has been dubbed a $\pcal$-decomposition in \Cref{sec:outline} where $\pcal$ below corresponds to the family of $(\widehat A,\, \tau\cdot \bw)$-polygons.

\newcommand{\disk}{\ensuremath{\mathsf{disk}}}
\newcommand{\polyg}{\ensuremath{\mathsf{polyg}}}
\newcommand{\leaf}{\ensuremath{\mathsf{leaf}}}

\begin{lemma}\label{lem:algo:sphere}
    Consider $\tau \ge 8, \,\bw \in \nn$, $A \sub \rr^2$, and a plane graph $G$ satisfying the following.
    \begin{enumerate}[(a)]
        \item $G$ is connected, bridgeless, and $A$-anchored.
        \item The branchwidth of $G$ is at most $\bw$.
        \item Every internal face of $G$ is an $(A, \tau)$-traversable  polygon.
        \item The outer face of $G$ is an axis-aligned rectangle, possibly with vertices on its sides.
        \item $G$ is contained in the interior of an axis-aligned rectangle $O$.
    \end{enumerate}
    \vspace{0.2cm}
    Let $\widehat A = \texttt{cast}(A,O)$.
    Then there exists a rooted binary tree $\widehat T$ and mappings $\leaf$ and $\polyg$
    with the following properties.
    \begin{enumerate}
        \item The mapping $\leaf$ is a bijection between the leaves of $\widehat T$ and  the edges of $G$.
        \item The mapping $\polyg$ assigns to each $t \in V(\widehat T)$ a  $(\widehat A,\, \tau\cdot \bw)$-polygon
        that intersects~$G$ only at vertices and
        so that 
        $\polyg(t) \cap E(G)$ equals the set $\{\leaf(z) \mid z \in Y_t\}$ where $Y_t$ is the set of all leaves in the subtree of $\widehat T$ rooted at $t$. 
        \item For each non-leaf $t \in V(\widehat T)$ with children $t_1,t_2$ the polygons $\polyg(t_1),\,\polyg(t_2)$ are internally disjoint and both contained in $\polyg(t)$.
    \end{enumerate}
\end{lemma}

\begin{figure}[t]
\centering
\includegraphics[width=0.8\textwidth]{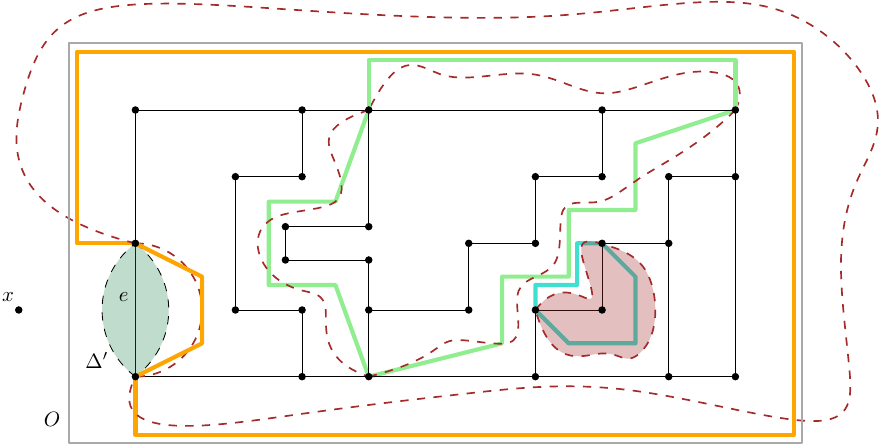}
\caption{An illustration to the proof of \Cref{lem:algo:sphere}.
For legibility, it focuses on only three internal faces of $G$.
The dashed curves represent $\gamma(f), \gamma(f_1), \gamma(f_2)$ for some exemplary $f_1,f_2 \in E(T)$.
The location of the point $x$ on the plane is outside the disk bounded by  $\gamma(f)$ which separates the edge $e \in E(G)$ from all the other edges.
The green area represents $\Delta'$ which is a new disk that surrounds $e$.
The brown area depicts $\disk(f_2)$.
The three colored polylines are the boundaries of $\polyg(f), \polyg(f_1), \polyg(f_2)$.
The replacements inside the internal faces are possible because they are $(A,\tau)$-traversable.
The replacements inside the outer face are performed along the bounding axis-aligned rectangle $O$ (gray) while preserving the directions of the curves, as described in \Cref{lem:algo:outer}.
}
    \label{fig:algo:branch}
\end{figure}

\begin{proof}
    The plane embedding of $G$ can be naturally transformed into a sphere embedding; let~$G_\Sigma$ denote the corresponding  graph embedded on a sphere $\Sigma$ and let $F_\Sigma$ denote the face of~$G_\Sigma$ originating from the outer face of $G$.
    By \Cref{lem:algo:sc-bound} there exists
     a faithful sphere-cut decomposition $(T, \leaf, \gamma)$ of $G_\Sigma$ of width $\bw$.

     Pick an arbitrary edge $e \in E(G_\Sigma)$ incident to $F_\Sigma$.
     Let $f \in E(T)$ be the unique edge in $T$ incident to the leaf $t_e := \leaf^{-1}(e) \in V(T)$.
     Next, let $\Delta$ be the open disk boundaried by $\gamma(f)$, such that $\Delta \cap E(G_\Sigma) = \{e\}$ and let $x \in \Sigma$ be an arbitrary point inside $\Delta \cap F_\Sigma$ that does not belong to $e$.
     Note that no curve $\gamma(f^*)$, for $f^* \in E(T)$, passes through $x$.
     Next let $\Delta'$ be a thin open disk around the interior of $e$ contained inside $\Delta$ whose boundary meets the embedded graph $G_{\Sigma}$ precisely at the endpoints of $e$.
     In particular, $\Delta'$ is chosen to only intersect the two faces of $F_{\Sigma}$ incident with the edge $e$, not contain or intersect any further vertices or edges of $G_{\Sigma}$, and not contain the point $x$.
     See \Cref{fig:algo:branch} for an interpretation of these on the plane.

     By puncturing the sphere at $x$, we obtain a plane embedding of $G_\Sigma$.
     Since $x \in F_\Sigma$, the outer face of this embedding is $F_\Sigma$, and so we arrive at a plane graph equivalent to $G$.
     Hence, we can project the considered $G_\Sigma$-nooses onto the plane and treat them as $G$-nooses.
     Let $\widehat T$ be obtained from $T$ by subdividing the edge $f$ and rooting $T$ at the newly formed node~$r$.
     The leaf sets of these trees are the same so we may assume that the mapping $\leaf$ is a bijection between leaves of $\widehat T$ and $E(G)$.
     We also treat $\gamma$ as a function from $E(\widehat T)$ where both edges obtained from subdividing $f$ are mapped to $\gamma(f)$.
     For $t\in V(\widehat T) \sm \{r,t_e\}$, let $\disk(t)$ be the bounded disk on the plane enclosed by $\gamma(f_t)$ where $f_t \in E(\widehat T)$ is the edge between $t$ and its parent in $\widehat T$.
    It is this side of $\gamma(f_t)$ that does not contain $x$, hence $\disk(t)$ surrounds the $\leaf$-images of the leaves
    of the connected component of $\widehat T \sm f_t$ that does not contain $r$.
     We set $\disk(t_e) = \Delta'$, which is also bounded on the plane because $x \not\in \bar{\Delta}'$.
     We summarize the construction so far.
      
     \begin{observation}
         For each non-root $t\in V(\widehat T)$ we have $\disk(t) \cap E(G) = \{ \leaf(z) \mid z \text{ is a descendant of } t \}$.
     \end{observation}
    
    Because we work with a faithful sphere-cut decomposition, we also obtain the following.

    \begin{observation}
         For each non-root $t\in V(\widehat T)$ 
         with children  $t_1,t_2$ 
         it holds that $\disk(t_1),\disk(t_2)$ are internally disjoint and both contained in $\disk(t)$.
     \end{observation}

    Our next goal is to replace $\disk(t)$ with an
  $(A,\, \tau\cdot \bw)$-polygon $\polyg(t)$.
     Recall that each internal face of $G$ is $(A,\tau)$-traversable.
     Also recall that $\partial (\disk(t))$ is a $G$-noose and, as such, it can traverse each face only once.
     For each $t \in V(\widehat T) \sm r$ and each internal face $F$ intersecting $\partial(\disk(t))$ we replace $F \cap \partial(\disk(t))$ with an  $A$-anchored polyline $\zeta_{t,F}$ of order at most~$\tau$, connecting the same pair of vertices of $F$ and contained in the interior of $F$ except for its endpoints.
     A different argument is needed 
    when $\partial(\disk(t))$ intersects the outer face of $G$ because we need to preserve the boundedness of $\disk(t)$.
    
    Recall that the outer face of $G$ is a subdivided axis-aligned rectangle $I$.
    For $t \in V(\widehat T) \sm r$ let $\rho(t)$ be the interval of $\partial I$, defined as $\rho(t) = \disk(t) \cap \partial I$.
    Consider the sequence $t_1,\dots,t_\ell$ of these nodes for which $\rho(t) \ne \emptyset$.
    The faithfulness of the sphere-cut decomposition implies that the curves $\partial(\disk(t))$, $t \in V(\widehat T) \sm r$, are pairwise non-crossing, which in turn implies that the intervals $\rho(t_1),\dots,\rho(t_\ell)$ are pairwise non-crossing.
    We can thus take advantage of \Cref{lem:algo:outer} which produces a sequence $\zeta^O_1, \dots, \zeta^O_\ell$ of $\widehat A$-anchored polylines passing through the outer face of $G$ while being contained in the axis-aligned rectangle $O$.
    We list three consequences of this construction.
    \begin{enumerate}
        \item The polyline $\zeta^O_i$ is contained in $O$ and has order at most $8 \le \tau$.
        \item The polyline $\zeta^O_i$ connects the endpoints of $\rho(t_i)$ in the same direction as $\rho(t_i)$, that is, the disk enclosed by $\rho(t_i) + \zeta^O_i$ is contained in the outer face of $G$.
        \item The closed polylines $\rho(t_i) + \zeta^O_i$ are pairwise non-crossing.
    \end{enumerate}

    We are ready to replace $\partial(\disk(t))$ with a union of polylines crossing the faces.
    Recall that $\partial(\disk(t))$ crosses at most $\bw$ faces and for each of them we need a replacement polyline of order at most $\tau$.
    For $t \in V(\widehat T) \sm r$, let $\polyg(t)$ be the polygon bounded by the concatenation of the constructed polylines.
    We infer that $\polyg(t)$ is an  $(\widehat A, \tau\cdot\bw)$-polygon.
    Due to the special treatment of the outer face, we obtain
   $\polyg(t) \cap E(G) = \disk(t) \cap E(G)$.
    The non-crossing property from \Cref{def:algo:traverse} and \Cref{lem:algo:outer} ensures that distinct polygons $\polyg(t_1), \polyg(t_2)$ are non-crossing.
    We can thus preserve the former property of disks.

      \begin{observation}
         For each non-root $t\in V(\widehat T)$ 
         with children  $t_1,t_2$ 
         it holds that $\polyg(t_1),\polyg(t_2)$ are internally disjoint and both contained in $\polyg(t)$.
     \end{observation}

    Finally, for the root $r$ of $\widehat T$ we define $\polyg(r)$ 
    as the bounding axis-aligned rectangle $O$.
    This polygon contains each $\polyg(t)$ for $t\ne r$.
    This concludes the proof of \Cref{lem:algo:sphere}.
\end{proof}

\subsection{Support graph}

We are now going to translate the region decomposition from \Cref{lem:decomp:baker-d-dir} into a plane graph whose edges accommodate
an approximate solution $S_{apx}$.
We formalize this property by the notion of a {\em support graph}.
This will be later combined with \Cref{lem:algo:sphere} to construct the so-called polygonal decomposition for $S_{apx}$. 

\begin{definition}
Let $S$ be an independent set of segments.
We say that a plane graph $G$ is a {\em support graph} for $S$ if each $s \in S$ is contained internally within an image of some edge $e \in E(G)$ and
each edge accommodates {a (possibly empty) colinear collection of segments from}  $S$.
\end{definition}

We need to argue that the vertices of the considered polygons belong to a set that will be known to the algorithm.
For this, recall the definitions of the family of lines $\mathcal{L}(X)$ and points $\grain(X)$ from \Cref{subsec:accomodating-lines-and-grain}.
We add more points to $\grain(X)$ to ensure a property needed in the next lemma.

\newcommand{\dgrain}{\mathsf{double}\text{-}\mathsf{grain}}

\begin{definition}
\label{def:double-grain}
    For a set of segments $X$, we define the set of points $\dgrain(X)$ by adding to $\grain(X)$ all the midpoints of segments with endpoints in $\grain(X)$.
\end{definition}

\begin{lemma}
\label{lem:algo:split}
    Let $\Omega$ be an  $\mathcal{L}(X)$-anchored $(b, \dcal)$-diagram
    that accommodates an independent segment set $S \sub X$.
    Consider a cell $c$ in $\Omega$ that accommodates a segment $s \in X$.
    \begin{enumerate}
        \item Let $p,q \in \rr^2$ be the intersections of the line $\ell(s)$ with $\partial c$.
        Then $p,q \in \grain(X)$.
        \item Let $c_1,c_2 \sub \rr^2$ be the polygons obtained from $c$ by splitting it across the line $\ell(s)$.
        Then each of  $c_1,c_2$ is convex and contains a point from $\dgrain(X)$ in its interior.
    \end{enumerate}
\end{lemma}
\begin{proof}
    Recall that for a segment $s \in X$ we denote by $\ell(s) \in \mathcal{L}(X)$ the line containing the segment $s$.
    Since $\ell(s) \in \mathcal{L}(X)$ and each side of $c$ also belongs to $\mathcal{L}(X)$, their intersections belong to $\grain(X)$ by the definition.
    Hence $p,q \in \grain(X)$.
    To see that $c_1,c_2$ are convex, observe that each of them is an intersection of $c$ with a half-plane, and an intersection of two convex sets is convex.

    To see the last part, recall that the cell $c$ accommodating the segment $s$ is a long $v$-cell where $v \in \dcal$ is such that $s$ is a $v$-segment.
    In particular, the cell $c$ is convex and it is not a triangle.
    Note that a convex polygon which is not a triangle always has a pair $(p',q')$ of vertices, for which the midpoint of the segment between $p'$ and $q'$ lies in its interior.
    Since each of $c_1,c_2$ has vertices in the set $\grain(X)$,
    there is a point from $\dgrain(X)$ in its interior.
\end{proof}

The latter property ensures that each of $c_1,c_2$ is $(\dgrain(X),3)$-traversable because any pair of points on its boundary can be connected via  a polyline of order 3 passing through any fixed point in the interior.

Next, we will use the following fact in the analysis of treewidth of the support graph.

\begin{lemma}[{\cite[Lemma 13.3]{fomin2019kernelization}}]
\label{lem:prelim:planar3n}
    Let $G$ be a planar graph, $U \sub V(G)$, and let $F$ be a set of vertices
from $V(G) \sm U$ such that every vertex from $F$ has at least three neighbors in $U$. Then $|F| \le 2 \cdot |U|$.
\end{lemma}

We move on to the main lemma of this subsection. 

\newcommand{\lcal}{\mathcal{L}}
\begin{lemma}\label{lem:algo:support}
    Let $\Omega$ be an 
    $\mathcal{L}(X)$-anchored
    $(b, \dcal)$-diagram
    that accommodates an independent segment set $S \sub X$ with weight function  $w \colon S \to \rr^+$.
    Next, let $0 < \eps \leq 1$ and $\tau = f_{\ref{lem:algo:support}}(b, \eps)$ where function $f_{\ref{lem:algo:support}}(b, \eps) \in \Oh(b^{20} / \eps^4)$ is defined in the proof. 
    Then there exists a subset $S_{apx} \sub S$ with a support graph $G$ with the following properties:
    \begin{enumerate}
        \item $w(S_{apx}) \ge (1-\eps) \cdot w(S)$,
        \item $G$ is $\dgrain(X)$-anchored and its outer face is the boundary of $[0,b] \times [0,b]$,
        \item each internal face of $G$ is $(\dgrain(X),\tau)$-traversable,
        \item $G$ is connected and bridgeless,
         \item the branchwidth of $G$ is at most $\tau$. 
    \end{enumerate}    
\end{lemma}

\begin{proof}
\newcommand{\child}{\mathsf{child}}

    We apply \Cref{lem:decomp:baker-d-dir} to the diagram $\Omega$ and $\eps' = \eps/2$; let $k = \Oh(b^8/\eps^2)$ be the parameter from \Cref{lem:decomp:baker-d-dir} describing the region decomposition.
    We obtain a contraction $\Omega_1$ of $\Omega$ such that 
    $w(\Omega_1) \ge (1-\frac\eps 2)\cdot w(\Omega) = (1-\frac\eps 2)\cdot w(S)$.
    Furthermore, $\Omega_1$ admits a  $(k,k)$-region decomposition
    $(T,\chi)$ with root $r$, such that $\sum_{t \in V(T) \sm r} w(\nabla(\chi(t))) \le \frac \eps 2 \cdot w(\Omega) \leq \frac \eps 2 \cdot w(S)$. 
    We perform yet another contraction $\Omega_2$ of $\Omega_1$.
    Let $\beta = \Oh(b^4)$ be as defined in \Cref{lem:nabla-into-simple-d-dir}.
    For a non-root $t \in V(T)$ let ${\cal C}_t$ 
    be the partition of $\nabla(\chi(t))$ into simple homogeneous regions from \Cref{lem:nabla-into-simple-d-dir}.
    We have $|{\cal C}_t| \le k\cdot\beta$.
    We obtain $\Omega_2$ from $\Omega_1$ by contracting each $F \in {\cal C}_t$ for each non-root $t \in V(T)$.
    Recall from \Cref{def:decomposition-d-dir} that $\Omega_1$ had no contractions in $\nabla(\chi(t))$ so $\Omega_2$ is well-defined.
    Let $S_{apx}$ be the set of segments from the non-contracted cells of $\Omega_2$.
    We have $w(S_{apx}) = w(\Omega_2) \ge  w(\Omega_1) -  \frac \eps 2\cdot w(S) \ge (1-\eps) \cdot w(S)$.
    
    We translate $\Omega_2$ into a plane graph $G_2$ in a natural way, 
    so that every intersection of three cells (regular or contracted) as well as every point where two cells and the boundary $\partial B$ meet becomes a vertex and the edges follow the boundaries of cells.
    Since $\Omega$ has vertices in the set $\grain(X) \sub \dgrain(X)$ then so does $G_2$. 
    Next, we obtain $G$ from $G_2$ by considering each non-contracted cell $c$ that accommodates a non-empty collection of colinear segments, say $S(c)$, adding two vertices on the boundary of $c$, and an edge $e_c$ between them, so that each segment  $s \in S(c)$ is contained inside $e_c$.
   The intersections of $\partial c$ with the line passing through $S(c)$ belong to $\grain(X)$ (\Cref{lem:algo:split}) and so do the two new vertices.
   In this way, the face $c$ in $G_2$ gets split into two faces in $G$.
    An internal face of $G$ is either a cell in $\Omega$, or a result of splitting a cell in $\Omega$, or it is a contraction of a simple $v$-homogeneous region of $\Omega$.
    In the first two cases, it is $(\dgrain(X), 3)$-traversable due to \Cref{lem:algo:split}.
    In the last case, it is $(\dgrain(X), \delta)$-traversable
    for $\delta = \Oh(b^3)$
    due to \Cref{lem:polyline-traverse}.

    \begin{claim}
        $G$ is connected.
    \end{claim}
    \begin{innerproof}
        Suppose it is not and let $F$ be a face incident to at least two connected components of $G$.
        $F$ cannot be the outer face because it surrounds a cycle corresponding to the boundary of $[0,b] \times [0,b]$ that has not been affected.
        If $F$ is an internal face, then it would need to originate from a contracted region $R$ that is not simple.
        This is impossible because we have only contracted simple regions.
    \end{innerproof}

    \begin{claim}
        $G$ has no bridges.
    \end{claim}
    \begin{innerproof}
        An edge $e$ in a plane graph forms a bridge if and only if it is incident to the same face on both sides.
        Such a face would need to originate from a single contracted region $R$ because initially each cell in a diagram is a convex polygon and the contracted regions are pairwise internally disjoint.
        But $\partial R$ is always a polyline without self-crossings and it cannot traverse $e$ twice, so this is impossible. 
    \end{innerproof}
    
    It remains to estimate $\bw(G)$.
    Constructing a branch decomposition of $G$ directly would be cumbersome, so instead we construct a tree decomposition and take advantage of \Cref{prop:bw-tw}.
    
    We define three vertex sets $V_t, U_t, D_t \sub V(G)$ for each node $t \in V(T)$.
    For a node $t$ the set $V_t$ comprises vertices lying in the interior of $\chi(t)$.
    For the root $r$ we define
    $D_r$ as the set of all vertices lying on the boundary of the box $[0,b] \times [0,b]$ and for a non-root $t$
    the set $D_t$ is given by vertices located on the boundary $\partial(\chi(t))$ and having at least one neighbor in $V_t$.
    For each $t \in V(T)$ the set $U_t$ is defined as $(V_t \cup D_t) \sm \bigcup_{z \in \child(t)} V_{z}$, where $\child(t) \sub V(T)$ is the set of children of $t$ (at most $k$ of them).
    
    \begin{claim}\label{claim:algo:boundary-vt}
        For each non-root $t \in V(T)$ it holds that $|D_t| \le 2(k\beta+1)$.
    \end{claim}
    \begin{innerproof}
        Recall that the faces of $G$ inside $\chi(t)$, that are incident to $\partial(\chi(t))$, correspond to the regions from ${\cal C}_t$, and that $|{\cal C}_t| \le k\beta$.

        First consider the corner case $|{\cal C}_t| = 1$.
        Since the only region in ${\cal C}_t$ is simple, this means that $\chi(t) \sm \nabla\chi(t)$ is empty, hence $V_t = \emptyset$ and so $D_t = \emptyset$.

        Assume now $|{\cal C}_t| \ge 2$.
        Then every vertex from $D_t$ is incident to two faces from ${\cal C}_t$.
        Consider a plane graph $H$ whose vertices are ${\cal C}_t \cup D_t$ plus one special vertex $u$, representing the outside of $\chi(t)$.
        We put an edge between $F \in {\cal C}_t$ and $v \in D_t$ whenever $v$ is incident to $F$.
        Next, we connect each  $v \in D_t$ to $u$.
        Clearly, $H$ is planar and each $v \in D_t$ has three neighbors in $V(H) \sm D_t$.
        From  \Cref{lem:prelim:planar3n} we infer that $|D_t| \le 2\cdot (|{\cal C}_t| + 1)$, concluding the proof.
    \end{innerproof}

    \begin{claim}\label{claim:algo:tw-ut}
        For each $t \in V(T)$ it holds that $\tw(G[U_t]) \le 6(k+1)$.
    \end{claim}
    \begin{innerproof}
        From the definition of a $k$-region decomposition, the region $O$ of $\Omega_1$, obtained from $\chi(t)$ by removing $\bigcup_{z \in \child(t)} \chi(z)$, has depth at most $k$.
        The depth of $O$ does not change in $\Omega_2$ because we only contract regions within the outer layer of $O$ (and only for non-root $t)$.
        Hence the subgraph of $G_2$, induced by the vertices from $O$ is $(k+1)$-outerplanar.
        The corresponding subgraph of $G$ is $2(k+1)$-outerplanar because each affected face of $G_2$ is being split in at most two.
        Consequently, $G[U_t]$ is also $2(k+1)$-outerplanar.
        The claim follows from \Cref{prop:outerplanar}.
    \end{innerproof}

    \begin{claim}\label{claim:algo:tw-vt}
        For each $t \in V(T)$ there exists a tree decomposition of $G[V_t \cup D_t]$ of width $\le 8(k+1)(k\beta+1)$.
        Furthermore, if $t\ne r$ then $D_t$ is contained in the root bag of this decomposition.
    \end{claim}
    \begin{innerproof}
        Note that for the open neighborhood of $V_t$ we have $N_G(V_t) \sub D_t$ and for a non-root $t$ we have equality.
    
        We perform induction bottom-up, starting from the leaves.
        If $t$ is a leaf, then $V_{t} \cup D_t = U_t$ and the current claim follows from the previous one by adding $D_t$ to all bags.
        We have $6(k+1) + 2(k\beta +1) \le 8(k+1)(k\beta+1)$.

        If $t$ is not a leaf, we have $V_t \cup D_t = U_t \cup \bigcup_{t' \in \child(t)} V_{t'}$.
        We take a tree decomposition of $G[U_t]$ of width $6(k+1)$ (from \Cref{claim:algo:tw-ut}) and add 
        \[
            \bigcup_{t' \in \child(t)} D_{t'} \cup 
            \begin{cases}
                D_t & \text{if } t \neq r \\
                \emptyset & \text{if } t = r \\
            \end{cases}
        \]
        (at most $2(k+1)(k\beta+1)$ vertices; \Cref{claim:algo:boundary-vt}) to all the bags.
        Let now $r^*$ denote the root of the obtained tree decomposition of $G[U_t]$.
        For every child $t'$ of $t$, we attach the tree decomposition of $G[V_{t'} \cup D_{t'}]$ (constructed inductively) by making its root adjacent to $r^*$.
        It remains to check that $6(k+1) + 2(k+1)(k\beta+1) + \le 8(k+1)(k\beta+1)$.
    \end{innerproof}

    \Cref{claim:algo:tw-vt} for $t=r$ yields a tree decomposition of $G[V_r \cup D_r] = G$ of width at most $8(k+1)(k\beta+1) \le 32\cdot k^2\beta$.
    By \Cref{prop:bw-tw}, it holds that $\bw(G) \le \tw(G) + 1$.
    We can thus set $f_{\ref{lem:algo:support}}(b,\eps) = 32\cdot k^2\beta + \delta \in \Oh(b^{20}/\eps^4)$.

    This concludes the proof of \Cref{lem:algo:support}.
\end{proof}

\subsection{Wrapping up}
\label{sec:wrap}

We are ready to describe our algorithm in detail and analyze it.
There is one difference compared to \Cref{sec:outline} -- in the base case we seek an independent collection of colinear segments instead of a single segment.
This is done in order to avoid adding further technicalities in \Cref{lem:algo:support}.
However, this does not complicate the algorithm much.

\begin{algorithm}[Polygonal DP]
\label{algo:polygon}
    The algorithm is given a set of segments~$X$ in $\rr^2$ with weights, 
    a set of points $A \sub \rr^2$, and an integer $\tau$.
    Then it considers the family $\cal Q$ of all simple $(A,\tau)$-polygons in the order of increasing area.
    For a polygon $Q \in \cal Q$ we set $\texttt{DP}[Q]$ to be a 
     subset of $X$ having maximal weight among the following choices.
    \begin{enumerate}
        \item A non-intersecting collection of colinear segments contained internally in $Q$.
        \item A union of $\texttt{DP}[Q_1]$ and $\texttt{DP}[Q_2]$ where $Q_1,Q_2 \in \cal Q$ are internally disjoint and both contained in $Q$.
    \end{enumerate}
    If none of the choices is available, we set $\texttt{DP}[Q] = \emptyset$. 
    The outcome of the algorithm is the maximum-weight encountered subset of $X$ for any $Q \in \cal Q$.
\end{algorithm}

It is straightforward that for every $Q \in \mathcal{Q}$, the set $\texttt{DP}[Q]$ is an independent subset of $X$ contained internally in $Q$.

\begin{lemma}
\label{lem:algo:runtime}
\Cref{algo:polygon} runs in time 
$|A|^{\Oh(\tau)} \cdot |X| + |X|^{\Oh(1)}$. 
\end{lemma}
\begin{proof}
    Clearly,  $|{\cal Q}| \le |A|^\tau$.
    Consequently, the number of triples $(Q,Q_1,Q_2)$ to be considered is at most  $|A|^{3\tau}$.
    For each $Q \in \cal Q$ we also need to find the maximum-weight collection $C$ of independent colinear segments inside $Q$.
    Let $X_1,X_2,\dots, X_\ell$ be the partition of $X$ into groups that are colinear.
    This partition can be precomputed in time $|X|^{\Oh(1)}$.
    For each $i \in [\ell]$ we
    consider the subset $X^Q_i \sub X_i$ of those segments that lie inside $Q$ and we
    seek the maximum-weight collection $C \sub X^Q_i$.
    This boils down to finding a maximum-weight independent set in an interval graph, which can be done in linear time.
\end{proof}

To prove our main theorem, we show that for sufficiently large $\tau$ the DP will detect an almost optimal solution.

\thmMain*
\begin{proof}
    By \Cref{lem:algo:reduce-to-box}
    we can reduce the problem to solving a $b$-bounded instance for $b = \Oh(\Delta/\eps)$.
    Hence, it suffices to solve a
    $b$-bounded instance in time $n^{\poly(b, \frac 1 \eps)}$.
    Let $X$ be an input to a $b$-bounded instance.
    Let $A = \texttt{cast}(\dgrain(X), O)$ where $O$ is the box $[-1,\, b+1] \times [-1,\, b+1]$ (see 
    \cref{def:algo:cast,def:double-grain}) -- we have $|A| = |X|^{\Oh(1)}$ and this construction takes polynomial time.
    We execute
    \Cref{algo:polygon} on input $(X,A,\tau^2)$, where $\tau = f_{\ref{lem:algo:support}}(b, \eps) \in \poly(b, \frac 1 \eps)$.
    Then due to  \Cref{lem:algo:runtime} the running time is  $|X|^{\poly(b, \frac 1 \eps)}$ and it remains to estimate the approximation factor.

    Let $S \sub X$ denote some fixed optimal solution. 
    By \Cref{lem:diagram:construct}, there exists an $\mathcal{L}(X)$-anchored $(b, \dcal)$-diagram that accommodates $S$.
    \Cref{lem:algo:support} states that there exist a subset
    $S_{apx} \sub S$, such that $w(S_{apx}) \ge (1-\eps)\cdot w(S)$, and an $A$-anchored plane graph $G$ that forms a support graph for $S_{apx}$.
    Furthermore, $G$ is connected, bridgeless, $\bw(G) \le \tau$, and each face of $G$ is $(A,\tau)$-traversable.
    Also, the outer face of $G$ is the boundary of $[0,b] \times [0,b]$
    and the set $A$ already includes the necessary points on $\partial O$.
    Hence, all the requirements of \Cref{lem:algo:sphere} are satisfied.
    This yields a polygonal decomposition $(\widehat T, \leaf,\polyg)$ of $G$ using $(A,\tau^2)$-polygons. 
    In particular, no polyline $\partial(\polyg(t))$ intersects $S_{apx}$ for any $t \in V(T)$.

    We argue that \Cref{algo:polygon} finds a solution no worse than $S_{apx}$.
    By the description of the algorithm, each polygon $\polyg(t)$, $t \in \widehat T$, will be considered at some point and each parent will be considered later than its children. 
    For each node $t \in V(\widehat T)$ we show inductively bottom-up that $w(\texttt{DP}[\polyg(t)]) \ge w(S_{apx} \cap \polyg(t))$.
    The base case  for leaves is clear since \Cref{algo:polygon} will consider an optimal maximum-weight independent set of colinear segments inside $\polyg(t)$.
    Consider now a non-leaf $t \in V(\widehat T)$ with children $t_1,t_2$.
    \Cref{lem:algo:sphere} guarantees that $\polyg(t_1), \polyg(t_2)$ are internally disjoint and both contained in $\polyg(t)$.
    Hence, their union will be considered as a possible choice for 
     $\texttt{DP}[\polyg(t)]$, implying that
     
     \begin{align*} 
     w(\texttt{DP}[\polyg(t)]) \ge  w(\texttt{DP}[\polyg(t_1)]) +  w(\texttt{DP}[\polyg(t_2)]) &\ge \\
     w(S_{apx} \cap \polyg(t_1)) + w(S_{apx} \cap \polyg(t_2)) &= w(S_{apx} \cap \polyg(t)).
     \end{align*}
    
     The last equality follows from the fact that $S_{apx} \cap \polyg(t)$ is the set of segments in the leaves of the subtree of $\widehat T$ rooted at $t$, which is a union of the sets of segments below $t_1$ and $t_2$. 
     This proves that \Cref{algo:polygon} will find a solution no worse than $S_{apx}$ when considering the polygon corresponding to the root $r$ of $\widehat T$, for which $S_{apx} \cap \polyg(r) = S_{apx}$.
     The theorem follows.
\end{proof}

\section{NP-hardness of MISS for Unit Axis-Parallel Segments}
\label{sec:nphard}

The goal of this section is to prove \cref{thm:main:nphard} which states that {\sc Maximum Independent Set of Unit Axis-Parallel Segments} is NP-hard.
To establish this, we will present a reduction from the {\sc Planar Monotone (2,3)-SAT} problem which was shown to be NP-hard by de Berg and Khosravi~\cite{BergK10}.\footnote{De Berg and Khosravi allow clauses with at most three literals. Clauses consisting of a single literal can be eliminated by unit propagation, which in polynomial time either shows that the formula is unsatisfiable, shows that it is satisfiable, or produces an equisatisfiable formula without such clauses, and which preserves monotonicity and the rectilinear representation.
Variables that no longer occur in any clause are then discarded. Hence the problem remains NP-hard when every clause has two or three literals.}
For clarity, we first recall the formal definition of the {\sc Planar Monotone (2,3)-SAT} problem: 

\defproblem{Planar Monotone (2,3)-SAT}
{A \emph{rectilinear} planar representation of a CNF formula $\Phi$ in which every clause consists of two or three literals, each variable is a horizontal segment on the $x$-axis, each clause is a horizontal segment above or below the $x$-axis with straight-line vertical connections to the variables it includes.
There are no clauses including both positive and negative occurrences of variables.
All positive clauses are above the $x$-axis and all negative clauses are below the $x$-axis.}
{Check whether~$\Phi$ is satisfiable.}

\begin{figure}[t]
\centering
\begin{tikzpicture}
\definecolor{light-gray}{gray}{0.90}
\tikzstyle{every node}=[inner sep=1pt,fill=light-gray]

\begin{scope}[shift={(0,0)}, xscale=0.4, yscale=0.23]

\foreach \i in {-1,...,30} {
        \draw[gray!30] (\i,13) -- (\i,-17);
    }

\foreach \i in {-17,...,13} {
        \ifodd\i
            \draw[gray!30] (-1,\i) -- (30,\i);
        \fi
    }

\draw[very thick, gray] (-1,0) -- (30,0);

\draw[fill=light-gray] (0,1) rectangle (4,-1);
\node (x1) at (2,0) {$x_1$};

\draw[fill=light-gray] (5,1) rectangle (9,-1);
\node (x2) at (7,0) {$x_2$};

\draw[fill=light-gray] (10,1) rectangle (14,-1);
\node (x3) at (12,0) {$x_3$};

\draw[fill=light-gray] (15,1) rectangle (21,-1);
\node (x4) at (18,0) {$x_4$};

\draw[fill=light-gray] (22,1) rectangle (24,-1);
\node (x5) at (23,0) {$x_5$};

\draw[fill=light-gray] (25,1) rectangle (29,-1);
\node (x6) at (27,0) {$x_6$};

\draw[fill=light-gray] (3,5) rectangle (12,7);
\node (c1) at (7.5,6) {$x_1 \vee x_2 \vee x_3$};
\draw[very thick] (3.5,1) -- (3.5,5);
\draw[very thick] (6.5,1) -- (6.5,5);
\draw[very thick] (11.5,1) -- (11.5,5);

\draw[fill=light-gray] (15,5) rectangle (27,7);
\node (c1) at (21,6) {$x_4 \vee x_4 \vee x_6$};
\draw[very thick] (16.5,1) -- (16.5,5);
\draw[very thick] (18.5,1) -- (18.5,5);
\draw[very thick] (26.5,1) -- (26.5,5);

\draw[fill=light-gray] (1,9) rectangle (29,11);
\node (c1) at (15,10) {$x_1 \vee x_3 \vee x_6$};
\draw[very thick] (1.5,1) -- (1.5,9);
\draw[very thick] (13.5,1) -- (13.5,9);
\draw[very thick] (28.5,1) -- (28.5,9);

\draw[fill=light-gray] (7,-5) rectangle (16,-7);
\node (c1) at (11.4,-6) {$\overline{x_2} \vee \overline{x_3} \vee \overline{x_4}$};
\draw[very thick] (7.5,-1) -- (7.5,-5);
\draw[very thick] (10.5, -1) -- (10.5,-5);
\draw[very thick] (15.5,-1) -- (15.5,-5);

\draw[fill=light-gray] (2,-9) rectangle (18,-11);
\node (c1) at (9.5,-10) {$\overline{x_1} \vee \overline{x_2} \vee \overline{x_4}$};
\draw[very thick] (2.5,-1) -- (2.5,-9);
\draw[very thick] (5.5, -1) -- (5.5,-9);
\draw[very thick] (17.5,-1) -- (17.5,-9);

\draw[fill=light-gray] (0,-13) rectangle (23,-15);
\node (c1) at (12.5,-14) {$\overline{x_1} \vee \overline{x_4} \vee \overline{x_5}$};
\draw[very thick] (0.5,-1) -- (0.5,-13);
\draw[very thick] (19.5,-1) -- (19.5,-13);
\draw[very thick] (22.5, -1) -- (22.5,-13);


\end{scope}

\end{tikzpicture}
\caption{A planar monotone (2,3)-SAT formula (after the transformation) with variables $x_1,\ldots,x_6$;
positive clauses $\phi_1 = \{x_1, x_2, x_3 \}$, $\phi_{2} = \{x_1, x_3, x_6\}$, and $\phi_3 = \{x_4, x_6 \}$, where the two-literal clause $\phi_3$ is replaced by $x_4 \vee x_4 \vee x_6$;
and negative clauses  $\phi_4 = \{ \overline{x_1}, \overline{x_4}, \overline{x_5} \}$, $\phi_5 = \{ \overline{x_1}, \overline{x_2}, \overline{x_4}\}$, and $\phi_6 = \{ \overline{x_2}, \overline{x_3}, \overline{x_4}\}$.
} 
\label{fig:sat}
\end{figure}
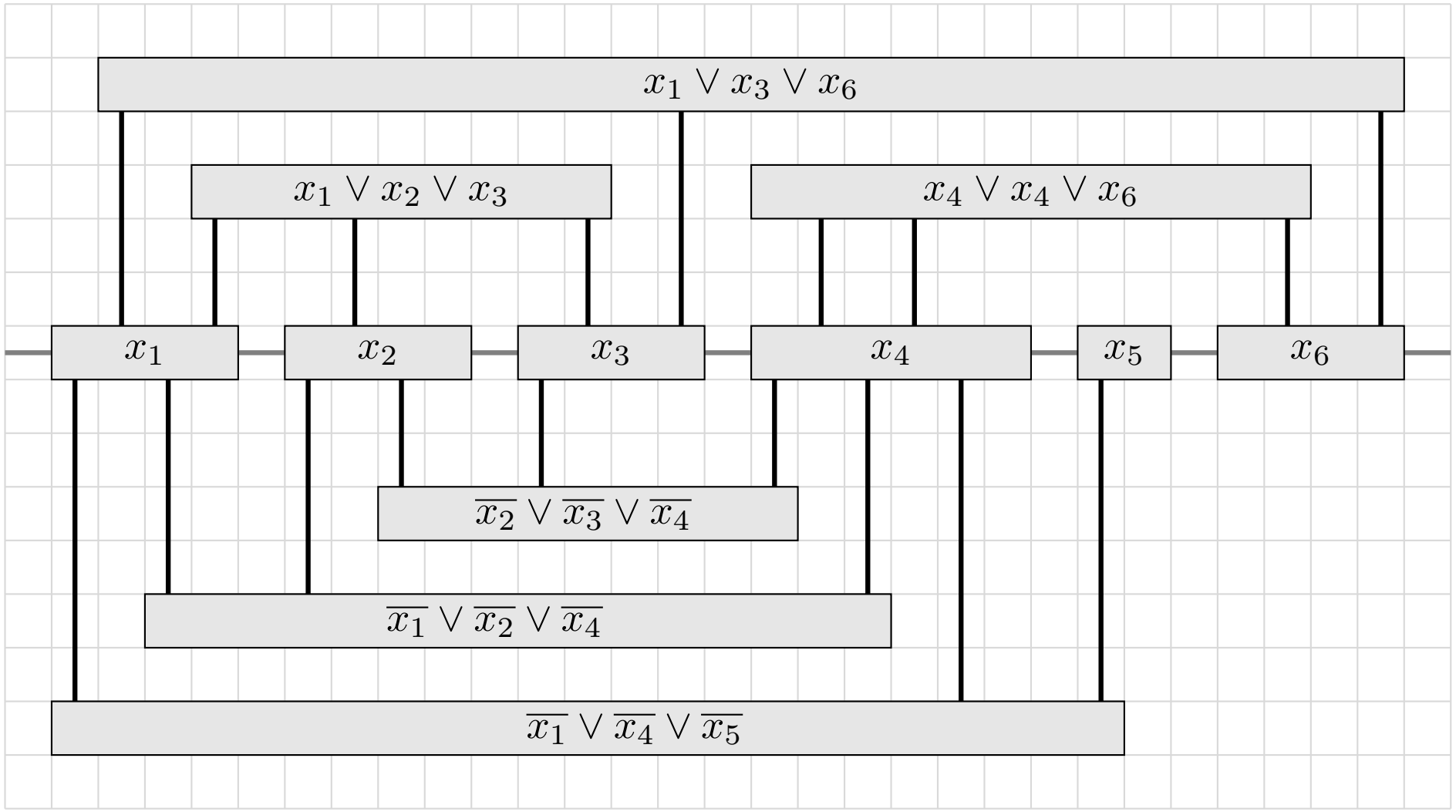

For a planar monotone (2,3)-SAT formula $\Phi$ together with its planar rectilinear representation we proceed as follows.
First, we get rid of the clauses with two literals by repeating one of their literals.
That is, every positive clause $x_i \vee x_j$ is replaced by the clause $x_i \vee x_j \vee x_j$, and in the rectilinear representation we duplicate the vertical connection between this clause and $x_j$, placing the copy right next to the original one; negative clauses with two literals are handled analogously.
Clearly, the new formula is equivalent to $\Phi$ and its representation remains planar and rectilinear.
So from now on we assume that every clause of $\Phi$ consists of exactly three literals, which are not necessarily distinct; accordingly, we treat clauses as multisets of literals.
In particular, by an \emph{occurrence} of a literal in a clause we mean an element of this clause counted with multiplicity: a repeated literal has two occurrences in the clause, each having its own vertical connection.
Throughout this section, the length of a path or of a cycle of segments is the number of its segments.
Let $n$ and $m$ denote the number of variables and clauses, respectively, in $\Phi$.
Let $x_1, \ldots, x_n$ be the variables in $\Phi$ and let $\phi_1, \ldots, \phi_m$ be the clauses in $\Phi$.
For a variable $x_i$, let $\occ(x_i)$ denote the maximum of the number of occurrences of the literal $x_i$ and the number of occurrences of the literal~$\overline{x_i}$ in the clauses of $\Phi$.
We start by transforming the rectilinear drawing of~$\Phi$ into a representation with the following properties (see \cref{fig:sat} for an illustration).
\begin{enumerate}
\item Each segment representing the variable $x_i$ is replaced by a rectangle of height~$1$ and length $2\occ(x_i)$ with integer coordinates. 
All of those rectangles have the same vertical coordinates and the distance between any consecutive such rectangles for the variables is equal to~$1$.
\item The vertical segments representing the occurrences of the variable $x_i$ in positive clauses are  arranged as follows.
Any two consecutive segments are at distance $2$ from each other. 
And the leftmost such segment is at distance $1.5$ from the left side of the rectangle representing $x_i$.
\item The vertical segments representing the occurrences of the variable $x_i$ in negative clauses are  arranged as follows.
Any two consecutive segments are at distance $2$ from each other. 
And the leftmost such segment is at distance $0.5$ from the left side of the rectangle representing $x_i$.
\item Each segment representing a positive clause $\phi_t = \{x_i, x_j, x_k\}$ is replaced by a rectangle of height~$1$ with integer coordinates. 
The horizontal coordinates of this rectangle are chosen so that it encompasses all vertical segments representing the occurrences of the literals in this clause.
The rectangle is placed at a non-zero even-length vertical distance from the rectangles representing $x_i$, $x_j$, and $x_k$ and we do so in such a way that 
no two clause rectangles touch---observe that vertical coordinates of absolute values upper-bounded by~$\Oh(m)$ suffice to achieve this.
We proceed analogously for the negative clauses.
\end{enumerate}
Note that once the rectangles for each variable are created, we can process the positive (``top side'') and negative (``bottom side'') literals independently using a sweep-line that moves horizontally and horizontally scales and vertically moves the representation of each clause if necessary. 
So such a representation of $\Phi$ can be obtained in 
time polynomial in $n+m$ and has size polynomial in $n+m$.

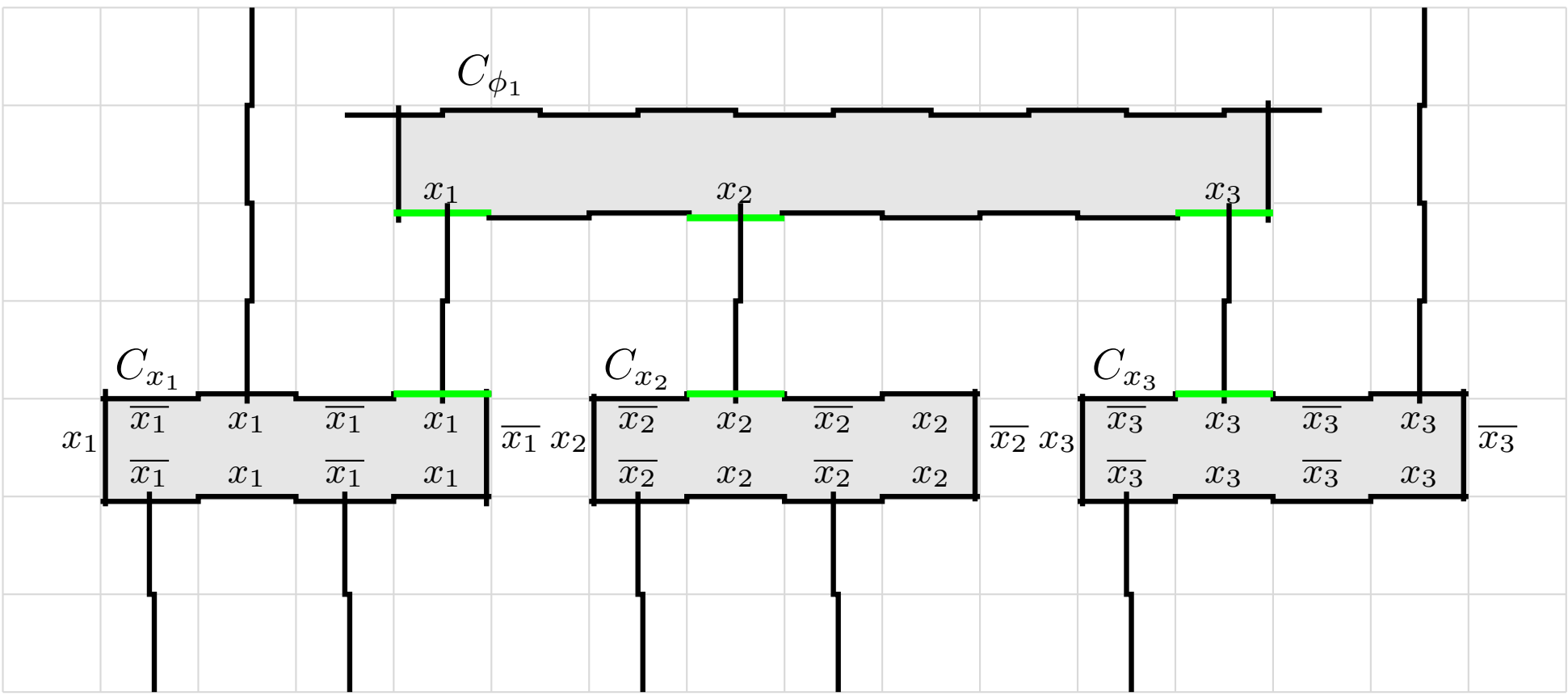
\begin{figure}[t]
\centering
\begin{tikzpicture}[xscale = 0.4,yscale=0.4]
\definecolor{light-gray}{gray}{0.90}

\foreach \i in {-2,0,...,30} {
        \draw[gray!30] (\i,9) -- (\i,-5);
    }

\foreach \i in {-5,-3,...,9} {
            \draw[gray!30] (-2,\i) -- (30,\i);
    }

\tikzstyle{every node}=[inner sep=1pt]


\begin{scope}[shift={(6,5.8)}]

\draw[fill=light-gray, draw=none] (0,-1.07) rectangle (18,1.07);

\node at (2,1.8) {$C_{\phi_1}$};

\begin{footnotesize}
\node at (1,-0.6) {$x_1$};
\node at (7,-0.6) {$x_2$};
\node at (17,-0.6) {$x_3$};
\end{footnotesize}
\draw[very thick] (0.1,-1.2)--(0.1,1.2);
\draw[very thick] (17.9,-1.2)--(17.9,1.3);
\draw[ultra thick, green] (0,-1)--(2,-1);
\draw[very thick] (1.9,-1.1)--(4,-1.1)--(4,-1)--(6.1,-1);
\draw[ultra thick, green] (6,-1.1)--(8,-1.1);
\draw[very thick] (7.9,-1)--(10,-1)--(10,-1.1)--(12,-1.1)--(12,-1)--(14,-1)--(14,-1.1)--(16.1,-1.1);

\draw[ultra thick, green] (16,-1)--(18,-1);

\draw[very thick] (-1,1)--(1,1)--(1,1.1)--(3,1.1)--(3,1)--
(5,1)--(5,1.1)--(7,1.1)--(7,1)--(9,1)--
(9,1.1)--(11,1.1)--(11,1)--(13,1)--(13,1.1)--(15,1.1)--(15,1)--(17,1)--(17,1.1)--(19,1.1);

\end{scope}

\begin{scope}[shift={(0,0)}]
\draw[fill=light-gray, draw=none] 
(0,-1.07) rectangle (8,1.07);

\node at (1,1.6) {$C_{x_1}$};

\begin{footnotesize}
\node[anchor=south] at (-0.4,-0.2) {$x_1$};
\node[anchor=south] at (1,0.2) {$\overline{x_1}$};
\node[anchor=south] at (3,0.2) {$x_1$};
\node[anchor=south] at (5,0.2) {$\overline{x_1}$};
\node[anchor=south] at (7,0.2) {$x_1$};

\node[anchor=south] at (1,-0.9) {$\overline{x_1}$};
\node[anchor=south] at (3,-0.9) {$x_1$};
\node[anchor=south] at (5,-0.9) {$\overline{x_1}$};
\node[anchor=south] at (7,-0.9) {$x_1$};
\node[anchor=south] at (8.6,-0.2) {$\overline{x_1}$};
\end{footnotesize}

\draw[very thick] (0.1,-1.2)--(0.1,1.2);
\draw[very thick] (7.9,-1.2)--(7.9,1.2);

\draw[very thick] (3,0.9) -- (3,3)--(3.1,3)--(3.1,5)--(3,5)--(3,7)--(3.1,7)--(3.1,9);

\draw[very thick] (7,0.9) -- (7,3)--(7.1,3)--(7.1,5);

\draw[very thick] (1,-0.9) -- (1,-3)--(1.1,-3)--(1.1,-5);

\draw[very thick] (5,-0.9) -- (5,-3)--(5.1,-3)--(5.1,-5);

\draw[very thick] (0,1)--(2,1)--(2,1.1)--(4,1.1)--(4,1)--(6,1)--(6,1.1)--(8,1.1);

\draw[ultra thick, green] (6,1.1)--(8,1.1);
\draw[very thick] (0,-1.1)--(2,-1.1)--(2,-1)--(4,-1)--(4,-1.1)--(6,-1.1)--(6,-1)--(8,-1);

\end{scope}

\begin{scope}[shift={(10,0)}]
\draw[fill=light-gray, draw=none] 
(0,-1.07) rectangle (8,1.07);
\node at (1,1.6) {$C_{x_2}$};
\begin{footnotesize}
\node[anchor=south] at (-0.4,-0.2) {$x_2$};
\node[anchor=south] at (1,0.2) {$\overline{x_2}$};
\node[anchor=south] at (3,0.2) {$x_2$};
\node[anchor=south] at (5,0.2) {$\overline{x_2}$};
\node[anchor=south] at (7,0.2) {$x_2$};

\node[anchor=south] at (1,-0.9) {$\overline{x_2}$};
\node[anchor=south] at (3,-0.9) {$x_2$};
\node[anchor=south] at (5,-0.9) {$\overline{x_2}$};
\node[anchor=south] at (7,-0.9) {$x_2$};
\node[anchor=south] at (8.6,-0.2) {$\overline{x_2}$};
\end{footnotesize}

\draw[very thick] (0.1,-1.2)--(0.1,1.1);
\draw[very thick] (7.9,-1.1)--(7.9,1.2);

\draw[very thick] (3,0.9) -- (3,3)--(3.1,3)--(3.1,5);

\draw[very thick] (1,-0.9) -- (1,-3)--(1.1,-3)--(1.1,-5);

\draw[very thick] (5,-0.9) -- (5,-3)--(5.1,-3)--(5.1,-5);

\draw[very thick] (0,1)--(2,1)--(2,1.1)--(4,1.1)--(4,1)--(6,1)--(6,1.1)--(8,1.1);
\draw[ultra thick, green] (2,1.1)--(4,1.1);

\draw[very thick] (0,-1.1)--(2,-1.1)--(2,-1)--(4,-1)--(4,-1.1)--(6,-1.1)--(6,-1)--(8,-1);

\end{scope}

\begin{scope}[shift={(20,0)}]
\draw[fill=light-gray, draw=none] 
(0,-1.07) rectangle (8,1.07);

\node at (1,1.6) {$C_{x_3}$};

\begin{footnotesize}
\node[anchor=south] at (-0.4,-0.2) {$x_3$};
\node[anchor=south] at (1,0.2) {$\overline{x_3}$};
\node[anchor=south] at (3,0.2) {$x_3$};
\node[anchor=south] at (5,0.2) {$\overline{x_3}$};
\node[anchor=south] at (7,0.2) {$x_3$};

\node[anchor=south] at (1,-0.9) {$\overline{x_3}$};
\node[anchor=south] at (3,-0.9) {$x_3$};
\node[anchor=south] at (5,-0.9) {$\overline{x_3}$};
\node[anchor=south] at (7,-0.9) {$x_3$};
\node[anchor=south] at (8.6,-0.2) {$\overline{x_3}$};
\end{footnotesize}

\draw[very thick] (0.1,-1.2)--(0.1,1.1);
\draw[very thick] (7.9,-1.1)--(7.9,1.2);

\draw[very thick] (3,0.9) -- (3,3)--(3.1,3)--(3.1,5);

\draw[very thick] (7,0.9) -- (7,3)--(7.1,3)--(7.1,5)--(7,5)--(7,7)--(7.1,7)--(7.1,9);

\draw[very thick] (1,-0.9) -- (1,-3)--(1.1,-3)--(1.1,-5);


\draw[very thick] (0,1)--(2,1)--(2,1.1)--(4,1.1)--(4,1)--(6,1)--(6,1.1)--(8,1.1);
\draw[ultra thick, green] (2,1.1)--(4,1.1);

\draw[very thick] (0,-1.1)--(2,-1.1)--(2,-1)--(4,-1)--(4,-1.1)--(6,-1.1)--(6,-1)--(8,-1);

\end{scope}

\end{tikzpicture}
\caption{Gadgets placed around the rectangles representing the variables $x_1$, $x_2$, and $x_3$, and around the rectangle representing the clause $\phi_1 = \{x_1, x_2, x_3\}$. Designated segments in~$C_{\phi_1}$ are drawn green. The consecutive segments on the vertical paths, and around the rectangles, intersect.
The minor shifts of segments appear in the picture only to ensure legibility.} 
\label{fig:sat_gadgets}
\end{figure}

Now we construct an instance $X(\Phi)$ of the {\sc Maximum Independent Set of Unit Axis-Parallel Segments} problem as follows (see \cref{fig:sat_gadgets} for an illustration):
\begin{enumerate}
\item For each variable $x_i$, we construct a cycle $C_{x_i}$ (called \emph{variable cycle})
consisting of $2\p(x_i)$ segments, where $\p(x_i) = 2 \occ(x_i)+1$.
The segments of $C_{x_i}$ are placed so that they coincide with the boundary of rectangle representing $x_i$. 
Observe that because the perimeter of the rectangle representing $x_i$ has length precisely $2\p(x_i)$, there is a unique such placement of segments: in this placement any two consecutive segments share the endpoint only and any two non-consecutive distinct segments are disjoint.
We label the segments in $C_{x_i}$ alternately with $x_i$ and $\overline{x_i}$ so that the segment on the left side of the rectangle representing $x_i$ is labeled $x_i$.
\item For each positive clause $\phi_t = \{x_i, x_j, x_k\}$, we construct a cycle $C_{\phi_t}$ (i.e., any two consecutive segments are non-disjoint while any two non-consecutive segments are disjoint) with the following properties:
\begin{itemize}
\item The segments of $C_{\phi_t}$ encircle the rectangle representing the clause $\phi_t$. 
\item In the lower part of $C_{\phi_t}$, which lies on the bottom side of the rectangle representing~$\phi_t$, we place three \emph{designated} segments, one for each occurrence of a literal in $\phi_t$.
The designated segment of an occurrence of $x_i$ (respectively $x_j$, $x_k$) is labeled $x_i$ (respectively $x_j$, $x_k$) and has the same $x$-coordinates as the segment labeled $x_i$ (respectively $x_j$, $x_k$) on the top side of the variable cycle $C_{x_i}$ (respectively $C_{x_j}$, $C_{x_k}$) corresponding to this occurrence.
Note that if $\phi_t$ contains a repeated literal, then two designated segments of $C_{\phi_t}$ have the same label; they correspond, however, to two different segments of the variable cycle.
\item The remaining segments of $C_{\phi_t}$ are arranged so that once the three designated segments are removed, the cycle $C_{\phi_t}$ decomposes into three paths, each of even length. 
Observe that the distance $d$ between two consecutive vertical lines attached to the rectangle representing~$\phi_t$ is at least two (it equals two only if both lines represent occurrences of the same repeated literal, and it is at least three otherwise).
So the gap between the corresponding designated segments has width $d-1 \geq 1$, and hence it is possible to either fill it with $d-1$ segments so that any consecutive two only share an endpoint, or with $d$ segments so that each two consecutive overlap and non-consecutive are disjoint.
In both cases, the segments filling the gap can be chosen so that none of them contains the midpoint of a designated segment, i.e., the point where the designated segment is touched by the vertical path introduced in the next step.
The third path goes around the remaining part of the rectangle representing~$\phi_t$.
It consists of unit segments sharing endpoints that cover the parts of the bottom side of the rectangle to the left of the leftmost and to the right of the rightmost designated segment, of the two vertical sides of the rectangle, each covered by a single unit segment, and of unit segments covering its top side.
The top side has integer width $w\geq 3$, and we cover it either by $w$ segments such that any two consecutive ones share only an endpoint, or by $w+1$ segments whose consecutive left endpoints are at distance $(w-1)/w>1/2$; in both cases, only the first and the last of them touch the vertical sides.
This allows us to choose the parity of the third path as well.
Hence $C_{\phi_t}$ consists of the three designated segments and three paths of even length; we denote its length by $2\p(\phi_t)+1$.
\end{itemize}
An analogous construction is performed for negative clauses.
\item For each occurrence of variable $x_i$ in positive clause $\phi_t$, we place an even-length path of co-linear vertical segments along the vertical segment representing this occurrence so that the following properties are satisfied.
Any two consecutive segments share only an endpoint and non-consecutive segments are disjoint. 
The first segment touches the segment labeled $x_i$ in $C_{x_i}$ corresponding to this occurrence and the last segment touches the designated segment of this occurrence in $C_{\phi_t}$. 
An analogous construction is performed for every occurrence of a negative literal in a negative clause. 
Let $2\p$ denote the total length of all paths introduced in this step.
\end{enumerate}
This completes the construction of $X(\Phi)$;
it is straightforward to verify that it can be computed in time polynomial in $n+m$.

First we argue that any independent set $I$ in $X(\Phi)$
has size at most
\[
\sum_{i=1}^n \p(x_i) \;+\; \sum_{t=1}^m \p(\phi_t) \;+\; \p.
\]
Indeed, $I$ may contain:
\begin{itemize}
    \item At most $\p(x_i)$ segments from every cycle $C_{x_i}$ (as $|C_{x_i}|=2\p(x_i)$). 
    And if it contains exactly $\p(x_i)$ segments, then these consist entirely of segments labeled $x_i$ or entirely of segments labeled $\overline{x_i}$.
    \item At most $\p(\phi_t)$ segments from every cycle $C_{\phi_t}$ (as $|C_{\phi_t}| = 2 \p(\phi_t)+1$).
    \item At most $\p$ segments from the paths representing occurrences of the literals in the clauses, namely at most half from each path representing an occurrence of a literal in a clause.
    And if $I$ contains $\p$ segments from these paths, then for each such path it takes exactly half of the segments and at least one end-segment of each such path is in $I$. 
\end{itemize}

\begin{lemma}
\label{lem:sat-ind-set}
Let $\phi_t$ be a clause in $\Phi$ and let 
$s^1_t$, $s^2_t$, and $s^3_t$ be the designated segments of~$C_{\phi_t}$.
\begin{enumerate}
    \item \label{item:sat-ind-set-non-existence} Every independent set in $C_{\phi_t}$ that contains none of the segments $s^1_t$, $s^2_t$, or $s^3_t$ has size at most $\p(\phi_t) - 1$.
    \item \label{item:sat-ind-set-existence} For each $r \in \{1,2,3\}$, there exists an independent set in $C_{\phi_t}$ of size $\p(\phi_t)$ that contains the segment $s^r_t$ and contains none of the segments in $\{s^1_t, s^2_t, s^3_t\} \setminus \{s^r_t\}$.
\end{enumerate}
\end{lemma}
\begin{proof}
To verify~\Cref{item:sat-ind-set-non-existence}, observe that any independent set in $C_{\phi_t}$ that avoids the segments $s^1_t, s^2_t, s^3_t$ can contain at most half of the segments from each even path obtained after removing these segments from the cycle $C_{\phi_t}$. 
Since the total size of the cycle is $2\p(\phi_t)+1$, the 
total length of those paths is $2\p(\phi_t)-2$ and hence, the
size of such an independent set is at most $\p(\phi_t)-1$.

To construct an independent set~$I$ with the properties stated in~\Cref{item:sat-ind-set-existence}, we proceed as follows.
Start by adding $s^r_t$ into $I$.
Then consider the three pairwise disjoint paths of even length obtained from $C_{\phi_t}$ by removing the segments $s^1_t, s^2_t, s^3_t$.
On each of the two paths adjacent to $s^r_t$ we start with a segment at distance exactly two from $s^r_t$ on $C_{\phi_t}$ and then add every second segment into $I$.
And from the third such path we start with an arbitrary endpoint and add every second segment into $I$.
By construction, $I$ is an independent set.
Because these three paths have total length $2\p(\phi_t)-2$, the cardinality of the constructed set $I$ is $(2\p(\phi_t)-2)/2 + 1 = \p(\phi_t)$.
\end{proof}

We now claim that $\Phi$ is satisfiable if and only if $X(\Phi)$ has an independent set of size
\[\sum_{i=1}^n \p(x_i) + \sum_{t=1}^m \p(\phi_t) + \p.\]

First, let the formula $\Phi$ be satisfiable and fix a satisfying assignment of its variables.
We claim that in the instance $X(\Phi)$ we can find an independent set $I$ of the above cardinality. 

If a variable $x_i$ has value \textsc{true}, we add to $I$ all segments labeled $\overline{x_i}$ from $C_{x_i}$; 
otherwise, we add to $I$ all segments labeled $x_i$ from $C_{x_i}$. 
From each path $P$ representing an occurrence of the variable $x_i$ in a clause of $\Phi$, we select every second segment into~$I$ starting as follows. 
If the corresponding segment $s$ from $C_{x_i}$ is not in $I$, we start with the vertical segment $y$ adjacent to $s$.
And otherwise, we start with the unique neighbor of $y$ on $P$.
By construction, the set $I$ constructed so far is independent.

Now for every positive clause $\phi_t = \{x_i, x_j, x_k\}$ we proceed as follows.  
Since $\Phi$ evaluates to \textsc{true}, at least one of the literals $x_i$, $x_j$, $x_k$, say $x$, is \textsc{true}.
Let $s'$ be the designated segment of an occurrence of $x$ in $\phi_t$.
By \Cref{lem:sat-ind-set} \cref{item:sat-ind-set-existence}, we may add to~$I$ the segment $s'$ and $\p(\phi_t)-1$ additional segments of $C_{\phi_t}$ none of which is designated, keeping the property that $I$ is independent restricted to $C_{\phi_t}$.
Because $x$ is \textsc{true}, no segment labeled $x$ on $C_{x}$ belongs to~$I$.
Hence, on the path representing the occurrence of $x$ corresponding to $s'$, the end-segment adjacent to $s'$ does not belong to $I$---thus $I$ remains independent after this step.
We handle the negative clauses in $\Phi$ in the same manner, thereby constructing an independent set $I$ of size
$\sum_{i=1}^n \p(x_i) + \sum_{t=1}^m \p(\phi_t) + \p$.

For the other direction, let $X(\Phi)$ admit an independent set of size
$\sum_{i=1}^n \p(x_i) + \sum_{t=1}^m \p(\phi_t) + \p$.
We use this set to construct an assignment for the variables of $\Phi$ that satisfies all clauses.
Since the size of $I$ attains the upper bound proved above, each of the bounds listed there is attained: $I$ contains exactly $\p(x_i)$ segments of every cycle $C_{x_i}$, exactly $\p(\phi_t)$ segments of every cycle $C_{\phi_t}$, and exactly $\p$ segments from the paths.
As argued above, in each cycle~$C_{x_i}$, the set $I$ either contains all segments labeled $x_i$---in which case we set~$x_i$ to \textsc{false}, or it contains all segments labeled~$\overline{x_i}$---in which case we set~$x_i$ to \textsc{true}.

Let $\phi_t$ be a positive clause, say $\phi_t = \{x_i, x_j, x_k\}$.
As argued above, $I$ contains exactly $\p(\phi_t)$ segments from the cycle $C_{\phi_t}$. 
\Cref{lem:sat-ind-set} \cref{item:sat-ind-set-non-existence} implies that $I$ contains a designated segment of $C_{\phi_t}$, say $s$.
Without loss of generality, assume that $s$ is labeled~$x_i$.
Let $P$ be the path of segments representing the occurrence of $x_i$ in $\phi_t$ corresponding to $s$.
Above we argued that $I$ contains at least one end-segment of $P$.
As $s$ belongs to $I$, $I$ does not contain the end-segment of $P$ adjacent to $s$. 
So the independent set $I$ contains the end-segment adjacent to the corresponding segment $s'$ of $C_{x_i}$.
Therefore, the segment $s'$ does not belong to $I$.
Because $\phi_t$ is a positive clause, the segment $s'$ is labeled $x_i$. As $s' \notin I$, the set $I$ contains all segments labeled $\overline{x_i}$ from $C_{x_i}$, so the constructed assignment sets $x_i$ to \textsc{true} and satisfies $\phi_t$.
A similar argument applies to every negative clause.
Therefore all clauses of $\Phi$ are satisfied, and $\Phi$ is satisfiable.
This completes the proof of \cref{thm:main:nphard}.

\section{Conclusion}

We have obtained a new connection between the plane-cutting DP and branchwidth, unlocking the potential of the graph-theoretical toolbox in the analysis of dynamic programming.
We employed this technique to show that the DP over low-order polygons yields a PTAS for finding a maximum weight independent set of segments in fixed directions and with bounded length ratio.
Following the convention of \cite{AdamaszekHW19} one can also consider ``$\delta$-large'' trapezoids in fixed directions.
We conjecture that our analysis could be extended to handle this scenario using the same diagram but we decided to focus on the most fundamental case of segments. 

There are two main directions for future work.
First, can we use branch decompositions to analyze the DP for segments of arbitrary lengths?
Already beating the 2-approximation in the axis-parallel case would be a major step forward.
This is also the first step towards breaching the factor 2 for the case of axis-parallel rectangles.
Second, can we get rid of the assumption that the set of directions is fixed?
To the best of our knowledge, no $\Oh(1)$-approximation is known even in the case of unit segments in arbitrary directions.

\section{Technical proofs}
\label{sec:technical}
In this section we provide the proofs omitted from \Cref{sec:region-decomp}.

\lemmaFreeLeg*

\begin{proof}
    Since $(A, A')$ is an edge of $G_R^v$ and $A$ is $v$-homogeneous, the region $A'$ is $v$-mixed.
    Suppose there is a cell $c \in A$ such that all of its legs are adjacent to some cell in $A'$, then $c$ is a $v$-cell.
    In the remainder of the proof, we show that $A$ is heavy, contradicting the assumption.

    Let $x_1$ and $x_2$ be the bases of the cell $c$.
    And let $l$ and $r$ denote the legs of the cell $c$ preceding and following, respectively, $x_1$ when traversing the boundary of $c$ in clockwise direction.
    By assumption, each of $l$ and $r$ shares a point with the boundary of $A'$.
    Fix a point $p_l$ (resp.\ $p_r$) of $l$ (resp.\ $r$) adjacent to the boundary of $A'$.
    Then each of $p_l$ and $p_r$ belongs to a boundary of the region~$A'$.     

    \begin{claim}
        The points $p_l$ and $p_r$ belong to the same boundary of the region $A'$.
    \end{claim}
    \begin{innerproof}
        Each of the points $p_l$ and $p_r$ belongs to some boundary of $A'$. 
        Furthermore, every curve connecting two points on different boundaries of $A'$ necessarily contains an internal point of $A'$.
        Since both $p_l$ and $p_r$ belong to the boundary of the cell $c$, there is a curve, say~$\phi^*$, with endpoints $p_l$ and $p_r$ such that each of its internal points is an internal point of~$c$.
        Recall that $c$ is contained in $A$ which is internally disjoint from $A'$.
        So if $p_l$ and $p_r$ would belong to different boundaries of $A'$, then the curve $\phi^*$ connecting them would contain an internal point of $A'$---contradicting disjointness of $A$ and $A'$. 
    \end{innerproof}  

    So let $\beta$ be the boundary of $A'$ to which both points $p_l$ and $p_r$ belong.
    Because no four cells touch in $\Omega$, $\beta$ is a simple closed curve.
    Let $x \in \{x_1, x_2\}$ be a base of $c$.
    Suppose that every point of $x$ belongs to $\beta$. 
    Then for every point $p$ of $x$ there exists a cell, say $c_x$, from $A'$ such that $p$ lies on the boundary of $c_x$.
    If $c_x$ would be a cell from $S \cup L$, the region $A$ containing $c$ would be heavy and this is not the case by assumption.
    Thus the cell $c_x$ is a $w$-cell for some direction $w \neq v \in \mathcal{D}$.
    Since no four cells touch in $\Omega$ (cf.\ \cref{item:no-four-cells-touch}), the cells adjacent to the cell $c$ at the interior of $x$ form a comb again implying that $A$ is heavy---a contradiction.
    Hence, each of the bases $x_1$ and $x_2$ contains a point $p_1$ (resp.\ $p_2$) that does not belong to $\beta$.    
    Let now $R_\beta$ denote the polygon enclosed by $\beta$. 
    
    If $\beta$ is a hole boundary of $A'$, the following holds.
    Since the region $A$ shares a point with the hole boundary of the region $A'$, the region $A$ is contained inside the hole $R_\beta$ of $A'$.
    By \cref{lem:homogeneous-region-surrounded-d-dir}, the region $A$ is heavy contradicting the assumption.

    So we remain with the case that $\beta$ is the outer boundary of $A'$.
    In this case $R_\beta$ consists of $A'$ and its holes.
    And the cell $c$ lies outside the region $R_\beta$.
    Both $\beta$ and the boundary of~$c$ are closed curves so we can define 
    the set $\pcal$ of faces into which the plane is partitioned by $\beta$ together with the boundary of $c$.
    The regions $R_\beta$ and $c$ are internally disjoint so we have~$R_\beta \in \pcal$ and~$c \in \pcal$.
    \begin{claim}
        The inner face $c$ is the only face in $\pcal$ such that both $p_1$ and $p_2$ lie on the boundary of this face.
    \end{claim}
    \begin{innerproof}
        Suppose there is a face $F' \in \pcal \setminus \{c\}$ such that both $p_1$ and $p_2$ lie on the boundary of $F'$.
        Then there is a simple curve $\psi$ connecting $p_1$ and $p_2$ whose every internal point is contained in $F'$, and in particular $\psi$ is internally disjoint from $c$ (i.e., it runs outside $c$) and $\beta$.
        Furthermore, recall that neither $p_1$ nor $p_2$ belongs to $\beta$ so the curve $\psi$ is fully disjoint from $\beta$.
        The union of the boundary of the cell $c$ together with the curve $\psi$ partitions the plane into two inner faces, one of them being the cell $c$, and the outer face---let the family $\widetilde{\mathcal{P}}$ consist of these three faces.
        Each of the points $p_l$ and $p_r$ lies on the boundary of exactly two of these faces, namely $c$ and one further face.
        Crucially, the points $p_l, p_1, p_r$, and $p_2$ occur in this order on the boundary of the cell $c$.
        Thus, the only face in $\widetilde{\mathcal{P}}$ such that both $p_l$ and $p_r$ lie on its boundary is the inner face $c$.
        Let $\beta'$ be an arbitrary of the two subcurves of $\beta$ with endpoints in $p_l$ and $p_r$.
        Then $\beta'$ either contains an internal point of the cell $c$ or crosses the curve $\psi$, leading to a contradiction.         
        Thus $c$ is indeed the unique face in $\pcal$ such that both $p_1$ and $p_2$ lie on its boundary.
    \end{innerproof}
    Because every point on the boundary of $c$ lies on the boundary of at least two faces, there exist faces $F_1$ and $F_2$ in $\pcal \setminus \{c\}$ such that $p_1$ lies on the boundary of $F_1$ and $p_2$ lies on the boundary of $F_2$.
    By the above claim, we have $F_1 \neq F_2$ and therefore, at least one of $F_1$ and $F_2$ is an inner face.
    Without loss of generality assume that $F_2$ is an inner face, we denote it by $F$ for simplicity.
    Let $v^\perp$ be a vector of non-zero length perpendicular to $v$.
    Recall that $c$ is a $v$-cell and its bases are parallel to the direction $v$ so projecting $x_1$ and $x_2$ on a line parallel to $v^\perp$ we obtain two points.
    In the remainder, we assume that the projection of $x_1$ is larger in direction $v^\perp$ than the base $x_2$, the proof is symmetric otherwise.
    Then the boundary of $F$ consists of some subcurves of $\beta$ together with some subcurves of the boundary of $c$.    
    The boundary of $F$ contains, by definition, no internal point of any cell from $R$.
    Therefore, every cell from $R$ is either contained inside $F$, or is internally disjoint from $F$.
    Also, every point on the boundary of $F$ belongs to some cell in $R$, and the region $R$ is simple (i.e., contains no holes).
    So for every point on the boundary of $F$, there is a cell in $R$ contained inside $F$ such that this point lies on the boundary of this cell.

    
    Let $p^*$ denote a minimal in $v^\perp$-direction point on the boundary of $F$, then from $p^*$ the inner face $F$ lies in $v^\perp$-direction.
    Note that $p^*$ does not belong to the boundary of $c$: because the projection of $x_2$ is smaller than the projection of $x_1$ in $v^\perp$-direction, the points at sufficiently small distance in $v^\perp$-direction from $x_2$ belong to $c$ and not to $F$.
    Let now $s^*$ denote an arbitrary of the two minimal subcurves of the boundary of $F$ that starts in $p^*$ and ends at a point that belongs to the boundary of $c$, then all points on this subcurve belong to $\beta$.
    As argued above, for every point $p$ of $s^*$ there is a cell $c_p$ contained in $F$ such that $p$ lies on the boundary of $c_p$.
    Because $F$ is disjoint from $R_\beta$ and $A'$ is contained in $R_\beta$, the cell $c_p$ does not belong to $A'$.
    Further, if $c_p$ would not be a $v$-cell it would belong to the maximal $v$-mixed region $A'$ because it shares a point with a boundary $\beta$ of $A'$ and no four cells touch in $\Omega$. 
    So $c_p$ is a $v$-cell for every $p$ on $s^*$.
    Furthermore, $c_p$ belongs to the maximal $v$-homogeneous region $A$ because along $s^*$ we reach the cell $c \in A$ by only visiting $v$-cells.
    So in particular, the cell $c_{p^*}$ belongs to $A$.
    By the choice of $p^*$, it belongs to the smaller in $v^\perp$-direction base, say $x^*$, of $c_{p^*}$, and in particular, $x^*$ is fully contained in $\beta$.
    Because no four cells touch in $\Omega$, all cells adjacent to $c_{p^*}$ at the interior of $x^*$ belong to $A'$, and in particular, none of them is a $v$-cell.
    So either one of such cells belongs to $S \cup L$, or they form a comb attached to $c_{p^*}$ along $x^*$.
    In any case the region $A$ containing $c_{p^*}$ is heavy---a contradiction.
\end{proof}

\lemmaLightHomogeneousLeaf*

\begin{proof}
    The leaf $A$ is a maximal either $v$-homogeneous or $v$-mixed region of $R$.
    If $A$ is a maximal $v$-homogeneous region, the lemma follows immediately.
    In the remainder, we thus assume that $A$ is $v$-mixed.
    We first handle the case that $A$ is $u$-homogeneous for some direction $u \neq v \in \dcal$.
    The region $A$ is a maximal $u$-homogeneous region of $R$: indeed, if there were a $u$-cell of $R \setminus A$ adjacent to $A$, it would contradict the maximality of the $v$-mixed region $A$.
    If $A$ is the unique node of $G_R^u$, i.e., $A = R$, the region $A$ is trivially a light $u$-homogeneous leaf of the tree $G_R^u$ and the lemma follows.
    Otherwise, $R \setminus A$ contains at least one cell so there exists a unique neighbor $A'$ of the leaf $A$ in the tree $G_R^v$, i.e., all cells of $R \setminus A$ adjacent to $A$ belong to the same maximal $v$-homogeneous region $A'$.
    Thus, all cells of $R \setminus A$ adjacent to $A$ belong to the same maximal $u$-mixed region and $A$ is again a light $u$-homogeneous leaf of the tree $G_R^u$.
    Hence, the lemma is proven for the case that $A$ is $u$-homogeneous for some $u \in \dcal$.
    Next, the region $A$ does not contain any cell from $S \cup L$ by lightness.
    So in the remainder, we assume that $A$ is $v$-mixed and it contains $x$-cells for at least two directions $x \in \dcal$.
    Let us point out that every subregion of the light region $A$ is also light by definition---this property will be actively used.

    To avoid some case distinctions later, it will be useful to assume that the leaf $A$ has a neighbor in the tree $G_R^v$, i.e., $A \neq R$ holds.
    For this, we first consider the case that $A = R$.
    The region $A = R$ is light and contains an $x_1$-cell and an $x_2$-cell for two distinct directions $x_1 \neq x_2 \in \dcal$.
    So the tree $G^{x_1}_R$ contains at least two nodes and hence any leaf $C$ of the tree $G^{x_1}_R$ has at least one neighbor.
    Any such leaf $C$ is also light due to $C \subseteq A = R$.
    Thus, we could use $A \coloneqq C$ as a light leaf with exactly one neighbor.
    For this reason, in the remainder of the proof we assume that the light leaf $A$ has exactly one neighbor in the tree $G_R^v$ and we will use $A'$ to denote this neighbor.    
        
    \begin{claim}\label{claim:holes-of-a}
        The region $A$ contains at most one hole.
        Furthermore, if $A$ contains a hole, then the region $A'$ is contained inside this hole.
        Also, in this case, every cell of $R \setminus A$ contained inside this hole and adjacent to $A$ belongs to $A'$.  
    \end{claim}
    \begin{innerproof}
        Consider an arbitrary hole $h$ of $A$.
        Because $R$ is simple, the hole $h$ contains a cell $c \in R$ adjacent to $A$.
        Every such cell $c$ is a $v$-cell by maximality of the $v$-mixed region $A$.
        Because $A'$ is the unique neighbor of $A$ in the tree $G^v_R$, the cell $c$ belongs to $A'$.
        The connectivity of the region $A'$ implies that it is contained in the hole $h$.
        From this, the claim follows.
    \end{innerproof}
    
    Next, we prove several useful properties of maximal homogeneous regions of $A$.
    \begin{claim}\label{claim:maximal-in-A-maximal-in-R}
        Let $X$ be a maximal homogeneous region of $A$.
        First, $X$ is a maximal homogeneous region of $R$.    
        Second, $X$ shares a point with the outer boundary of $R$.
        In particular, $X$ shares a point with the outer boundary of $A$.
    \end{claim}
    \begin{innerproof}
        Let $u \in \dcal$ be such that $X$ is a maximal $u$-homogeneous region of $A$.
        Because $A$ is $v$-mixed, we have $u \neq v$.
        First, for the sake of contradiction suppose that $X$ is not a maximal $u$-homogeneous region of $R$.
        Then there exists a $u$-cell $c$ of $R \setminus X$ adjacent to $X$.
        Because $X$ is maximal in $A$, we have $c \notin A$.
        Hence, $c$ is a $u$-cell from $R \setminus A$ adjacent to the maximal $v$-mixed region $A$ of $R$ with $u \neq v$, contradicting the maximality of $A$.
        So $X$ is indeed a maximal $u$-homogeneous region of $R$ and, in particular, a node of $G_R^u$. 
        
        Now, for the sake of contradiction, suppose that $X$ shares no point with the outer boundary of $R$.
        Hence, at each point on the outer boundary of $X$, the region $X$ is adjacent to a cell (other than a $u$-cell) of $R \setminus X$.
        All of these cells adjacent to the outer boundary of $X$ thus belong to the same maximal $u$-mixed region, say $X'$, of the region $R$ (the connectivity is witnessed by the outer boundary of $X$), and $X$ is contained inside a hole of $X'$.
        Therefore, $X$ is heavy by \cref{lem:homogeneous-region-surrounded-d-dir}.
        Together with $X \subseteq A$, this contradicts the lightness of $A$.
    \end{innerproof}

    \begin{figure}[t]
    \centering
    \includegraphics[width=6.5cm]{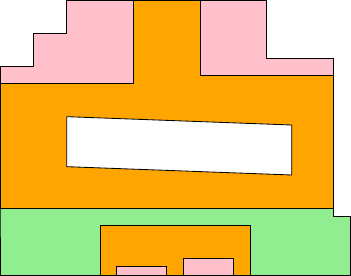}
    \caption{
    A region $A$ with at most one hole. 
    In this case, the white hole of $A$ contains the unique neighbor $A'$ of $A$ as well as possibly further cells of $R \setminus (A \cup A')$ contained in holes of $A'$.
    Each of the maximal homogeneous regions of $A$ (in green, orange, and pink) shares a point with the outer boundary of $A$, i.e., it is not fully surrounded by $A$, as it would be heavy otherwise.
    For each of the green and orange maximal homogeneous regions $X$ of $A$, the intersection $\partial X \cap \partial A$ consists of at least two curves inducing a ``nesting'' $XYXY$-free structure in the word $\omega$.
    For each of the pink maximal homogeneous regions $X$ of $A$, the intersection $\partial X \cap \partial A$ consists of a single curve, thus satisfying \cref{claim:single-curve-intersection}.
    } 
    \label{fig:light-homogeneous-leaf-word}
    \end{figure}

    \begin{claim}\label{claim:single-curve-intersection}
        There exist at least two maximal homogeneous regions $X$ of $A$ such that the intersection $\partial_A \cap \partial_X$ consists of a single curve of positive length.
    \end{claim}
    \begin{innerproof}
        First of all, by the previous claim, each maximal homogeneous region of $A$ shares a point with the outer boundary of $A$.
        As one can see in \cref{fig:light-homogeneous-leaf-word}, this intersection is not necessarily connected, though.
        
        Because no four cells touch in the diagram, each connected component of the intersection $\partial_A \cap \partial_X$ is a curve of positive length (i.e., not a single point).
        We can partition the outer boundary $\partial_A$ into subcurves of positive length such that each subcurve runs along the boundary of the same maximal homogeneous region of $A$ and is maximal with this property.
        We label each such subcurve by the corresponding maximal homogeneous region of $A$ and obtain a cyclic word $\omega$ in which no two consecutive letters are equal.
        Proving the claim is now equivalent to finding two distinct letters, each occurring exactly once in $\omega$.
        We focus on this in the remainder.

        We first argue that $\omega$ does not contain $XYXY$ as a cyclic subsequence for any two distinct maximal homogeneous regions $X \neq Y$ of $A$.
        For the sake of contradiction, suppose this is the case.
        Then there exist two such regions $X \neq Y$ as well as four pairwise distinct subcurves $\alpha_1^X, \alpha_1^Y, \alpha_2^X, \alpha_2^Y$ occurring in this ordering along $\partial_A$ such that $\alpha_1^X, \alpha_2^X$ are labeled $X$ and $\alpha_1^Y, \alpha_2^Y$ are labeled $Y$.
        Fix arbitrary internal points $p_1^X$, $p_1^Y$, $p_2^X$, and $p_2^Y$ on $\alpha_1^X$, $\alpha_1^Y$, $\alpha_2^X$, and $\alpha_2^Y$, respectively.
        Because $X$ (resp.\ $Y$) is a a region and no four cells touch, there exists a curve $\beta_X$ (resp.\ $\beta_Y$) with endpoints $p_1^X$ and $p_2^X$ (resp.\ $p_1^Y$ and $p_2^Y$) such that its interior is contained in the interior of $X$ (resp.\ $Y$).
        Because the points $p_1^X$,  $p_1^Y$, $p_2^X$, and $p_2^Y$ alternate on the outer boundary $\partial A$ of the (connected) region $A$ and we have $X \subseteq A$, $Y \subseteq A$, the curves $\beta_X$ and $\beta_Y$ intersect, i.e., distinct maximal homogeneous regions $X$ and $Y$ of $A$ intersect in their interior, yielding a contradiction.
        
        Thus, the cyclic word $\omega$ indeed does not contain any subsequence of the form $XYXY$.
        Informally speaking, the letters in $\omega$ define a non-intersecting, but possibly nested, structure.
        Because $A$ contains at least two maximal homogeneous regions, the word $\omega$ consists of at least two letters.
        From this, the claim follows by the following reasoning.
        If no letter in $\omega$ occurs more than once, then each of at least two maximal homogeneous regions of $A$ trivially satisfies the desired property.
        
        Otherwise, pick an arbitrary maximal homogeneous region $Z$ of $A$ that occurs at least twice in $\omega$. 
        Let $\omega_1$ and $\omega_2$ be two internally disjoint (i.e., possibly sharing start- or end-letters) subwords of $\omega$ 
        such that each of $\omega_1$ and $\omega_2$ starts and ends with $Z$, and every internal letter of $\omega_1$ and $\omega_2$ is distinct from $Z$.        
        Note that $\omega_1$ and $\omega_2$ are not cyclic anymore, these are just words.
        Because $\omega$ contains no subword of the form $ZYZY$, no internal letter of $\omega_i$ occurs in $\omega$ but outside $\omega_i$ for each $i \in [2]$.
        
        For each index $i \in [2]$, we proceed as follows.
        We start with $\omega' \coloneqq \omega_i$ and maintain the following invariant:
        \begin{itemize} 
            \item $\omega'$ is a subword of $\omega_i$, 
            \item $\omega'$ has equal start- and end-letters, 
            \item and every internal letter of $\omega'$ is first, distinct from the start-letter and second, does not appear in $\omega$ outside $\omega'$.
        \end{itemize}
        Note that $\omega'$ always has a length of at least three because no two consecutive letters are equal in $\omega$.
        If all internal letters of $\omega'$ are pairwise distinct, the invariant ensures that any such letter satisfies the desired condition.
        Otherwise, pick a letter $Z'$ occurring at least twice in $\omega'$ and restrict $\omega'$ to a subword between two consecutive occurrences of $Z'$.
        Because $\omega$ contains no subword of the form $Z'YZ'Y$, the invariant remains satisfied.
        Each such step decreases the length of $\omega'$ so the process terminates and eventually we find an internal letter in $\omega'$ that occurs exactly once.
        By the invariant, this letter comes from $\omega_i$ and occurs exactly once in $\omega$.
        Because $\omega_1$ and $\omega_2$ are internally disjoint, this results in two distinct letters, each occurring exactly once in $\omega$ as desired.
    \end{innerproof}
    For the remainder of the proof, we thus fix two maximal homogeneous regions $X_1 \neq X_2$ of $A$ such that each of the intersections $\partial_A \cap \partial X_1$ and $\partial_A \cap \partial X_2$ consists of a single curve of positive length.
    Let $u_1$ and $u_2$ be such that $X_1$ and $X_2$ are $u_1$- and $u_2$-homogeneous, respectively.
    Both $X_1$ and $X_2$ are subsets of $A$ and therefore, light.
    We also have $u_1 \neq v \neq u_2$.
    
    By \cref{claim:maximal-in-A-maximal-in-R}, the homogeneous regions $X_1$ and $X_2$ are also maximal in $R$ and thus they are nodes of the trees $G_R^{u_1}$ and $G_R^{u_2}$, respectively. 
    In the remainder of the proof, we argue that at least one of $X_1$ and $X_2$ is a leaf of the corresponding tree.
    In other words, there is an index $i \in [2]$ such that all cells of $R \setminus X_i$ adjacent to $X_i$ belong to the same maximal $u_i$-mixed region.
    For this, it suffices to show that these adjacent cells form a region, i.e., are connected.
    Recall that $X_i \subseteq A$ and $A'$ is the only neighbor of $A$ in $G_R^v$.
    So every cell adjacent to a cell of $X_i$ either belongs to $A$ or to $A'$.
    We will actively use this fact below.
    
    We also recall the property \ref{item:no-four-cells-touch} of a diagram. 
    In particular, it implies that for any two cells that share a point, their boundaries share a curve of positive length. 
    Thus, if we consider some simple curve, then the cells touching this curve ``from one side'' (which will become more precise from the context) form a (connected) region.
    This property will be used several times below.

    \begin{claim}
        For every $i \in [2]$, if the region $X_i$ contains a hole, then this hole contains $A'$. 
        In particular, $X_i$ contains at most one hole, and at most one of $X_1$ and $X_2$ contains a hole.
    \end{claim}
    \begin{innerproof}
        First, fix an index $i \in [2]$ and let $X_i$ contain a hole $h$.
        Because $X_i \subseteq A$, the regions $X_i$ and $A'$ are internally disjoint.
        Thus, the (connected) region $A'$ is fully contained either inside a hole of $X_i$ or outside the polygon defined by the outer boundary $\partial X_i$.
        For the sake of contradiction, suppose that $A'$ is not contained inside $h$.
        Thus, by \cref{claim:holes-of-a} together with the fact that $X_i \subseteq A$, the interior of $h$ contains no hole of $A$, i.e., all cells contained inside $h$ belong to $A$.

        Consider an arbitrary point $p$ on the boundary of the hole $h$.
        By simplicity of $R$, there is a cell $c$ of $R \setminus X_i$ inside $h$ adjacent to $X_i$ at $p$.
        By maximality of $X_i$ in $R$ (cf.\ \cref{claim:maximal-in-A-maximal-in-R}), the cell $c$ is not a $u_i$-cell.
        Following the boundary of $h$ witnesses connectivity of all such cells, i.e., all such cells belong to the same maximal $u_i$-mixed region, say $Y_i$, of $R$ fully contained in the hole $h$ of $X_i$.
        In particular, we have $Y_i \subseteq A$ as all cells inside $h$ belong to $A$ as argued above.
        The region $Y_i$ is a neighbor of $X_i$ in the tree $G_R^{u_i}$.
        By \cref{lem:homogeneous-region-surrounded-d-dir}, the region $Y_i$ is heavy, contradicting the lightness of its superset $A$.
        Thus, the hole $h$ indeed contains the region $A'$ in its interior.
        In particular, the region $X_i$ contains at most one hole.

        For the last claim, suppose that each of $X_1$ and $X_2$ contains a hole, say $h_1$ and $h_2$, respectively.
        Then each of the two holes $h_1$ and $h_2$ contains the region $A'$ in its interior.
        Because $A'$ is a region, i.e., non-empty and connected, the holes $h_1$ and $h_2$ cannot be disjoint.
        The regions $X_1$ and $X_2$ are internally disjoint.
        Thus, the region $X_1$ is contained inside the hole $h_2$, or the region $X_2$ is contained inside the hole $h_1$.
        However, this implies that at least one of the maximal homogeneous regions $X_1$ and $X_2$ of $A$ does not share a point with the outer boundary of $A$, contradicting \cref{claim:maximal-in-A-maximal-in-R}.
    \end{innerproof}
    Now we make a case distinction on whether one of $X_1$ and $X_2$ contains a hole.
    
    \subparagraph*{Case 1: At least one of $X_1$ and $X_2$ contains a hole} 
    By the previous claim, we know that at most one of $X_1$ and $X_2$ contains a hole.
    So without loss of generality, we assume that this is the case for $X_1$.
    Then $X_1$ contains exactly one hole $h_1$, the region $A'$ is contained inside $h_1$, and $X_2$ contains no holes.
    We now argue that $X_2$ is a leaf of the tree $G_R^{u_2}$.
    First, as $X_2$ shares a point with the outer boundary of $A$ by \cref{claim:maximal-in-A-maximal-in-R}, it is not contained inside $h_1$ and thus $X_2$ shares no point with $A'$.
    Thus, every cell of $R \setminus X_2$ adjacent to $X_2$ belongs to $A$.
    As $X_2$ contains no holes, all cells of $R$ adjacent to $X_2$ are adjacent along the outer boundary $\partial X_2$.    
    As all such cells belong to $A$ and no four cells touch, all such adjacencies occur along $\partial X_2 \setminus \partial A$ by definition of the outer boundary of $A$.
    On the other hand, we now argue that every point $p$ of $\partial X_2 \setminus \partial A$ is adjacent to some cell of $A \setminus X_2$.
    Indeed, if the point $p$ would belong to a hole boundary of $A$, by \cref{claim:holes-of-a}, the region $X_2$ would be adjacent to the region $A'$, leading to a contradiction.
    Thus, the point $p$ does not belong to any boundary of $A$ while being on the boundary of $X_2$.
    Hence, there is a cell of $A \setminus X_2$ adjacent to $X_2$ at $p$.
    Recall that by the choice of $X_2$, the intersection $\partial X_2 \cap \partial A$ consists of a single curve; thus, the remainder $\partial X_2 \setminus \partial A$ is also a single curve.
    Altogether, this implies that all cells of $R \setminus X_2$ adjacent to $X_2$ form a region as any two can be reached from each other along the curve $\partial X_2 \setminus \partial A$.
    Hence, all such adjacent cells belong to the same maximal $u_2$-mixed region and thus, $X_2$ is a desired light $u_2$-homogeneous leaf of $G_R^{u_2}$.

    \subparagraph{Case 2: None of $X_1$ and $X_2$ contains a hole}
    If for some $i \in [2]$, the region $X_i$ is non-adjacent to $A'$, the same reasoning as in \textbf{Case 1} implies that $X_i$ is a leaf of $G_R^{u_i}$.
    Indeed, in this case all cells of $R \setminus X_i$ adjacent to $X_i$ belong to $A \setminus X_i$, they are all adjacent to $X_i$ along a single curve $\partial X_i \setminus \partial A$, and each point on this curve is adjacent to some cell of $A \setminus X_i$, implying connectivity.
    So we remain with the case that both $X_1$ and $X_2$ are adjacent to $A'$.
    To conclude the proof, we make the last case distinction based on whether the region $A$ contains a hole.
    
    \subparagraph*{Subcase 2.1: $A$ contains a hole}
    By \cref{claim:holes-of-a}, the hole, say $h$, of $A$ is unique, the neighbor $A'$ is contained inside $h$, and at every point of the boundary of $h$, the region $A$ is adjacent to some cell (by simplicity of $R$), and this cell belongs to $A'$.
    We argue that $X_2$ is a leaf of the tree $G_R^{u_2}$.
    First, because $X_2$ contains no holes, for all cells of $R \setminus X_2$ adjacent to $X_2$, the adjacencies occur somewhere along the outer boundary $\partial X_2$.
    Next, since $A'$ is contained inside a hole of $A$ and $A'$ is the unique neighbor of $A$ in $G_R^{u_2}$, no cell of $R \setminus X_2$ is adjacent to $X_2$ along the outer boundary of $A$, i.e., along $\partial X_2 \cap \partial A$.
    Now consider an arbitrary point $p$ on the single curve $\partial X_2 \setminus \partial A$. 
    If $p$ belongs to the boundary of the hole $h$, there is a $v$-cell of $A'$ adjacent to $X_2$ at $p$.
    If $p$ does not belong to the boundary of $h$, it does not belong to any boundary of $A$, and thus there is a cell of $A \setminus X_2$ adjacent to $X_2$ at $p$---this cell is not a $u_2$-cell by the maximality of the $u_2$-homogeneous region $X_2$.
    Thus, at any point of $\partial X_2 \setminus \partial A$, there is a cell of $R \setminus X_2$ adjacent to $X_2$.
    So all cells of $R \setminus X_2$ adjacent to $X_2$ belong to the same maximal $u_2$-mixed region where the connectivity of these cells is witnessed by the curve $\partial X_2 \setminus \partial A$.
    Thus, the node $X_2$ indeed has a unique neighbor in the tree $G_R^{u_2}$, i.e., it is a leaf.

    \begin{figure}[t]
    \centering
    \includegraphics{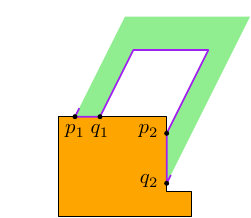}
    \caption{
    The region $A$ is depicted in orange.
    A part of its unique neighbor $A'$ is depicted in green.
    The outer boundary of $A$ is black and a part of the boundary $\psi_{A'}$ of $A'$ is represented in purple.
    If the intersection $\partial A \cap \psi_{A'}$ consists of at least two curves, the union of regions $A \cup A'$ would contain a white hole. 
    By simplicity of $R$, there would be a cell of $R \setminus (A \cup A')$ with the point $q_1$ on its boundary.
    However, this cell can be neither a $v$-cell by the maximality of the $v$-homogeneous region $A'$ nor of any different type by the maximality of the $v$-mixed region $A$.
    So the intersection $\partial A \cap \psi_{A'}$ indeed consists of a single curve.
    } 
    \label{fig:light-homogeneous-leaf-non-consecutive-intersection}
    \end{figure}

    \subparagraph*{Subcase 2.2: $A$ contains no holes}
    This is the last subcase.
    Here, the region $A'$ is adjacent to $A$ along some points of the outer boundary $\partial A$.
    Recall that each of $X_1$ and $X_2$ is adjacent to $A'$ as we handled the other case already.
    Those adjacencies happen at some points of the intersections $\partial X_1 \cap \partial A$ and $\partial X_2 \cap \partial A$, respectively.
    Let $\psi_{A'}$ denote the unique boundary (outer or hole) of $A'$ such that some points of this boundary of $A'$ are adjacent to $A$.
    This boundary is indeed unique because both $A$ and $A'$ are connected and they are internally disjoint.
    \begin{claim}
        The intersection $\partial A \cap \psi_{A'}$ consists of a single curve.
    \end{claim}
    
    \begin{innerproof}
        For the sake of contradiction, suppose that this intersection consists of at least two curves.
        Let $\alpha_1$ and $\alpha_2$ be two consecutive on $\partial A$ subcurves of this intersection.
        Let $p_1$ and $q_1$ be the endpoints of $\alpha_1$ and let $q_1$ and $q_2$ be the endpoints of $\alpha_2$. 
        We refer to \cref{fig:light-homogeneous-leaf-non-consecutive-intersection} for an illustration.
        Because each of $A$ and $A'$ is a region, i.e., connected, the region $A \cup A'$ contains a hole $h$ such that the point $p$ lies on the boundary of this hole for some $p \in \{p_1, p_2, q_1, q_2\}$.
        The point $p$ belongs, by definition, to both $\partial A$ and $\psi_{A'}$. 
        The region $R$ is simple so the hole $h$ contains a cell $c \in R \setminus (A \cup A')$ such that $p$ belongs to the boundary of $c$.
        No four cells touch.
        If $c$ is a $v$-cell, then this contradicts the maximality of the maximal $v$-homogeneous region $A'$. 
        If $c$ is not a $v$-cell, then this contradicts the maximality of the maximal $v$-mixed region $A$. 
        In each case, we obtain a contradiction so the claim follows.
    \end{innerproof}
    
    Let $\psi_{\cap} = \partial A \cap \psi_{A'}$---this intersection consists of a single curve by the above claim.
    Further, let $\alpha_i = \partial A \cap \partial X_i$ for each $i \in [2]$---this intersection also consists of a single curve by the choice of $X_i$.
    We refer to \cref{fig:light-homogeneous-leaf-boundary-intersections} for an illustration. 
    The curves $\psi_{\cap}$, $\alpha_1$, and $\alpha_2$ are subcurves of $\partial A$. 
    Because both $X_1$ and $X_2$ are adjacent to $A'$, the subcurve $\psi_{\cap}$ of $\partial_A$ intersects both internally disjoint subcurves $\alpha_1$ and $\alpha_2$.
    Thus, there exists an index $i \in [2]$ such that the intersection $\psi_\cap \cap \alpha_i$ is a single curve which contains at least one endpoint, say $p$, of $\alpha_i$.
    The point $p$ is also an endpoint of the subcurve $\partial X_i \setminus \alpha_i = \partial X_i \setminus \partial A$.
    Altogether, we have the following properties:    
    
    \begin{itemize}
        \item No cell of $R \setminus (A \cup A')$ is adjacent to $X_i$.
        \item For all cells of $A \setminus X_i$ adjacent to $X_i$, the adjacency happens along the single curve $\partial X_i \setminus \partial A$.
        \item At every point $q$ of $\partial X_i \setminus \partial A$, the region $X_i$ is adjacent to some cell of $A \setminus X_i$: this is because $A$ contains no holes so $q$ does not belong to any boundary of $A$.
        \item For all cells of $A'$ adjacent to $X_i$, the adjacency happens along the single curve $\psi_\cap \cap \alpha_i$.
        \item At every point $q$ of $\psi_\cap \cap \alpha_i$, there is a cell of $A'$ adjacent to $X_i$: this is because the subcurve $\psi_\cap$ of $\psi_{A'}$ runs along the boundary of $A'$.
    \end{itemize}

    \begin{figure}[h]
    \centering
    \includegraphics{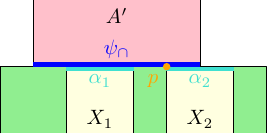}
    \caption{
    Schematic representation for Subcase 2.2. 
    The region $A$ is depicted in green and light yellow.
    The pink region $A'$ is adjacent to both regions $X_1$ and $X_2$. Thus, the consecutive intersection $\psi_\cap = \partial A \cap \psi_{A'}$ contains at least one endpoint $p$ of the intersection $\alpha_2 = \partial A \cap \partial X_2$.
    Thus, all cells adjacent to $X_2$ form a (connected) region.
    } 
    \label{fig:light-homogeneous-leaf-boundary-intersections}
    \end{figure}
    
    The two curves $\partial X_i \setminus \partial A$ and $\psi_\cap \cap \alpha_i$ share the point $p$.
    Thus, their union is a single (possibly closed) curve.
    Altogether, the cells of $R \setminus X_i$ adjacent to $X_i$ form a region as any two of them can reach each other by walking along $(\partial X_i \setminus \partial A) \cup (\psi_\cap \cap \alpha_i)$, i.e., they all belong to the same maximal $u_i$-mixed region.
    Therefore, $X_i$ is indeed the desired light $u_i$-homogeneous leaf of the tree $G_R^{u_i}$.
    This concludes the proof.
\end{proof}

\lemmaOneStepDecomposition*
\begin{proof}
    Recall that we have $d = |\dcal|$.
    We define the value $k = f_{\ref{lem:one-step-of-the-decomposition-d-dir}}(b,  \varepsilon) = 2 \cdot \ell + d \cdot (2 \cdot f_{\ref{lem:number-of-heavy-nodes-d-dir}}(b) + 3 \cdot f_{\ref{lem:number-of-heavy-nodes-d-dir}}(b) \cdot (2 \cdot \lceil 1 / \varepsilon \rceil + 2)) \in \Oh(b^2 \cdot \frac 1 \eps)$.
    We refer to \cref{fig:outline:arms} on page~\pageref{fig:outline:arms} for an illustration in the axis-aligned case.

    In the following, we describe the construction of the regions $O, R_1, R_2, \dots, R_{\lambda}$. 
    First, recall that no four cells touch in $\Omega$ so the set of cells $\nabla R$ is a region (i.e., connected) because we can follow $\partial R$ to reach any cell in $\nabla R$ from any other.
    We define $O^0 = \nabla R$ and $R^0 = R \setminus \nabla R$.
    By \cref{lem:minus-nabla-d-dir}, the set of cells $R^0$ is a disjoint union of regions of total complexity upper-bounded by $r \cdot f_{\ref{lem:minus-nabla-d-dir}}(b)$.
    So let $R^0_1, \dots, R^0_t$ be the non-empty connected components of $R^0$ for some $t \leq r \cdot f_{\ref{lem:minus-nabla-d-dir}}(b)$---note that each of them is a simple region because the starting region $R$ is simple and iteratively removing cells of an outer layer cannot produce a hole.
    Then $O^0, R^0_1, \dots, R^0_t$ is a decomposing collection with which we start.
    The construction will essentially consist of three main steps: exhaustive elimination of light $v$-homogeneous leaves in $G^v_{R^0_1}, \dots, G^v_{R^0_t}$ (cf.\ \cref{lem:adding-a-light-leaf-to-a-decomposing-collection-d-dir}) for every direction $v \in \mathcal{D}$, then contractions of some regions, and then another round of the exhaustive elimination of light $v$-homogeneous leaves.
    Let us remark that in every step we will take a direction $v \in \dcal$ and a maximal $v$-homogeneous region $X$ of $R^0_q$ for some $q \in [t]$, remove $X$ from $R^0_q$ and add it to $O$.
    Then the set of maximal homogeneous regions of $R^0_1, \dots, R^0_t$ after this operation is precisely the set of maximal homogeneous regions of $R^0_1, \dots, R^0_t$ minus the maximal homogeneous region $X$: indeed, a removal of a maximal homogeneous region can neither split a maximal homogeneous region nor can it merge two maximal homogeneous regions.
    For this reason, we will sometimes speak about maximal homogeneous regions without specifying the underlying region.
    And also, this ensures that the number of maximal homogeneous regions in question remains upper-bounded by $r \cdot f_{\ref{lem:minus-nabla-d-dir}}(b)$.

    For the first step, we choose the regions $A^1, A^2, \dots $ iteratively as follows.
    We start with~$i = 1$.
    If there exists an index $q \in [t]$ and a direction $w_i \in \mathcal{D}$ such that the tree $G^{w_i}_{R^{i-1}_q}$ (cf.\ \cref{lem:g-r-is-a-tree-d-dir}) contains a light $w_i$-homogeneous leaf $A^i$, we set $O^i = O^{i-1} \cup A^i$ and $R^i_q = R^{i-1}_q \setminus A^i$ for every $q \in [t]$.
    And continue with the next iteration $i+1$.
    This procedure exhaustively removes light homogeneous leaves from the graphs $(G_{R^0_j}^{v})_{j \in [t], v \in \mathcal{D}}$.
    Let $p$ denote the smallest integer such that none of the graphs in the family $(G_{R^p_j}^v)_{j \in [t], v \in \dcal}$ contains such a leaf.
    \cref{lem:light-leaf-implies-light-homogeneous-leaf-d-dir} implies that every leaf in each of the graphs $(G_{R^p_j}^{v})_{j \in [t], v \in \mathcal{D}}$ is now heavy.
    By construction every region $A^{i+1}$ (with $i \in [p-1]_0$) is a maximal $w_{i+1}$-homogeneous region of $R_q^i$ (for some $q \in [t]$) and hence, as argued earlier, $A^{i+1}$ is a maximal $w_{i+1}$-homogeneous region of some $R_q^0$ (for some $q \in [t]$).
    Therefore, $p$ is upper-bounded by the total complexity of $R^0_1, \dots, R^0_t$, i.e., $p \leq r \cdot f_{\ref{lem:minus-nabla-d-dir}}(b)$.

    \begin{claim}\label{claim:a-i-point-adjacent-with}
        The ordered collection $O^p, R_1^p, \dots, R_t^p$ is a decomposing collection of $R$.
        And for every $i \in [p]$, every cell in $A^i$ has a 
        point shared with $O^{i-1}$.
    \end{claim}
    \begin{innerproof}
        The sequence $O^0, R_1^0, \dots, R_t^0$ is a decomposing collection of $R$ as argued before.
        The claim follows from this by induction using \cref{lem:adding-a-light-leaf-to-a-decomposing-collection-d-dir}.
    \end{innerproof}

    
    Now let $O' = O^p$ and $R'_q = R^p_q$ for every $q \in [t]$.
    In particular, for every $q \in [t]$, the region~$R'_q$ is a subset of $R^0_q$ consisting of some maximal homogeneous regions of $R^0_q$.
    In the second step, we carry out another procedure adding some maximal homogeneous regions of $R'_1, \dots, R'_t$ to~$O'$ and involving some contractions as follows.

    For any fixed direction $v \in \dcal$ the following holds.
    By \cref{lem:number-of-heavy-nodes-d-dir}, the total number of heavy nodes in the graphs of the family $(G_{R'_q}^v)_{q \in [t]}$ is upper-bounded by $f_{\ref{lem:number-of-heavy-nodes-d-dir}}(b)$.
    Also, the exhaustive elimination of light leaves carried out above ensures that every leaf of each of these graphs is heavy.
    And by \cref{lem:g-r-is-a-tree-d-dir} each of these graphs is a tree.
    The number of nodes of degree at least three in a tree is upper-bounded by the number of its leaves. 
    Altogether, these properties imply that the total number of nodes of degree at least three in these graphs is upper-bounded by the number of heavy nodes, i.e., by $f_{\ref{lem:number-of-heavy-nodes-d-dir}}(b)$.

    In the following process for every $a = 0, 1, \dots, d$, we will construct the integers $p_a$ and $t_{a}$ and the sequences of regions $O^{a,p_a}, (R^{a, p_a}_i)_{i \in [t_{a}]}$ with the following properties:
    \begin{enumerate}
        \item\label{item:a-0-is-decomposing-collection} The sequence $O^{a,p_a}, (R^{a, p_a}_q)_{q \in [t_{a}]}$ is a decomposing collection of $R$ (cf.\ \cref{claim:a-a-j-shares-a-point}).
        \item For every $q \in [t_{a}]$, there exists an index $q' \in [t]$ such that the region $R^{a, p_{a}}_q$ is a union of some maximal homogeneous regions of $R'_{q'}$. 
        \item\label{item:number-of-leaves-and-degree-3} For every $v \in \dcal$ and every $q \in [t_{a}]$, the tree $G^v_{R^{a,p_{a}}_q}$ contains no light leaves.
        Hence, it contains at most $f_{\ref{lem:number-of-heavy-nodes-d-dir}}(b)$ leaves and therefore, also at most $f_{\ref{lem:number-of-heavy-nodes-d-dir}}(b)$ nodes of degree at least three.
    \end{enumerate}
    Let $p_0 = 0$ and let $t_{0} = t$.
    Further let $O^{0,0} = O'$,  and let $R^{0,0}_q = R'_q$ for every $q \in [t_{0}]$.
    Then this choice satisfies the above three conditions for $a = 0$.
    Now we proceed as follows.    
    Let $w_1, \dots, w_d$ be an arbitrary ordering of the directions in $\dcal$.
    Suppose we have already constructed those sequences for $0, \dots, a-1$ for some $0 \leq a-1 < d$.
    We now describe the construction of $p_a$, $t_a$, and the family of regions $O^{a,p_a}, (R^{a, p_a}_i)_{i \in [t_{a}]}$.
    To improve readability, we denote $w_a$ simply by $v$.
    Let $G^v$ denote the forest defined as the union of the graphs in the family $(G^v_{R^{a-1,p_{a-1}}_q})_{q \in [t_{a-1}]}$---each of the graphs in this family is indeed a tree by \cref{lem:g-r-is-a-tree-d-dir}.
    Now consider the subset, denoted by $S^v$, of all light nodes in $G^v$ of degree exactly two. 
    Then every region which is a subset of $S^v$ is also light.
    Then the subgraph of $G^v$ induced by $S^v$ is a node-disjoint union of paths whose number can be upper-bounded as follows:
    \begin{claim}\label{claim:number-of-paths-in-s}
        The subgraph of $G^v$ induced by $S^v$ is a node-disjoint union of at most $3 \cdot f_{\ref{lem:number-of-heavy-nodes-d-dir}}(b)$ paths.
    \end{claim}
    \begin{innerproof}
        Let $q$ denote the number of nodes of degree other than two in $G^v$, i.e., leaves (at most $f_{\ref{lem:number-of-heavy-nodes-d-dir}}(b)$ of them by property~\ref{item:number-of-leaves-and-degree-3}) and nodes of degree at least three (also at most $f_{\ref{lem:number-of-heavy-nodes-d-dir}}(b)$ of them by property~\ref{item:number-of-leaves-and-degree-3}).
        Then we have $q \leq 2\cdot f_{\ref{lem:number-of-heavy-nodes-d-dir}}(b)$.
        The edge set of the forest $G^v$ is uniquely partitioned into at most $q$ edge-disjoint paths with end-points in nodes of degree other than two.
        Now the connected components of $G^v[S^v]$ are obtained from this partition as follows.
        First, we remove all nodes of degree other than two: this keeps the number of (non-empty) paths upper-bounded by $q$ as a path can only lose its end-points this way, and some paths may become empty.
        And then we remove at most $f_{\ref{lem:number-of-heavy-nodes-d-dir}}(b)$ heavy nodes: each single removal splits a path into at most two, i.e., increases the number of paths by at most one.
        Hence, the number of connected components of $G^v[S^v]$ is at most $3 \cdot f_{\ref{lem:number-of-heavy-nodes-d-dir}}(b)$.
    \end{innerproof}

    Now let $z_v \leq 3 \cdot f_{\ref{lem:number-of-heavy-nodes-d-dir}}(b)$ denote the number of connected components of $G^v[S^v]$ (we recall that each such connected component is a path) and let $z'_v \leq z_v$ denote the number of connected components consisting of at least $2 \cdot \lceil 1 / \varepsilon \rceil + 2$ nodes.
    Further, let $S^v_1, \dots, S^v_{z_v}$ denote the node sets of connected components of $G^v[S^v]$ so that each of $S^v_1, \dots, S^v_{z'_v}$ contains at least $2 \cdot \lceil 1 / \varepsilon \rceil + 2$ nodes.
    Then $S^v_1, \dots, S^v_{z_v}$ are pairwise disjoint.   
    And for every $j \in [z'_v]$, the following applies.
    Because the graph $G^v$ is bipartite, every second node on the path $G^v[S^v_j]$ is a maximal $v$-homogeneous region.
    Let $H^v_j$ denote the set of all $v$-homogeneous nodes on the path $G^v[S^v_j]$ except for the endpoints of this path.
    Then we have $|H_j^v| \geq \lceil 1 / \varepsilon \rceil$. 
    Thus, there exists a $v$-homogeneous node, say $Q^v_j$, in $H^v_j$ such that 
    \begin{equation}\label{eq:weight-of-q}
        w(Q^v_j) \leq \varepsilon \cdot w(H^v_j).
    \end{equation}

    \begin{claim}\label{claim:q-shares-a-point-with-b}
        For every $j \in [z'_v]$, the region $Q^v_j$ shares a point with $O^{a-1,p_{a-1}}$.
    \end{claim}

    \begin{innerproof}
        The region $Q_j^v$ is a maximal $v$-homogeneous region of $R^{a-1,p_{a-1}}_{q_j}$ for some $q_j \in [t_{a-1}]$.
        Let $v^\perp$ be a vector of non-zero length perpendicular to $v$.
        Consider a maximal in $v^\perp$-direction base $x$ over the cells from $Q^v_j$ (i.e., project all bases of cells from $Q^v_j$ to $v^\perp$ and take a base with the largest in direction $v^\perp$ projection) and let $c$ denote the cell to which it belongs.
        Because $\nabla R \subseteq O^{a-1,p_{a-1}}$ and no cell of $Q^v_j$ is contained in $O^{a-1,p_{a-1}}$, no point of $x$ belongs to $\partial R$.
        The region $R$ is simple so every point of $x$ is adjacent to some cell of $R$ other than $c$.
        Because $Q^v_j$ is light, it is not adjacent to any cell in $S \cup L$ and it has no comb attached to any of its cells in $\Omega$.
        Thus, there is a $v$-cell $c' \in R$ adjacent to $c$ at some point of $x$.
        By the choice of $x$, we have $c' \notin Q^v_j$.
        Because $Q^v_j$ is a maximal $v$-homogeneous region of $R^{a-1,p_{a-1}}_{q_j}$, the cell $c'$ does not belong to $R^{a-1,p_{a-1}}_{q_j}$.
        By properties of a decomposing collection, the elements of the family $(R^{a-1,p_{a-1}}_{q})_{q\in[t_{a-1}]}$ are disjoint.
        So the cell $c'$ does not belong to $R^{a-1,p_{a-1}}_{q}$ for any $q\in[t_{a-1}]$.
        Therefore, $c'$ belongs to $O^{a-1,p_{a-1}}$, i.e., $Q^v_j$ indeed shares a point with $O^{a-1,p_{a-1}}$.
    \end{innerproof}
    
    \begin{claim}\label{claim:q-is-simple-and-no-nabla}
        For every $j \in [z'_v]$, the region $Q^v_j$ is simple and internally disjoint from $O^{a-1,p_{a-1}}$.
    \end{claim}

    \begin{innerproof}
        We have $Q_j^v \subseteq S^v$ so the second property applies simply by definition of the set $S^v$.
        Suppose the region $Q^v_j$ is not simple, i.e., there is a hole.
        We have $Q^v_j \subseteq R^{a-1,p_{a-1}}_{q_j}$ for some $q_j \in [t_{a-1}]$, and $R^{a-1,p_{a-1}}_{q_j}$ is a simple region by properties of a decomposing collection (cf.\ property~\ref{item:a-0-is-decomposing-collection}). 
        So since $Q^v_j$ is a maximal $v$-homogeneous region, there exists a neighbor, say $Y$, of $Q^v_j$ in $G^v$ such that $Y$ is contained in one of the holes of $Q^v_j$.
        By \cref{lem:homogeneous-region-surrounded-d-dir}, the region $Y$ is heavy.
        Recall that by definition, the region $Q^v_j$ is a node of the path $G^v[S^v_j]$ but not an endpoint.
        So for its neighbor $Y$, we also have $Y \in S^v_j$.
        But all nodes in $S^v_j \subseteq S^v$ are light by definition---a contradiction.
    \end{innerproof}

    For every $j \in [z'_v]$, we contract the $v$-homogeneous region $Q^v_j$.
    To later distinguish the contractions carried out in different iterations, we call the contractions of $Q_1^v, \dots, Q_{z'_v}^v$ the \emph{$v$-contraction}.
    \begin{claim}\label{claim:one-contraction-well-defined}
        The $v$-contraction is well-defined. 
    \end{claim}
    \begin{innerproof}
        For every $j \in [z'_v]$, the region $Q^v_j$ is simple and $v$-homogeneous by the previous claim.
        And for $j \neq j' \in [z'_v]$ the maximal $v$-homogeneous regions $Q^v_j$ and $Q^v_{j'}$ are disjoint, in particular, they are internally disjoint. 
    \end{innerproof}
    Later we will also argue that the $v$-contractions 
    are pairwise disjoint for directions $v \in \dcal$ 
    so that the final contraction is well-defined as well.

    Now let $O^{a,0} = O^{a-1,p_{a-1}} \cup \bigcup_{j \in [z'_v]} Q^v_j$ and let $R^{a,0}_1, \dots, R^{a, 0}_{t_{a}}$ be the non-empty connected components of $R \setminus O^{a,0}$ for some integer $t_{a}$.    

    \begin{claim}
        The sequence $O^{a,0}, R^{a,0}_1, \dots, R^{a, 0}_{t_{a}}$ is a decomposing collection of $R$.
    \end{claim}
    \begin{innerproof}
        We know that $O^{a-1,p_{a-1}}$ is a region by property \ref{item:a-0-is-decomposing-collection}.
        And by \cref{claim:q-shares-a-point-with-b}, for every $j \in [z'_v]$ the region $Q_j^v$ shares a point with $O^{a-1,p_{a-1}}$. 
        No four cells touch in $\Omega$ so $O^{a,0}$ is a region.
        To obtain the regions $(R^{a,0}_q)_{q \in [t_{a}]}$ we started with the family $(R^{a-1, p_{a-1}}_i)_{i \in [t_{a-1}]}$ of pairwise disjoint simple regions and removed the regions $Q_1^v, \dots, Q_{z'_v}^v$.
        Because each of the regions $Q_1^v, \dots, Q_{z'_v}^v$ shares a point with $O^{a-1,p_{a-1}}$ and every region in $(R^{a-1, p_{a-1}}_i)_{i \in [t_{a-1}]}$ corresponds to a hole in $O^{a-1,p_{a-1}}$, this removal does not produce any hole, i.e., each region in $(R^{a,0}_q)_{q \in [t_{a}]}$ is simple.
        The remaining properties of a decomposing collection follow immediately.
    \end{innerproof}
    
    Now we carry out another round of the elimination of light homogeneous leaves.
    First of all, we eliminate all cells contained in the nodes on the paths $(S^v_j)_{j \in [z_v']}$ as follows. 
    We start with $O^{a,0}$ and proceed for each $j \in [z_v']$ as follows.
    Process the nodes on the path $S^v_j$ in the order of increasing distance to $Q^v_j$ and break ties arbitrarily.
    As long as the current node $X$ (recall that it is light) of $S^v_j$ was not eliminated completely (i.e., some maximal homogeneous region of $X$ is still not a part of $O^{a,0}$), take a homogeneous leaf of one of the current subtrees such that this leaf is contained in $X$ and add it to $O^{a,0}$---this is possible for the following reason. 
    The unique neighbor of $X$ on this path with the smaller distance to $Q^v_j$ was already fully eliminated, i.e., added to $O^{a,0}$ (either this neighbor is $Q^v_j$ itself or it has been already fully processed due to the smaller distance).
    The other neighbor of $X$ was not affected during this process due to larger distance to $Q^v_j$.
    So if $X$ is $v$-homogeneous, then it is a light $v$-homogeneous leaf of one of the current subtrees and can be eliminated.
    If $X$ is $v$-mixed, then every maximal $v$-mixed node of one of the current subtrees which is a subset of $X$ is a leaf so by \cref{lem:light-leaf-implies-light-homogeneous-leaf-d-dir} it contains a $w$-homogeneous leaf as a subset for some direction $w \neq v \in \dcal$.
    This way, we add all cells on the paths $(S^v_j)_{j \in [z_v']}$ to $O^{a,0}$. 
    Let $y$ be the number of maximal homogeneous regions added to $O^{a,0}$ this way and let $A^{a,1}, \dots, A^{a,y}$ be the ordering in which they were added.
    For every index $j \in [y]$, we let $O^{a,j} = O^{a,j-1} \cup A^{a,j}$ and $R^{a,j}_{q'} = R^{a,j-1}_{q'} \setminus A^{a,j}$ for all $q' \in [t_{a}]$.
    
    Next, starting with $j=y+1$, as long as there exists a direction $u_j \in \dcal$ and an index $q \in [t_{a}]$ such that the tree $G^{u_j}_{R^{a,j-1}_q}$ contains a light $u_j$-homogeneous leaf, say $A^{a,j}$, we set $O^{a,j} = O^{a,j-1} \cup A^{a,j}$ and $R^{a,j}_{q'} = R^{a,j-1}_{q'} \setminus A^{a,j}$ for all $q' \in [t_{a}]$---we naturally discard $R^{a,j}_{q'}$ and decrease $t_a$ if this region became empty in this step.
    We finally define $p_a$ to be the smallest integer such that no such direction exists anymore.
    Then move to the iteration $a+1$ if $a < d$ (and stop otherwise).    
   
    \begin{claim}\label{claim:a-a-j-shares-a-point}
        For every $j \in [p_a]$, the sequence $O^{a,j}, (R^{a,j}_{q})_{q \in [t_{a}]}$ is a decomposing collection of $R$.
        In particular, $O^{a,p_a}, (R^{a,p_a}_{q})_{q \in [t_{a}]}$ is a decomposing collection of $R$.
        Further, for every $j \in [p_a]$, every cell in the region $A^{a,j}$ shares a point with $O^{a,j-1}$.
    \end{claim}
    \begin{innerproof}
        In the previous claim we argued that the sequence $O^{a,0}, (R^{a,0}_{q})_{q \in [t_{a}]}$ is a decomposing collection of $R$.
        The remainder follows from \cref{lem:adding-a-light-leaf-to-a-decomposing-collection-d-dir} by induction over $j$.
    \end{innerproof}

    \begin{claim}\label{lem:neighbors-of-contraction}
        For every $j \in [z'_v]$, we have $S^v_j \subseteq O^{a, p_a}$.
        In particular, every cell in $R \setminus Q^v_j$ adjacent to $Q^v_j$ belongs to $O^{a, p_a}$.
    \end{claim} 
    \begin{innerproof}
        The first claim follows immediately from the construction.
        Now consider a cell $c \in R \setminus Q_j^v$ adjacent to $Q_j^v$.
        If $c$ belongs to $O^{a-1,p_{a-1}}$, the second claim follows.
        Otherwise, because $Q_j^v$ is a node of $G^v$, i.e., a maximal $v$-homogeneous region of some region in the family $(R^{a-1,p_{a-1}}_q)_{q \in [t_{a-1}]}$, the cell $c$ belongs to some neighbor of $Q_j^v$ in $G^v$.
        Because $Q_j^v$ is a node of $G^v[S^v_j]$ and it is not an end-node of this path, the cell $c$ belongs to $S^v_j$.
        By the first claim, we have~$c \in O^{a, p_a}$.
    \end{innerproof}
    
    \begin{claim}
        The union of the $w_a$-contractions for all $a \in [d]$ is well-defined, i.e., the contracted regions are pairwise internally disjoint.
    \end{claim}
    \begin{innerproof}
        We prove the claim by induction.
        By \cref{claim:one-contraction-well-defined}, for any $a \in [d]$, the regions contracted in $w_a$-contraction are pairwise internally disjoint.
        In particular, the claim is true for $j = 1$. 
        Now suppose it holds for some $1 \leq j < a$.
        We show that every region contracted in the $w_{j+1}$-contraction is internally disjoint from every region contracted in a $w_q$-contraction for any $1 \leq q \leq j$.
        All regions contracted in $w_q$-contraction belong to $O^{q,0} \subseteq O^{q, p_q} \subseteq O^{j, p_{j}}$.
        Therefore, by \cref{claim:q-is-simple-and-no-nabla} the regions contracted in $w_q$-contraction are internally disjoint from the regions contracted in $w_{j+1}$-contraction as claimed.
    \end{innerproof}
    
    \begin{claim}\label{claim:weight-contraction}
        For every $a \in [d]$, the total weight of the cells contracted in the $w_a$-contraction is upper-bounded by $\varepsilon \cdot w((O^{a,p_a} \setminus \nabla R) \cap C_{w_a})$.
    \end{claim}
    \begin{innerproof}
        Let $a \in [d]$ be arbitrary and let $v = w_a$ for simplicity.
        By the choice of $Q^{v}_j$ (cf.\ \eqref{eq:weight-of-q}), we have $w(Q^{v}_j) \leq \varepsilon \cdot w(H^{v}_j)$ for every $j \in [z'_{v}]$ where $H^v_1, \dots, H^v_{z'_v}$ are pairwise disjoint subsets of $C_v$ and each of them is internally disjoint from $\nabla R$. 
        Further, by \cref{lem:neighbors-of-contraction}, we have $H^v_j \subseteq S^v_j \subseteq O^{a,p_a}$.
        So the total weight of the $v$-contraction is 
        \[
            \sum_{j \in [z'_v]} w(Q^v_j) \leq \sum_{j \in [z'_v]} \varepsilon \cdot w(H^v_j) \leq \varepsilon \cdot w((O^{a,p_a} \setminus \nabla R) \cap C_{v})
        \]
        as claimed.
    \end{innerproof}

    \begin{claim}\label{claim:no-contractions-in-nabla}
        All contractions occur in $O^{d,p_d} \setminus \nabla R$.
        The total weight of all contractions is upper-bounded by $\varepsilon \cdot w(O^{d,p_d} \setminus \nabla R)$.
    \end{claim}
    \begin{innerproof}
        Every contraction is a part of $w_a$-contraction for some $a \in [d]$.
        First, by \cref{claim:q-is-simple-and-no-nabla} and due to $\nabla R = O^0 \subseteq O' = O^{0,0} \subseteq O^{a-1,p_{a-1}}$, no $w_a$-contraction occurs in $\nabla R$.
        And second, recall that by definition, the family $(C_v)_{v \in \dcal}$ consists of pairwise disjoint sets of cells.
        So with the previous claim the total weight of the contracted cells is upper-bounded by 
        \[
            \sum_{a \in [d]} \varepsilon \cdot w((O^{a,p_a} \setminus \nabla R) \cap C_{w_a}) \leq \sum_{a \in [d]} \varepsilon \cdot w((O^{d,p_d} \setminus \nabla R) \cap C_{w_a}) \leq \varepsilon \cdot w(O^{d,p_d} \setminus \nabla R)
        \]
        as claimed.
    \end{innerproof}

    \begin{claim}
        In total, the (pairwise disjoint) regions in the family $(R^{a,p_a}_{q})_{q \in [t_{a}]}$ contain at most $2 \cdot f_{\ref{lem:number-of-heavy-nodes-d-dir}}(b) + 3 \cdot f_{\ref{lem:number-of-heavy-nodes-d-dir}}(b) \cdot (2 \cdot \lceil 1 / \varepsilon \rceil + 2)$ maximal $w_a$-homogeneous regions.
    \end{claim}
    \begin{innerproof}
        To prove the bound, we first consider the trees in the family $(G_{R^{a-1,p_{a-1}}_q}^{w_a})_{q \in [t_{a-1}]}$, i.e., in the forest $G^v$.
        In total, they contain at most $f_{\ref{lem:number-of-heavy-nodes-d-dir}}(b)$ heavy nodes by \cref{lem:number-of-heavy-nodes-d-dir}.
        Each leaf of this forest is heavy (cf.\ property~\ref{item:number-of-leaves-and-degree-3}).
        So there exist at most $f_{\ref{lem:number-of-heavy-nodes-d-dir}}(b)$ leaves in $G^v$.
        And thus there are also at most $f_{\ref{lem:number-of-heavy-nodes-d-dir}}(b)$ nodes of degree at least three in the forest $G^v$.
        By definition, the set $S^v = \bigcup_{j \in [z_v]} S^v_j$ is the set of all light nodes of degree exactly two in~$G^v$.
        And we have $z_v \leq 3 \cdot f_{\ref{lem:number-of-heavy-nodes-d-dir}}(b)$ by \cref{claim:number-of-paths-in-s}.
        For every $z'_v < j \leq z_v$, we have $|S^v_j| < 2 \cdot \lceil 1 / \varepsilon \rceil + 2$.
        And for every $j \in [z'_v]$, we have $S^v_j \subseteq O^{a,p_a}$ by \cref{lem:neighbors-of-contraction}, i.e., no cell of $S^v_j$ belongs to any region in the family $(R^{a,p_a}_{q})_{q \in [t_{a}]}$.
        Thus, by construction, every maximal $w_a$-homogeneous region of one of $(R^{a,p_a}_{q})_{q \in [t_{a}]}$ is either a heavy node of $G^v$, or a node of degree at least three in $G^v$, or it is one of at most $3 \cdot f_{\ref{lem:number-of-heavy-nodes-d-dir}}(b) \cdot (2 \cdot \lceil 1 / \varepsilon \rceil + 2)$ nodes of $\bigcup_{j \in \{z'_v+1, \dots, z_v\}} S^v_j$.
        From this the bound follows.
    \end{innerproof}

    \begin{claim}\label{claim:complexity-r-d-p-d}
        The total complexity of all regions in $(R^{d,p_d}_{q})_{q \in [t_{d}]}$ as well as the value $|\{q \in [t_{d}] \mid R^{d,p_d}_{q} \neq \emptyset\}|$ (i.e., number of non-empty regions in this family) are both upper-bounded by $k$. 
    \end{claim}
    \begin{innerproof}
        First of all, the pairwise disjoint regions in the family $(R^{a,p_a}_{q})_{q \in [t_{a}]}$ contain at most $2 \cdot \ell$ cells from $S \cup L$.
        Now fix an arbitrary $a \in [d]$.
        By the previous claim, the regions in the family $(R^{a,p_a}_{q})_{q \in [t_{a}]}$ contain at most $2 \cdot f_{\ref{lem:number-of-heavy-nodes-d-dir}}(b) + 3 \cdot f_{\ref{lem:number-of-heavy-nodes-d-dir}}(b) \cdot (2 \cdot \lceil 1 / \varepsilon \rceil + 2)$ maximal $w_a$-homogeneous regions.
        In iterations, $a+1, \dots, d$, the number of maximal $w_a$-homogeneous regions can only decrease because every step takes one maximal homogeneous region and removes it. 
        So this bound also holds for elements of the family $(R^{d,p_d}_{q})_{q \in [t_{d}]}$.
        Because $|\dcal| = d$, pairwise disjoint regions in the family $(R^{d,p_d}_{q})_{q \in [t_{d}]}$ contain at most $2 \cdot \ell + d \cdot (2 \cdot f_{\ref{lem:number-of-heavy-nodes-d-dir}}(b) + 3 \cdot f_{\ref{lem:number-of-heavy-nodes-d-dir}}(b) \cdot (2 \cdot \lceil 1 / \varepsilon \rceil + 2)) = k$ maximal homogeneous regions.
        This bounds the total complexity of those regions as well as the number of non-empty elements of this family.
    \end{innerproof}

    \begin{claim}\label{claim:depth-of-b-d-p-d}
        The depth of $O^{d, p_d}$ is upper-bounded by $r \cdot f_{\ref{lem:minus-nabla-d-dir}}(b) + 1$.
    \end{claim}
    \begin{innerproof}
        To bound the depth of $O^{d, p_d}$ we will rely on \cref{lem:depth-lemma-for-B-d-dir}.
        For this, we define the following sequence of pairwise internally disjoint regions:
        \begin{enumerate}
            \item First, $O^0 = \nabla R$.
            \item Then $A^1, \dots, A^p$.
            \item After that for $a = 1, \dots, d$ and $v = w_a$
            \begin{enumerate}
                \item $Q_1^v, \dots, Q_{z'_v}^v$,
                \item followed by $A^{a,1}, \dots, A^{a,p_a}$.
            \end{enumerate}
        \end{enumerate}
        By construction, $O^{d, p_d}$ is an internally disjoint union of the regions in this sequence.
        Then by \cref{claim:a-i-point-adjacent-with}, \cref{claim:q-shares-a-point-with-b}, and \cref{claim:a-a-j-shares-a-point}, this sequence satisfies the preconditions of \cref{lem:depth-lemma-for-B-d-dir}.
        So the depth of $O^{d, p_d}$ is upper-bounded by the number of elements in this sequence.
        By construction every region in this sequence, except for the first one, is a maximal homogeneous region of one of $R^0_1, \dots, R^0_t$.
        In the beginning of the proof of this lemma we have argued that the total complexity of these regions is upper-bounded by $r \cdot f_{\ref{lem:minus-nabla-d-dir}}(b)$.
        Thus, the depth of~$O^{d, p_d}$ is upper-bounded by $r \cdot f_{\ref{lem:minus-nabla-d-dir}}(b) + 1$.
    \end{innerproof}

    \begin{claim}\label{claim:r-i-is-heavy}
        For every $q \in [t_{d}]$, if the region $R^{d,p_d}_q$ is non-empty, then it is heavy.
    \end{claim}
    \begin{innerproof}
        Suppose that $R^{d,p_d}_q$ is non-empty and light for some $q \in [t_{d}]$.
        Because $R^{d,p_d}_q$ is non-empty, the graph $G^{w_1}_{R^{d,p_d}_q}$ contains at least one node and therefore, it contains a leaf which is then light.
        By \cref{lem:light-leaf-implies-light-homogeneous-leaf-d-dir}, there also exists a light $w$-homogeneous leaf of $G^w_{R^{d,p_d}_q}$ for some direction $w \in \dcal$ contradicting the definition of $R^{d,p_d}_q$. 
    \end{innerproof}
    Finally, we define $O = O^{d,p_d}$ and we define the regions $R_1, \dots, R_\lambda$ as all non-empty elements of the family $(R^{d,p_d}_{q})_{q \in [t_{d}]}$.
    By \cref{claim:a-a-j-shares-a-point} it is a decomposing collection of $R$.
    The complexity of each of $R_1, \dots, R_\lambda$ and an upper-bound on $\lambda$ follow by \cref{claim:complexity-r-d-p-d}.
    Each of $R_1, \dots, R_\lambda$ is heavy by \cref{claim:r-i-is-heavy}.
    \cref{claim:no-contractions-in-nabla} bounds the total weight of contracted cells and implies that all contractions occur in $O$. 
    Finally, \cref{claim:depth-of-b-d-p-d} bounds the depth of $O$.
\end{proof}

\bibliographystyle{plainurl}
\bibliography{bib}

\end{document}